\pdfoutput=1
\documentclass[aps,prx,reprint,superscriptaddress,nofootinbib]{revtex4-2}
\usepackage{paper}

\begin{document}

\title{Learning non-Abelian symmetries: from non-Pauli stabilizers to
  many-body dynamics}

\author{Aidan Epperly}
\thanks{These authors contributed equally to this work.}
\affiliation{Department of Mathematics, University of California, Davis, CA 95616, USA}
\author{Gideon Lee}
\thanks{These authors contributed equally to this work.}
\affiliation{Pritzker School of Molecular Engineering, The University of Chicago, Chicago, Illinois 60637, USA}
\author{Samyak Surti}
\thanks{These authors contributed equally to this work.}
\affiliation{Department of Computer Science, University of California, Davis, CA 95616, USA}
\email{spsurti@ucdavis.edu}

\begin{abstract}

    Symmetries are central to quantum information, computing, and physics. These ideas come together in the State Hidden Subgroup Problem (StateHSP), which asks for the symmetry group of a quantum state, given copies. 
    We give an efficient algorithm to solve StateHSPs defined over nilpotent groups admitting constant-length central series with a penultimate term of constant exponent. As applications of our algorithm, we show that one can learn $n$-qubit $\XS$ stabilizer states with $O(n^3\log(n/\delta))$ copies and $O(n^4\log (n/\delta))$ classical time and $n$-qubit, degree-$d$ generalized phase states, with phase polynomials defined over $\bb Z_{2^r}$ for $r,d = O(1)$, in $\poly(n)\log(1/\delta)$ copies and classical time, for $\delta$ the failure probability. Via a straightforward reduction to the latter, we also show that $n$-qubit Clifford hierarchy stabilizer states defined over stabilizers with constant Clifford hierarchy level can be learned in $\poly(n)\log(1/\delta)$ copies and classical time.
    Beyond learning nonabelian stabilizer states, we further study the problem of learning dynamical symmetries. Through the Choi state, this reduces to a StateHSP. However, additional promises on the dynamics are needed to maintain an orthogonality gap large enough for efficient learning. We show that generic dynamics provide such promises, with the notion of genericity borrowed from statistical physics in terms of an absence of resonances, presence of disorder, or randomness in time. Together, our results not only establish new efficient algorithms for non-abelian StateHSPs, they also show that hidden subgroup structure arises naturally across quantum information and many-body physics, and further that the StateHSP is a natural lens by which to view the connections between these fields. 

\end{abstract}

\maketitle

\section{Introduction}
\label{sec:intro}
Symmetry is ubiquitous in quantum information and quantum computing. Given a quantum object, e.g., a quantum state or an operator, we are often interested in the symmetries that can be imposed on this object~\cite{Bennett_PRA_1996_mixed_state_entanglement,Wallman_PRA_2016_noise_tailoring,Dankert_PRA_2009_exact_approx_unitary_designs,Barenco_SIAMJComput_1997_symmetrization,Zanardi_PLA_1999_symmetrizing,gottesman1997stabilizercodesquantumerror} or are intrinsic to this object~\cite{Gottesman_arXiv_1998_Heisenberg_rep,Aaronson_PRA_2004_improved_sim_stab_circs,bravyi2017taperingqubitssimulatefermionic,Montanaro_Quantum_2017_Bell_sampling,Gross_CMP_2021_Clifford_Schur_Weyl,Chen_PRB_2013_SPT_cohomology,Bouland_STOC_2025_state_hidden_subgroup,kitaev_arXiv_1995_abelian_stabilizer,Childs_RMP_2010_qu_alg_algebraic_probs,Eastin_PRL_2009_restrictions_transversal,Bravyi_PRL_2013_classification_topologically_protected}, with the goal of performing tasks such as noise twirling, quantum error mitigation, quantum error correction, realizing unitary designs, or performing state/channel tomography, among others. As such, this work considers the following question: \\
\begin{center}
    \textit{Given black-box access to a quantum object, can you learn its symmetries efficiently?}
\end{center}

A canonical instance of this question is the task of learning Pauli stabilizer states~\cite{Dehaene_PRA_2003_Clifford_stabilizer,Montanaro_Quantum_2017_Bell_sampling}. An algorithm agnostic to the structure of these states~\cite{Haah_IEEE_2017_sample_optimal_tomography} will require exponentially many copies in the number of qubits. By contrast, Montanaro, building off of Refs.~\cite{AaronsonGottesman_2008_identifying_stabilizer_states,Aaronson_PRA_2004_improved_sim_stab_circs,Rocchetto_arXiv_2018_stabiliserstatesefficientlypaclearnable}, gave a beautifully simple algorithm~\cite{Montanaro_Quantum_2017_Bell_sampling} requiring just a linear number of copies and cubic classical time. Crucially, these algorithms utilize the invariance of Pauli stabilizer states under the action of an abelian Pauli subgroup and Fourier sampling---projection onto Fourier sectors---over representations of abelian groups~\cite{Childs_RMP_2010_qu_alg_algebraic_probs,Hinsche_PRXQuantum_2026_abelian_StateHSP}. Indeed, the symmetry structure of Pauli stabilizer states has also been leveraged to efficiently, classically simulate Clifford circuits~\cite{Gottesman_arXiv_1998_Heisenberg_rep,Aaronson_PRA_2004_improved_sim_stab_circs}. 

Naturally, generalizing such ideas to a broader class of quantum objects is an attractive proposition. However, the primary impediment in doing so, in some sense, is the ambient group of symmetries that act on these objects rather than the objects themselves. In particular, symmetries of certain quantum objects may be too ungainly \cite{Hallgren_JACM_2010_limitations_coset_states,Moore_SIAMJComput_2008_symmetric_group_strong_Fourier,Kuperberg_SIAMJComput_2005_dihedral_HSP}, rendering Fourier-sampling-based approaches futile, while on the other hand, some quantum objects may have underlying symmetry structure that has not yet received sufficient attention in the literature. A timely example is the stabilizer formalism itself. Pauli stabilizers form only a skeleton of the codes and states of physical interest. For instance, the $XP$~\cite{Ni_JMP_2015_noncommuting_stabilizers,Webster_Quantum_2022_XP_formalism} and Clifford-hierarchy stabilizer formalisms~\cite{fechisin2026cliffordhierarchystabilizerformalismapplications,Kobayashi_PRL_2026_Clifford_hierarchy_stabilizer_codes} describe codes whose stabilizers are no longer Pauli operators and commute only on the code space. These capture topological order beyond the Pauli setting, including twisted quantum doubles and nonabelian topological order~\cite{fechisin2026cliffordhierarchystabilizerformalismapplications,Christos_arXiv_2026_nonabelian_qLDPC_gauging,Zhu_arXiv_2026_nonabelian_qLDPC_TQFT}, and are of growing interest in quantum error correction as routes to magic states~\cite{Kobayashi_PRL_2026_Clifford_hierarchy_stabilizer_codes,Christos_arXiv_2026_nonabelian_qLDPC_gauging,Zhu_arXiv_2026_nonabelian_qLDPC_TQFT,Chang_arXiv_2026_magic_code_surgery,Davydova_PRX_2026_universal_ft_without_knots}. Hence, developing a unifying perspective may aid in classifying when certain symmetry-learning tasks are tractable and when others are provably hard.

Towards codifying such a perspective for quantum states, 
the authors of Ref.~\cite{Bouland_STOC_2025_state_hidden_subgroup} introduce
the \df{state hidden subgroup problem (StateHSP)}\footnote{It should be noted that a simpler version of this problem was originally posed in Ref.~\cite{Friedl_SIAMJComput_2014_hidden_translation} nearly two decades prior to Bouland et al.'s work as the \textsf{Stabilizer} problem}. The StateHSP was initially introduced purely as a way to formalize the search version of bipartite and multipartite entanglement testing~\cite{Harrow_JACM_2013_testing_product_states,Harrow_ACMSIAM_2017_multipartite_entanglement_testing,jones2024testingmultipartiteproductnesseasier}, called the \df{hidden cut problem}. Morally, the StateHSP is a natural quantum analog of the classical \df{hidden subgroup problem (HSP)}. However, in this work we argue that the StateHSP can serve as a powerful organizing principle for the task of symmetry-learning quantum objects more generally. Our work builds off of ideas presented in earlier works concerning the HSP~\cite{Simon_SIAMJComput_1997_quantum_computation,roetteler1998polynomialtimesolutionhiddensubgroup,Hallgren_STOC_2000_normal_subgroup_reconstruction,shor_SIAM_1997_polynomial_factoring,kitaev_arXiv_1995_abelian_stabilizer,jozsa_PRSL_1998_quantum_alg_fourier,hallgren_ACM_2007_pells_equation,ettinger_IPL_2004_quantum_query_complexity,hallgren_SIAM_2003_hidden_subgroup,grigni_Combinatorica_2004_nonabelian_hsp,ivanyos_IJFCS_2003_efficient_some_nonabelian,bacon_IEEE_2005_optimal_meas_hsp,Bacon_CJTCS_2006_optimal_measurements,Bacon_QuantumInfComput_2008_Heisenberg_CG,Bacon_arXiv_2008_multiple_squares_CG,ivanyos_STACS_2007_extraspecial_groups,Ivanyos_Algorithmica_2012_nil_2_HSP,Friedl_SIAMJComput_2014_hidden_translation,Imran_QuantumInfComput_2022_exact_HSP,Imran_QuantumInfProcess_2024_zero_sum,Regev_arXiv_2004_polynomial_space_dihedral_HSP,Kuperberg_SIAMJComput_2005_dihedral_HSP,Kuperberg_TQC_2013_collimation_sieve}, the StateHSP~\cite{Bouland_STOC_2025_state_hidden_subgroup,Hinsche_arXiv_2024_single_copy_stabilizer_testing,Allcock_arXiv_2025_qudit_Bell_sampling,Lee_arXiv_2026_T_conjugated_stabilizers}, and quantum many-body dynamics~\cite{Zhan_PRXQuantum_2024_learning_conservation_laws,LaBorde_PRL_2022_testing_Hamiltonian_symmetry,LaBorde_Quantum_2023_testing_symmetry,Rethinasamy_CJP_2025_complexity_and_symmetry,Arunachalam_arXiv_2024_structured_Hamiltonian_testing,Holt_arXiv_2026_learning_quantum_symmetries} in an effort to convey the surprising reach of the StateHSP framework. From this perspective, it becomes clear what the difficulty with the non-Pauli  symmetries is --- they correspond to non-abelian Hidden Subgroup Problems! The fact that Fourier-sampling-based approaches do not work out of the box can then be explained by well-known limitations of Fourier sampling for non-abelian HSPs \cite{hallgren_SIAM_2003_hidden_subgroup,grigni_Combinatorica_2004_nonabelian_hsp,Moore_SIAMJComput_2008_symmetric_group_strong_Fourier,Hallgren_JACM_2010_limitations_coset_states}.  This brings us to the focus of this work.

\subsection{Summary of results}
\label{ssec:results}

\subsubsection{StateHSP}
First, we show how to extend StateHSP solvers to finite groups of constant nilpotency class $k = O(1)$ with the commutator $[\grp G,\grp G]$ of constant exponent. In particular, we give
an efficient algorithm for this class of groups that is not only efficient in copy and time complexity, but also relies exclusively on Fourier sampling over representations of \df{abelian} groups. We believe that our approach serves as a blueprint, not only for quantum states, but for more general symmetry-learning tasks that can be reduced to a StateHSP.

Further, we discuss the fact that a StateHSP algorithm can also be obtained \df{indirectly}, by reducing the StateHSP to a standard HSP over the same ambient group via orthogonality amplification~\cite{Bouland_arXiv_2024_state_hidden_subgroup} to produce coset states. Then, one can run a known, efficient HSP algorithm~\cite{Friedl_SIAMJComput_2014_hidden_translation,Imran_QuantumInfProcess_2024_zero_sum} to learn the hidden subgroup. We compare the two routes in \Cref{ssec:indirect_algorithms}. We numerically show that our \df{direct} algorithm uses fewer gates and has lower non-Clifford depth.

\subsubsection{Learning non-Pauli stabilizer states}

We identify several learning tasks that can be naturally framed as nonabelian StateHSPs. We begin by examining symmetry-learning of quantum states with nonabelian ambient symmetries. To motivate this study, we give an efficient algorithm for StateHSPs over $\cal D_4^n$ which enables one to learn $n$-qubit $\XS$ stabilizer states~\cite{Ni_JMP_2015_noncommuting_stabilizers} with $O(n^3 \log (n/\delta))$ copies and $O(n^4 \log (n/\delta))$ classical time for $\delta$ the failure probability, whilst using quantum circuits requiring Clifford gates, classical feed-forward, single-qubit Pauli measurements, and at most $n$ classically controlled gates of $T$-type. This task constitutes the simplest nonabelian generalization of learning qubit Pauli stabilizer states. 

Additionally, and perhaps more interestingly, we show that the task of learning \df{degree-$d$ generalized phase states}~\cite{Arunachalam_TQC_2023_learning_phase_states} can be reduced to nonabelian StateHSPs over groups our algorithm is efficient for. In particular, we obtain copy- and time-efficient algorithms for learning these states using entangled measurements. Compared to the results Ref.~\cite{Arunachalam_TQC_2023_learning_phase_states} obtains for learning degree-$d$ binary phase states with entangled measurements, we perform exponentially better in classical time complexity, while losing out by a polynomial factor in copy-complexity. This resolves an open question posed in their work. Further, we obtain polynomial (in the number of qubits) copy- and time-complexity upper bounds for learning degree-$d$ generalized phase states, filling a gap present in their work.
These algorithms are efficient for phase polynomials with constant degree $d$ defined over $\bb Z_{2^r}$ with constant $r$.
We additionally show that quantum circuits for our algorithms require gates in at most the $(r+d-1)$st level of the Clifford hierarchy (for $d \geq 2$) and classical feedforward. As a nice upshot, the recently introduced class of \df{Clifford-hierarchy stabilizer states}~\cite{fechisin2026cliffordhierarchystabilizerformalismapplications} can also be learned efficiently via a reduction to our algorithm for degree-$d$ generalized phase states, with copy- and time-complexity having exponential dependence on the level of the Clifford hierarchy. Finally, we also comment on algorithms for learning hidden subspaces~\cite{Holt_arXiv_2026_learning_quantum_symmetries} by appealing to Slater determinants.

\subsubsection{Dynamical symmetry learning}

The second prong of our work aims to show that a broad class of learning tasks concerning quantum many-body dynamics can be phrased naturally as StateHSPs. This greatly expands the scope of the StateHSP. Here, our interest is in symmetries of dynamics, or of the objects that generate them, such as Hamiltonians. We will call the task of learning these symmetries \emph{dynamical symmetry learning} (\Cref{sec:dsl}). We show that these symmetries can be imprinted onto states, namely the Choi states of the dynamics, thus reducing this problem to a StateHSP (\Cref{sec:reduction}). However, imprinting the symmetries onto a state is only one half of the story.  We must also show that the resulting states fulfill the promises of a StateHSP, in particular that every false candidate is separated by an inverse-polynomial gap. The surprising connection we develop here is that these promises correspond quite well to notions of genericity in statistical physics: the relevant overlap is an infinite-temperature autocorrelator, and the gap expresses its relaxation (\Cref{sec:ergodicity-expectation}). We make the connection between dynamical symmetries, generic dynamics, and hidden subgroup problems clear by exploring several representative examples.

\subsection{Relation to prior work}
\label{ssec:prior-work}

We discuss literature relevant to the two main focuses of our work: (1) StateHSPs over restricted classes of abelian and nonabelian groups and (2) reducing various quantum many-body dynamics' learning tasks to StateHSPs.

\subsubsection{StateHSP}
\label{sssec:state-hsp}
Naturally, the origin of the StateHSP problem is in quantum algorithms for the classical HSP~\cite{Simon_SIAMJComput_1997_quantum_computation,roetteler1998polynomialtimesolutionhiddensubgroup,Hallgren_STOC_2000_normal_subgroup_reconstruction,shor_SIAM_1997_polynomial_factoring,kitaev_arXiv_1995_abelian_stabilizer,jozsa_PRSL_1998_quantum_alg_fourier,hallgren_ACM_2007_pells_equation,ettinger_IPL_2004_quantum_query_complexity,hallgren_SIAM_2003_hidden_subgroup,grigni_Combinatorica_2004_nonabelian_hsp,ivanyos_IJFCS_2003_efficient_some_nonabelian,bacon_IEEE_2005_optimal_meas_hsp,Bacon_CJTCS_2006_optimal_measurements,Bacon_QuantumInfComput_2008_Heisenberg_CG,Bacon_arXiv_2008_multiple_squares_CG,ivanyos_STACS_2007_extraspecial_groups,Ivanyos_Algorithmica_2012_nil_2_HSP,Friedl_SIAMJComput_2014_hidden_translation,Imran_QuantumInfComput_2022_exact_HSP,Imran_QuantumInfProcess_2024_zero_sum,Regev_arXiv_2004_polynomial_space_dihedral_HSP,Kuperberg_SIAMJComput_2005_dihedral_HSP,Kuperberg_TQC_2013_collimation_sieve}. There is a long line of works developing quantum algorithms for nonabelian HSPs over various classes of nonabelian groups~\cite{roetteler1998polynomialtimesolutionhiddensubgroup,Hallgren_STOC_2000_normal_subgroup_reconstruction,grigni_Combinatorica_2004_nonabelian_hsp,ivanyos_IJFCS_2003_efficient_some_nonabelian,Bacon_CJTCS_2006_optimal_measurements,Bacon_arXiv_2008_multiple_squares_CG,ivanyos_STACS_2007_extraspecial_groups,Ivanyos_Algorithmica_2012_nil_2_HSP,Friedl_SIAMJComput_2014_hidden_translation,Imran_QuantumInfComput_2022_exact_HSP,Imran_QuantumInfProcess_2024_zero_sum,Regev_arXiv_2004_polynomial_space_dihedral_HSP,Kuperberg_SIAMJComput_2005_dihedral_HSP,Kuperberg_TQC_2013_collimation_sieve}. Of particular interest to us are \textit{efficient} quantum algorithms in this regime. Some works achieve efficiency by making use of nonabelian quantum Fourier transforms of suitable groups~\cite{roetteler1998polynomialtimesolutionhiddensubgroup,grigni_Combinatorica_2004_nonabelian_hsp,Hallgren_STOC_2000_normal_subgroup_reconstruction}; however, of greater relevance to our work are algorithms that decompose a generically nonabelian HSP problem into smaller abelian HSPs. 

In this vein, we are particularly inspired by Refs.~\cite{ivanyos_IJFCS_2003_efficient_some_nonabelian,Friedl_SIAMJComput_2014_hidden_translation,ivanyos_STACS_2007_extraspecial_groups,Ivanyos_Algorithmica_2012_nil_2_HSP,Imran_QuantumInfComput_2022_exact_HSP,Imran_QuantumInfProcess_2024_zero_sum}. Ref.~\cite{ivanyos_IJFCS_2003_efficient_some_nonabelian} constitutes, to our knowledge, the first such algorithm for normal hidden subgroups, groups with small commutator subgroup, and groups with elementary abelian normal 2-subgroup. Notably, for a normal subgroup $\grp N$, this work reduces the HSP to learning $\grp H \cap \grp N$ and $\grp H \grp N/\grp N$, which are either abelian HSPs, or are nonabelian HSPs over sufficiently small groups whose solutions can be brute-forced. This can be thought of as the origin for our kernel-projection-lift (KPL) decomposition (\Cref{ssec:kpl}). Ref.~\cite{Friedl_SIAMJComput_2014_hidden_translation} extends this framework to nonabelian solvable groups of constant exponent and constant-length derived series, not only for the HSP, but also a generalization which they call the \df{hidden translation problem (HTP)}. The HTP over a group $\grp G$ can be understood as an HSP over $\grp G \rtimes \bb Z_2$. In particular, they show that for a suitable normal subgroup $\grp N$, HTP over $\grp G$ can be reduced to a HTP over $\grp G / \grp N$ and a HTP over $\grp N$, resulting in a binary tree-like recursive structure. By comparison, our work only recurses on quotients, thus resulting in a linear recursive structure. In this way, Refs.~\cite{Ivanyos_Algorithmica_2012_nil_2_HSP,Imran_QuantumInfComput_2022_exact_HSP,Imran_QuantumInfProcess_2024_zero_sum} are similar to our work. In particular, Ref.~\cite{Ivanyos_Algorithmica_2012_nil_2_HSP} considers the HSP for nil-2 groups $\grp G$ and recurses on its \df{refined polycyclic presentation} 
\begin{equation}
    \grp G = \grp G_1 \triangleright \dots \triangleright \grp G_{s+1} = \{1\},
\end{equation}
where each $\grp G_{i+1}$ is normal in $\grp G_i$ and $\grp G_i / \grp G_{i+1}$ is a cyclic group of prime order $r_i$. Ref.~\cite{Imran_QuantumInfComput_2022_exact_HSP} also utilizes the KPL decomposition and recurses on derived series of $\grp G$. Further, Ref.~\cite{Imran_QuantumInfProcess_2024_zero_sum} is conceptually the most similar to our work in that it also recurses on a central series of $\grp G$ with constant nilpotency class and prime factors of $|\grp G|$ bounded by a constant.

The \textsf{Stabilizer} problem introduced in Ref.~\cite{Friedl_SIAMJComput_2014_hidden_translation} is the most direct link to the StateHSP. An instance of this problem is given by $\textsf{Stabilizer}(\grp G,\alpha,t)$ where $\grp G$ is the ambient group, $\alpha$ is a group action of $\grp G$, and $t$ is the number of copies of a state $\ket{\Psi}$ that one is afforded. The task is to identify $O(\log |\grp G|)$-many generators of the stabilizer subgroup of $\ket{\Psi}$ in $\grp G$ given $t$ copies of a state $\ket{\Psi}$ and access to a group action $\alpha$. Although the \textsf{Stabilizer} problem is defined very similarly to the StateHSP, there is a key differentiating factor between these two problems. In particular, coset states $\ket{g\grp H}$ in the context of HSP are orthogonal by definition. By contrast, for the StateHSP all we are promised is a small, but positive gap $\varepsilon$ between states under the action of some unitary representation $R$ of $\grp G$. Maintaining this gap throughout our learning algorithm captures the non-triviality of the StateHSP over nonabelian groups compared to prior HSP works over these same classes of groups.

Ref.~\cite{Bouland_STOC_2025_state_hidden_subgroup} formally introduced the StateHSP problem as a useful framework for an entanglement testing problem called the \df{hidden cut problem}. Here, they give an efficient algorithm for StateHSPs over $\grp G = \bb Z_2^n$. In the process, they rule out a proposal for pseudoentangled states constructed by taking tensor products of highly entangled states on smaller subsystems. Then, Ref.~\cite{Hinsche_PRXQuantum_2026_abelian_StateHSP} extends the scope of Bouland et al.'s work to \textit{all} finite abelian groups and discusses three main applications, namely (1) stabilizer learning, (2) the hidden cut problem, and (3) hidden translation symmetries. As a follow-up, Ref.~\cite{Allcock_arXiv_2025_qudit_Bell_sampling} extends finite abelian StateHSPs to the general qudit case. 

The first StateHSP work over nonabelian groups is Ref.~\cite{Lee_arXiv_2026_T_conjugated_stabilizers} where they give an efficient algorithm to learn order-2, involutory hidden subgroups of the "multiple-squares group" $\cal D_4^n$. Crucially, their algorithm breaks down the otherwise nonabelian StateHSP problem into abelian StateHSPs. In this way, the origins of our StateHSP algorithm are in this work. 

Most recently, we became aware of conceptually similar work due to Holt and Subramanian~\cite{Holt_arXiv_2026_learning_quantum_symmetries}. This work gives various efficient algorithms for finding the normal core of a hidden subgroup $\grp H$, i.e., the largest normal subgroup contained in $\grp H$, for any finite group, so long as the quantum Fourier transform (QFT) corresponding to the representation of this finite group can be implemented efficiently. Further, they give algorithms for learning the hidden subgroup when the ambient group is \df{poly-near Hamiltonian} where $[\grp G : \rm{Baer}(\grp G)] = \rm{polylog}|\grp G|$, for $\rm{Baer}(\grp G)$ the intersection of the normalizers of all subgroups of $\grp G$. This work also frames more physically relevant learning tasks, e.g., learning symmetries of unitaries and Hamiltonians, as StateHSPs and gives efficient algorithms for these objects under certain promises on the ambient group structure. 
Although our work is somewhat similar in scope, we believe our approach to algorithms for StateHSPs over nonabelian groups, in addition to the results we obtain, are sufficiently different from this work. Notably, we do not appeal to nonabelian Fourier sampling at any point, which is a core tool in the algorithms of Ref.~\cite{Holt_arXiv_2026_learning_quantum_symmetries}. Further, the authors of this work put forth a conjecture regarding efficient algorithms for all StateHSPs defined over central extensions of abelian groups. We believe our work answers this conjecture to a certain degree, where we interpret efficiency to mean classical time- and copy-complexity scaling as $\rm{polylog}(|\grp G|)$. However, we do not hold that all such StateHSPs can be solved efficiently using our approach; as an explicit example, our algorithm does not enable us to efficiently solve all  StateHSPs defined over the dihedral groups $\cal D_N$ for $N = 2^k$, as these groups are of size $2^{k+1}$ with nilpotency class $k$ and our algorithm's copy- and time-complexities have exponential dependence on $k$.

\subsubsection{Learning non-Pauli stabilizer states}

The usual framework for going beyond Pauli stabilizer states is the $t$-doped stabilizer problem~\cite{Lai_IEEETIT_2022_learning_circuits_T_gates,Grewal_Quantum_2025_few_non_Clifford,Grewal_arXiv_2023_few_non_Clifford_single_copy,Leone_Quantum_2024_learning_t_doped,Chia_Quantum_2024_t_doped_single_copy,Hangleiter_PRL_2024_Bell_sampling_circuits}. This generalizes Pauli stabilizer states by recognizing that they are prepared by Clifford circuits, and asking what happens if one introduces $t$ non-Clifford gates. With $t$ $T$ gates, the state is still stabilized by an abelian group of at least $2^{n-t}$ Pauli operators. These algorithms learn this group by Bell or Bell-difference sampling~\cite{Grewal_STOC_2024_Bell_difference} and rotate it away with a Clifford circuit, before learning the remaining $\sim t$ degrees of freedom via tomography. The difference from the present work is that they do not exploit any structure in the stabilizers beyond the Pauli group. In the language of this work, the $t$-doped methods learn the abelian hidden subgroup structure, in the form of the Pauli stabilizers, and beyond that fall back on the most general and structure-agnostic approach possible, which works when the remaining degrees of freedom are few. Ref.~\cite{Aguilar_arXiv_2026_Clifford_disentanglers} pushes beyond few non-Clifford gates exactly by exploiting additional structure (although it remains within the abelian problem).

The $XS$ stabilizer states~\cite{Ni_JMP_2015_noncommuting_stabilizers}, our central example, live outside both settings. Their stabilizer groups are nonabelian and contain non-Pauli operators. Furthermore, their non-Clifford content is unbounded: for instance, $n/2$ copies of the two-qubit $XS$ stabilizer state $(|01\rangle+e^{-i\pi/4}|10\rangle)/\sqrt2$ have stabilizer nullity $n/2$~\cite{Beverland_QST_2020_lower_bounds_non_Clifford}, far outside the regime of nullity $O(\log n)$ in which the guarantees of $t$-doped learners are efficient (note that stabilizer nullity here is $n$ minus stabilizer dimension).  They are, however, closely related to the phase states for which Ref.~\cite{Arunachalam_TQC_2023_learning_phase_states} gives learning algorithms (see \Cref{sssec:generalized-phase-states} for the exact relation and further details).

Apart from the StateHSP algorithms of Ref.~\cite{Holt_arXiv_2026_learning_quantum_symmetries} and the $\mathcal D_4^n$ algorithm of Ref.~\cite{Lee_arXiv_2026_T_conjugated_stabilizers}, we are not aware of prior algorithms that learn non-Pauli stabilizer groups of quantum states from copies in a computationally efficient manner. Neither of these previous works covers $XS$ stabilizer states or phase states, or the general class of groups considered in this work.

\subsubsection{Dynamical symmetry learning}
\label{sssec:dynamical-symmetry-learning}

Beyond the StateHSP algorithms discussed above, Ref.~\cite{Holt_arXiv_2026_learning_quantum_symmetries} also studied the closely related problems of learning the symmetries of a unitary and of a Hamiltonian, through the same Choi-state reduction, with the separation of false candidates taken as a promise. Here we ask for the full group of dynamical symmetries together with their characters, and ask where the separation comes from. Adjacent problems have received considerable attention: testing or estimating a specified symmetry~\cite{LaBorde_PRL_2022_testing_Hamiltonian_symmetry,LaBorde_Quantum_2023_testing_symmetry,Bandyopadhyay_OSID_2023_testing_open_system_symmetries,Chen_arXiv_2024_hypothesis_testing_symmetry_dynamics,Hayashi_arXiv_2025_predicting_symmetries}, learning conserved quantities~\cite{Zhan_PRXQuantum_2024_learning_conservation_laws}, learning the Hamiltonian outright~\cite{Arunachalam_arXiv_2024_structured_Hamiltonian_testing}, and inferring a hidden symmetry from spectral data~\cite{Bai_arXiv_2026_bootstrapping_symmetries}. Each either estimates the gap, assumes it, or sidesteps it by learning a different object. 

On the physics side, dynamical symmetries are well studied as a phenomenon, for instance as period doubling in Floquet time crystals~\cite{Chinzei_PRL_2020_time_crystals,Else_PRL_2016_floquet_time_crystals,Zaletel_RMP_2023_discrete_time_crystals}. In this literature, the symmetry operators are postulated rather than learned. The gaps we derive draw on the equilibration and deep-thermalization literature~\cite{Short_NJP_2012_finite_time_equilibration,Mark_PRX_2024_maximum_entropy_temporal_ensembles,Mark_arXiv_2026_deep_thermalization_review}.

\subsection{Open questions}
\label{ssec:open-questions}
We now comment on a few open directions of interest. 

\begin{enumerate}
    \item \textbf{(Beyond constant-length central series)} In this work, we provide efficient StateHSP algorithms for groups with constant-length central series whose penultimate term has constant exponent. One natural question to ask is if one can recover efficient algorithms for groups whose central series are of length, say $\log n$ for $n := \log |\grp G|$.
    \item \textbf{(Beyond nilpotent groups)} One nice property nilpotency affords us in this work is centrality at each step of KPL recursion. By contrast for solvable groups, we can at most promise the existence of a non-trivial abelian, \textit{normal} subgroup at each stage of an analogous recursive process. The effect of this is that sampling characters of these normal subgroups projects us onto isotypic subspaces that are \textit{not} left invariant under action of the original representation $R$. This problem then trickles down to learning the lift as well. As such, we ask if efficient StateHSP algorithms can be constructed for groups with constant exponent and constant-length derived series, as was shown in Ref.~\cite{Friedl_SIAMJComput_2014_hidden_translation} in the context of the standard HSP problem.
    \item \textbf{(Optimizing or lower-bounding the reduction from StateHSP to HSP)} 
    One fact we acknowledge in our work is that any StateHSP instance can be reduced to a standard HSP instance over the same ambient group via orthogonality amplification~\cite{Bouland_arXiv_2024_state_hidden_subgroup}. As a result, efficient algorithms for StateHSPs can be obtained, assuming efficient HSP algorithms for groups of interest exist. In \Cref{ssec:indirect_algorithms} we show that our direct algorithm compares favorably with this route. A few questions remain. Can the reduction itself be made cheaper, for instance by using fewer copies per amplified coset state? Additionally, can a lower bound be proved on the number of copies of input state $\ket{\Psi}$ needed by any algorithm using this reduction?
    \item \textbf{(When can dynamical symmetry learning yield useful separations?)} In this work we focused on the mapping from dynamical symmetry learning to StateHSPs, and its connections to physics. When the dynamics is given as a black box with a prescribed access model, the usefulness of this reduction is that of the StateHSP itself. However, we have not established when it is \textit{useful} to treat dynamical symmetry learning as a StateHSP. A natural formulation asks whether there exist dynamics whose classical description is hard to learn the symmetries from, while the quantum object, the Choi state, is easy to learn from. Such dynamics may be straightforward to construct artificially, for example one period of a dynamics implementing an HSP oracle. The open question is whether natural dynamics, in a sense that would need to be made precise, can exhibit such a separation. Along similar lines, we might ask whether the dynamics of any physical system of broad interest non-trivially encodes a cryptographic problem.
\end{enumerate}

\subsection{Reading guide}
\label{ssec:reading-guide}

The remainder of this work is broken into three sections.
\begin{enumerate}
    \item In \Cref{sec:setting} we describe the background knowledge necessary to understand the remainder of the work as well as provide relevant definitions for the StateHSP and its variants.
    \begin{enumerate}
        \item Those familiar with the setting can likely skip \Cref{ssec:preliminaries}, though some notational conventions are established there that continue for the rest of the paper.
        As such, a brief overview of the section would likely serve even an experienced reader.
        \item \Cref{ssec:statehsp} contains all of the most important definitions in the paper.
        In it, we define the StateHSP and also a number of related problems in the same family.
        Our definition of the StateHSP is standard, though several other problems, particularly the EnsembleHSP (\Cref{def:ensembleHSP}), are defined as well.
        \item In \Cref{ssec:checklist}, we discuss our approach for how to take a relatively generic symmetry learning problem and reduce it to a problem in the StateHSP family.
        This section is short and comparatively light on theory so as to be more approachable to those without a strong background in the math.
    \end{enumerate}
    \item \Cref{sec:nonabelian-statehsp} contains the majority of the results in the paper, including the main algorithm (\Cref{alg:learn}) and main theorem (\Cref{thm:efficient-nil-k-StateHSP}).
    \begin{enumerate}
        \item In \Cref{ssec:nil-2}, we present the nil-$2$ case of our algorithm in great detail.
        We pay specific attention to this case because the main building blocks of our nil-$k$ algorithm are all contained in this simpler case.
        In terms of exposition, it contains our more important theoretical results.
        \item \Cref{sssec:d4n} and \Cref{sssec:learning-xs-stabilizers} contain examples of applying \Cref{thm:efficient-nil-2-StateHSP} to the nil-$2$ case.
        We provide efficient algorithms for learning hidden subgroups of $\cal D_4^n$ as well as learning $\XS$ stabilizer states.
        \item \Cref{ssec:nil-k} contains the nil-$k$ version of our algorithm and the main theorem of this work.
        \item \Cref{sssec:generalized-phase-states} contains an application of the nil-$k$ algorithm to learning generalized phase states.
        We show that such states can be learned efficiently both in terms of copies and classical computational complexity.
    \end{enumerate}
    \item Our final section, \Cref{sec:dynamical-symmetry-learning}, provides an in-depth description of how to take a problem of physical interest and turn it into a StateHSP. The main goal is to highlight connections between physical principles underlying particular notions of thermalization and universality and the framework of the StateHSP. This section takes a more expository tone with proofs beyond the basic details of the reduction largely deferred to an appendix. 
\end{enumerate}

\section{Setting}
\label{sec:setting}

\subsection{Preliminaries}
\label{ssec:preliminaries}

\subsubsection{Algebra}
\label{sssec:algebra}

Let $\grp G$ be a finite group. By a \df{representation} of $\grp G$, we mean a group homomorphism $R : \grp G \to \grp{U}(\cal H)$. 
We will often care about representations that are only defined up to a global phase. 
In such a case, we have a group homomorphism 
\begin{align}
    R : \grp G \to \prjgrp{U}(\cal H) = \grp{U}(\cal H) / \grpcent{\grp{U}(\cal H)} 
\end{align}
between the group $\grp G$ and the projective unitary group $\prjgrp{U}(\cal H)$, which is defined as the unitary group modulo its center.
Such a homomorphism is called a \df{projective representation} of $\grp G$. 
To distinguish representations from their projective counterparts, we will often refer to a nonprojective representation as an \df{ordinary representation}.

The representation theory of abelian groups, specifically, will play a pivotal role in the ensuing discussion, so it is worth reviewing some of the basic theory.
The primary distinction between abelian and nonabelian representation theory lies in the fact that all of the irreducible representations---the ``atomic'' representations from which all other representations can be built---of an abelian group are one dimensional. 
Thus, the irreducible representations (irreps) of an abelian group can be identified with the group characters.

\begin{definition}[Characters and Annihilators]
    Let $\grp K$ be a finite abelian group. A \df{character} of $\grp K$ is a group homomorphism 
    \begin{align}
        \chi : \grp K \to \grp U(1).
    \end{align}
    The set of all characters of $\grp K$, denoted $\widehat{\grp K}$, forms an abelian group under pointwise multiplication.
    This group is called the \df{(Pontryagin) dual} of $\grp K$ and serves much the same role in the study of abelian groups as the dual space does in the study of vector spaces.
    
    Given a subgroup $\grp J \subgroupeq \grp K$, we define the \df{annihilator subgroup} 
    \begin{align}
        \grp J^\perp = \left \{ \chi \in \widehat{\grp K} \st \chi(g) = 1 \text{ for all } g\in \grp J \right \} \subgroupeq \widehat{\grp K}.
    \end{align}
    For subgroups $\widehat{\grp J} \subgroupeq \widehat{\grp K}$, we abuse notation and define 
    \begin{align}
        \label{eq:dual-of-annihilator}
        \widehat{\grp J}^\perp = \left \{ g \in \grp K \st \chi(g) = 1 \text{ for all } \chi \in \widehat{\grp J} \right \} \subgroupeq \grp K,
    \end{align}
    which amounts to identifying $\grp K$ with its double-dual $\hat{\hat{\grp K}}$. 
    These groups are canonically isomorphic under the map $g \mapsto (ev_g : \chi \mapsto \chi(g))$, so this abuse of notation is well-justified.
\end{definition}

\begin{ilem}[Double Annihilator Identity]
    For every subgroup $\grp J$ of an abelian group $\grp K$, the identity 
    \begin{align}
        (\grp J^\perp)^\perp = \grp J
    \end{align}
    holds.
    In this way, it can be said that the annihilator $\grp J^\perp$ determines $\grp J$.
\end{ilem}

The identification of the irreps of an abelian group with the group characters has the advantage of yielding a very simple notion of a Fourier transform for abelian groups.

\begin{definition}[Fourier transform and projector]
    \label{def:fourier-transform-proj}
    Let $\grp K$ be a finite abelian group.
    Given a function $f : \grp K \to \bb C$, the \df{Fourier transform} $\widehat{f}: \widehat{\grp K} \to \bb C$ of $f$ is given by the formula
    \begin{align}
        \widehat{f}(\chi) = \sum_{g \in \grp K} \Bar{\chi}(g) f(g).
    \end{align}
    This naturally extends to matrix-valued maps as well.
    Given a function $F : \grp K \to \cal B(\cal H)$, we define its Fourier transform by the formula
    \begin{align}
        \widehat{F}(\chi) = \sum_{g\in \grp K} \Bar{\chi}(g) F(g).
    \end{align}
    If $R : \grp K \to \grp U(\cal H)$ is an ordinary representation and $\chi$ a character of $\grp K$, then the \df{Fourier projector} associated to $\chi$ is
    \begin{align}
        \Pi_{\chi} = \frac{1}{|\grp K|} \widehat{R}(\chi) = \frac{1}{|\grp K|} \sum_{g \in \grp K} \Bar{\chi}(g) R(g).
    \end{align}
\end{definition}

Throughout this work, the primary way that we will encounter abelian groups is through group cohomology, specifically through so-called central extensions.
For a more thorough review of group cohomology, we recommend \cite{rotman2017advanced2}.

\begin{definition}[Extensions]
    \label{def:extensions}
    Given an abelian group $\grp K$ and a potentially nonabelian group $\grp Q$, an \df{extension} of $\grp K$ by $\grp Q$ is a short exact sequence 
    \begin{center}
        \begin{tikzcd}[sep=small]
            \grp 1 \arrow[r] & \grp K \arrow[r,"\iota"] & \grp E\arrow[r,"\pi"] & \grp Q \arrow[r] & \grp 1
        \end{tikzcd}
    \end{center}
    By an abuse of notation, we also may refer to the group $\grp E$ itself as an extension of $\grp K$ by $\grp Q$. If $\iota(\grp K) \subgroupeq \grpcent{\grp E}$ is a central subgroup of $\grp E$, then this is called a \df{central extension}.
    Henceforth, and without loss of generality, we will assume that $\iota$ is an inclusion map.
    Thus we may freely treat $\grp K$ as a subgroup of $\grp E$ and $\pi:\grp E \to \grp Q$ as the quotient map.
\end{definition}

\begin{definition}[Sections and Cocycles]
    \label{def:sections-cocycles}
    Given an extension 
    \begin{center}
        \begin{tikzcd}[sep=small]
            \grp 1 \arrow[r] & \grp K \arrow[r,"\iota"] & \grp E\arrow[r,"\pi"] & \grp Q \arrow[r] & \grp 1,
        \end{tikzcd}
    \end{center}
    a \df{section} $s: \grp Q \to \grp E$ is a map satisfying the property $\pi \circ s = id$.
    We say that a section is \df{normalized} if 
    \begin{align}
        s(1) = 1 \in \grp E.
    \end{align}
    A section need not be a group homomorphism and will often fail to be so.
    Given a normalized section $s$, we can define the map $c_s : \grp Q \times \grp Q \to \grp K$ such that 
    \begin{align}
        \label{eq:cocycle-from-section}
        s(x)s(y) = c_s(x,y)s(xy).
    \end{align}
    The map $c_s$ effectively characterizes how far $s$ is from being a group homomorphism.
    When the section is normalized and the extension is central, we can see that $c_s$ obeys an interesting identity
    \begin{equation}
        \begin{aligned}
            \label{eq:cocycle-equations}
            &c_s(1,x) = c_s(x,1) = 1,\\
            &c_s(x,y)c_s(xy,z) = c_s(x,yz)c_s(y,z).
        \end{aligned} 
    \end{equation}
    Any map $c : \grp Q \times \grp Q \to \grp K$ satisfying the above equations is called a \df{2-cocycle} and these equations are known as the \df{2-cocycle equations}.
    In the special case that the section $s$ is a group homomorphism, then $c_s$ will be the constant map $c_s(x,y) = 1$. 
    In such a case, we say that the extension \df{splits}.
\end{definition}

Given groups $\grp K$ abelian and $\grp Q$ potentially nonabelian, the \df{extension problem} is to characterize all possible extensions $\grp E$ of $\grp K$ by $\grp Q$.
Remarkably, for central extensions, the extension problem is solved by understanding the 2-cocycles of $\grp K$ and $\grp Q$.
A stronger version of the following theorem could be stated, but it requires a more extensive discussion of cohomology.

\begin{ithm}
    \label{thm:extension-problem}
    Suppose we have an abelian group $\grp K$, a group $\grp Q$, and a 2-cocycle $c : \grp Q \times \grp Q \to \grp K.$
    Then there is a group $\grp E = \grp E(\grp K, \grp Q, c)$ and homomorphisms $\iota : \grp K \to \grp E$ and $\pi : \grp E \to \grp Q$ such that 
    \begin{center}
        \begin{tikzcd}[sep=small]
            \grp 1 \arrow[r] & \grp K \arrow[r,"\iota"] & \grp E\arrow[r,"\pi"] & \grp Q \arrow[r] & \grp 1
        \end{tikzcd}
    \end{center}
    is exact.
    Moreover, if $\grp E$ is any central extension of $\grp K$ by $\grp Q$, then there exists some 2-cocyle $c$ such that 
    $$
    \grp E \cong \grp E(\grp K, \grp Q, c).
    $$
\end{ithm}

The study and application of central extensions naturally leads to the study of \df{nilpotent} groups.
We can induct on the ideas outlined in \Cref{thm:extension-problem} by viewing the quotient group $\grp Q$ as a central extension
    \begin{center}
        \begin{tikzcd}[sep=small]
            \grp 1 \arrow[r] & \grp K'_1 \arrow[r,"\iota"] & \grp E_1 := \grp Q\arrow[r,"\pi"] & \grp E_2 \arrow[r] & \grp 1.
        \end{tikzcd}
    \end{center}
We use the notation $\grp K_1'$ instead of, say, $\grp K_1$ as a reminder that $\grp K_1'$ is a subgroup of $\grp Q$ and not $\grp E$.
The resulting sequence of quotient groups 
$$
\grp E = \grp E_0, \grp E_1, \grp E_2, \dots
$$
corresponds to a sequence of subgroups 
$$
\grp K_0 \normal \grp K_1 \normal \grp K_2 \normal \dots \normaleq \grp E
$$
such that $\grp E / \grp K_i = \grp E_{i + 1}$, and $\grp K_{i + 1} / \grp K_{i} \cong \grp K'_{i+ 1}$.
\begin{definition}[Nilpotent Groups and Upper Central Series]
    \label{def:nilpotent-upper-central}
    If there exists any such ascending chain of central subgroups such that $\grp E = \grp K_m$ for some $m$, then we say that $\grp E$ is \df{nilpotent}.
    If $\grp E$ is nilpotent, then there exists a unique shortest ascending chain of central subgroups which we call the \df{upper central series}
    \begin{align}
        \grp 1 = \grp Z_0 \normal \grp Z_1 \normal \grp Z_2 \normal \dots \normal \grp Z_\ell = \grp E
    \end{align}
    with $\grp Z_1 = \grpcent{\grp G}$ and $\grp Z_{i+1} / \grp Z_i \cong Z(\grp G / \grp Z_i)$.
    The length $\ell$ of this series is called the nilpotency class of $\grp E$.
    We denote by \df{nil}-$\ell$ the set of all nilpotency class $\ell$ groups.
\end{definition}
Henceforth, we will only work with groups $\grp G$ that are nilpotent.
In fact, we will often go one step further and assume that $\grp G$ is a so-called $p$-group: a group whose cardinality is a power of a prime $p$, with the elementary $p$-groups $\bb Z_p^k$ playing a particularly important role.
The reason that this is allowable is that all finite nilpotent groups can be built, in a very natural way, from their Sylow-$p$ groups.
\begin{ithm}[Sylow (1)]
    Let $\grp G$ be a finite group with order $|\grp G| = p^k m$ where $p$ does not divide $m$ and $k > 0$.
    Then there exists a group $\grp G_p$ of order $p^k$.
    Such a group $\grp G_p$ is called a \df{Sylow-$p$ group}.
\end{ithm}
\begin{ithm}[Sylow (2)]
    If $\grp G_p$ and $\grp G'_p$ are Sylow-$p$ groups of the same finite group $\grp G$, then there is some $g \in \grp G$ such that $\grp G_p = g \grp G'_p g^{-1}$ and are thus isomorphic.
    Any two groups related in such a way are called \df{conjugate}.
\end{ithm}
\begin{ithm}[Sylow (3)]
    Let $\grp G$ be a finite group with order $|\grp G| = p^k m$ where $p$ does not divide $m$ and $k > 0$.
    If $n_p$ is the number of Sylow-$p$ groups of $\grp G$, then the following hold.
    \begin{enumerate}
        \item The number $n_p$ divides $m$.
        \item The number $n_p \equiv 1$ modulo $p$.
        \item If $N_{\grp G}(\grp G_p)$ is the normalizer of any Sylow-$p$ group in $\grp G$, then we have $n_p = |\grp G : N_{\grp G}(\grp G_p)|$, the index of $N_{\grp G}(\grp G_p)$ in $\grp G$.
    \end{enumerate}
\end{ithm}
\begin{ithm}[Classification of Finite Nilpotent Groups]
    \label{thm:classification-finite-nilpotent-groups}
    A group $\grp G$ is nilpotent if and only if it is an (internal) direct product of its Sylow-$p$ groups, as in 
    \begin{align}
        \grp G = \prod_{p} \grp G_p.
    \end{align}
    In this way, we can view $p$-groups as the building blocks of nilpotent groups.
\end{ithm}
\begin{icor}
    If $\grp H \subgroupeq \grp G$ for $\grp G$ finite nilpotent, then $\grp H$ is an (internal) direct product of the form
    \begin{align}
        \grp H = \prod_{p} (\grp G_p \cap \grp H).
    \end{align}
    Moreover, each group $\grp H_p = \grp G_p \cap \grp H$ is a Sylow-$p$ group of $\grp H$.
\end{icor}
In light of these two results, we can often reduce to the case that $\grp G$ is itself a $p$-group.
One useful consequence of this extra structure is the following result.
\begin{ilem}
    If $\grp G$ is a $p$-group, then there is an ascending chain
    \begin{align}
        \grp 1 = \grp P_0 \normal \grp P_1 \normal \dots \normal \grp P_{\ell + k} = \grp G
    \end{align}
    such that $\grp P_{i+1} /\grp P_{i} \subgroupeq Z(\grp G / \grp P_i)$ and $\grp P_{i+ 1} / \grp P_{i} \cong \bb Z_p^{n_i}$.
\end{ilem}

Finally, the \df{exponent} $\exp(\grp G)$ of a finite group $\grp G$ is the least integer $e \geq 1$ such that $g^e = 1$ for every $g \in \grp G$.

\begin{remark} \label{rmk:proj-reps}
At the end of the day, our goal is to construct a quantum algorithm to solve the StateHSP.
When we think of a representation in this context, we ought to have in mind that a representation is describing which specific unitary we should apply if we wish to act by $g \in \grp G$.
For projective representations, where we map into equivalence classes of unitaries up to sign, this amounts to picking a particular normalized section $s : \prjgrp{U}(\cal H) \to \grp U(\cal H)$ of the central extension 
\begin{equation}
        \begin{tikzcd}[sep=small]
            \grp 1 \arrow[r] & \grp U(1) \arrow[r,"\iota"] & \grp U(\cal H)\arrow[r,"\pi"] & \prjgrp{U}(\cal H) \arrow[r] & \grp 1
        \end{tikzcd}
\end{equation}
or, equivalently, the $2$-cocycle $c_s$.
When defining a projective representation, we may opt to state it as a map $R : \grp G \to \grp U(\cal H)$, by which we mean a projective representation composed with a normalized section.
\end{remark}

\subsubsection{Statistics}
\label{sssec:statistics}

Let $\grp G$ be a finite \textit{abelian} group and $R : \grp G \rightarrow \grp U(\cal H)$ be a unitary representation for $\grp G$. We now define the statistical machinery that our algorithms make use of. Recall the Fourier projector $\Pi_\chi$ (\Cref{def:fourier-transform-proj}) for a character $\chi \in \widehat{\grp G}$ over a finite abelian group $\grp G$
\begin{equation}
    \label{eq:character-povm}
    \Pi_\chi := \frac{1}{|\grp G|} \sum_{g \in \grp G} \overline{\chi(g)}R(g), \quad \chi \in \widehat{\grp G}
\end{equation}
Hereafter, we will refer to $\{\Pi_\chi\}_{\chi \in \widehat{\grp G}}$ as the \emph{character POVM}.
We call the measurement distribution induced by the character POVM the \textit{Fourier-sampling distribution} 
\begin{equation}
    q_\Psi(\chi) := \bra{\Psi} \Pi_\chi \ket{\Psi}, \quad \chi \in \widehat{\grp G}.
\end{equation}

We state a result due to Ref.~\cite{Hinsche_PRXQuantum_2026_abelian_StateHSP} regarding the Fourier-sampling distribution mass on annihilators of subgroups of $\grp G$.

\begin{lem}[$q_\Psi$ mass on subgroups~\cite{Hinsche_PRXQuantum_2026_abelian_StateHSP}]
    \label{lemma:fourier-mass-subgroups}
    Let $\grp K \leq \grp G$ be a subgroup of $\grp G$ and let $\grp K^\perp$ be its annihilator. Then,
    \begin{equation}
        q_\Psi(\grp K^\perp) = \rm{Tr}(\Pi_{\grp K}\ket{\Psi}\bra{\Psi}) = \frac{1}{|\grp K|}\sum_{k \in \grp K} \bra{\Psi} R(k) \ket{\Psi},
    \end{equation}
    where $\Pi_{\grp K} = \frac{1}{|\grp K|} \sum_{k \in \grp K} R(k)$.
\end{lem}

If $R(h)\ket{\Psi} = \ket{\Psi}$ for every $h \in \grp H \leq \grp G$, then $\rm{supp}(q_\Psi) \subseteq \grp H^\perp$ as 
\begin{equation}
    \Pi_\chi\ket{\Psi} = \Pi_\chi R(h)\ket{\Psi} = \chi(h)\Pi_\chi\ket{\Psi},
\end{equation}
via a straightforward re-indexing argument.
Assuming $\Pi_\chi\ket{\Psi} \ne 0$, it must be the case that $\chi(h) = 1$ for all $h \in \grp H$, therefore all such $\chi \in \grp H^\perp$. Granted, this result in and of itself only guarantees that we can recover the generators of some subgroup $\grp K \leq \grp G$ such that $\grp H \leq \grp K$. Therefore, we also need the following: one can show that the Fourier-sampling distribution is anti-concentrated on any proper subgroup of the annihilator $\grp H^\perp$~\cite{Hinsche_PRXQuantum_2026_abelian_StateHSP}:

\begin{lem}[Anti-concentration of the Fourier-sampling distribution~\cite{Hinsche_PRXQuantum_2026_abelian_StateHSP}]
    \label{lemma:fourier-sampling-anticoncentration}
    Let $\grp G$ be a finite abelian group, let $\grp H \leq \grp G$, and let $\ket{\Psi}$ be a state such that 
    \begin{equation}
        \begin{alignedat}{2}
            &R(h)\ket{\Psi} = \ket{\Psi}, &\forall h \in H, \\
            &|\bra{\Psi} R(g) \ket{\Psi}| \leq 1 - \varepsilon, &\forall g \not \in H.
        \end{alignedat}
    \end{equation}
    Then every proper subgroup $\grp J < \grp H^\perp$ satisfies 
    \begin{equation}
        q_\Psi(\grp J) := \sum_{\chi \in J} q_\Psi(\chi) \leq 1 - \frac{\varepsilon}{2}.
    \end{equation}
    
\end{lem}

We additionally state a well-known result regarding the mass on samples from a probability distribution over a finite abelian group:

\begin{lem}[Probability mass on generated subgroup~\cite{Chen_STOC_2025_stabilizer_bootstrapping,Grewal_Quantum_2025_few_non_Clifford}]
    \label{lemma:probability-mass-generated-subgroup}
    Let $p$ be a probability distribution on a finite abelian group $\grp G$, let $\varepsilon, \delta \in (0,1)$, and let $g_1, \dots, g_m$ be independent samples from $p$. If the number of samples 
    \begin{equation}
        m \geq \frac{2(\log |\grp G| + \log(1/\delta))}{\varepsilon},
    \end{equation}
    then, with probability at least $1 - \delta$, 
    \begin{equation}
        p\left(\langle g_1, \dots, g_m \rangle \right) \geq 1 - \varepsilon.
    \end{equation}
\end{lem}

\subsubsection{Physics}
We begin by discussing quantum objects whose symmetries are isomorphic to subgroups of the $n$-qubit Pauli group. Denoted $\cal P_n$, the $n$-qubit Pauli group is generated by the $n$-fold tensor product of single-qubit Pauli matrices (in addition to global phases)
\begin{equation}
    \cal P_n := \{\pm 1, i\} \times \{I,X,Y,Z\}^{\otimes n}.
\end{equation}
Of particular relevance to this work are \df{Pauli stabilizer states}~\cite{Gottesman_arXiv_1998_Heisenberg_rep,Aaronson_PRA_2004_improved_sim_stab_circs}. To motivate them, we first define \df{Pauli stabilizer codes}~\cite{gottesman1997stabilizercodesquantumerror}. Given an $n$-qubit Hilbert space $\cal H$, a Pauli stabilizer code $\cal C \subseteq \cal H$ is a $k$-dimensional subspace of $\cal H$ for $k \leq n$ where
\begin{equation}
    \cal C := \{\ket{\Psi} \in \cal H \mid s\ket{\Psi} = \ket{\Psi}, \forall s \in \cal S\},
\end{equation}
for $\cal S$ the stabilizer group where
\begin{equation}
    \begin{aligned}
        \cal S := \langle s_1, \dots, s_{n-k} \rangle, \quad s_i \in \cal P_n, \\ \quad [s_i, s_j] = I, \ \forall i,j \in [n-k].
    \end{aligned}
\end{equation}
In this way, Pauli stabilizer states can be understood as 0-dimensional Pauli stabilizer codes where $k = n$. Conveniently, they admit a normal form~\cite{Dehaene_PRA_2003_Clifford_stabilizer}
\begin{equation}
    \label{eq:stab-state-normal-form}
    \ket{\Psi} = \frac{1}{\sqrt{A}} \sum_{x \in A} i^{\ell(x)}(-1)^{q(x)}\ket{x},
\end{equation}
for $A$ an affine subspace of $\bb F_2^n$, $\ell$ a linear function in $x$, and $q$ a quadratic function in $x$.

Stabilizer states admit natural generalizations beyond the Pauli group. The $\XS$ stabilizer formalism~\cite{Ni_JMP_2015_noncommuting_stabilizers} will be of particular interest to this work. Let $\omega=e^{i\pi/4}$ and consider the group of $n$-qubit $\XS$-strings
\begin{equation}
    \label{eq:xs-group}
    \begin{aligned}
        \XS(n) &:= \bigl\{\omega^k X(a)S(b) : k\in\bb Z_8,\\
        &\qquad\quad a\in\bb Z_2^n,\ b\in\bb Z_4^n\bigr\},\\
        X(a)S(b) &:= \bigotimes_{j=1}^n X^{a_j}S^{b_j},
    \end{aligned}
\end{equation}
where $S=\mathrm{diag}(1,i)$. An \df{$\XS$ stabilizer state} is the unique state $\ket{\Psi}$ for which $g\ket{\Psi}=\ket{\Psi}$ for every $g$ in some subgroup of $\XS(n)$~\cite{Ni_JMP_2015_noncommuting_stabilizers}. Unlike the Pauli case, the stabilizers of an $\XS$ stabilizer state may not commute (although they must commute on the state itself).

The $\XS$ stabilizer states have a normal form analogous to \Cref{eq:stab-state-normal-form}. Up to a permutation of the qubits, we may write any $\XS$ stabilizer state as
\begin{equation}
    \label{eq:xs-normal-form}
    \ket{\Psi}=\frac{1}{\sqrt{2^t}}\sum_{x\in\bb F_2^t}\omega^{\ell(x)}\,i^{q(x)}\,(-1)^{c(x)}\,\ket{x,Wx+\mu},
\end{equation}
for a binary matrix $W$, a vector $\mu$, and $\ell$, $q$, $c$ linear, quadratic and cubic polynomials~\cite{Ni_JMP_2015_noncommuting_stabilizers}. We note that every $\XS$ stabilizer state can be prepared by a Clifford circuit followed by a polynomial (in $n$) number of $T$, controlled-$S$ and controlled-controlled-$Z$ gates~\cite{Ni_JMP_2015_noncommuting_stabilizers}. We note that beyond the $\XS$ formalism, which is arguably the minimal generalization, there also exist generalizations like the $XP$ formalism~\cite{Webster_Quantum_2022_XP_formalism} or Clifford-hierarchy stabilizer states~\cite{fechisin2026cliffordhierarchystabilizerformalismapplications,Kobayashi_PRL_2026_Clifford_hierarchy_stabilizer_codes}.

Finally, we describe Choi states, which will be relevant when we deal with dynamical symmetry learning~(\Cref{sec:dynamical-symmetry-learning}). Let $\cal H$ have dimension $d$ and an orthonormal basis $\{\ket{j}\}$, and let
\begin{equation}
    \ket{\Phi}:=\frac{1}{\sqrt d}\sum_{j=1}^{d}\ket{j}\ket{j}
\end{equation}
be the maximally entangled state, which lives across two copies of $\cal H$. For an operator $X$ on $\cal H$ we may write
\begin{equation}
    \label{eq:vectorization}
    |X\rangle\!\rangle:=(I\otimes X)\ket{\Phi},
    \qquad
    \langle\!\langle X|Y\rangle\!\rangle=\frac1d\Tr\bigl(X^\dagger Y\bigr).
\end{equation}
This allows us to map operators on $\cal H$ to vectors in $\cal H \otimes \cal H$; in particular, $|X\rangle\!\rangle$ is a unit vector whenever $X$ is unitary. For a unitary $U$, $|U\rangle\!\rangle$ is called the \df{Choi state} of the channel $\rho\mapsto U\rho U^\dagger$~\cite{Jamiolkowski_RepMathPhys_1972_linear_transformations,Choi_LinearAlgebraAppl_1975_completely_positive}. The transpose identity $(M\otimes I)\ket{\Phi}=(I\otimes M^{T})\ket{\Phi}$ gives
\begin{equation}
    \label{eq:vectorization-conjugation}
    \bigl(\overline A\otimes B\bigr)|X\rangle\!\rangle=|BXA^\dagger\rangle\!\rangle
\end{equation}
for all operators $A,B,X$, where $\overline A$ is the entrywise complex conjugate in the basis $\{\ket{j}\}$. In particular, a representation $R$ of $\grp G$ on $\cal H$ induces the doubled representation $\overline R\otimes R$, which acts on vectorized operators by conjugation, $|X\rangle\!\rangle\mapsto|R(g)XR(g)^\dagger\rangle\!\rangle$. Conveniently, for a projective $R$, the phases of $\overline R$ and $R$ cancel, so $\overline R\otimes R$ is an ordinary representation.

\subsection{The state hidden subgroup problem}
\label{ssec:statehsp}

The \df{state hidden subgroup problem (StateHSP)}~\cite{Bouland_STOC_2025_state_hidden_subgroup,Hinsche_PRXQuantum_2026_abelian_StateHSP,Allcock_arXiv_2025_qudit_Bell_sampling,Lee_arXiv_2026_T_conjugated_stabilizers,Holt_arXiv_2026_learning_quantum_symmetries} is a natural quantum analog to the classical \df{hidden subgroup problem}~\cite{Simon_SIAMJComput_1997_quantum_computation,roetteler1998polynomialtimesolutionhiddensubgroup,Hallgren_STOC_2000_normal_subgroup_reconstruction,shor_SIAM_1997_polynomial_factoring,kitaev_arXiv_1995_abelian_stabilizer,jozsa_PRSL_1998_quantum_alg_fourier,hallgren_ACM_2007_pells_equation,ettinger_IPL_2004_quantum_query_complexity,hallgren_SIAM_2003_hidden_subgroup,grigni_Combinatorica_2004_nonabelian_hsp,ivanyos_IJFCS_2003_efficient_some_nonabelian,bacon_IEEE_2005_optimal_meas_hsp,Bacon_CJTCS_2006_optimal_measurements,Bacon_QuantumInfComput_2008_Heisenberg_CG,Bacon_arXiv_2008_multiple_squares_CG,ivanyos_STACS_2007_extraspecial_groups,Ivanyos_Algorithmica_2012_nil_2_HSP,Friedl_SIAMJComput_2014_hidden_translation,Imran_QuantumInfComput_2022_exact_HSP,Imran_QuantumInfProcess_2024_zero_sum,Regev_arXiv_2004_polynomial_space_dihedral_HSP,Kuperberg_SIAMJComput_2005_dihedral_HSP,Kuperberg_TQC_2013_collimation_sieve}. However, instead of being given access to a function $f$ on a group $\grp G$ hiding a subgroup $\grp H \leq \grp G$, we are given copies of a state $\ket{\Psi}$ that is invariant under the action of a hidden subgroup $\grp H \leq \grp G$. We define the problem formally:

\begin{definition}[State Hidden Subgroup Problem (StateHSP)~\cite{Bouland_STOC_2025_state_hidden_subgroup}]\label{def:StateHSP}
Let $\grp G$ be a finite group, and $R: \grp G \rightarrow \grp U(\cal H)$ be a unitary representation of $\grp G$. Suppose we are given a subgroup $\grp H \leq \grp G$ and copies of a state $\ket{\Psi} \in \cal H$ such that 
    \begin{enumerate}
        \item For any $h \in \grp H$, we have $R(h)\ket{\Psi} = \ket{\Psi}$,
        \item For any $g \not \in \grp H$, we have $\left| \bra{\Psi} R(g) \ket{\Psi} \right| < 1 - \varepsilon$, for some constant $\varepsilon > 0$.
    \end{enumerate}
The problem is to identify $\grp H$.
\end{definition}

The orthogonality allowance $\varepsilon$ is a crucial feature of StateHSPs as it dictates the probability with which we can differentiate symmetries of $\ket{\Psi}$ from non-symmetries~\cite{Bouland_STOC_2025_state_hidden_subgroup}. Hereafter, we will refer to an instance of the StateHSP by the tuple $(R, \ket{\Psi}, \varepsilon)$ for $\varepsilon > 0$ the (at least $\rm{poly}^{-1}(\log |\grp G|)$) gap against non-symmetries. We begin by stating the efficient algorithm for StateHSPs over finite abelian groups presented in Ref.~\cite{Hinsche_PRXQuantum_2026_abelian_StateHSP}; this serves as an important subroutine for our algorithms.

\begin{thm}[Efficient algorithm for the abelian StateHSP~\cite{Hinsche_PRXQuantum_2026_abelian_StateHSP}]
    \label{thm:abelian-statehsp-alg}
    Let $\grp G$ be a finite abelian group, let $R: \grp G \to \grp U(\cal H)$ be a unitary representation, and suppose that copies of $\ket{\Psi} \in \cal H$ satisfy the promises of Def.~\ref{def:StateHSP} for an unknown subgroup $\grp H \leq \grp G$ and $\varepsilon > 0$. Assuming efficient implementation of the character POVM and efficient classical arithmetic in $\grp G$ and $\widehat{\grp G}$, Fourier sampling identifies $\grp H$ with probability at least $1 - \delta$ using 
    \begin{equation}
        O\left(\frac{\log |\grp G| + \log(1/\delta)}{\varepsilon}\right)
    \end{equation}
    copies and time polynomial in $\log |\grp G|$, $1/\varepsilon$, and $\log(1/\delta)$.
\end{thm}

In addition to the StateHSP as defined in \Cref{def:StateHSP}, we find it necessary to introduce different variants of this problem in the context of stabilizer learning of quantum states and dynamical symmetry learning. We begin by defining a pair of problems that assume a weaker set of conditions compared to the StateHSP with regards to the stabilization of states and the choice of representation. 

\begin{definition}[Ray-StateHSP]
    \label{def:ray-StateHSP}
    Let $\grp G$ be a finite group, and $R: \grp G \to \grp U(\cal H)$ an ordinary representation of $\grp G$.
    Suppose we are given a subgroup $\grp H \subgroupeq \grp G$ and copies of a state $\ket{\Psi} \in \cal H$ such that
    \begin{enumerate}
        \item For any $h \in \grp H$, we have $R(h)\ket{\Psi} = e^{i\theta}\ket{\Psi}$,
        \item For any $g \notin \grp H$, we have $|\bra{\Psi}R(g)\ket{\Psi}| \leq 1- \varepsilon$, for some constant $\varepsilon$.
    \end{enumerate}
    The problem is to identify $\grp H$.
\end{definition}

\begin{definition}[Projective-StateHSP]
    \label{def:proj-StateHSP}
    Let $\grp G$ be a finite group, and $P : \grp G \to \grp U(\cal H)$ a \emph{projective} representation of $\grp G$. Suppose we are given a subgroup $\grp H \leq \grp G$ and copies of a state $\ket{\Psi} \in \cal H$ such that 
    \begin{enumerate}
        \item For any $h \in \grp H$, we have $P(h)\ket{\Psi} = e^{i\theta}\ket{\Psi}$,
        \item For any $g \notin \grp H$, we have $|\bra{\Psi} P(g) \ket{\Psi}| \leq 1 - \varepsilon$,
    \end{enumerate}
    The problem is to identify $\grp H$.
\end{definition}

Often, reducing from a Ray-StateHSP instance or Projective-StateHSP instance to a StateHSP instance can be done straightforwardly by tensoring up sufficiently many copies of $\ket{\Psi}$ and the corresponding representation. These StateHSP variants naturally arise in the context of learning $XS$ stabilizer states (\Cref{sssec:learning-xs-stabilizers}) and generalized phase states (\Cref{sssec:generalized-phase-states}).

We define one more variant to the standard StateHSP wherein an ensemble of states respect a hidden symmetry rather than a single state. 

\begin{definition}[EnsembleHSP]\label{def:ensembleHSP}
    Let $\grp G$ be a finite group. Suppose we are given i.i.d. samples $(\lambda, \ket{\Phi_\lambda})$ from an ensemble $\cal E$ in which each $\ket{\Phi_\lambda}$ carries an ordinary representation $D_\lambda$ of $\grp G$. Further, suppose there is a hidden subgroup $\grp H \leq \grp G$ and $\kappa, \varepsilon > 0$ such that  
    \begin{enumerate}
        \item For any $h \in \grp H$ and any state label $\lambda$, $D_\lambda(h)\ket{\Phi_\lambda} = \ket{\Phi_\lambda}$,
        \item (Real-part gap promise) For all $g \not \in \grp H$, 
        \begin{equation}
            \rm{Re} \ \underset{\lambda}{\bb E} \bra{\Phi_\lambda} D_\lambda(g) \ket{\Phi_\lambda} \leq 1 - \kappa.
        \end{equation}
        \item (Modulus gap promise) For all $g \not \in H$,
        \begin{equation}
            \left| \underset{\lambda}{\bb E} \bra{\Phi_\lambda} D_\lambda(g) \ket{\Phi_\lambda}\right| \leq 1-\varepsilon
        \end{equation}
    \end{enumerate}
    The problem is to identify $L$.  
\end{definition}

As with the Ray-StateHSP and Projective-StateHSP, the EnsembleHSP arises naturally in the context of our StateHSP algorithms for nil-$k$ groups (\Cref{ssec:nil-k}). As a note, the EnsembleHSP can be likened to the MixedStateHSP defined in Ref.~\cite{Hinsche_PRXQuantum_2026_abelian_StateHSP}. In particular, one could consider the classical mixture over all label-state pairs $(\lambda, \ket{\Phi_\lambda})$. For our purposes however, we find it more natural to state this problem in terms of sampling from a distribution over labeled states and labeled ordinary representations of $\grp G$. We will notate an EnsembleHSP instance by $(\cal E, \kappa)$ or $(\cal E, \varepsilon)$ where $\cal E$ is the \df{source} that supplies these, $\kappa$ is the \emph{real-part gap} and $\varepsilon$ is the usual StateHSP \textit{modulus gap}. We motivate the choice of the former gap in \Cref{par:ensembles-neutral-collections-average-gap-sufficient}. At a high-level, the introduction of a real-part gap becomes necessary when the modulus of $\bra{\Psi} R(g) \ket{\Psi}$ of a manifest non-stabilizer $g \not \in \grp H$ has modulus 1. However, we will show a procedure that guarantees a modulus gap, which implies a real-part gap. Whether we define an EnsembleHSP with a real-part gap or a modulus gap will be clear from context.
Thus, a StateHSP instance can be understood as a degenerate EnsembleHSP where the i.i.d. samples $(\lambda, \ket{\Phi_\lambda})$ are just replaced with samples of a fixed state $\ket{\Psi}$. We note that Ref.~\cite{Holt_arXiv_2026_learning_quantum_symmetries} also defines similar variants of StateHSPs. By introducing the notion of an EnsembleHSP, we hope to provide an interface by which future learning tasks, not solely restricted to learning quantum states, can be understood and solved in a structured manner.

\subsection{Applicability checklist and scope}
\label{ssec:checklist}

With the background material and definitions in place, let us return to the motivating question from the introduction: \textit{Given black-box access to a quantum object, can we learn its symmetries efficiently?}
\Cref{thm:efficient-nil-k-StateHSP} answers this question positively under two main assumptions.
First, the quantum object must be a state (StateHSP) or an ensemble of states (EnsembleHSP).
Second, the ambient group $\grp G$ containing the hidden symmetry group must be nil-$k$ for some $k = O(1)$, with $[\grp G,\grp G]$ of constant exponent.
We argue that the second assumption is the more restrictive of the two.
The first is mild: many objects of interest can be encoded as states whose symmetries are those of the object, such as unitaries and Hamiltonians through their Choi states (\Cref{sec:dynamical-symmetry-learning}) and subspaces through their Slater states or the purifications of their maximally mixed states (\Cref{sssec:learning-subspace-stabilizers}).
In fact, the very notion of a symmetry typically leads to \emph{some} form of StateHSP: a symmetry entails some form of group action and thus, often, a representation.
As long as this representation is unitary, we will have some form of StateHSP.
In fact, it is exactly this process that allows us to reduce HSP to StateHSP.

There is, thus, a relatively straightforward path for turning a more generic symmetry learning task into a StateHSP.
For now, we will focus on a fixed problem instance.
In keeping with the notation of this paper, we will assume that our task is to learn a hidden subgroup $\grp H \subgroupeq \grp G$ of symmetries for some fixed object $\cal O$.
We will denote by $g \cdot \cal O$ the action of $g \in \grp G$ on $\cal O$, whatever form that takes.
By a symmetry, we mean an $h \in \grp G$ such that $h \cdot \cal O = \cal O$.
\begin{enumerate}
    \item Is the ambient group $\grp G$ finite and nilpotent?
    \item How does the group $\grp G$ act on $\cal O$?
    Does this action yield a nice representation?
    \begin{enumerate}
        \item Commonly, $\cal O$ will either belong to some finite set on which $\grp G$ acts, or $\cal O$ will belong to a $\grp G$-module (i.e., a vector space on which $\grp G$ acts linearly).
        \item In the former case, a typical HSP algorithm will likely be more useful, while in the latter we already have a representation and a method of encoding $\cal O$ as a vector.
        \item Henceforth, we assume a representation $R: \grp G \to \grp{GL}(\cal H)$ and an injective encoding map $r$ mapping $\cal O$ into $\cal H$ such that $R(g)r(\cal O) = r(g \cdot \cal O)$.
        The black-box assumptions on access to $\cal O$ thus become copy access to $r(\cal O)$.
    \end{enumerate}
    \item Is $R$ a unitary representation?
    \begin{enumerate}
        \item While any representation of a finite group (over $\bb C$) can be made unitary after a change of basis, this is generically hard.
        In particular, access to $r(\cal O)$ does not give us efficient access to an alternative encoding of $\cal O$, which a change of basis would require.
    \end{enumerate}
    \item How large is the StateHSP gap $\varepsilon$? If no gap exists, how large is the real-part gap $\kappa$?
    \begin{enumerate}
        \item By finiteness, every problem that has made it this far will satisfy \emph{some} gap, though it may only be a real-part gap as in \Cref{def:ensembleHSP}.
        The difficulty is that this gap may be inverse polynomial in $|\grp G|$, or even smaller.
        \item Gaps can come from either side of the problem.
        If group elements don't map too close to each other under $R$, then we can typically expect a reasonable gap.
        On the other hand, specific features of the object $\cal O$ can yield gaps far larger than those intrinsic to the group.
        Examples of such features are described in \Cref{sssec:generalized-phase-states} and \Cref{sec:dynamical-symmetry-learning}.
    \end{enumerate}
\end{enumerate}

The answers to the first three of these questions dictate if a symmetry learning task can be reduced to a StateHSP that \Cref{alg:learn} can solve.
The question of efficiency then boils down to several additional factors.
First and foremost, our algorithms depend exponentially on the nilpotency class $k$.
Thus, we cannot guarantee efficiency for families of problems with growing nilpotency class.
Similarly, an important part of the algorithm uses copies and classical compute that grow rapidly with the group exponent.
Under the weakest assumptions that we can make, our bounds are polylogarithmic in $|\grp G|$ only when the commutator subgroup $[\grp G,\grp G]$ has constant exponent.
Lastly, the actual gates necessary to implement our methods depend on the representation $R$.
Our algorithm assumes access to four primitive operations, the exact gate-level implementations of which depend on $\grp G$ and $R$.

\section{Non-Abelian StateHSP}
\label{sec:nonabelian-statehsp}
The theory surrounding abelian StateHSPs on finite groups has been well-developed~\cite{Bouland_STOC_2025_state_hidden_subgroup,Hinsche_PRXQuantum_2026_abelian_StateHSP,Allcock_arXiv_2025_qudit_Bell_sampling}, so it is only natural to consider \textit{nonabelian} variants of this problem. Indeed, there are many examples of quantum objects that exhibit nonabelian symmetries~\cite{Kitaev_AnnPhys_2003_anyons,Nayak_RMP_2008_nonabelian_anyons,Ni_JMP_2015_noncommuting_stabilizers,fechisin2026cliffordhierarchystabilizerformalismapplications,Schuch_PRB_2011_classifying_phases,Chen_PRB_2013_SPT_cohomology,Kranzl_PRXQuantum_2023_thermalization_noncommuting_charges,Majidy_NatRevPhys_2023_noncommuting_conserved_charges}. Hence, identifying when such symmetries can be learned efficiently would allow for understanding and classifying a much richer class of quantum objects and dynamics.

Towards this goal, we identify a class of finite, \textit{nonabelian} groups for which we have an efficient algorithm to solve corresponding StateHSPs. In particular, we provide an algorithm for solving StateHSPs when the ambient group $\grp G$ admits a central series $\{1\} = \grp N_0 \leq \grp N_1 \leq \dots \leq \grp N_k = \grp G$ of constant length $k$ whose penultimate term $\grp N_{k-1}$ has constant exponent. Such an $\grp N_{k-1}$ always lies between $[\grp G, \grp G]$ and the $(k-1)$st center $\grp Z_{k-1}(\grp G)$. The upper central series is one such choice, and taking $\grp N_{k-1}$ as small as possible only requires that $[\grp G, \grp G]$ have constant exponent. Hence, given a quantum object with an unknown group of symmetries $\grp{H}\leq \grp{G}$ and given a unitary representation $R : \grp{G} \to \grp{U}(\cal{H})$ under which said object is represented by a state $\ket{\Psi} \in \cal{H}$, we give an algorithm to learn the generators of $\grp{H}$ in $\rm{poly}(\log|\grp{G}|, 1/\varepsilon, \log(1/\delta))$ copies and classical computation time.
\footnote{We require a method to reduce the quantum object to a quantum state preserving the symmetries of the quantum object.} Here, $\varepsilon > 0$ is the usual StateHSP gap and $\delta$ is the failure probability we allow ourselves.

We begin by presenting the algebraic framework for our algorithm (Sec.~\ref{ssec:kpl}). At a high-level, for a hidden subgroup $\grp H$, we deconstruct $\grp H$ into simpler pieces that uniquely identify it. Then, we discuss the core quantum and classical algorithmic primitives necessary to learn these pieces efficiently when $\grp G$ has nilpotency class 2 (Sec.~\ref{ssec:nil-2}). As motivating examples for this regime, we give an efficient algorithm for StateHSPs with $\grp G = \cal D_4^n$ (Sec.~\ref{sssec:d4n}). We then reduce the problem of learning \df{XS stabilizer states}~\cite{Ni_JMP_2015_noncommuting_stabilizers} into a StateHSP for similar $\grp G$ (Sec.~\ref{sssec:learning-xs-stabilizers}). Following this, we show that the algorithmic primitives introduced in \Cref{ssec:nil-2} can be applied recursively in order to obtain StateHSP algorithms for groups $\grp G$ with a central series of constant length $k$ whose penultimate term has constant exponent. As a somewhat unexpected candidate for this setting, we show that the task of learning \df{degree-$d$ generalized phase states}~\cite{Arunachalam_TQC_2023_learning_phase_states} can be reframed as an efficiently-solvable StateHSP, under the assumption that $d=O(1)$ and the $q$th root-of-unity the phase polynomials are defined over is $q=2^r$ for $r = O(1)$ (Sec.~\ref{sssec:generalized-phase-states}). As a consequence of this result, we show that the recently-introduced \df{Clifford-hierarchy stabilizer states}~\cite{fechisin2026cliffordhierarchystabilizerformalismapplications} are efficiently-learnable when the Clifford hierarchy level the states are defined over is assumed to be constant. We round out our examples with a brief discussion on reducing symmetry-learning of \df{subspaces} to a suitable StateHSP using the Pl\"ucker embedding (\Cref{sssec:learning-subspace-stabilizers}).

Further, acknowledging the fact that a StateHSP algorithm can be obtained \df{indirectly} by appealing to a reduction from StateHSP to standard HSP via orthogonality amplification~\cite{Bouland_arXiv_2024_state_hidden_subgroup}, we compare our approach to this reduction using HSP solvers due to Refs.~\cite{Friedl_SIAMJComput_2014_hidden_translation,Imran_QuantumInfProcess_2024_zero_sum}. We provide numerics demonstrating that our \df{direct} algorithm outperforms this indirect algorithm in terms of gate count and non-Clifford depth. We also comment on optimizations that can be made to the indirect route and ultimately show these optimizations would also benefit our direct algorithm (Sec.~\ref{ssec:indirect_algorithms}). Finally, for readers with a symmetry-learning problem in mind, we provide a brief applicability checklist to determine whether said problem can be suitably framed as a StateHSP instance and if it can be solved efficiently (\Cref{ssec:checklist}).

\subsection{The kernel--projection--lift decomposition}
\label{ssec:kpl}
For the class of problems studied in this work, we take advantage of \Cref{thm:extension-problem} to frame the task of learning a hidden subgroup $\grp H$ as a \df{group extension problem}. By doing so, we reduce learning $\grp H$ to identifying three components: generators of a particular normal subgroup, the generators of the quotient of $\grp H$ by it, and a suitable map $\tau_H$ supplying information lost in quotienting.

We give exclusive attention to central extensions (Def.~\ref{def:extensions}) as they are the most natural step beyond abelian groups. As such, we begin by assuming knowledge of a central subgroup $\grp Z \leq \grpcent{\grp G}$. We then write the corresponding central extension
\begin{equation}
    \label{eq:G-extension}
    \begin{tikzcd}[sep=small]
        \grp 1 \arrow[r] & \grp Z \arrow[r,"\iota"] & \grp G\arrow[r,"\pi"] & \grp A = \grp G/\grp Z \arrow[r] & \grp 1,
    \end{tikzcd}
\end{equation}
with inclusion map $\iota$ and quotient map $\pi$. Further, suppose we have knowledge of a section $s : \grp A \rightarrow \grp G$ with associated 2-cocycle $c_s : \grp A \times \grp A \rightarrow \grp Z$ obeying the 2-cocycle equations (\Cref{def:sections-cocycles}). This is not the extension we will be studying, as under the assumptions of Def.~\ref{def:StateHSP}, the group $\grp G$ is already known to us. The extension of interest is described by $\grp H$ and two other groups

\begin{equation}
    \grp C := \grp H \cap \grp Z, \quad \grp L := \pi(\grp H),
\end{equation}
where we refer to $\grp C$ as the \textit{kernel} (of $\pi|_{\grp H}$) and $\grp L$ as the \textit{projection} (of $\grp H$ under $\pi$). Further, we note that via a straightforward application of the second isomorphism theorem, we have $\grp H/ \grp C \cong \grp L$. We define the central extension of $\grp C$ by $\grp L$
\begin{equation}
    \begin{tikzcd}[sep=scriptsize]
        \grp 1 \arrow[r] & \grp C \arrow[r,"\iota|_{\grp C}"] & \grp H \arrow[r,"\pi|_{\grp H}"] & \grp L \arrow[r] & \grp 1,
    \end{tikzcd}
\end{equation}
which we can relate to Eq.~\eqref{eq:G-extension} by the commutative diagram

\begin{equation}
    \begin{tikzcd}[row sep=tiny]
        \grp 1 \arrow[r] & \grp Z \arrow[r,"\iota"] & \grp G\arrow[r,"\pi"] & \grp A \arrow[r] & \grp 1, \\[1.2em]
         \arrow[u, "", yshift=-0.75em] & \arrow[u, hook, yshift=-0.75em] & \arrow[u,hook, yshift=-0.75em] & \arrow[u,hook, yshift=-0.75em] & \arrow[u,"",yshift=-0.75em]\\
        \grp 1 \arrow[r] & \grp C \arrow[r,"\iota|_{\grp C}"] & \grp H \arrow[r,"\pi|_{\grp H}"] & \grp L \arrow[r] & \grp 1.
    \end{tikzcd}
\end{equation}

Crucially however, $\grp C$ and $\grp L$ alone do not identify the hidden subgroup $\grp H$. While they determine which fibers $\pi^{-1}(x)$ intersect $\grp H$, namely those with $x \in \grp L$, these groups do not tell us where elements of $\grp H$ live in each such fiber. This missing information is supplied by a map $\tau_{\grp H} : \grp L \rightarrow \grp Z/ \grp C$, which we call the \textit{lift}.

We provide some intuition for the lift. Notice that the projection $\pi$ discards information corresponding to $\grp Z = \ker(\pi)$. Hence, elements of $\grp G$ that differ only by a central element all have the same image under $\pi$. Upon learning the projection $\grp L$, we will know the $x \in \grp A$ that are images of \textit{some} element in $\grp H$, but we will not know any \textit{specific} preimage of $x$ in $\grp H$. Fix an element $x \in \grp L$. Then, we will show below that there exists some element $z_x \in \grp Z$ such that $h_x := z_xs(x) \in \grp H$. This $z_x$ (up to elements of $\grp C$) constitutes the information discarded in quotienting. Morally, then, the lift $\tau_{\grp H}$ maps each $x \in \grp L$ to a coset $z_x\grp C \in \grp Z/\grp C$, thus recovering this lost information.
We make this intuition more rigorous with the following lemma:

\begin{lem}[Fibers of the quotient map]
\label{lemma:quotient-map-fibers}
Let $\grp Z \leq \grpcent{\grp G}$, $\pi: \grp G \to \grp A$, and $s : \grp A \to \grp G$ be a normalized section of $\pi$. Let $\grp H \leq \grp G$, $\grp C := \grp H \cap \grp Z$, $\grp L = \pi(\grp H)$.
    \begin{enumerate}[label=(\roman*)]
        \item For every $x \in \grp A$, $\pi^{-1}(x) = \grp Zs(x)$.
        \item For each $x \in \grp L$, there is $z_x \in \grp Z$ with $z_xs(x) \in \grp H$, and the coset $z_x\grp C$ does not depend on the choice of $z_x$. Hence
        \begin{equation}
                \tau_{\grp H} : \grp L \to \grp Z/ \grp C, \quad x \mapsto z_x\grp C
        \end{equation} 
        is well-defined (it depends on the fixed section $s$). Equivalently, $\tau_{\grp H}(x) = t(x)s(x)^{-1} \grp C$ for any section $t : \grp L \to \grp H$ of $\pi|_{\grp H}$.
        \item For $x \in \grp L$, 
        \begin{equation}
            \grp H \cap \pi^{-1}(x) = \{zs(x) : z \in \grp Z, z\grp C = \tau_{\grp H}(x)\}.
        \end{equation}
    \end{enumerate}
\end{lem}

\begin{proof}
    Let $g \in \pi^{-1}(x) = \{g_x \in \grp G \mid \pi(g_x) = x\}$. Consider the element $gs(x)^{-1}$. We have $\pi(gs(x)^{-1}) = \pi(g)\pi(s(x)^{-1}) = xx^{-1} = e$, using the fact that $\pi \circ s = \rm{id}_{\grp A}$. Therefore, $gs(x)^{-1} \in \ker(\pi) = \grp Z$ which implies $g \in \grp Zs(x)$. For inclusion in the reverse direction, for arbitrary $z \in \grp Z$, $\pi(zs(x)) = \pi(z)\pi(s(x)) = x \implies zs(x) \in \pi^{-1}(x)$.

    If $x \in \grp L$, there exists $h_x \in \grp H$ for which $\pi(h_x) = x \implies h_x \in \pi^{-1}(x)$. Hence, there exists $z_x \in \grp Z$ such that $h_x = z_xs(x)$. Suppose there exists $z_x' \in \grp Z$ also satisfying $z_x's(x) \in \grp H$. Then
    \begin{equation}
        (z_x's(x))(z_xs(x))^{-1} = z_x'(z_x)^{-1} \in \grp H \cap \grp Z = \grp C.
    \end{equation}
    Therefore, the map $\tau_{\grp H} : \grp L \to \grp Z/\grp C$ given by $x \mapsto z_x\grp C$ is well-defined. Equivalently, we can define it in terms of the sections $s$ and $t$ by $x \mapsto t(x)s(x)^{-1}\grp C$, taking $z_x := t(x)s(x)^{-1}$.

    Let $h_x \in \grp H \cap \pi^{-1}(x)$. By (i), $h_x = zs(x)$ for some $z \in \grp Z$, and by $(ii)$, $z \grp C = \tau_{\grp H}(x)$. This gives the forward inclusion. Conversely, let $z \in \grp Z$ with $z \grp C = \tau_{\grp H}(x) = z_x \grp C$. Then $z = cz_x$ for some $c \in \grp C$, so $zs(x) = cz_xs(x) \in \grp H$, since both $c$ and $z_xs(x)$ lie in $\grp H$. This gives the reverse inclusion.
\end{proof}

\begin{figure}[t]
\centering
\definecolor{kplgray}{HTML}{4D4D4D}
\definecolor{kplblue}{HTML}{0072B2}
\definecolor{kplorange}{HTML}{E69F00}
\definecolor{kplpurple}{HTML}{CC79A7}
\definecolor{kplgreen}{HTML}{009E73}
\begin{tikzpicture}[
  >=stealth,
  box/.style={draw=#1!85!black, fill=#1!12, line width=0.6pt, rounded corners=2pt,
              align=center, inner sep=2pt, minimum height=7mm, font=\footnotesize},
  box/.default=kplgray,
  sub/.style={font=\scriptsize},
  arr/.style={->, line width=0.6pt, draw=#1!85!black},
  arr/.default=kplgray,
]
  \node[box=kplgray,   text width=12mm] (cs)  at (0,0)
       {Center\\ Sampling};
  \node[box=kplblue,   text width=10mm] (C)   at (2.1, 0.65)
       {learn $\grp C$\\[-3pt]{\color{kplblue!70!black}\tiny StateHSP}};
  \node[box=kplorange, text width=19mm] (L)   at (2.55,-0.55)
       {learn $\grp L$\\[-3pt]{\color{kplorange!60!black}\tiny EnsembleHSP}};
  \node[box=kplpurple, text width=9mm]  (tau) at (4.6,0)
       {learn\\ $\tau_{\grp H}$};
  \node[box=kplgreen,  text width=17mm] (H)   at (6.3,0)
       {reconstruct\\ $\grp H$};

    \draw[arr=kplblue]   (C.south) -- node[right, font=\small, text=kplblue!85!black, inner sep=1pt] {$\grp C^\perp$} (C.south |- L.north);
  \draw[arr=kplblue]   (cs.east) to[out=0,in=180]
       node[pos=0.55, above left, font=\tiny, text=kplblue!85!black, inner sep=0.5pt] {$\eta$} (C.west);
  \draw[arr=kplorange] (cs.east) to[out=0,in=180]
       node[pos=0.65, below left, font=\tiny, text=kplorange!85!black, inner sep=0.5pt] {$\ket{\Psi_\eta}$} (L.west);
  \draw[arr=kplblue]   (C.east) to[out=0,in=180] (tau.west);
  \draw[arr=kplorange] (L.east) to[out=0,in=180] (tau.west);
  \draw[arr=kplpurple] (tau.east) -- (H.west);
\end{tikzpicture}
\caption{The kernel--projection--lift (KPL) pipeline. Center sampling helps in learning $\grp C$ and $\grp L$: the outcomes $\eta\in\widehat{\grp Z}$ are the samples of an abelian StateHSP (\Cref{thm:abelian-statehsp-alg}) for the
kernel $\grp C=\grp H\cap\grp Z$, and the post-measurement states $\ket{\Psi_\eta}$ are aggregated
into neutral collections to form an abelian EnsembleHSP (\Cref{thm:abelian-ensembleHSP}) which reveals the projection
$\grp L=\pi(\grp H)$. 
The kernel is learned first. Its annihilator $\grp C^\perp$ fixes the tower of groups used by the zero-sum finder (\Cref{alg:recursive-finder}) when learning $\grp L$. 
Both are then used to learn the lift
$\tau_{\grp H}:\grp L\to\grp Z/\grp C$, through a series of abelian StateHSPs on fresh copies of $\ket{\Psi}$, after which $\grp H$ is reconstructed as
$\langle\grp C,\,z_1s(x_1),\dots,z_rs(x_r)\rangle$.}
\label{fig:kpl}
\end{figure}
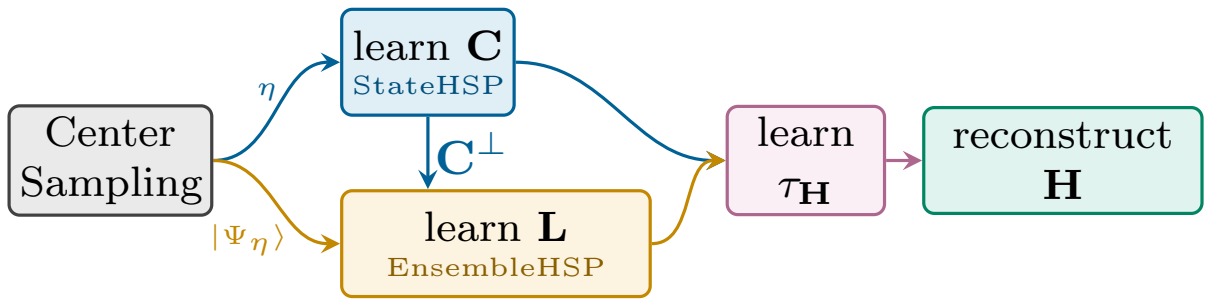

By \Cref{lemma:quotient-map-fibers}(iii),
\begin{equation}
    \grp H = \bigcup_{x \in \grp L} \{zs(x) : z \in \grp Z,\ z\grp C = \tau_{\grp H}(x)\},
\end{equation}
so we can treat $(\grp C,\grp L,\tau_{\grp H})$ as a set of coordinates that uniquely identify the hidden subgroup $\grp H$. Moreover, $\tau_{\grp H}$ is determined by its values on any generating set of $\grp L$ (\Cref{lem:learning-tau-gens-suffices}). This decomposition of $\grp H$ into coordinates suggests an algorithmic framework, which we refer to as the \df{kernel-projection-lift (KPL) decomposition} (Fig.~\ref{fig:kpl}).

In \Cref{ssec:nil-2}, we discuss the case where $\grp G$ is a nil-2 group and $\grp Z$ is a central subgroup of constant exponent with $[\grp G, \grp G] \leq \grp Z \leq \grpcent{\grp G}$ (for instance $\grp Z = \grpcent{\grp G}$ or $\grp Z = [\grp G, \grp G]$). This constitutes the simplest, non-trivial scenario where the KPL decomposition is applicable. Here, we will show that the kernel $\grp C$, which is abelian by assumption, is typically easy to learn as an abelian StateHSP. Since $[\grp G, \grp G] \leq \grp Z$, the quotient $\grp A$ is also abelian; however, learning $\grp L$ will require generalizing the StateHSP to what we call an \df{EnsembleHSP} (\Cref{def:ensembleHSP}), defined over an ensemble of states and ordinary representations of $\grp A$.

In the more general case where $\grp A$ remains nonabelian, we must recurse on the KPL decomposition, whereby the problem of learning $\grp L$ is further reduced to learning an appropriate kernel, projection, and lift. We expand on this in Sec.~\ref{ssec:nil-k}.

Assuming we have learned generators for $\grp{C}$ and $\grp{L}$ and the lift $\tau_{\grp{H}}$, we can reconstruct the hidden subgroup $\grp H$:

\begin{lem}[Hidden subgroup reconstruction]
    \label{lemma:hidden-subgroup-reconstruction}
    Let $x_1, \dots, x_r$ generate $\grp L$, and choose representatives $z_i \in \grp Z$ of $\tau_{\grp H}(x_i) = z_{x_i}\grp C$. Then 
    \begin{equation}
        \grp H = \langle \grp C, z_1s(x_1), \dots, z_rs(x_r)\rangle.
    \end{equation}
\end{lem}

\begin{proof}
    Let $\grp H' := \langle \grp C, z_1s(x_1), \dots, z_rs(x_r)\rangle$. By
    \Cref{lemma:quotient-map-fibers}(iii), each $z_is(x_i) \in \grp H$, so $\grp H' \leq \grp H$,
    and $\pi(\grp H') \supseteq \langle x_1, \dots, x_r \rangle = \grp L$. Given $h \in \grp H$, pick
    $h' \in \grp H'$ with $\pi(h') = \pi(h)$. Then $h'^{-1}h \in \grp H \cap \ker\pi = \grp C \leq \grp H'$,
    so $h \in \grp H'$.
\end{proof}

Moving forward, we assume $\grp G$ is a $p$-group. Since $\grp G$ is nilpotent, it is the direct product of its Sylow subgroups $\grp G_p$, so $\grp H = \prod_p (\grp H \cap \grp G_p)$ and each $(R|_{\grp G_p}, \ket{\Psi}, \varepsilon)$ is a StateHSP instance with hidden subgroup $\grp H \cap \grp G_p$ and the same gap. The decomposition can be computed once the primes dividing $|\grp G|$ are known.

\subsection{Overview of algorithm for StateHSPs over nil-$k$ groups}
\label{ssec:nil-k-overview}
In this subsection, we provide a high-level overview of our algorithm for StateHSPs over groups $\grp G$ with a central series
\begin{equation}
    \begin{aligned}
    \{1\} = \grp N_0 \leq \grp N_1 \leq \dots \leq \grp N_k = \grp G, \\
    \grp N_{t+1}/\grp N_t \leq \grpcent{\grp G/\grp N_t},
    \end{aligned}
\end{equation}
of constant length $k = O(1)$ whose penultimate term $\grp N_{k-1}$ has constant exponent. Necessarily $[\grp G, \grp G] \leq \grp N_{k-1} \leq \grp Z_{k-1}$ (\Cref{def:nilpotent-upper-central}), since $\grp G/\grp N_{k-1}$ is abelian. For $k = 2$ this is the setting of \Cref{ssec:nil-2}, with $\grp Z = \grp N_1$.

\begin{widetext}
\begin{alg}[Efficient algorithm for StateHSPs over nil-$k$ groups]
    \ \ \ \ \
    \begin{itemize}
        \item \textbf{Inputs:}
        \begin{itemize}
            \item Ambient group $\grp G$ and a central series $\{1\} = \grp N_0 \triangleleft \dots \triangleleft \grp N_k = \grp G$ with $\exp(\grp N_{k-1}) = O(1)$
            \item Unitary representation $R : \grp G \to \grp U(\cal H)$
            \item Quantum state $\ket{\Psi} \in \cal H$ invariant under $R(h)$ for $h \in \grp H$, a hidden subgroup $\grp H \leq \grp G$
            \item Modulus gap $\varepsilon > 0$
        \end{itemize}
        \item \textbf{Output:} Generators of $\grp H$
    \end{itemize}
    We recurse on the central series. At layer-$t$ for $0 \leq t \leq k-1$, define
    \begin{itemize}
        \item $\grp G_t := \grp G / \grp N_t$
        \item $\grp A_t := \grp N_{t+1} / \grp N_t \leq \grpcent{\grp G_t}$
        \item Projection $\pi_t : \grp G_t \to \grp G_{t+1} := \grp G_t / \grp A_t$ and corresponding section $s_t : \grp G_{t+1} \to \grp G_t$
        \item $\grp H_0 := \grp H$, \quad $\grp H_t := \pi_{t-1}(\grp H_{t-1})$ for $1 \leq t \leq k-1$.
    \end{itemize}
    \begin{enumerate}
         \item \textbf{(Base case):} If $t = k-1$, solve an \df{abelian EnsembleHSP} (\Cref{thm:abelian-ensembleHSP}) for $\grp H_t$ over $\grp G_t$ (for $k = 1$, an abelian StateHSP, \Cref{thm:abelian-statehsp-alg}).
        \item \textbf{(Learn kernel):} Define the $t$th-kernel 
        \begin{equation}
            \grp C_t := \grp H_t \cap \grp A_t.
        \end{equation}
        Solve an \df{abelian EnsembleHSP} (\Cref{thm:abelian-ensembleHSP}) for $\grp C_t$ over $\grp A_t$ (for $t = 0$ this is an abelian StateHSP, \Cref{lemma:learning-kernel}).
        \item \textbf{(Learn projection):} Define the $t$th-projection 
        \begin{equation}
            \grp H_{t+1} := \pi_t(\grp H_t).
        \end{equation}
        Solve an \df{EnsembleHSP (\Cref{thm:efficient-nil-k-StateHSP}} for $\grp H_{t+1}$ over $\grp G_{t+1}$.
    
        \item \textbf{(Learn lift):} Define the $t$th-lift
        \begin{equation}
            \tau_{\grp H_t} : \grp H_{t + 1} \to \grp A_t / \grp C_t, \quad x \mapsto z_x \grp C_t,
        \end{equation}
        such that $z_xs_t(x) \in \grp H_t$. Let $\{x_1, \dots, x_{r_t}\}$ be generators of $\grp H_{t + 1}$. For each $x_i$ define
        \begin{equation}
            \grp B_{x_i} := \grp A_t \langle s_t(x_i) \rangle
        \end{equation}
        Solve an \df{abelian EnsembleHSP} (\Cref{thm:abelian-ensembleHSP}; for $t = 0$, an abelian StateHSP) for each $\grp H_t \cap \grp B_{x_i}$ over $\grp B_{x_i}$, and extract $h_i = z_{x_i}s_t(x_i) \in \grp H_t \cap \pi_t^{-1}(x_i)$ from its generators as in \Cref{lemma:learning-lift}.
    
        \item \textbf{(Reconstruction):} Return generators of $\grp H_t$ where
        \begin{equation}
            \grp H_t := \langle \grp C_t, h_1, \dots, h_{r_t} \rangle
        \end{equation}
    \end{enumerate}
\end{alg}
\end{widetext}

\subsection{Algorithmic primitives to learn hidden subgroup coordinates --- nil-2 groups}
\label{ssec:nil-2}
Having established the KPL decomposition framework (\Cref{ssec:kpl}), we will now outline algorithmic primitives that leverage this decomposition.  We stress that the algebraic decomposition we have introduced is relatively well-known, not only in a strictly mathematical context~\cite{rotman2017advanced2}, but also with respect to prior works concerning the HSP. Refs.~\cite{Imran_QuantumInfComput_2022_exact_HSP,Imran_QuantumInfProcess_2024_zero_sum,ivanyos_IJFCS_2003_efficient_some_nonabelian,Ivanyos_Algorithmica_2012_nil_2_HSP} in particular utilize an algebraic prescription very similar to ours. As such, exposition of the KPL decomposition primarily serves as an organizing principle for nonabelian StateHSPs more broadly. In the following subsections, we show how the kernel $\grp C$ (\Cref{sssec:learning-kernel}), the projection $\grp L$ (\Cref{sssec:learning-projection}), and the lift $\tau_{\grp H}$ (\Cref{sssec:learning-lift}) can be learned efficiently, specifically in the case where the ambient group $\grp G$ is of nilpotency class 2, or nil-2, and has a constant exponent central subgroup $\grp Z$ that lies between the commutator subgroup $[\grp G, \grp G]$ and the center $\grpcent{\grp G}$. Ultimately, we show the following result:

\begin{infthm}{thm:efficient-nil-2-StateHSP}{Efficient algorithm for StateHSPs over nil-2 groups, informal}
    Let $\grp G$ be a nil-2 group with a central subgroup $\grp Z \supseteq [\grp G, \grp G]$ of constant exponent. Then StateHSPs over $\grp G$ with gap $\varepsilon$ can be solved with probability at least $1-\delta$ using $\rm{poly}(\log|\grp G|, 1/\varepsilon, \log(1/\delta))$ copies and classical time.
\end{infthm}

Algorithmically, we note that a key difficulty for this class of StateHSPs is exposing a description of the projection $\grp L$ with carefully engineered quantum measurements. In general, there is not a single measurement that directly samples elements of $\grp L$ or a deterministic procedure that reliably obtains a conditional state whose stabilizer group is $\grp L$. To address this difficulty and upgrade the KPL decomposition (\Cref{ssec:kpl}) to a concrete algorithm for nonabelian StateHSPs, we will motivate a useful generalization to the StateHSP which we call the \textit{ensemble hidden subgroup problem (EnsembleHSP)} (\Cref{def:ensembleHSP}). At a high-level, characters are collected so as to form an ensemble of corresponding conditional states that are each promised to be stabilized by $\grp L$ under the action of ordinary representations of $\grp A$. Simultaneously, under these same ordinary representations, all non-stabilizers are promised to have a positive, \df{gap-on-average} over the ensemble and can therefore be eliminated efficiently.

We make a few important remarks regarding how characters are viewed moving forward in addition to the subroutine by which generators of the KPL decomposition components are actually obtained.

\begin{remark}[Additive notation for characters]
\label{rmk:additive-characters}
    Since sampled characters will be viewed as vectors, we write corresponding abelian groups additively for the remainder of this subsection: $(\chi+\chi')(g):=\chi(g)\chi'(g)$, and
    $0$ denotes the trivial character. Group elements, however, remain multiplicative, as do the
    \emph{values} $\chi(g)\in\grp U(1)$; for instance, $(\sum_j\eta_j)(z)=\prod_j\eta_j(z)$.
\end{remark}

\begin{remark}[Obtaining subgroups from sampled characters]
    \label{remark:howell-normal-form}
    A common subroutine featured in our algorithms is Fourier sampling over finite, abelian groups $\grp Z$ (See \Cref{def:fourier-transform-proj} and Eq.~\eqref{eq:character-povm}). For our purposes, we will assume such groups $\grp Z$ are $p$-groups. In performing this sampling procedure, we obtain characters $\chi$ that live in the dual group $\widehat{\grp Z}$. These characters, under StateHSP and EnsembleHSP promises (\Cref{def:StateHSP} and ~\Cref{def:ensembleHSP}, respectively), will be supported on an annihilator subgroup $\grp K^\perp \leq \widehat{\grp Z}$ corresponding to $\grp K \leq \grp Z$. As such, these sampled characters form a set of linear constraints whose solution reveals a set of generators of $\grp K$. When $\grp K^\perp$ is elementary abelian, we have the good fortune of proceeding with standard linear algebra over finite fields. However, in the case $\grp K^\perp$ is a generic finite $p$-group of the form $\oplus_{i=1}^d \bb Z_{p^{k_i}}$, the presence of non-trivial zero divisors necessitates a modification. In particular, we will appeal to the \df{Howell Normal Form (HNF)} (See Appendix A of Ref.~\cite{Webster_Quantum_2022_XP_formalism} for a nice exposition), which generalizes RREF to rings. In particular, upon obtaining $M$ character samples $\{\chi_i\}_{i=1}^M \in \grp K^\perp$, one can stack these samples into an $M \times d$ matrix and compute the annihilator of $\grp K^\perp$, namely $(\grp K^\perp)^\perp = \grp K$, using the HNF. This requires $O(Md^2)$ group operations. In general, $d$ is upper-bounded by $\log |\grp G|$ and we will discuss the choice of $M$ on a case-by-case basis.

\end{remark}

\subsubsection{Learning the kernel $\grp C$}
\label{sssec:learning-kernel}

As our initial input, we are given a StateHSP instance $(R, \ket{\Psi}, \varepsilon)$ with corresponding hidden subgroup $\grp H$. The task of learning the kernel $\grp C$ is the most straightforward of the three KPL decomposition components. In particular, observe that $\grp C \leq \grp Z$ for $\grp Z$ central, and thus abelian.
Hence, the problem of learning the unknown kernel $\grp C$, given known finite abelian group $\grp Z$, constitutes an \textit{abelian} StateHSP instance $(R|_{\grp Z}, \ket{\Psi}, \varepsilon)$. Previous work has shown that the StateHSP over finite, abelian groups can be solved efficiently (\Cref{thm:abelian-statehsp-alg}) by Fourier sampling characters of the group. This is accomplished by measuring the character POVM $\{\Pi_\eta\}_{\eta \in \widehat{\grp Z}}$ for $\grp Z$ (Eq.\eqref{eq:character-povm}) where
\begin{equation}
    \label{eq:central-subgroup-character-povm}
    \Pi_\eta := \frac{1}{|\grp Z|}\sum_{z \in \grp Z}\overline{\eta(z)}R|_{\grp Z}(z), \quad \eta \in \widehat{\grp Z}.
\end{equation}
The projector $\Pi_\eta$ projects onto subspaces $\cal H_\eta$ such that
\begin{equation}
    \label{eq:central-subgroup-isotypic-decomp}
    \cal H = \bigoplus_{\eta \in \widehat{\grp Z}} \cal H_\eta, \quad R(z)|_{\cal H_\eta} = \eta(z)I, \ z \in \grp Z.
\end{equation}
This decomposition holds for any representation of the abelian group $\grp Z$. Indeed, centrality of $\grp Z$ is why each $\Pi_\eta$ commute with all of $R(\grp G)$, so that each $\cal H_\eta$ is invariant under $R(\grp G)$.
We refer to Fourier sampling with respect to this POVM as \emph{center sampling} and will often refer to the sampled characters as \emph{central characters}. In particular, it suffices to show that we can efficiently recover generators of $\grp C$ (\Cref{lemma:probability-mass-generated-subgroup}), which holds true as (1) characters of $\grp Z$ obtained via Fourier sampling are contained in $\grp C^\perp$ (\Cref{lemma:fourier-mass-subgroups}) and (2) the sampled generators are anti-concentrated on any proper subgroups of $\grp C^\perp$ (\Cref{lemma:fourier-sampling-anticoncentration}). These facts follow from the StateHSP invariance and gap promises. Thus, we obtain the following result:

\begin{lem}[Learning kernel $\grp C$]
    \label{lemma:learning-kernel}
    Let $(R, \ket{\Psi},\varepsilon)$ be a StateHSP instance for $\grp G$ a finite group with nilpotency class 2, $\varepsilon > 0$, and $\grp H$ the hidden subgroup corresponding to this instance. Further, let $\grp Z \leq \grpcent{\grp G}$ be a central subgroup of constant exponent and define $\grp C := \grp Z \cap \grp H$. Then, $(R|_{\grp Z}, \ket{\Psi},\varepsilon)$ is a new StateHSP instance with corresponding hidden subgroup $\grp C$. For $\varepsilon,\delta \in (0,1)$, abelian Fourier sampling identifies $\grp C$ with success probability at least $1 - \delta$ using
    \begin{equation}
        O\left(\frac{\log |\grp Z| + \log(1/\delta)}{\varepsilon}\right)
    \end{equation}
    copies and time polynomial in $\log |\grp Z|$, $1/\varepsilon$, and $\log (1/\delta)$.
\end{lem}

\begin{proof}
    Notice that the gap transfers from the original StateHSP instance to this new one due to the fact that $\grp Z \backslash \grp C \subseteq \grp G \backslash \grp H$. Hence, for all $z \not \in \grp C$, $|\bra{\Psi} R|_{\grp Z}(z) \ket{\Psi}| \leq 1 - \varepsilon$. We then invoke Theorem~\ref{thm:abelian-statehsp-alg} to obtain the desired result. Generators of $\grp C$ are obtained via the Howell Normal Form as described in \Cref{remark:howell-normal-form}.
\end{proof}

\subsubsection{Learning the projection $\grp L$}
\label{sssec:learning-projection}

We now detail the process of learning the projection $\grp L := \pi(\grp H)$.
Since $[\grp G, \grp G] \leq \grp Z$, $\grp A$ is abelian.
It turns out, not only does center sampling allow us to learn the kernel $\grp C$, it also outputs data that is crucial for learning $\grp L$ (\Cref{fig:kpl}). 
In particular, we obtain character labels $\eta \in \grp C^\perp$, corresponding post-measurement states $\ket{\Psi_\eta} := \Pi_\eta \ket{\Psi}/\sqrt{q_\Psi(\eta)}$ for $q_\Psi(\eta) = \bra{\Psi} \Pi_\eta \ket{\Psi}$, and representations $D_\eta : \grp A \rightarrow \grp U(\cal H_\eta)$ of $\grp A$, for $\cal H_\eta$ the $\eta$-isotypic subspace corresponding to character $\eta$. The maps $D_\eta$, induced by the projection $\Pi_\eta$ and section $s : \grp A \to \grp G$ of $\pi$ are given by

\begin{equation}
    \label{eq:resolved-quotient-action}
    D_\eta(a) := R(s(a))|_{\cal H_{\eta}}.
\end{equation}
We refer to $D_\eta$ as the \textit{resolved quotient action}; importantly, each $D_\eta$ is a \textit{projective} representation.

\begin{lem}[$D_\eta$ is projective]
    \label{lemma:resolved-quotient-action}
    The resolved quotient action $D_\eta$ is a projective representation with corresponding 2-cocycle $\eta \circ c_s$, for $c_s$ the 2-cocycle of section $s$ (Eq.\eqref{eq:cocycle-from-section}).
\end{lem}

\begin{proof}
    Let $a,b \in \grp A$. Then
    \begin{gather}
        D_\eta(a)D_\eta(b) = R(s(a))|_{\cal H_\eta}R(s(b))|_{\cal H_\eta} \\
        \label{eq:proj-rep-two-cocycle}
        = \eta(c_s(a,b))R(s(ab))|_{\cal H_\eta} = \eta(c_s(a,b))D_\eta(ab).
    \end{gather}
\end{proof}

We observe it is insufficient to perform measurements on individual states $\ket{\Psi_\eta}$ in order to obtain samples of $\grp L^\perp$ as we did for the kernel $\grp C$. The most glaring issue is that even if $\grp A$ is abelian, $D_\eta$ will not respect commutativity of $\grp A$ in general. This fact alone prevents us from performing abelian Fourier sampling to learn generators of $\grp L$. Indeed, the corresponding projectors $\{\Pi_\chi\}_{\chi \in \widehat{\grp A}}$ need not form a POVM. Hence, this will be the first issue we address in the following subsection.

Other representation-agnostic issues also persist. For $x \in \grp L$, consider $h_x \in \grp H$ such that $\pi(h_x) = x$. Then, from \Cref{lemma:quotient-map-fibers}, we know that $h_x = z_xs(x) \implies s(x) = h_xz_x^{-1}$ for some $z_x \in \grp Z$ and therefore
\begin{equation}
    D_\eta(x)\ket{\Psi_\eta} = \eta(z_x^{-1})\ket{\Psi_\eta}.
\end{equation}
This may seem serviceable at first, given that $|\bra{\Psi_\eta} D_{\eta}(x) \ket{\Psi_\eta}| = 1$ for all $x \in \grp L$.
However, it may be the case that for elements $y \not \in \grp L$, $\ket{\Psi_\eta}$ is \textit{also} stabilized up to a phase, in which case $D_\eta$ has no modulus gap against such non-stabilizers. Hence, we cannot guarantee that an individual post-measurement state is exactly fixed by $\grp L$ under the resolved quotient action. Therefore, the problem of learning the projection $\grp L$ presently does not even satisfy the conditions of the weaker Projective-StateHSP (\Cref{def:proj-StateHSP}). \\

\paragraph{Obtaining ordinary representations from neutral collections}
We now discuss a resolution to the most pressing issue preventing us from learning $\grp L$: upgrading the projective representation $D_\eta$ of $\grp A$ to an ordinary representation of $\grp A$. Intuitively, we can obtain such a representation if we tensor together post-measurement states $\ket{\Psi_\eta}$ and representations $D_\eta$ in order to eliminate the contribution from the cocycle $\eta \circ c_s$ in Eq.~\eqref{eq:proj-rep-two-cocycle}. We now define the structure by which we can eliminate this unwanted contribution.

\begin{definition}[Neutral collection]
    \label{def:neutral-collection}
    A collection $\bm{\eta} := \{\left(\eta_j, \ket{\Psi_{\eta_j}}, D_{\eta_j} \right)\}_{j=1}^{m}$ of characters $\eta_j \in \grp C^\perp$, corresponding post-measurement states $\ket{\Psi_{\eta_j}}$, and projective representations $D_{\eta_j}$ is \textit{neutral} if
    \begin{equation}
        \sum_{j=1}^m \eta_j = 0.
    \end{equation}
    Equivalently, $\sum_{j=1}^m \eta_j(z) = 0$ for all $z\in \grp Z$.
\end{definition}

This definition straightforwardly supplies the following result:

\begin{lem}[Neutral collections admit an ordinary representation]
    \label{lemma:forming-neutral-collections}
    Let $\bm{\eta} = \{\left(\eta_j, \ket{\Psi_{\eta_j}}, D_{\eta_j} \right)\}_{j=1}^m$ be a neutral collection. Define
    \begin{equation}
        \label{eq:neutral-collection-state-rep}
        \ket{\Psi_{\bm{\eta}}} := \bigotimes_{j=1}^m \ket{\Psi_{\eta_j}}, \quad D_{\bm{\eta}}(a) := \bigotimes_{j=1}^m D_{\eta_j}(a).
    \end{equation}
    Then $D_{\bm{\eta}}$ is an ordinary representation of $\grp A$. Further, $\ket{\Psi_{\bm{\eta}}}$ is \textit{$\grp L$-stabilized}, as for all $x \in \grp L$,
    \begin{equation}
    D_{\bm{\eta}}(x)\ket{\Psi_{\bm{\eta}}} = \ket{\Psi_{\bm{\eta}}}.
    \end{equation}
\end{lem}

\begin{proof}
    Let $a,b \in \grp A$, then
    \begin{equation}
        D_{\bm{\eta}}(a)D_{\bm{\eta}}(b) = \left[\prod_{j=1}^m \eta_j(c_s(a,b))\right] D_{\bm{\eta}}(ab) = D_{\bm{\eta}}(ab),
    \end{equation}
    where the penultimate equality is due to $D_{\bm{\eta}}$ being a tensor product of the $D_{\eta_j}$'s for $j=1 \dots m$ and an application of \Cref{lemma:resolved-quotient-action}. The final equality follows from neutrality of the collection. The fact that $\ket{\Psi_{\bm{\eta}}}$ is a +1-eigenstate of $D_{\bm{\eta}}$ follows similarly, applying neutrality to the collection of eigenvalues $\{\eta_j(z_x^{-1})\}_{j=1}^m$ of each post-measurement state $\ket{\Psi_{\eta_j}}$ with respect to operator $D_{\eta_j}$.
\end{proof}

Hence, by identifying neutral collections of center sampling measurement outcomes $\bm{\eta} = \{\left(\eta_j, \ket{\Psi_{\eta_j}}\right)\}_{j=1}^{m}$ we can obtain the desired ordinary representation of $\grp A$. Similar notions of neutrality have arisen in previous HSP~\cite{Ivanyos_Algorithmica_2012_nil_2_HSP, Imran_QuantumInfProcess_2024_zero_sum} and StateHSP~\cite{Lee_arXiv_2026_T_conjugated_stabilizers} works. Indeed, we will appeal to the algorithm of Ref.~\cite{Kothari_2026_Speedup_F3n} for efficiently identifying such neutral collections (\Cref{par:efficient-gapped-neutral-collections}), which improves on the algorithms of Refs.~\cite{Imran_QuantumInfProcess_2024_zero_sum,Kothari_STOC_2026_SIS_no_speedup}. The aforementioned algorithms find subsets of a set of vectors living in vector spaces over finite fields whose sum is the zero vector. As such, for our purposes we will refer to this class of algorithms as \df{zero-sum finders}.

We make a brief remark about how ordinary representations $D_{\bm{\eta}}$ are actually applied as gates in the context of examples discussed in \Cref{sssec:learning-xs-stabilizers} and in \Cref{sssec:generalized-phase-states}.
\begin{remark}[Practical Application of $D_{\bm \eta}$]\label{rmk:all-just-tensor-powers}
    Computing the product $D_{\bm\eta}(x) \ket{\Psi_{\bm\eta}}$ is simpler than it may appear.
    In particular, we note the equality
    \begin{equation}
        \begin{aligned}
            D_{\bm\eta}(x) \ket{\Psi_{\bm\eta}} = R(s(x))^{\otimes m} \ket{\Psi_{\bm\eta}}.
        \end{aligned}
    \end{equation}
    Moreover, this equality is independent of the choice of section since the value of two sections $s(x),s'(x)$ only differ by $s(x)z_x = s'(x)$ for $z_x \in \grp Z$.
    By neutrality, $R(z_x^{-1})^{\otimes m}$ acts trivially on $\ket{\Psi_{\bm \eta}}$.
    Hence, we conclude
    \begin{equation}
        \begin{aligned}
            D_{\bm\eta}(x) \ket{\Psi_{\bm\eta}} = R(s(x))^{\otimes m} \ket{\Psi_{\bm\eta}} = R(s'(x))^{\otimes m}\ket{\Psi_{\bm \eta}}
        \end{aligned}
    \end{equation}
\end{remark}
\paragraph{Arbitrary neutral collections are insufficient}
Suppose we obtain a neutral collection $\bm{\eta}$ in the most naive way possible: sample central characters until there exists a subset of these characters that form a neutral collection $\bm{\eta}$ (employing the use of zero-sum finders~\cite{Imran_QuantumInfProcess_2024_zero_sum,Kothari_STOC_2026_SIS_no_speedup,Kothari_2026_Speedup_F3n}). At this stage, it may be tempting to declare that we have obtained an abelian StateHSP instance with ordinary representation $D_{\bm{\eta}}$ and state $\ket{\Psi_{\bm{\eta}}}$, corresponding to hidden subgroup $\grp L \leq \grp A$. However, such an instance can have \textit{no gap} with respect to $\grp L$, even though by \Cref{lemma:forming-neutral-collections} $\ket{\Psi_{\bm{\eta}}}$ is $\grp L$-stabilized.

Consider the following example:
\begin{example}[One copy of $\cal D_4$ on two qubits]
    \label{ex:neutral-collection-zero-gap}
    Let $R : \cal D_4 \rightarrow \grp U(\bb C^2 \otimes \bb C^2)$ be a unitary representation of $\cal D_4$ where, for $a,b$ the generators of $\cal D_4$ respecting $a^2 = b^4 = 1$ and $aba = b^{-1}$, it is given by
    \begin{equation}
        R(a) = X \otimes X, \quad R(b) = e^{i\pi Z/4} \otimes e^{i\pi Z/4}.
    \end{equation}
    Further, let $\grp Z = \{ 1, b^2 \}$. Then, $\grp A := \grp G/ \grp Z \cong \bb Z_2 \times \bb Z_2$. We denote by $\pi : \grp G \to \grp A$ the projection map. Consider the state formed by a linear combination of the Bell states $\ket{\Phi^\pm} := (\ket{00} \pm \ket{11})/\sqrt{2}$ and $\ket{\Psi^\pm} := (\ket{01} \pm \ket{10})/\sqrt{2}$:
    \begin{multline}
        \ket{\Psi} = \alpha\ket{\Phi^+} + \beta\ket{\Psi^+} \\ = \alpha\left(\frac{\ket{00} + \ket{11}}{\sqrt{2}}\right) + \beta \left(\frac{\ket{01} + \ket{10}}{\sqrt{2}}\right),
    \end{multline}
    
    with $|\alpha|^2 + |\beta|^2 = 1$ and $\alpha, \beta \neq 0$.
    One can show that the hidden subgroup $\grp H$ corresponding to $\ket{\Psi}$ is $\{1,a\}$ and therefore $\grp L := \{1, \bar{a}\}$, for $\bar{a} := \pi(a)$. In particular, note that
    \begin{equation}
        R(a)\ket{\Psi} = \ket{\Psi},
    \end{equation}
    while
    \begin{equation}
        \begin{aligned}
            R(b)\ket{\Phi^+} = i\ket{\Phi^-}, \quad R(b^2)\ket{\Phi^+} = -\ket{\Phi^+}, \\
            R(b^3)\ket{\Phi^+} = -i\ket{\Phi^-},
        \end{aligned}
    \end{equation}
    \begin{equation}
        R(b)\ket{\Psi^+} = \ket{\Psi^+}.
    \end{equation}
    It is straightforward to verify no element of the form $a^ub^v$ for $v \ne 0$ stabilizes $\ket{\Psi}$. For instance, $\bra{\Psi} R(b^2) \ket{\Psi} = |\beta|^2 - |\alpha|^2$, so the gap at $b^2$ is $2\min(|\alpha|^2, |\beta|^2)$. Given $\grp Z$ has two elements, so will $\widehat{\grp Z} = \{\eta_+, \eta_-\}$, where $\eta_+$ is trivial and $\eta_-(b^2) = -1$. Indeed, by Eq.\eqref{eq:central-subgroup-character-povm}, the projectors onto the isotypic subspaces of $\grp Z$ are
    \begin{equation}
        \Pi_{\eta_+} := \frac{1 + R(b^2)}{2}, \quad \Pi_{\eta_-} := \frac{1 - R(b^2)}{2}.
    \end{equation}
    Suppose we measure $\eta_+$, which corresponds to projecting $\ket{\Psi}$ onto the state $\ket{\Psi_{\eta_+}} := \Pi_{\eta_+}\ket{\Psi}/\|\Pi_{\eta_+}\ket{\Psi}\| = \ket{\Psi^+}$. Correspondingly, since $\eta_+$ is the trivial character, we obtain the ordinary representation $D_{\eta_+}$ as per Eq.~\eqref{eq:resolved-quotient-action} where we define the section $s : \grp A \to \grp G$ such that $s(\bar{a}^u\bar{b}^v) = a^ub^v$ for $u,v \in \bb Z_2$. Then, we note that although $D_{\eta_+}$ is an ordinary representation as $\{\eta_+, \ket{\Psi_{\eta_+}}\}$ is a neutral collection in and of itself, $\ket{\Psi_{\eta_+}}$ is stabilized by \textit{all} elements of $\grp A$ and therefore \textit{does not} have a gap with respect to $\grp L$. We discuss the case of $\cal D_4$ in full generality in \Cref{sssec:d4n}.
\end{example}

Thus, in general, the full stabilizer $\grp K_{\bm{\eta}} \supseteq \grp L$ of $\ket{\Psi_{\bm{\eta}}}$ may be strictly larger than $\grp L$. Furthermore, since the process of sampling central characters is random, each neutral collection obtained may be different from the one preceding it and therefore may be stabilized by a different group (containing $\grp L$) each time. We now show that this issue can be addressed with the help of randomization. \\

\paragraph{\emph{Ensemble} of neutral collections with a gap-on-average suffices to solve abelian EnsembleHSPs}
\label{par:ensembles-neutral-collections-average-gap-sufficient}

We have seen that any particular neutral collection $\bm{\eta}$ may not have a gap $\varepsilon > 0$ with respect to $\grp L$ under the action of an ordinary representation $D_{\bm{\eta}}$ (\Cref{ex:neutral-collection-zero-gap}). However, if we instead promise the existence of $\kappa > 0$ such that
\begin{equation}
    \label{eq:real-part-gap-promise}
    \rm{Re} \ \underset{\bm \lambda}{\bb E}  \bra{\Phi_{\bm\lambda}} D_{\bm\lambda}(y) \ket{\Phi_{\bm\lambda}} \leq 1 - \kappa, \quad \forall y \not \in \grp L,
\end{equation}
where $\bm \lambda$ labels a neutral collection, $D_{\bm{\lambda}}$ is an \df{ordinary} representation of $\grp A$ and $\ket{\Phi_{\bm \lambda}}$ is the $\grp L$-stabilized state (\Cref{lemma:forming-neutral-collections}) corresponding to $\bm \lambda$, then elements $y \not \in \grp L$ can be eliminated efficiently. We note that as opposed to the modulus gap assumed in \Cref{def:StateHSP}, we consider this \df{real-part gap} (Eq.~\eqref{eq:real-part-gap-promise}) due to the aforementioned issue that non-stabilizers may still stabilize $\ket{\Phi_{\bm \lambda}}$ up to a modulus-1 phase.

Indeed, this perspective of averaging over an ensemble (or source) $\cal E$ of $\grp L$-stabilized neutral collections motivates the \emph{EnsembleHSP} (\Cref{def:ensembleHSP}). In particular, we notate such an EnsembleHSP instance by $(\cal E, \kappa)$, corresponding to $\grp L$. Since $[\grp G, \grp G] \leq \grp Z$, the group $\grp A$ is abelian, and we will prove this EnsembleHSP can be solved efficiently with small failure probability when we are given a real-part gap promise as in Eq.~\eqref{eq:real-part-gap-promise}. Prior to this, we first state two supporting lemmas concerning the support of the sampled characters of $\grp A$ and anticoncentration of the sampling distribution on any proper subgroups of $\grp L^\perp$. These are natural generalizations of \Cref{lemma:fourier-mass-subgroups} and \Cref{lemma:fourier-sampling-anticoncentration} to the EnsembleHSP setting. Importantly, these lemmas (in addition to \Cref{thm:abelian-ensembleHSP}) do not rely on neutrality. They hold for any ensemble of $\grp L$-stabilized states with ordinary representations of $\grp A$.

\begin{lem}[Learned subgroup always contains $\grp L$]
    \label{lemma:learned-projection-contains-L}
    Let $\grp A$ be a finite abelian group. Suppose we obtain i.i.d. samples $(\bm\lambda, \ket{\Phi_{\bm\lambda}})$ from a source $\cal E$ where each state $\ket{\Phi_{\bm\lambda}}$ is $\grp L$-stabilized (\Cref{lemma:forming-neutral-collections}) under an ordinary representation $D_{\bm\lambda}$ of $\grp A$. Then, every sampled character induced by the character POVM $\{\Pi_{\bm\lambda,\chi}\}_{\chi \in \widehat{\grp A}}$ where
    \begin{equation}
        \Pi_{\bm\lambda,\chi} := \frac{1}{|\grp A|} \sum_{x \in \grp A} \overline{\chi(x)}D_{\bm\lambda}(x),
    \end{equation}
    lies in the annihilator subgroup $\grp L^\perp$.
\end{lem}

\begin{proof}
    Let $x \in \grp L$. Then, for each sample $(\bm\lambda, \ket{\Phi_{\bm\lambda}})$ we have
    \begin{equation}
        \Pi_{\bm\lambda,\chi} \ket{\Phi_{\bm\lambda}} = \Pi_{\bm\lambda,\chi} D_{\bm\lambda}(x)\ket{\Phi_{\bm\lambda}} = \chi(x)\Pi_{\bm\lambda,\chi} \ket{\Phi_{\bm\lambda}},
    \end{equation}
    where the first equality follows from the fact that each $\ket{\Phi_{\bm\lambda}}$ is $\grp L$-stabilized and the second equality follows from re-indexing the sum in the character POVM formula and factoring out the character contribution $\chi(x)$. Thus, so long as the probability of measuring character $\chi$ is non-zero, it follows that $\chi(x) = 1$ for all $x \in \grp L$, across all samples. This implies that a sampled character $\chi$ is always contained in $\grp L^\perp$.
\end{proof}

\begin{lem}[Anticoncentration of ensemble Fourier sampling]
    \label{lemma:false-label-positive-probability}
    Let $\grp A$ be a finite abelian group. Suppose we obtain i.i.d. samples $(\bm\lambda, \ket{\Phi_{\bm\lambda}})$ from a source $\cal E$ where each state $\ket{\Phi_{\bm\lambda}}$ is $\grp L$-stabilized (\Cref{lemma:forming-neutral-collections}) under an ordinary representation $D_{\bm\lambda}$ of $\grp A$ and suppose $\cal E$ satisfies the real-part gap promise Eq.~\eqref{eq:real-part-gap-promise} with parameter $\kappa$.
    Then, for every $y \not \in \grp L$ and every sampled character induced by character POVM $\{\Pi_{\bm\lambda,\chi}\}_{\chi \in \widehat{\grp A}}$
    \begin{equation}
        \rm{Pr}[\chi(y) \ne 1] \geq \frac{\kappa}{2}.
    \end{equation}
\end{lem}

\begin{proof}
    We begin by noting that
    \begin{equation}
        \label{eq:rep-sum-over-projectors}
        D_{\bm\lambda}(y) = \sum_{\chi \in \widehat{\grp A}} \chi(y)\Pi_{\bm\lambda,\chi}.
    \end{equation}
    Then, fixing a particular sample $(\bm\lambda, \ket{\Phi_{\bm\lambda}})$ and some $y \in \grp A$, we have
    \begin{gather}
        \underset{\chi \in \widehat{\grp A}}{\bb E}[\chi(y) \mid \bm\lambda] = \sum_{\chi \in \widehat{\grp A}} p(\chi)\chi(y) \\ = \sum_{\chi \in \widehat{\grp A}} \bra{\Phi_{\bm\lambda}} \Pi_{\bm\lambda,\chi} \ket{\Phi_{\bm\lambda}} \chi(y) = \bra{\Phi_{\bm\lambda}} D_{\bm\lambda}(y) \ket{\Phi_{\bm\lambda}},
    \end{gather}
    where the last equality follows by applying Eq.~\eqref{eq:rep-sum-over-projectors}. Then, it follows that
    \begin{equation}
        \underset{\chi \in \widehat{\grp A}}{\bb E}[\chi(y)] = \underset{\bm\lambda}{\bb E} \bra{\Phi_{\bm\lambda}} D_{\bm\lambda}(y) \ket{\Phi_{\bm\lambda}}.
    \end{equation}

    Utilizing the fact that $|\chi(y)| = 1$ for any $y \in \grp A$, the following inequality holds:
    \begin{equation}
        1 - \rm{Re} \chi(y) \leq 2 \cdot \bf{1}[\chi(y) \ne 1],
    \end{equation}
    as when $\chi(y) = 1$, both sides of the inequality vanish; for $\chi(y) \ne 1$, we have $1 - \rm{Re} \chi(y) \leq 2$, which holds as $\rm{Re} \chi(y) \geq -1$. Then, taking an expectation over $\chi \in \widehat{\grp A}$, yields
    \begin{gather}
                1 - \rm{Re}\underset{\chi \in \widehat{\grp A}}{\bb E}[\chi(y)] \\ = 1 - \rm{Re}\underset{\bm\lambda}{\bb E} \bra{\Phi_{\bm\lambda}} D_{\bm\lambda}(y) \ket{\Phi_{\bm\lambda}} \leq 2 \cdot \rm{Pr}[\chi(y) \ne 1].
    \end{gather}
    By the EnsembleHSP gap promise (\Cref{def:ensembleHSP}), it follows that
    \begin{equation}
        2 \cdot \rm{Pr}[\chi(y) \ne 1] \geq \kappa,
    \end{equation}
    giving us the desired result.
\end{proof}

We now state and prove a result for solving abelian EnsembleHSPs. This result enables us to efficiently learn $\grp L$, under the assumption we have already procured an ensemble of real-part gapped, neutral collections.

\begin{thm}[Efficient algorithm for abelian EnsembleHSP]
\label{thm:abelian-ensembleHSP}
    Let $\grp A$ be a finite abelian group. Let $\cal E$ denote an ensemble satisfying the promises of \Cref{def:ensembleHSP} for an unknown subgroup $\grp L \leq \grp A$ and real-part gap $\kappa > 0$. Each element of the ensemble is labeled by $\bm\lambda$ and consists of an ordinary representation $D_{\bm\lambda} : \grp A \to \grp U(\cal H_{\bm\lambda})$ and an $\grp L$-stabilized state $\ket{\Phi_{\bm\lambda}} \in \cal H_{\bm\lambda}$. Assuming efficient implementation of the character POVM of $\grp A$ and efficient classical arithmetic in $\grp A$ and $\widehat{\grp A}$, Fourier sampling characters $\chi_1, \dots, \chi_M$ identifies $\grp L$ with probability at least $1 - \delta$ for
    \begin{equation}
         M \geq \frac{2}{\kappa} \ln\left( \frac{|\grp A|}{\delta}\right),
    \end{equation}
    requiring classical time polynomial in $\log|\grp A|$, $1/\kappa$, and $\ln(1/\delta)$.
\end{thm}
\begin{proof}
    A failure event is characterized by the scenario where an element $y \not \in \grp L$ is in the kernel of all sampled characters, as this leads to the incorrect conclusion that $y$ is a stabilizing element of the ensemble $\cal E$ under action of each sampled ordinary representation $D_{\bm\lambda}$ of $\grp A$. We would like to ensure that the probability $\rm{Pr}\left[y \in \bigcap_{i=1}^M \ker \chi_i\right]$ of this failure event is bounded from above by $\delta$. By \Cref{lemma:learned-projection-contains-L}, every sampled $\chi$ lies in $\grp L^\perp$, so $\chi(y)$ depends only on the coset $y\grp L$, and it suffices to consider one representative $y$ of each non-trivial coset. Using \Cref{lemma:false-label-positive-probability}, we can bound the probability that an element $y \not \in \grp L$ survives sampling $M$ characters $\chi_1, \dots, \chi_M$ by
    \begin{equation}
        \rm{Pr}\left[y \in \bigcap_{i=1}^M \ker \chi_i\right] \leq \left(1 - \frac{\kappa}{2}\right)^M \leq e^{-\kappa M/2}.
    \end{equation}
    Taking a union bound over the $[\grp A : \grp L] - 1 < |\grp A|$ non-trivial cosets of $\grp L$ and computing the bound on $M$ gives the desired sample complexity bound. Upon obtaining sufficiently-many characters of $\grp A$, generators of $\grp L$ are obtained via the Howell Normal Form as described in \Cref{remark:howell-normal-form}, in time polynomial in $M$ and $\log|\grp A|$.
\end{proof}

Therefore, under the real-part gap promise of \Cref{def:ensembleHSP}, one can learn a hidden subgroup $\grp L \leq \grp A$ fixing an ensemble of states $\{\ket{\Phi_{\bm\lambda}}\}_{\bm\lambda}$ with a number of Fourier samples over $\grp A$ and classical time, polynomial in $1/\kappa$, $\log|\grp A|$, and $\ln(1/\delta)$.

\paragraph{Forming collections that preserve a gap-on-average}
We have shown that a gap-on-average over an ensemble of neutral collections suffices to learn the hidden subgroup $\grp L \leq \grp A$ for $\grp A$ abelian (\Cref{thm:abelian-ensembleHSP}). What remains is to show that such collections can be constructed efficiently.

From \Cref{ex:neutral-collection-zero-gap}, we know that a naive strategy for constructing neutral collections does not, in general, preserve the gap. The driving observation of this subsection will be that center sampling does not lose us the original StateHSP gap promise outright; rather, it becomes distributed across sectors $\cal H_\eta$ for $\eta \in \grp C^\perp$, and it can be recovered by averaging over characters corresponding to these sectors. We begin by making this observation precise (\Cref{lemma:gap-bridging-identity}) and then identify which strategies preserve a gap-on-average (\Cref{cor:multi-copy-gap-bridging-identity-ub}). Throughout this subsection we work with the
modulus gap $\varepsilon$ of \Cref{def:StateHSP}; the real-part gap reenters in
\Cref{par:efficient-gapped-neutral-collections}.

For $y \in \grp A$ and $w \in \grp Z$, define the following quantities:
\begin{equation}
    \label{eq:gap-mediated-by-quotient-elements}
    F_y(w) := \bra{\Psi} R(ws(y)) \ket{\Psi},
\end{equation}
\begin{equation}
    \label{eq:post-center-sampling-gap}
    f_\eta(y) := \bra{\Psi_\eta} D_\eta(y) \ket{\Psi_\eta}.
\end{equation}
Here, $F_y(w)$ is the overlap amplitude for element $ws(y) \in \pi^{-1}(y) = \grp Zs(y)$ acting on the original state $\ket{\Psi}$, and $f_\eta(y)$ is the analogous quantity for $y$ acting on a post-measurement state $\ket{\Psi_\eta}$. We observe that if $y \not \in \grp L$, then no point of $\pi^{-1}(y)$ lies in $\grp H$ and $|F_y(w)| \leq 1 - \varepsilon$ for every $w \in \grp Z$. By contrast, for a given sector $\cal H_\eta$, since $D_\eta(y)=R(s(y))|_{\cal H_\eta}$ (\Cref{lemma:resolved-quotient-action})
and $R(w)$ acts on $\cal H_\eta$ as the scalar $\eta(w)$
(Eq.~\eqref{eq:central-subgroup-isotypic-decomp}),
\begin{equation}
    \label{eq:post-meas-fiber-overlap}
    \bra{\Psi_\eta} R(ws(y)) \ket{\Psi_\eta} = \eta(w)\,f_\eta(y).
\end{equation}
So, within a single sector all points of the fiber $\pi^{-1}(y)$ differ only by the phase $\eta(w)$. The post-measurement state $\ket{\Psi_\eta}$ therefore cannot distinguish between these points and need not inherit the gap from $\ket{\Psi}$. Indeed, it is possible for $|f_\eta(y)| = 1$ when $ws(y)$ is manifestly not a symmetry of $\ket{\Psi}$ for any $w \in \grp Z$. Note also that $F_y$ is well-defined on $\grp Z/\grp C$ as for $c \in \grp C$, $R(c)\ket{\Psi} = \ket{\Psi}$ and $c$ is central, so $F_y(wc) = F_y(w)$.

To remedy this issue, we now show that averaging over sectors recovers the overlap amplitude of $\ket{\Psi}$ at every point in the fiber $\pi^{-1}(y)$.

\begin{lem}[Lifting $\varepsilon$-promise gap to center samples]
    \label{lemma:gap-bridging-identity}
    Let $f_\eta$ and $F_y$ be defined as above in Eqs.~\eqref{eq:gap-mediated-by-quotient-elements} and~\eqref{eq:post-center-sampling-gap}. Then, for all $y \in \grp A$ and $w \in \grp Z$
    \begin{equation}
        \underset{\eta \sim q_\Psi}{\bb E}\left[f_\eta(y)\eta(w)\right] = F_y(w).
    \end{equation}
\end{lem}
\begin{proof}
    Recall that $q_\Psi(\eta) = \bra{\Psi} \Pi_\eta \ket{\Psi}$ is the Fourier-sampling distribution, so that $\ket{\Psi_\eta} = \Pi_\eta \ket{\Psi}/\sqrt{q_\Psi(\eta)}$. Then
    \begin{align}
        \underset{\eta \sim q_\Psi}{\bb E}\left[f_\eta(y)\eta(w)\right]
        &= \sum_{\eta} q_\Psi(\eta) \bra{\Psi_\eta} D_\eta(y) \ket{\Psi_\eta} \eta(w) \\
        &= \sum_{\eta} q_\Psi(\eta) \frac{\bra{\Psi} \Pi_\eta R(s(y)) \Pi_\eta \ket{\Psi}}{q_\Psi(\eta)} \eta(w) \\
        &= \bra{\Psi}R(s(y)) \left(\sum_{\eta} \eta(w)\Pi_\eta\right) \ket{\Psi} \\
        &= \bra{\Psi}R(s(y))R(w)\ket{\Psi} = F_y(w).
    \end{align}
    The first equality is the definition of $f_\eta$, with the sum over $\eta$ such that $q_\Psi(\eta) > 0$. The second uses $\ket{\Psi_\eta} = \Pi_\eta \ket{\Psi}/\sqrt{q_\Psi(\eta)}$. The third follows from the fact that $\Pi_\eta$ is Hermitian and idempotent, and that $\Pi_\eta$ commutes with $R(s(y))$ by centrality of $\grp Z$. Note that terms with $q_\Psi(\eta) = 0$ contribute nothing since then $\Pi_\eta\ket{\Psi} = 0$.
    The final equality uses the fact that $\sum_\eta \eta(w)\Pi_\eta = R(w)$, which is Fourier inversion on $\grp Z$, and that $w$ is central.
\end{proof}

For every choice of $w\in\grp Z$, the map $s':=ws$ is a different section of $\pi$, and by
Eq.~\eqref{eq:post-meas-fiber-overlap}, $\eta(w)f_\eta(y)=\bra{\Psi_\eta}R(s'(y))\ket{\Psi_\eta}$ is
the post-measurement amplitude computed with $s'$. Thus, \Cref{lemma:gap-bridging-identity} states
that, for every choice of section, averaging the post-measurement amplitudes over sectors reproduces
the amplitude of $\ket\Psi$ at the corresponding point $ws(y)$ of the fiber. In particular, as seen earlier, for
$y\notin\grp L$, $|\bb E_\eta[\eta(w)f_\eta(y)]|=|F_y(w)|\le1-\varepsilon$ for every $w$. Therefore, even just measuring and forgetting the central label preserves the gap, irrespective of what section is used and even if no individual sector is gapped.

When forming neutral collections, however, we must select which samples to keep based on the character labels we observe. Any such selection has the effect of reweighting each sampled label's contribution by a quantity conditioned on the label itself. We denote this quantity by $\Gamma(\eta)$. For instance, $\Gamma(\eta)$ can be the probability with which a character label $\eta$ is kept, or---as we will see in \Cref{par:efficient-gapped-neutral-collections}---it can encode the expected amplitudes $f_{\eta}(y)$ of every other sample retained in the collection, not including the one being conditioned on. Hence, an outcome $\eta$ is counted towards the average with weight $q_\Psi(\eta)\Gamma(\eta)$ rather than just $q_\Psi(\eta)$, for some function
\begin{equation}
    \Gamma : \grp C^\perp \to \bb C, \quad |\Gamma| \leq 1.
\end{equation}
We will hereafter refer to $\Gamma$ as a \df{selection rule}.
It is then natural to ask how the weighted average $\underset{\eta}{\bb E}[f_\eta(y)\Gamma(\eta)]$ relates to the gap on the original state $\ket{\Psi}$.

We stress that $\bb E_\eta[f_\eta(y)\Gamma(\eta)]$ is an \emph{unnormalized} average. If a procedure keeps $\eta$ with probability $\Gamma(\eta)$ and discards the sample otherwise, the ensemble it produces consists only of kept samples, so its average amplitude is the conditional expectation $\bb E[f_\eta(y)\Gamma(\eta)]/\bb E[\Gamma(\eta)]$. A bound on the numerator then gives a gap only if $\bb E[\Gamma(\eta)]$ is bounded below. \textsf{RBSA} (\Cref{alg:rbsa}) on the other hand never discards a run. Hence, the zero-sum finder always returns a neutral collection. Its output ensemble is therefore exactly the unconditioned distribution, and the selection rules arising in its analysis (\Cref{thm:RBSA-preserves-gap}) only reweight terms inside an unconditioned expectation. Bounding unnormalized averages is thus exactly what is needed.

Recall that $\grp C^\perp\leq\widehat{\grp Z}$ consists of the characters of $\grp Z$ that are trivial on $\grp C$, i.e.\ $\grp C^\perp\cong\widehat{\grp Z/\grp C}$; in particular, $\eta(w)$ depends only on the coset $w\grp C$. By
\Cref{eq:dual-of-annihilator}, the characters of $\grp C^\perp$ are therefore precisely the evaluation maps $\eta\mapsto\eta(w)$, $w\in\grp Z/\grp C$. These are exactly the weights appearing in \Cref{lemma:gap-bridging-identity}. Thus, weighting by $\eta(w)$ replaces the section $s$ by $ws$, and each such weight preserves the gap. Since any function on $\grp C^\perp$ is a linear combination of its characters, every selection rule $\Gamma$ is a linear combination of choices of section, to which \Cref{lemma:gap-bridging-identity} applies term by term. If the coefficients formed a convex combination, the gap would follow immediately. In general, however, they are complex and their moduli need not sum to one, so contributions from different sections can add constructively; a gap survives only if the total size of the coefficients is bounded. The following lemma provides this bound. We state it for an arbitrary function on $\grp C^\perp$, since we apply it first to a single label $\eta$ to see that a single sample cannot guarantee a gap. Then, we apply it to a \emph{sum} of character labels $\sigma=\sum_j\eta_j$, which is again an element of $\grp C^\perp$.

\begin{lem}[Fourier decomposition and Fourier weight of selection rule]
    \label{lemma:selection-fourier-decomp}
    Let $\Gamma : \grp C^\perp \to \bb C$ with $|\Gamma| \leq 1$ encode the selection rule on a character $\sigma$. Then, we can decompose $\Gamma$ as
    \begin{equation}
        \Gamma(\sigma) = \sum_{w \in \grp Z/ \grp C} \widehat{\Gamma}(w)\sigma(w),
    \end{equation}
    where
    \begin{equation}
        \sum_w |\widehat{\Gamma}(w)| \leq \sqrt{[\grp Z : \grp C]}
    \end{equation}
\end{lem}

\begin{proof}
    We observe that since $\grp C^\perp$ is a finite abelian group, we can decompose any function $\Gamma : \grp C^\perp \to \bb C$ into orthogonal characters $\chi_w : \grp C^\perp \to \bb C$ indexed by $w \in \grp Z / \grp C$, where $\chi_w(\sigma) = \sigma(w)$. Therefore, we have
    \begin{equation}
        \Gamma(\sigma) = \sum_{w \in \grp Z/\grp C} \widehat{\Gamma}(w)\sigma(w).
    \end{equation}
    We now use the fact that the inner-product $\langle \Gamma, \Gamma \rangle$ is given by
    \begin{equation}
        \frac{1}{[\grp Z : \grp C]} \sum_{\sigma \in \grp C^\perp} |\Gamma(\sigma)|^2 = \sum_{w \in \grp Z / \grp C} |\widehat{\Gamma}(w)|^2,
    \end{equation}
    where the equality above is due to Parseval's theorem. Using the fact that $|\Gamma| \leq 1$, we obtain the inequality
    \begin{equation}
        \label{eq:squared-modulus-sum-inequality}
        \sum_{w \in \grp Z / \grp C} |\widehat{\Gamma}(w)|^2 \leq \frac{1}{[\grp Z : \grp C]} \cdot [\grp Z : \grp C] = 1.
    \end{equation}
    We now consider the inner product $\langle \vec{v}, \vec{1}\rangle$, for $\vec v := \{|\widehat{\Gamma}(w)|\}_{w \in \grp Z/\grp C}$, the vector of absolute values of Fourier coefficients. By the Cauchy-Schwarz inequality, this can be upper-bounded by $||\vec v||\cdot ||\vec{1}||$, which results in the inequality
    \begin{equation}
        \begin{aligned}
            \sum_{w \in \grp Z/ \grp C} |\widehat{\Gamma}(w)| \leq \sqrt{\sum_{w \in \grp Z / \grp C} |\widehat{\Gamma}(w)|^2} \sqrt{[\grp Z : \grp C]} \\ \leq \sqrt{[\grp Z : \grp C]},
        \end{aligned}
    \end{equation}
    where the second inequality results from an application of Eq.~\eqref{eq:squared-modulus-sum-inequality}, thus giving us our desired result.
\end{proof}

We will make use of this lemma in its full generality shortly. We find the case where $\sigma = \eta$, for $\eta$ a single central character to be illustrative of a further issue that may arise:
\begin{equation}
 \label{eq:single-character-failure-mode}
    \left|\bb E_\eta[\Gamma(\eta)f_\eta(y)]\right|
    =\Big|\sum_{w\in\grp Z/\grp C}\widehat\Gamma(w)F_y(w)\Big|
    \le\sqrt{[\grp Z:\grp C]}\,(1-\varepsilon),
\end{equation}
for $y \not\in \grp L$. This bound typically exceeds one. Hence, when the selection criterion is determined by single-character labels, the above upper-bound cannot guarantee that any gap persists. This is not merely a weakness of the bound. If we are trying to enforce neutrality with a single-character weight $\Gamma(\eta)$, the only way to do so is to exclusively keep trivial characters. \Cref{ex:neutral-collection-zero-gap}, however, clearly illustrates that such a strategy loses us the desired gap promise. This can be explained by the observation that neutrality is a property that depends on a \df{set} of character samples, not individual ones. Hence, we must generalize our analysis to averages over \df{sets of character samples} and weights $\Gamma$ that are functions on \df{sums of these samples}.

To this end, suppose we fix an index set $J$ of candidate post-measurement states $\{\ket{\Psi_{\eta_j}}\}_{j \in J}$ in advance and restrict our access to only sums of their character labels $\sigma_J = \sum_{j \in J} \eta_j$. Then we can define $\Gamma : \grp C^\perp \to \bb C$ for $|\Gamma| \leq 1$ where $\Gamma(\sigma_J)$ is the multi-character selection rule corresponding to candidate set $J$. For instance, we can define $\Gamma(\sigma_J) = \bf{1}[\sigma_J = 0]$, the indicator function for the neutrality condition. As such, we would like to bound
\begin{equation}
    \underset{\{\eta_j\}_{j \in J}}{\bb E} \left[ \prod_{j \in J} f_{\eta_j}(y) \Gamma(\sigma_J)\right],
\end{equation}
where \Cref{lemma:gap-bridging-identity} handles the case where the average is over individual characters. Therefore, by writing $\Gamma$ as a sum of characters of $\grp Z$, we can invoke \Cref{lemma:gap-bridging-identity} to bound the gap over such a candidate set $J$. In conjunction with \Cref{lemma:selection-fourier-decomp}, we can now prove the form of the averaged gap when an arbitrary selection rule is specified by a function $\Gamma : \grp C^\perp \to \bb C$ with $|\Gamma| \leq 1$.

\begin{lem}
    \label{lemma:multi-copy-gap-bridging-identity}
    Let $J$ index $m$ copies of $\ket{\Psi}$. Center sample them and define $\sigma_J = \sum_{j \in J} \eta_j \in \grp C^\perp$. Let $\Gamma$ be any function of $\sigma_J$ with $|\Gamma| \leq 1$. Then, for every $y \in \grp A$, we have
    \begin{equation}
        \underset{\{\eta_j\}_{j \in J}}{\bb E} \left[ \prod_{j \in J} f_{\eta_j}(y) \Gamma(\sigma_J)\right] = \sum_{w \in \grp Z / \grp C} \widehat{\Gamma}(w)(F_y(w))^m.
    \end{equation}
\end{lem}

\begin{proof}
    With some algebraic manipulation and an application of \Cref{lemma:selection-fourier-decomp}, we can rewrite
    \begin{multline}
        \underset{\{\eta_j\}_{j \in J}}{\bb E} \left[ \prod_{j \in J} f_{\eta_j}(y) \Gamma(\sigma_J)\right] \\ = \sum_{w \in \grp Z / \grp C} \underset{\{\eta_j\}_{j \in J}}{\bb E} \left[ \left(\prod_{j \in J} f_{\eta_j}(y)\right) \widehat{\Gamma}(w) \sigma_J(w)\right],
    \end{multline}
    which by independence of the $m$ copies allows us to factorize the expectation to be over individual character labels
    \begin{equation}
        = \sum_{w \in \grp Z / \grp C} \widehat{\Gamma}(w) \prod_{j \in J} \underset{\eta}{\bb E} [f_{\eta_j}(y)\eta(w)],
    \end{equation}
    \begin{equation}
        = \sum_{w \in \grp Z / \grp C} \widehat{\Gamma}(w) (F_y(w))^m,
    \end{equation}
    where the last equality follows from an application of \Cref{lemma:gap-bridging-identity}.
\end{proof}

From this, we can obtain the following corollary of \Cref{lemma:multi-copy-gap-bridging-identity}.

\begin{cor}
    \label{cor:multi-copy-gap-bridging-identity-ub}
    For $y \not \in \grp L$, the modulus of the expression from \Cref{lemma:multi-copy-gap-bridging-identity} is upper-bounded as follows:
    \begin{equation}
        \left| \underset{\{\eta_j\}_{j \in J}}{\bb E} \left[ \prod_{j \in J} f_{\eta_j}(y) \Gamma(\sigma_J)\right]\right| \leq \sqrt{[\grp Z : \grp C]} (1 - \varepsilon)^m.
    \end{equation}
\end{cor}

\begin{proof}
     If $y \not \in \grp L$, then for any choice of $w \in \grp Z$, we know that $|F_y(w)| \leq 1 - \varepsilon$ by \Cref{def:StateHSP}. Further, we know from \Cref{lemma:selection-fourier-decomp} that $\sum_{w \in \grp Z / \grp C} |\widehat{\Gamma}(w)| \leq \sqrt{[\grp Z : \grp C]}$. Putting these facts together gives us an upper-bound on the modulus gap when $y \not \in \grp L$:
    \begin{multline}
        \left| \underset{\{\eta_j\}_{j \in J}}{\bb E} \left[ \prod_{j \in J} f_{\eta_j}(y) \Gamma(\sigma_J)\right]\right| \\ \leq \left(\sum_{w \in \grp Z / \grp C} |\widehat{\Gamma}(w)|\right)\max_{w}|F_y(w)|^m \leq \sqrt{[\grp Z : \grp C]}(1-\varepsilon)^m
    \end{multline}
\end{proof}

With the above lemma, we can now tune the parameter $m$, the number of samples that constitute a collection, in order to ensure that we always maintain a positive gap for $y \not \in \grp L$, such that the upper bound does not exceed 1.

To note, we do not want to outright demand that the sum of characters we average over forms a neutral collection, i.e., by setting $\Gamma(\sigma) = \bf{1}[\sigma = 0]$. Although such a collection may be gapped and neutral, we may not obtain it efficiently. We analyze this efficiency failure in App.~\ref{app:inefficient-gapped-neutral-collection}. \\

\paragraph{Efficiently obtaining gapped, neutral collections}
\label{par:efficient-gapped-neutral-collections}
We now introduce the randomized procedure for obtaining \textit{gapped neutral collections efficiently}. This procedure resolves all prior roadblocks we faced (\Cref{ex:neutral-collection-zero-gap}, Eq.~\eqref{eq:single-character-failure-mode}, App.~\ref{app:inefficient-gapped-neutral-collection}). We call this procedure \textit{random block-sum aggregation (\textsf{RBSA})}

\begin{boxedalgorithm}{Random block-sum aggregation $\textsf{RBSA}(q,b,\pi, \cal A)$}
\label{alg:rbsa}
\begin{algorithmic}[1]
\Require Block count $q$, block length $b$, inclusion probability $\pi\in(0,1]$; a zero-sum finder $\cal A$ for $\grp C^\perp$ requiring block count $q$.
\Ensure  A neutral collection.
\For{$i=1,\dots,q$}                                   \Comment{samples blocked independently of labels}
  \For{$j=1,\dots,b$}
    \State Center-sample $(i,j)$-th input sample; record $\eta_{ij}\in \grp C^\perp$
           and $\ket{\Psi_{\eta_{ij}}}$
  \EndFor
\EndFor
\For{$i=1,\dots,q$}
  \State $r_i\gets\emptyset$
  \For{$j=1,\dots,b$}
    \State $r_i\gets r_i\cup\{j\}$ with probability $\pi$
  \EndFor
  \State $\sigma_i\gets\sum_{j\in r_i}\eta_{ij}$
\EndFor
\State $I\gets \cal A(\sigma_1,\dots,\sigma_q)$             \Comment{$I\neq\emptyset$, $\sum_{i\in I}\sigma_i=0$; $\cal A$ sees only the $\sigma_i$}
\State \Return $\displaystyle\bigotimes_{i\in I}\bigotimes_{j\in r_i}\ket{\Psi_{\eta_{ij}}}$,
       $\{\eta_{ij}\}_{i\in I,\ j\in r_i}$, and $\{D_{\eta_{ij}}\}_{i\in I,\ j\in r_i}$
\end{algorithmic}
\end{boxedalgorithm}

\Cref{alg:rbsa} works by arranging a pre-fixed set of $qb$ central samples into $q$ blocks of $b$ samples each. In each block $i \in [q]$, for $[q] = \{1,2, \dots, q\}$, the central sample $\eta_{i,j}$ for $j \in [b]$ is retained with probability $\pi$, else it is ignored. We then form block sums $\{\sigma_i\}_{i \in [q]}$ which are then passed to a zero-sum finder algorithm $\cal A$. The parameters $q$ and $b$ are chosen so as to ensure the zero-sum finder is guaranteed to succeed in finding a neutral collection and a constant-sized gap is achieved, respectively. Notably, the algorithm $\cal A$ never sees individual character samples when forming neutral collections, thus avoiding the issue that arises in Eq.~\eqref{eq:single-character-failure-mode}.

We motivate the above procedure further by showing how each of the failure modes discussed earlier arise from an improper choice of RBSA parameters. For the time being, suppose we keep all samples, i.e., $\pi = 1$. Consider the case where $q=1$ (one block). Given the zero-sum subset algorithm $\cal A$ only sees block sums, we must sample characters until they sum to 0. From App.~\ref{app:inefficient-gapped-neutral-collection}, we know this approach gives gapped, neutral collections, but may require exponentially-many samples of $\ket{\Psi}$ in the worst-case. Alternatively, consider the case where $b = 1$ (one sample per block). Granting that the zero-sum finder algorithm $\cal A$ will find a neutral collection efficiently, in the worst-case it will not be gapped with respect to $\grp L$ (\Cref{ex:neutral-collection-zero-gap}). Therefore, intuition tells us to interpolate between these two regimes, which is exactly what $\textsf{RBSA}$ does.

Before we proceed to prove that $\sf{RBSA}$ obtains gapped, neutral collections, we must first discuss the algorithm for zero-sum finder $\cal A$. This algorithm is key for $\sf{RBSA}$'s efficiency. Note that in general, $\grp C^\perp \cong \bigoplus_{j} \bb Z_{p^{k_j}}$, by the structure theorem of finite abelian $p$-groups~\cite{rotman2015advanced1}. Therefore, the zero-sum finder $\cal A$ will have to find a zero-sum subset $I \subseteq [q]$ within the input block-sums $\{\sigma_i\}_{i\in[q]}$. Interestingly, our implementation of $\cal A$ is comprised of adaptively-chosen zero-sum finders over smaller groups. Although seemingly counter-intuitive, this is due to the fact that different "off-the-shelf" zero-sum finders have complementary strengths and weaknesses, e.g., Gaussian elimination for $p=2$, a (not generally efficient) pigeonhole finder\footnote{This finder works by taking successive prefix sums $S_k=\sum_{i=1}^k\sigma_i$ for $k\in\{0,\dots,q\}$ until $k_1$ and $k_2$ are encountered for which $S_{k_1} = S_{k_2}$. Hence, it must be the case that the intermediate elements $\{\sigma_i\}_{i=k_1+1}^{k_2}$ sum to zero.} over $\bb Z_{p^{k}}$, and efficient zero-sum-finders over $\bb F_p^k$ due to Refs.~\cite{Imran_QuantumInfProcess_2024_zero_sum,Kothari_STOC_2026_SIS_no_speedup,Kothari_2026_Speedup_F3n}.

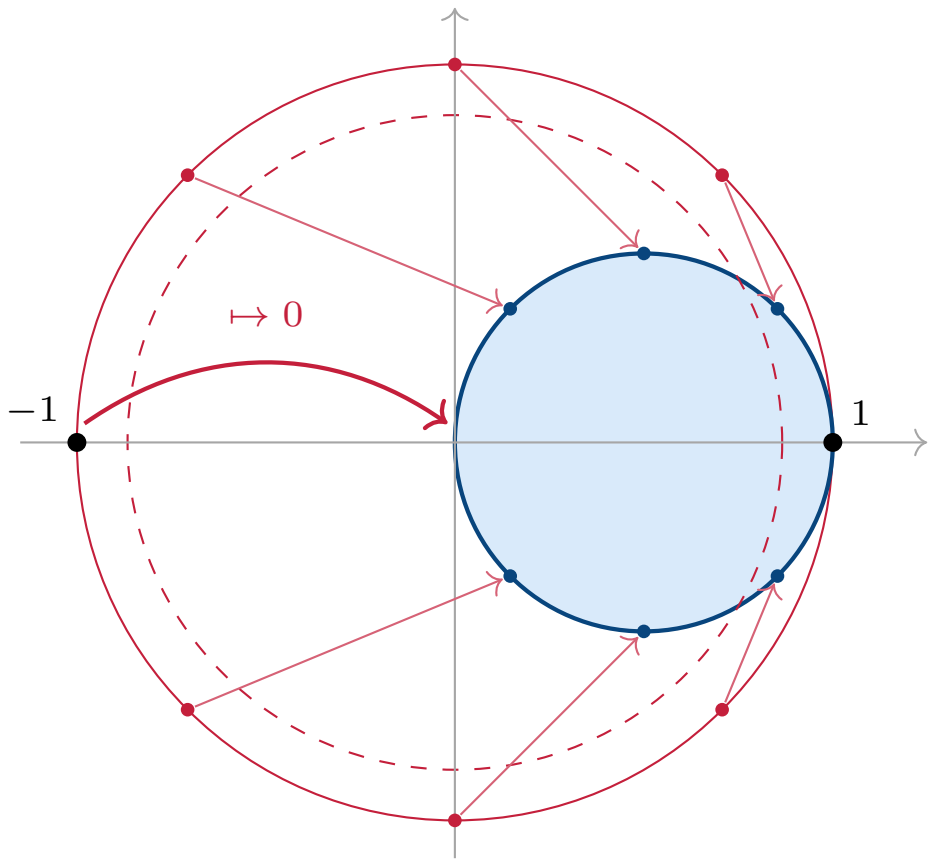
\begin{figure}[t]
    \centering
    \definecolor{darkcerulean}{rgb}{0.03, 0.27, 0.49}
    \definecolor{babyblueeyes}{rgb}{0.63, 0.79, 0.95}
    \definecolor{cardinal}{rgb}{0.77, 0.12, 0.23}
    \begin{tikzpicture}[scale=2.5]
      \fill[babyblueeyes!40] (0.5,0) circle (0.5);
      \draw[cardinal] (0,0) circle (1);
      \draw[darkcerulean, thick] (0.5,0) circle (0.5);
      \draw[dashed, cardinal] (0,0) circle ({sqrt(0.75)});
      \draw[->, gray!70] (-1.15,0) -- (1.25,0);
      \draw[->, gray!70] (0,-1.1) -- (0,1.15);
      \foreach \a in {45,90,135,225,270,315}{
        \fill[cardinal] ({cos(\a)},{sin(\a)}) circle (0.018);
        \draw[->, cardinal!70, shorten <=1.5pt, shorten >=1.5pt]
          ({cos(\a)},{sin(\a)}) -- ({(1+cos(\a))/2},{sin(\a)/2});
        \fill[darkcerulean] ({(1+cos(\a))/2},{sin(\a)/2}) circle (0.018);
      }
      \fill (1,0) circle (0.025) node[above right, font=\scriptsize] {$1$};
      \fill (-1,0) circle (0.025) node[above left, font=\scriptsize] {$-1$};
      \draw[->, cardinal, thick, bend left=35] (-0.98,0.05) to (-0.02,0.05);
      \node[font=\scriptsize, text=cardinal] at (-0.5,0.34) {$\mapsto 0$};
\end{tikzpicture}
    \caption{Effect of \textsf{RBSA} on the gap. \textsf{RBSA} turns a real-part gap into a modulus gap. Let $F$ be shorthand notation for $F_y(w)$, $y\in\grp A$, $w\in\grp Z$. With inclusion probability $\pi = 1/2$, each central sample contributes $(1 + F)/2$ on average, mapping the unit disk (red) into the disk of radius $1/2$ centered at $1/2$ (blue). Only stabilizers ($F=1$) remain on the unit circle while for non-stabilizers, $\mathrm{Re}\,F\le1-\kappa$ gives $|(1+F)/2|^2\le1-\kappa/2$ (dashed red).}
    \label{fig:rbsa-effect-on-gap}
\end{figure}

We now provide the setup for the zero-sum finder $\cal A$. Since $\grp C$ is learned before $\grp L$ (\Cref{lemma:learning-kernel}, Fig.~\ref{fig:kpl}), we know $\grp C^\perp$, and its cyclic decomposition and the maps below can be computed in time polynomial in $\log|\grp Z|$. We begin by defining $\grp W_0 := \grp C^\perp$. One can then form a tower of groups
\begin{equation}
    \grp C^\perp = \grp W_0 \supseteq \grp W_1 \dots \supseteq \grp W_m = 0,
\end{equation}
where $\grp  W_k = p^k \grp W_0$ and $m = \max_j\{k_j\}$. Crucially, $\grp W_k / \grp W_{k+1} \cong \bb F_p^{r_k}$ where $r_k = \#\{j : k_j > k\}$. As such, we define quotient maps $\phi_k : \grp W_k \to \grp W_k/\grp W_{k+1}$. Subdividing $\grp C^\perp$ in this manner allows us to pick a zero-sum finder $F_k$ for each quotient group isomorphic to $\bb F_p^{r_k}$. For an arbitrary choice of zero-sum finder $F_k$, we denote by $q_k = q(p,r_k)$ the number of character samples required for $F_k$ to succeed. Notably,
\begin{enumerate}[label=(\arabic*)]
    \item for $p=2$, $r_k + 1$ samples suffice for Gaussian elimination and takes time $O(r_k^3)$,
    \item for the pigeonhole finder, $p^{r_k}$ samples suffice and takes time $O(p^{r_k})$, and
    \item for $p \geq 3$, for the finder from Ref.~\cite{Kothari_2026_Speedup_F3n}, $O(p^{p^2}(r_k+1)^{(p-1)})$ samples suffice and takes time $\poly(p^{p^2}(r_k+1)^{(p-1)})$.
\end{enumerate}

Finally, let
\begin{equation}
    \label{eq:per-layer-block-count}
    Q_k = \prod_{j=k}^{m-1} q_j, \quad Q_m = 1
\end{equation}
As we will show, the number of character sample blocks $\sf{RBSA}$ will need is $q := Q_0$. With this, we are now ready to outline the algorithm $\cal A$, which we call a \textit{recursive zero-sum finder}.

\begin{boxedalgorithm}{Recursive zero-sum finder $\textsf{RecurseZeroSum}(k;\,w_1,\dots,w_{Q_k})$}
\label{alg:recursive-finder}
\begin{algorithmic}[1]
\Require Level $0\le k\le m$; elements $w_1,\dots,w_{Q_k}\in \grp W_k$, where $\grp W_0=\grp C^\perp$, $\grp W_k=p^k \grp W_0$,
         $\grp W_k/\grp W_{k+1}\cong\mathbb F_p^{r_k}$, $\grp W_m=0$, and $Q_k=\prod_{j=k}^{m-1}q_j$ (so $Q_m=1$);
         for each $k<m$, a zero-sum finder $F_k$ for $\mathbb F_p^{r_k}$ with a $q_k$-sample requirement,
         and the quotient map $\phi_k:\grp W_k\to \grp W_k/\grp W_{k+1}$.
\Ensure  Nonempty $\mathcal I\subseteq[Q_k]$ with $\sum_{l\in\mathcal I}w_l=0$.
\If{$k=m$}
  \State \Return $\{1\}$                                         \Comment{$\grp W_m=0$}
\EndIf
\For{$i\in[Q_{k+1}]$}                                            \Comment{group $i$ holds positions $(i-1)q_k+1,\dots,iq_k$}
  \For{$j\in[q_k]$}
    \State $v_{i,j}\gets w_{(i-1)q_k+j}$
    \State $\bar v_{i,j}\gets\phi_k(v_{i,j})$                    \Comment{image in $\grp W_k/\grp W_{k+1}\cong\mathbb F_p^{r_k}$}
  \EndFor
  \State $L_i\gets F_k\big(\bar v_{i,1},\dots,\bar v_{i,q_k}\big)$ \Comment{$\emptyset\neq L_i\subseteq[q_k]$, $\sum_{j\in L_i}\bar v_{i,j}=0$}
  \State $u_i\gets\sum_{j\in L_i}v_{i,j}$                        \Comment{$u_i\in\ker\phi_k= \grp W_{k+1}$}
\EndFor
\State $\mathcal L\gets\textsf{RecurseZeroSum}\big(k+1;\,u_1,\dots,u_{Q_{k+1}}\big)$ \Comment{$\emptyset\neq\mathcal L\subseteq[Q_{k+1}]$}
\State \Return $\mathcal I=\big\{(i-1)q_k+j\ :\ i\in\mathcal L,\ j\in L_i\big\}$
\end{algorithmic}
\end{boxedalgorithm}
Hence, in the context of \Cref{alg:rbsa}, when we run the zero-sum finder $\cal A$, we are calling $\textsf{RecurseZeroSum}(0;\sigma_1, \dots, \sigma_q)$ where $q = Q_0$. We prove that under our assumption that $\grp Z$ is a constant exponent central subgroup, $\textsf{RecurseZeroSum}$ is efficient in the context of $\textsf{RBSA}$.

\begin{lem}[\textsf{RecurseZeroSum} is efficient]
    \label{lemma:recursezerosum-efficient}
    Assume $\grp Z$ has bounded exponent, and that each finder $F_k$ is deterministic and succeeds on \emph{every} input of $q_k$ vectors in $\bb F_p^{r_k}$ (not only on random inputs). Then on any $Q_0$ inputs $\sigma_1, \dots, \sigma_{Q_0} \in \grp C^\perp$, \textsf{RecurseZeroSum} succeeds in returning a subcollection of block-sums that sum to 0 with $Q_0 = \rm{polylog}|\grp Z|$ and in time $\rm{polylog} |\grp Z|$.
\end{lem}

\begin{proof}
    We begin by observing some properties of $\grp C^\perp$. Recall that by the structure of finite abelian $p$-groups~\cite{rotman2015advanced1}, we can write $\grp C^\perp$ as a direct sum of cyclic $p$-groups:
    \begin{equation}
        \label{eq:C-perp-decomp}
        \grp C^\perp \cong \bigoplus_j \mathbb{Z}_{p^{k_j}}.
    \end{equation}
    Under the assumption that $\grp Z$ has bounded exponent, it follows that $\grp C^\perp$ also has bounded exponent, as it is dual to a quotient group of $\grp Z$. Thus, $k_j$ for each summand in Eq.~\eqref{eq:C-perp-decomp} is bounded by a constant. Additionally, the number of summands in Eq.~\eqref{eq:C-perp-decomp} is upper-bounded by $\log |\grp Z| \leq \log | \grp G|$. In particular, $r_0$ is the number of summands and therefore $r_0 = \max_{k} \{r_k\}$, where $r_k$ is the number of copies of $\bb F_p$ in the quotient $\grp W_k / \grp W_{k+1}$.

    We provide an inductive argument validating the correctness of \textsf{RecurseZeroSum}. Let $P(k)$ for $0 \leq k \leq m$ be the following statement: for any $w_1, \dots, w_{Q_k} \in \grp W_k$, $\textsf{RecurseZeroSum}(k; w_1, \dots, w_{Q_k})$ returns a nonempty $\cal I \subseteq [Q_k]$ with $\sum_{l \in \cal I} w_l = 0$. For $k = m$, we know that $Q_m = 1$, and $w_1 \in \grp W_m = \{0\}$, so $w_1 = 0$ and the algorithm call returns $\cal I = \{1\}$. Now, assume $k < m$ and assume that $P(k+1)$ is true. Since $Q_k = q_kQ_{k+1}$, the inputs to \textsf{RecurseZeroSum} are grouped into $Q_{k+1}$ groups of $q_k$ elements each:
    \begin{equation}
        v_{i,j} := w_{(i-1)q_k + j}, \quad i \in [Q_{k+1}], j \in [q_k].
    \end{equation}
    For each group $i \in [Q_{k+1}]$, we obtain the projections $\bar{v}_{i,j} := \phi_k(v_{i,j})$ for $\phi_k : \grp W_k \to \grp W_k/\grp W_{k+1}$. By the guarantee of $F_k$ on $q_k$ elements, we obtain a nonempty $L_i \subseteq [q_k]$ such that
    \begin{equation}
        \sum_{j \in L_i} \bar{v}_{i,j} = 0 \in \grp W_k/\grp W_{k+1}.
    \end{equation}
    This then implies that
    \begin{equation}
        u_i := \sum_{j \in L_i} v_{i,j} \in \ker \phi_k = \grp W_{k+1}.
    \end{equation}
    Given that the $Q_{k+1}$ elements $u_1, \dots u_{Q_{k+1}}$ live in $\grp W_{k+1}$, by $P(k+1)$, the recursive call returns a nonempty $\cal L \subseteq [Q_{k+1}]$ such that
    \begin{equation}
        \sum_{i \in \cal L} u_i = 0
    \end{equation}
    Lifting back up, the algorithm returns $\cal I = \{(i-1)q_k + j : i \in \cal L, j \in L_i\}$ such that
    \begin{equation}
        \sum_{l \in \cal I} w_l = \sum_{i \in \cal L} \sum_{j \in L_i} v_{i,j} = \sum_{i \in \cal L} u_i = 0.
    \end{equation}
    Given $\cal L$ and $L_i$ are nonempty, it follows that $\cal I$ must also be non-empty. This proves $P(k)$ to be true, and therefore by induction $P(0)$ holds.

    We now prove the number of block-sums that suffice for $\textsf{RecurseZeroSum}$ to succeed. From \Cref{alg:recursive-finder}, we exclusively run zero-sum finders $F_k$ over groups of the form $\bb F_p^{r_k}$. As a result, making a worst-case assumption that $p \geq 3$, we can always exercise the option to run the finder due to Ref.~\cite{Kothari_2026_Speedup_F3n} which requires $q_k = O(p^{p^2}(r_k + 1)^{(p-1)}) \leq O(p^{p^2}(r_0 + 1)^{(p-1)})$ character block-sums. Hence, we can upper-bound the number of character block-sums we need for success by
    \begin{equation}
        Q_0 = \prod_{k=0}^{m-1} q_k \leq c^m p^{mp^2}(r_0+1)^{m(p-1)} = \rm{polylog}(|\grp Z|),
    \end{equation}
    where $c$ is the constant hidden in $q_k = O(\cdot)$, and the second equality follows from the fact that $m$ and $p$ are both bounded by a constant and $r_0 \leq \log |\grp Z|$. We now prove $\textsf{RecurseZeroSum}$ is efficient in runtime. We note that at recursion level $k$, zero-sum finder $F_k$ is called $Q_{k+1}$ times, each on $q_k$ elements. We continue to assume we run the finder from Ref.~\cite{Kothari_2026_Speedup_F3n}. Then, over all the recursive layers, our total runtime scales as
    \begin{equation}
        \begin{aligned}
        \sum_{k=0}^{m-1} Q_{k+1} \rm{poly}(q_k) \leq \sum_{k=0}^{m-1} Q_0 \ \rm{poly}(q_k) \\
        \leq \rm{polylog}(|\grp Z|),
        \end{aligned}
    \end{equation}
    plus the one-time cost, polynomial in $\log|\grp Z|$, of decomposing $\grp C^\perp$ and evaluating the maps $\phi_k$, as desired. The induction above uses the hypothesis that each $F_k$ succeeds on every input. The block sums come from an unknown distribution, and deeper levels see sums chosen by the levels above.
\end{proof}

We now prove $\sf{RBSA}$ obtains gapped, neutral collections efficiently.
\begin{thm}[\textsf{RBSA} obtains gapped, neutral collections efficiently]
    \label{thm:RBSA-preserves-gap}
    Suppose the zero-sum finder $\cal A$ is deterministic (or uses randomness independent of the samples), so that it depends on block $i$ only through $\sigma_i$. On input $(q,b,\pi,\cal A)$, $\sf{RBSA}$ outputs a state and $\grp L$-stabilizing ordinary representation of $\grp A$ (\Cref{lemma:forming-neutral-collections})
    \begin{equation}
        \ket{\Phi} := \bigotimes_{i \in I} \left( \bigotimes_{j \in r_i} \ket{\Psi_{\eta_{ij}}}\right), \quad D_{\bm{\eta}} := \bigotimes_{i \in I} \left( \bigotimes_{j \in r_i} D_{\eta_{ij}}\right),
    \end{equation}
    respectively, and character labels $\{\eta_{ij}\}_{i \in I, j \in r_i}$ where $\{r_i\}_{i \in [q]}$ is the set of samples included in the $i$th block-sum $\sigma_i := \sum_{j \in r_i} \eta_{ij}$, and $I$ is the zero-sum subset returned by zero-sum finder $\cal A$ such that for all $y \not \in \grp L$,
    \begin{multline}
        \left| \underset{\{\eta_{ij}\}_{\substack{i \in [q], j \in [b] \\ r_i \subseteq [b]}}}{\bb E} \bra{\Phi} D_{\bm{\eta}}(y) \ket{\Phi}\right| \\ \leq q \sqrt{[\grp Z : \grp C]} \underset{w \in \grp Z/\grp C}{\max} |1 - \pi + \pi F_y(w)|^b.
    \end{multline}
\end{thm}

\begin{proof}
    We assume $y \not \in \grp L$. Observe that
    \begin{equation}
        \bra{\Phi} D_{\bm{\eta}}(y) \ket{\Phi} = \prod_{i \in I, j \in r_i} f_{\eta_{ij}}(y).
    \end{equation}
    For ease of analysis, we define $P_i := \prod_{j \in r_i} f_{\eta_{ij}}(y)$ for $i \in [q]$, and
    \begin{equation}
        G_i := \bf{1}[\min I = i] \prod_{i' \in I \setminus \{i\}} P_{i'},
    \end{equation}
    so that, since $I$ is nonempty and exactly one $i$ equals $\min I$,
    \begin{equation}
        \label{eq:neutral-collection-expectation-decomposition}
        \bra{\Phi} D_{\bm{\eta}}(y) \ket{\Phi} = \prod_{i \in I} P_i = \sum_{i \in [q]} P_iG_i.
    \end{equation}
    The key observation is that $G_i$ is conditionally independent of $P_i$ given $\sigma_i$. Indeed, $G_i$ depends on block $i$ only through $I$, and $\cal A$ sees block $i$ only through $\sigma_i$. Every other quantity in $G_i$ comes from the other blocks, which are independent of block $i$. This is the reason \textsf{RBSA} hands $\cal A$ only block sums. Hence, defining the selection rule
    \begin{equation}
        \Gamma_i(\sigma) := \bb E \left[G_i \ \big| \ \sigma_i = \sigma \right], \qquad |\Gamma_i| \leq 1,
    \end{equation}
    we have $\bb E[P_iG_i] = \bb E[P_i\,\Gamma_i(\sigma_i)]$.  By \Cref{lemma:selection-fourier-decomp}, we can Fourier decompose $\Gamma_i$ as
    \begin{equation}
        \Gamma_i(\sigma_i) = \sum_{w \in \grp Z / \grp C} \widehat{\Gamma_i}(w) \sigma_i(w), \qquad \sum_{w} |\widehat{\Gamma_i}(w)| \leq \sqrt{[\grp Z : \grp C]}.
    \end{equation}
    Then, by linearity of expectation, we compute the expectation over terms $P_i\Gamma_i$ (we drop notation for the randomness the expectation is taken over for convenience),
    \begin{multline}
        \label{eq:rbsa-effect-on-gap}
        \bb{E} [P_i\Gamma_i] = \sum_{w \in \grp Z / \grp C} \widehat{\Gamma_i}(w) \bb{E}[P_i\sigma_i(w)]  \\ = \sum_{w \in \grp Z / \grp C} \widehat{\Gamma_i}(w) (1 - \pi + \pi F_y(w))^b,
    \end{multline}
    where the second equality invokes \Cref{lemma:multi-copy-gap-bridging-identity} and averages over the choice of subset $r_i \subseteq [b]$ for each block $i$. Recall from \Cref{alg:rbsa} that $\pi$ is the probability with which we retain a sample $(\eta_{ij}, \ket{\Psi_{\eta_{ij}}})$ in each block. Now, for the modulus of $\bb E \bra{\Phi} D_{\bm{\eta}}(y) \ket{\Phi} = \sum_{i \in [q]} \bb E[P_i\Gamma_i]$, we apply the triangle inequality and sum over $i \in [q]$, resulting in
    \begin{equation}
        \big|\bb{E} \bra{\Phi}D_{\bm{\eta}}(y)\ket{\Phi}\big| \leq q\sqrt{[\grp Z : \grp C]} \underset{w \in \grp Z / \grp C}{\max} |1 - \pi + \pi F_y(w)|^b,
    \end{equation}
    using $\sum_w |\widehat{\Gamma_i}(w)| \leq \sqrt{[\grp Z : \grp C]}$ (\Cref{lemma:selection-fourier-decomp}). Therefore, for $y \not \in \grp L$, we have shown that \textsf{RBSA} can achieve a positive gap for suitable block length parameter $b$. Further, by \Cref{lemma:recursezerosum-efficient}, \textsf{RBSA} ensures that given block-sums $\{\sigma_i\}_{i \in [q]}$, a neutral collection is obtained efficiently.
\end{proof}

\begin{cor}[\textsf{RBSA} achieves a constant gap]
    \label{cor:rbsa-constant-gap}
    Let $q$ be the \textsf{RBSA} block count, and let
    \begin{equation}
        \rho := \max_{y \not \in \grp L} \max_{w \in \grp Z / \grp C} |1 - \pi + \pi F_y(w)| \in [0,1).
    \end{equation}
    If $b \geq \ln(4q\sqrt{|\grp Z|})/\ln(1/\rho)$, then $|\bb E \bra{\Phi} D_{\bm\eta}(y) \ket{\Phi}| \leq 1/4$ for every $y \notin \grp L$, so the output ensemble has a modulus gap, and therefore a real-part gap (\Cref{def:ensembleHSP}), of $3/4$. In particular:
    \begin{enumerate}[label=(\roman*)]
        \item For a StateHSP input with modulus gap $\varepsilon$, take $\pi = 1$; then $\rho \leq 1 - \varepsilon$, and $b = \left\lceil \ln(4q\sqrt{|\grp Z|})/\varepsilon \right\rceil$ suffices.
        \item For an EnsembleHSP input with only a real-part gap $\kappa$ 
    (\Cref{rmk:rbsa-ensemble-inputs}), take $\pi = 1/2$; then $\ln(1/\rho) \geq \kappa/4$, and $b = \left\lceil (4/\kappa) \ln(4q\sqrt{|\grp Z|}) \right\rceil$ suffices.
    \end{enumerate}
    
\end{cor}

\begin{proof}
    From \Cref{thm:RBSA-preserves-gap}, using $[\grp Z : \grp C] \leq |\grp Z|$, it suffices that
    \begin{equation}
         q\sqrt{|\grp Z|}\, \rho^b \leq \frac{1}{4}
        \iff b \geq \frac{\ln(4q\sqrt{|\grp Z|})}{\ln(1/\rho)},
    \end{equation}
    and noting that $\rho < 1$. Fix $y \notin \grp L$ and $w \in \grp Z/\grp C$. Since $ws(y) \notin \grp H$, the input gap applies to $F_y(w)$, and $|F_y(w)| \leq 1$. For (i), $\pi = 1$ gives $|1 - \pi + \pi F_y(w)| = |F_y(w)| \leq 1 - \varepsilon$, and $\ln(1/(1-\varepsilon)) \geq \varepsilon$. For (ii), with $\pi = 1/2$ and $\mathrm{Re}\,F_y(w) \leq 1 - \kappa$,
    \begin{align}
        \left|\frac{1+F_y(w)}{2}\right|^2 = \frac{1 + 2\,\mathrm{Re}\,F_y(w) + |F_y(w)|^2}{4} 
        \\ \leq \frac{1 + \mathrm{Re}\,F_y(w)}{2} 
        \\ \leq 1 - \frac{\kappa}{2}
    \end{align}
    (Fig.~\ref{fig:rbsa-effect-on-gap}), so $\ln(1/\rho) \geq \frac12\ln\frac{1}{1-\kappa/2} \geq \kappa/4$.
\end{proof}

\begin{remark}[Ensemble inputs]
    \label{rmk:rbsa-ensemble-inputs}
    The nil-$k$ recursion (\Cref{ssec:nil-k-overview}) applies \textsf{RBSA} to an EnsembleHSP instance $(\cal E, \kappa)$ instead of a single state: each sample is a fresh i.i.d.\ draw $(\bm\lambda, \ket{\Phi_{\bm\lambda}}, D_{\bm\lambda})$ from $\cal E$, center-sampled with respect to $D_{\bm\lambda}|_{\grp Z}$. Everything above carries over with
    \begin{equation}
        F_y(w) := \underset{\bm\lambda}{\bb E} \bra{\Phi_{\bm\lambda}} D_{\bm\lambda}(ws(y)) \ket{\Phi_{\bm\lambda}}
    \end{equation}
    in place of Eq.~\eqref{eq:gap-mediated-by-quotient-elements}. \Cref{lemma:gap-bridging-identity} holds for each $\bm\lambda$ and is then averaged over $\bm\lambda$. The factorization in \Cref{lemma:multi-copy-gap-bridging-identity} uses only that distinct samples are independent, which holds because the draws are i.i.d. Neutral collections of such samples are $\grp L$-stabilized with ordinary representations, by the proof of \Cref{lemma:forming-neutral-collections}. The promise of a general EnsembleHSP bounds only the real part, $\mathrm{Re}\,F_y(w) \leq 1 - \kappa$ for $ws(y) \notin \grp H$, in which case \Cref{cor:rbsa-constant-gap}(ii) applies with $\pi = 1/2$. The ensembles produced by \textsf{RBSA} itself satisfy the stronger bound $|F_y(w)| \leq 1/4$ (\Cref{thm:RBSA-preserves-gap}), so at layers $t \geq 1$ of the nil-$k$ recursion one can take $\pi = 1$.
\end{remark}

By \Cref{cor:rbsa-constant-gap}, the number of character samples $b$ in each of $q$ blocks is $O(\log|\grp Z|/\varepsilon)$ for a StateHSP input, and $O(\log|\grp Z|/\kappa)$ for an EnsembleHSP input. With \textsf{RBSA}'s guarantees proved, we can finally prove that the projection $\grp L$ can be learned efficiently.

\begin{lem}[Learning projection $\grp L$]
    \label{lemma:learning-projection}
    Let $(R, \ket{\Psi}, \varepsilon)$ be a StateHSP instance as in \Cref{lemma:learning-kernel}, and suppose $\grp C$ has been learned. Assume the character POVM of $\grp A$ under $D_{\bm\eta}$ can be implemented efficiently. Then, for $\delta \in (0,1)$, the projection $\grp L := \pi(\grp H)$ can be learned as an EnsembleHSP (\Cref{def:ensembleHSP}) with probability at least $1-\delta$, using
    \begin{equation}
         M \cdot qb = O\left(\frac{\rm{polylog}(|\grp Z|)}{\varepsilon} \ln \left(\frac{|\grp A|}{\delta}\right)\right)
    \end{equation}
    copies of $\ket{\Psi}$, where $M = \frac{8}{3}\ln(|\grp A|/\delta)$ is the number of neutral collections and $q$, $b$ are as in \Cref{cor:rbsa-constant-gap}(i), and classical time polynomial in $\log|\grp G|$, $1/\varepsilon$, and $\ln(1/\delta)$.
\end{lem}

\begin{proof}
    We form an EnsembleHSP instance whose source is \textsf{RBSA} with $\pi = 1$, run on fresh copies of $\ket{\Psi}$, so that its outputs are i.i.d. Each output is a neutral collection, and hence is $\grp L$-stabilized under an ordinary representation $D_{\bm\eta}$ of $\grp A$ (\Cref{lemma:forming-neutral-collections}). With $q$ as in \Cref{lemma:recursezerosum-efficient} and $b = \lceil \ln(4q\sqrt{|\grp Z|})/\varepsilon \rceil$, \Cref{cor:rbsa-constant-gap}(i) gives $|\bb E \bra{\Phi} D_{\bm\eta}(y) \ket{\Phi}| \leq 1/4$ for every $y \notin \grp L$, so the ensemble has a real-part gap of $3/4$. By \Cref{thm:abelian-ensembleHSP}, $M = \frac{2}{3/4}\ln(|\grp A|/\delta) = \frac{8}{3}\ln(|\grp A|/\delta)$ neutral collections suffice to learn $\grp L$ with probability at least $1 - \delta$; we use $|\grp A|$ since $[\grp A : \grp L]$ is unknown.

    Each collection consumes $qb$ copies of $\ket{\Psi}$, with $q = \rm{polylog}(|\grp Z|)$ and $b = O(\log|\grp Z|/\varepsilon)$, for a total of $M \cdot qb$ copies. Classically, each run of \textsf{RBSA} computes $q$ block sums of at most $b$ labels and runs \textsf{RecurseZeroSum} in time $\rm{polylog}(|\grp Z|)$ (\Cref{lemma:recursezerosum-efficient}); since \textsf{RBSA} is run once per collection, this costs $M \cdot \rm{polylog}(|\grp Z|)/\varepsilon$ in total. Finally, the Howell-form step of \Cref{thm:abelian-ensembleHSP} takes time polynomial in $M$ and $\log|\grp A|$. As $|\grp Z|, |\grp A| \leq |\grp G|$, the total classical time is polynomial in $\log|\grp G|$, $1/\varepsilon$, and $\ln(1/\delta)$.
\end{proof}

\subsubsection{Learning the lift $\tau_{\grp H}$}
\label{sssec:learning-lift}
To complete the single-layer KPL learning pipeline, we must learn the lift $\tau_{\grp H} : \grp L \to \grp Z / \grp C$ which maps a label $x \in \grp L$ to a coset $z_x\grp C$ such that $z_xs(x) \in \grp H$. We assume at this stage that we have learned the kernel $\grp C$ and the projection $\grp L$. Let $G_{\grp L} = \{x_1, \dots, x_r\}$ be a generating set of $\grp L$. Conveniently, the mappings $x \mapsto z_x \grp C$ for $x \in \grp L$ that constitute $\tau_{\grp H}$ can be learned via a series of abelian StateHSPs. At a high-level, for each label $x_i \in G_{\grp L}$, we can define an abelian group $\grp B_{x_i} := \grp Z\langle s(x_i) \rangle$. Then, the hidden subgroup of interest is $\grp H \cap \grp B_{x_i}$. This is nearly identical to the setup of learning the hidden subgroup $\grp C$ in ambient central subgroup $\grp Z$. Hence, for each $x_i \in G_{\grp L}$, we can define an abelian StateHSP instance $(R|_{\grp B_{x_i}}, \ket{\Psi}, \varepsilon)$. Solving each StateHSP instance will reveal an element $z_{x_i}s(x_i) \in \grp B_{x_i}$ that stabilizes $\ket{\Psi}$ under the action of the representation $R$ restricted to $\grp B_{x_i}$. By \Cref{lemma:hidden-subgroup-reconstruction}, it also suffices to learn the mappings $\tau_{\grp H}(x_i)$ for $x_i \in G_{\grp L}$, though we show this for concreteness.

\begin{lem}[Lift determined by values on generators of $\grp L$]
    \label{lem:learning-tau-gens-suffices}
    Write $s(x)s(y) = c_s(x,y)\,s(xy)$. For all $x,y\in\grp L$,
    \begin{equation}
        \tau_{\grp H}(xy) = \tau_{\grp H}(x)\,\tau_{\grp H}(y)\,c_s(x,y)\,\grp C.
    \end{equation}
    In particular, $\tau_{\grp H}$ is determined by its values on any generating set of $\grp L$.
\end{lem}

\begin{proof}
    By \Cref{lemma:quotient-map-fibers}(ii), pick $z_x, z_y \in \grp Z$ with $z_xs(x), z_ys(y) \in \grp H$. Since $\grp Z$ is central,
    \begin{equation}
        z_xs(x)\,z_ys(y) = z_xz_y\,s(x)s(y) = z_xz_y\,c_s(x,y)\,s(xy),
    \end{equation}
    and this element lies in $\grp H \cap \pi^{-1}(xy)$. By \Cref{lemma:quotient-map-fibers}(iii), $\tau_{\grp H}(xy) = z_xz_y\,c_s(x,y)\,\grp C = \tau_{\grp H}(x)\,\tau_{\grp H}(y)\,c_s(x,y)\,\grp C$. For the last claim, suppose $\tau'$ satisfies the same identity and agrees with $\tau_{\grp H}$ on a generating set. Then $\mu(x) := \tau'(x)\,\tau_{\grp H}(x)^{-1}$ satisfies $\mu(xy) = \mu(x)\mu(y)$, since the factors $c_s(x,y)\grp C$ cancel, so $\mu : \grp L \to \grp Z/\grp C$ is a homomorphism. It is trivial on a generating set, hence trivial, and $\tau' = \tau_{\grp H}$.
\end{proof}

With this, we can now state our result for learning the lift $\tau_{\grp H}$.

\begin{lem}[Learning the lift $\tau_{\grp H}$]
    \label{lemma:learning-lift}
    Assume we know generators of the kernel $\grp C$ and the projection $\grp L$. In particular, let the generators of $\grp L$ be given by $G_{\grp L} = \{x_1, \dots, x_r\}$. Let the lift $\tau_{\grp H} : \grp L \to \grp Z / \grp C$ be the map given by $x \mapsto z_x\grp C$ such that $z_xs(x) \in \grp H$. Further define $\grp B_{x_i} = \grp Z \langle s(x_i) \rangle$ for each $x_i \in G_{\grp L}$, and let $B := \max_i |\grp B_{x_i}| \leq |\grp Z| \cdot \max_i \mathrm{ord}(x_i) \leq |\grp G|$. Then, $\tau_{\grp H}$ can be learned, with probability at least $1-\delta$, via a series of $r$ abelian StateHSPs $(R|_{\grp B_{x_i}}, \ket{\Psi}, \varepsilon)$, each with failure probability $\delta/r$, corresponding to hidden subgroups $\grp H \cap \grp B_{x_i}$, using
    \begin{equation}
        O\left(\frac{r\,(\log B + \log(r/\delta))}{\varepsilon}\right)
    \end{equation}
    copies of $\ket{\Psi}$ and time polynomial in $r$, $\log B$, $\log(1/\delta)$ and $1/\varepsilon$. Choosing an irredundant generating set gives $r \leq \log_2|\grp L|$.
\end{lem}

\begin{proof}
    Each $\grp B_{x_i}$ is abelian, as $\grp Z$ is central and $\langle s(x_i) \rangle$ is cyclic, and $\grp B_{x_i} \setminus (\grp H \cap \grp B_{x_i}) \subseteq \grp G \setminus \grp H$, so $(R|_{\grp B_{x_i}}, \ket{\Psi}, \varepsilon)$ is an abelian StateHSP instance. By \Cref{thm:abelian-statehsp-alg}, each hidden subgroup $\grp H \cap \grp B_{x_i}$ is learned with probability at least $1 - \delta/r$ using $O((\log B + \log(r/\delta))/\varepsilon)$ copies of $\ket{\Psi}$ and time polynomial in $\log B$, $1/\varepsilon$, and $\log(r/\delta)$. A union bound over the $r$ instances gives overall success probability at least $1 - \delta$.

    It remains to extract an element $z_{x_i}s(x_i) \in \grp H$ from the returned generators $g_1, \dots, g_n$ of $\grp H \cap \grp B_{x_i}$. Write $\pi(g_l) = x_i^{k_l}$ and $N := \mathrm{ord}(x_i)$. Since $\pi$ is a homomorphism, $\pi(\grp H \cap \grp B_{x_i}) = \langle x_i^{k_1}, \dots, x_i^{k_n} \rangle$, and since $x_i \in \grp L$ this image is all of $\langle x_i \rangle$. As $\grp G$ is a $p$-group, $N$ is a power of $p$ and the subgroups of $\langle x_i\rangle$ form a chain, so some $k_l$ is coprime to $p$. With $a := k_l^{-1} \bmod N$, the element $h_i := g_l^{a} \in \grp H$ satisfies $\pi(h_i) = x_i$, so by \Cref{lemma:quotient-map-fibers}(i), $z_{x_i} := h_is(x_i)^{-1} \in \grp Z$ and $\tau_{\grp H}(x_i) = z_{x_i}\grp C$. By \Cref{lem:learning-tau-gens-suffices}, these values determine $\tau_{\grp H}$ on all of $\grp L$, and by \Cref{lemma:hidden-subgroup-reconstruction}, they suffice to reconstruct $\grp H$.
\end{proof}

\subsubsection{Putting it all together}
Combining \Cref{lemma:learning-kernel}, \Cref{lemma:learning-projection} and \Cref{lemma:learning-lift} with \Cref{lemma:hidden-subgroup-reconstruction} gives our algorithm for nil-2 groups. We first learn the kernel $\grp C$ by center sampling. Knowing $\grp C$ fixes the tower used by the zero-sum finder, so we then run \textsf{RBSA} to build an ensemble of neutral collections and learn the projection $\grp L$ from it. Finally, we learn the lift $\tau_{\grp H}$ from a generating set of $\grp L$ and reconstruct $\grp H$. Each step uses fresh copies of $\ket{\Psi}$, and a union bound over the three steps gives the overall failure probability.
We now state our main result for StateHSPs over nil-2 groups:

\begin{thm}[Efficient algorithm for StateHSP over nil-2 groups]
    \label{thm:efficient-nil-2-StateHSP}
    Let $\grp G$ be a nil-2 group and $\grp Z$ a subgroup of constant exponent with $[\grp G, \grp G] \leq \grp Z \leq \grpcent{\grp G}$, and let $\grp A := \grp G/\grp Z$, with section $s$ and cocycle $c_s$. Let $(R, \ket{\Psi}, \varepsilon)$, $\varepsilon > 0$, be a StateHSP instance with hidden subgroup $\grp H \leq \grp G$. Assume that controlled $R(g)$ can be implemented efficiently for $g \in \grp G$, that arithmetic in $\grp G$, $\grp Z$, $\grp A$ and their duals is efficient, and that $s$ and $c_s$ can be evaluated efficiently. Then, for every $\delta \in (0,1)$, generators of $\grp H$ can be learned with probability at least $1 - \delta$ using
    \begin{equation}
        \rm{poly}(\log|\grp G|, 1/\varepsilon, \log(1/\delta))
    \end{equation}
    copies of $\ket{\Psi}$ and classical time.
\end{thm}

\begin{proof}

    By \Cref{lemma:hidden-subgroup-reconstruction}, it suffices to learn the kernel $\grp C := \grp H \cap \grp Z$, the projection $\grp L := \pi(\grp H)$, and the lift $\tau_{\grp H}$ on a generating set of $\grp L$. We learn them in this order, each from copies of $\ket{\Psi}$ and with failure probability $\delta/3$, so that a union bound gives overall failure probability at most $\delta$. The access assumptions enable the center sampling of $\grp Z$, the character POVM of $\grp A$ under $D_{\bm\eta}$, and the abelian Fourier sampling over the groups $\grp B_{x_i}$ used below.

    By \Cref{lemma:learning-kernel}, $\grp C$ is learned using
    \begin{equation}
        c_{\grp C} := O\left(\frac{\log|\grp Z| + \log(1/\delta)}{\varepsilon}\right)
    \end{equation}
    copies and time $\rm{poly}(\log|\grp Z|, 1/\varepsilon, \log(1/\delta))$. By \Cref{lemma:learning-projection}, $\grp L$ is learned from $M = \frac{8}{3}\ln(3|\grp A|/\delta)$ neutral collections, which form an EnsembleHSP with a real-part gap of $3/4$, using
    \begin{equation}
        c_{\grp L} := M \cdot qb = O\left(\frac{\rm{polylog}(|\grp Z|)}{\varepsilon}\ln\frac{|\grp A|}{\delta}\right)
    \end{equation}
    copies and time polynomial in $\log|\grp G|$, $1/\varepsilon$, and $\log(1/\delta)$. By \Cref{lemma:learning-lift}, for a generating set of $\grp L$ of size $r \leq \log_2|\grp L|$, the lift is learned using
    \begin{equation}
        c_{\tau_{\grp H}} := O\left(\frac{r\,(\log B + \log(3r/\delta))}{\varepsilon}\right)
    \end{equation}
    copies, with $B \leq |\grp G|$, and time polynomial in $r$, $\log B$, $1/\varepsilon$, and $\log(1/\delta)$. Since $|\grp Z|, |\grp A|, B \leq |\grp G|$ and $r \leq \log_2|\grp G|$, the total copy count $c_{\grp C} + c_{\grp L} + c_{\tau_{\grp H}}$ and the total classical time are $\rm{poly}(\log|\grp G|, 1/\varepsilon, \log(1/\delta))$. Finally, \Cref{lemma:hidden-subgroup-reconstruction} returns generators of $\grp H$ from those of $\grp C$ and the elements $z_{x_i}s(x_i)$.
\end{proof}

In the following subsection (\Cref{ssec:single-layer-examples}), we discuss motivating examples where \Cref{thm:efficient-nil-2-StateHSP} applies for efficiently solving StateHSPs over $\cal D_4^n$ (\Cref{sssec:d4n}) and, in-turn, efficiently learning $XS$ stabilizer states~\cite{Ni_JMP_2015_noncommuting_stabilizers} (\Cref{sssec:learning-xs-stabilizers}).

\subsection{Single-layer examples}
\label{ssec:single-layer-examples}
\subsubsection{StateHSP for $\cal D_4^n$}
\label{sssec:d4n}

The KPL method described in \Cref{sec:nonabelian-statehsp} allows us to rederive and extend the results of \cite{Lee_arXiv_2026_T_conjugated_stabilizers} for learning hidden subgroups of $\cal D_4^n$, the $n$-fold product of the eight-element dihedral group $\cal D_4$.
In keeping with the language of \cite{Lee_arXiv_2026_T_conjugated_stabilizers}, we will refer to this group as the multiple-squares group.
We will also borrow the paper's notation: writing the elements of the multiple-squares group with $r^a = (r^{a_1}, r^{a_2},\dots, r^{a_n}) \in \cal D_4^n$ denoting a tuple of reflections, for $a \in \bb Z_2^n$, and $s^b = (s^{b_1},s^{b_2}, \dots , s^{b_n}) \in \cal D_4^n$ denoting a tuple of rotations, for $b \in \bb Z_4^n$.
Every element in $\cal D_4^n$ can be written uniquely in the form $r^a s^b$.
Decomposing the string $b$ into $b = b_0 + 2 b_1$ for $b_0,b_1 \in \bb Z_2^n$, we obtain the longer, and more useful, decomposition $r^a s^{b_0}s^{2b_1}$.

Let us now compute the upper central series of the group $\cal D_4^n$.
The center $\grp Z = \grpcent{\cal D_4^n}$ is exactly those elements $s^b \in \cal D_4^n$ having each entry $b_i \in \set{0,2} \subseteq \bb Z_4$.
All rotations commute with each other, and this particular subgroup of rotations is exactly the set of rotations that commute with every reflection.
Moreover, no element $r^a s^b$ with $a \neq 0$ can commute with every rotation since $s r s^{-1} = rs^{-2}$.
From the decomposition $r^a s^{b_0} s^{2b_1}$, we see that elements of $\cal D_4^n$ are mapped to the coset $r^a s^{b_0} \grp Z$ under the quotient map.
Hence, the quotient $\grp A = \cal D_4^n / \grp Z$ is isomorphic to $\bb F_2^{2n}$ under the map $r^a s^{b_0} \grp Z \mapsto (a,b_0)$.
The center $\grp Z$ is isomorphic to $\bb F_2^n$ under the map $s^{2b_1} \mapsto b_1$.
Thus the quotient is abelian and no further KPL recursion is necessary.
Take special note that the center is an \textit{elementary} $2$-group.

We consider the following projective representation of $\cal D_4^n$
\begin{equation}
    \begin{aligned}
        R : \cal D_4^n &\to \grp U(\cal H), \\
        r^a s^b &\mapsto X(a)S(b) = \bigotimes_{j = 1}^n X^{a_j} S^{b_j} \in \XS(n),
    \end{aligned}
\end{equation}
with $\XS(n)$ the group of $n$-qubit $\XS$-strings and $\cal H$ an $n$-qubit space.
This is indeed a projective representation, and not an ordinary representation, as $XS^\dagger XS = -iZ$.
We assume that, for some subgroup $\grp H \subgroupeq \cal D_4^n$, we have access to copies of a state $\ket{\Psi}$ such that
\begin{equation}\label{eq:statehsp-d4}
    \begin{aligned}
        R(h) \ket{\Psi} =  e^{i\pi k_h/4}\ket{\Psi}, & \; h\in \grp H \\
        |\bra{\Psi} R(g) \ket{\Psi}| \leq 1 - \varepsilon,& \; g \notin \grp H,
    \end{aligned}
\end{equation}
for $k_h \in \mathbb{Z}$.
In words, we require $\ket{\Psi}$ to be uniquely stabilized by $R(\grp H)$, up to a phase.
This is almost a Ray-StateHSP as in \Cref{def:ray-StateHSP}, but the representation in this case is projective and not ordinary.
To promote this to an ordinary representation, we consider the ordinary representation $R^{\otimes 8} : \cal D_4^n \to \XS(8n)$ defined by
\begin{equation}\label{eq:de-sign-xs}
    \begin{aligned}
        r^as^b \overset{R^{\otimes 8}}{\mapsto } X^{\otimes 8}(a)S^{\otimes 8}(b) = \bigotimes_{j = 1}^n (X^{a_j} S^{b_j})^{\otimes 8}.
    \end{aligned}
\end{equation}
This is an ordinary representation because the cocycle $c$ satisfying $R(g)R(h) = c(g,h)R(gh)$ has image in $\langle i I\rangle$.
The state $\ket{\Psi}^{\otimes 8}$ is an honest stabilizer state of $\grp H$ under the representation $R^{\otimes 8}$ by the equality
\begin{equation}
    \begin{aligned}
        R^{\otimes 8}(h) \ket{\Psi}^{\otimes 8} = e^{i8\pi k_h/4} \ket{\Psi}^{\otimes 8} = \ket{\Psi}^{\otimes 8}, \; h\in \grp H.
    \end{aligned}
\end{equation}
The gap is not only maintained but also boosted, with
\begin{equation}
    \begin{aligned}
        |\bra{\Psi}^{\otimes 8} R^{\otimes 8}(g) \ket{\Psi}^{\otimes 8}| \leq (1 - \varepsilon)^8, \; g \notin \grp H.
    \end{aligned}
\end{equation}
Thus, under this new representation, we have a proper StateHSP instance.
One can show that $R^{\otimes 8}$ is an embedding of $\cal D_4^n$ into the group $\XS(8n)$.
For ease of exposition we will henceforth identify elements of $\cal D_4^n$ with their image under $R^{\otimes 8}$.

Before continuing, we should remark on $\varepsilon$.
While we typically assume that we are given the $\varepsilon$ promise, when $\ket{\Psi}$ is the unique state stabilized, up to phase, by $R(\grp H)$, we have an \textit{a priori} guarantee of a gap.
Under this assumption, we can always take $\varepsilon = 1 - 2^{-1/2}$.
The following quantization lemma establishes the result.
\begin{ilem}\label{lem:xs-quantization-lemma}
    Let $\ket{\Psi} \in \cal H$ be the unique state stabilized, up to phase, by a subgroup $\grp H' \subgroupeq \XS(n)$.
    Then for all $X(a)S(b) \in \XS(n)$, we have
    \begin{equation}
        \begin{aligned}
            |\bra{\Psi} X(a)S(b) \ket{\Psi}|^2 \in \set{0, 1, 2^{-1}, 2^{-2}, \dots}.
        \end{aligned}
    \end{equation}
    In particular, every element $X(a)S(b)$ that does not stabilize $\ket{\Psi}$ up to phase satisfies the gap inequality
    \begin{equation}
        \begin{aligned}
            |\bra{\Psi} X(a)S(b) \ket{\Psi}| \leq 1 - \varepsilon
        \end{aligned}
    \end{equation}
    with $\varepsilon = 1 - 2^{-1/2}$.
\end{ilem}
\begin{proof}
    This is a special case of \Cref{cor:xdiag-quantization}, which we prove in \Cref{sssec:generalized-phase-states}.
    We defer the proof until then.
\end{proof}

What remains is to establish that we can efficiently implement all of the sampling procedures assumed in \Cref{thm:efficient-nil-2-StateHSP}.
This breaks into three distinct procedures: center sampling $\cal D_4^n$ with $\ket{\Psi}^{\otimes 8}$, Fourier sampling $\grp A = \cal D_4^n / \grp Z$ using the labeled post-measurement states, and Fourier sampling $\grp B_x$ to learn the lift.
Here we distinguish between Fourier sampling and center sampling: using center sampling to refer to the case where we need a useful post-measurement state and Fourier sampling to mean that our only goal is to solve an abelian State/EnsembleHSP.

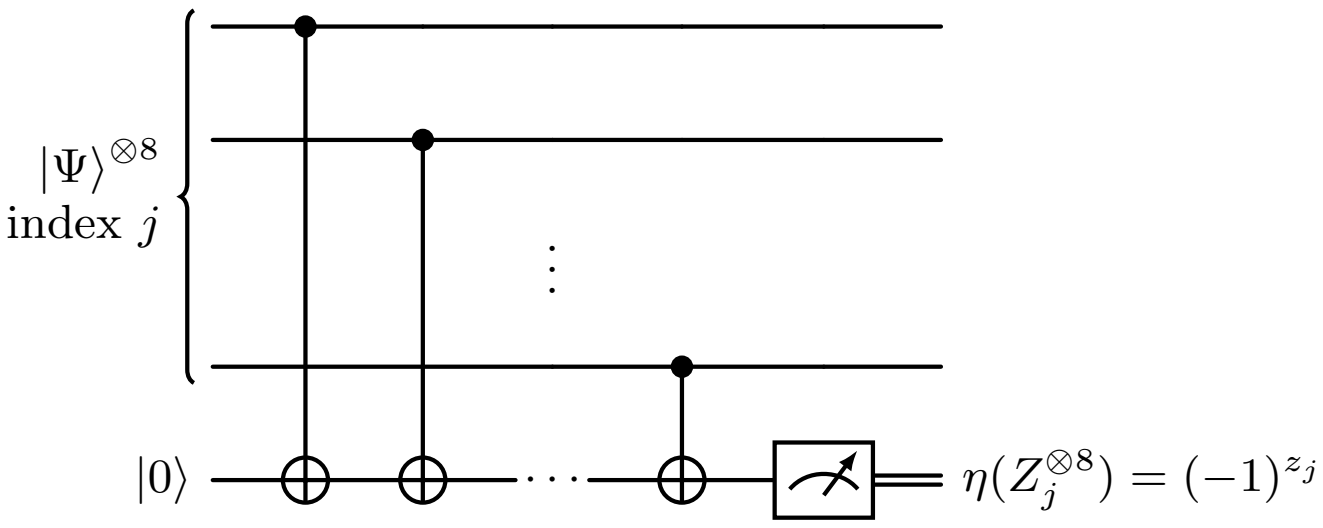
\begin{figure}[H]
    \begin{centering}
        \begin{quantikz}[row sep={0.75cm,between origins}, column sep=0.45cm]
        \lstick[4]{\begin{tabular}{@{}r@{}}$\ket{\Psi}^{\otimes 8}$\\ \small index $j$\end{tabular}}
                            & \ctrl{4} & & & & & \\
                            & & \ctrl{3} & & & & \\
        \setwiretype{n}     & & & \vdots & & & \\
                            & & & & \ctrl{1} & & \\
        \lstick{$\ket{0}$}  & \targ{} & \targ{} & \push{\,\cdots\,} & \targ{} & \meter{} & \setwiretype{c} \rstick{$\eta(Z_j^{\otimes 8}) = (-1)^{z_j}$}
        \end{quantikz}
    \end{centering}
    \caption{Circuit for center sampling $\cal D_4^n$, measuring $Z_j^{\otimes 8}$ on each index $j$.}
    \label{fig:center-sampling-D4}
\end{figure}

Under $R$, the image of $\grp Z$ is the Pauli $Z$ group, so its image under $R^{\otimes 8}$ is $Z^{\otimes 8}(n) \subgroupeq S^{\otimes 8}(n) \subgroupeq \XS(8n)$.
We can center sample $\cal D_4^n$ by measuring $Z_j^{\otimes 8}$ on each of the $n$ indices $j$ of $\ket{\Psi}^{\otimes 8}$ as depicted in \Cref{fig:center-sampling-D4}.
This gives us a central character $\eta$ and a post-measurement state $\ket{\Phi_\eta} = \Pi_\eta \ket{\Psi}^{\otimes 8}/\sqrt{q_{\Psi^{\otimes 8}}(\eta)}$.
The character $\eta$ is determined by the values $\eta(Z_j^{\otimes 8}) = (-1)^{z_j}$ for $z_j \in \set{0,1}$ the measurement outcome.

Each labeled post-measurement state $(\eta_i, \ket{\Phi_{\eta_i}})$ is a projective stabilizer state of some $\grp K_{\eta_i} \subgroupeq \grp A = \cal D_4^n / \grp Z$ under a projective representation we denote by
\begin{equation}
    \begin{aligned}
        D_{\eta_i} : \grp A \to \grp U(\Pi_{\eta_i} \cal H^{\otimes 8}).
    \end{aligned}
\end{equation}
Implementing this representation is quite simple, with
\begin{equation}
    D_{\eta_i}(X^{\otimes 8}(a)S^{\otimes 8}(b_0) \grp Z) \Pi_{\eta_i} = X^{\otimes 8}(a)S^{\otimes 8}(b_0) \Pi_{\eta_i},
\end{equation}
as in \Cref{rmk:all-just-tensor-powers}.
After assembling $m$-many such post-measurement states into a neutral collection $\bm \eta$, as described in \Cref{sssec:learning-projection}, we obtain an honest stabilizer state $\ket{\Phi_{\bm \eta}}$ of the group $\grp L \subgroupeq \grp A$ under the ordinary representation
\begin{equation}
    \begin{aligned}
        D_{\boldsymbol{\eta}} : \grp A &\to \grp{U}(\Pi_{\boldsymbol{\eta}}\cal H^{\otimes 8m}) \\
        X^{\otimes 8}(a)S^{\otimes 8}(b_0)\grp Z &\mapsto \bigotimes_{i = 1}^m D_{\eta_i}(X^{\otimes 8}(a)S^{\otimes 8}(b_0)\grp Z).
    \end{aligned}
\end{equation}
For any $\ket{\Phi} \in \Pi_{\bm\eta} \cal H^{\otimes 8m}$, this representation acts by
\begin{equation}
    \begin{aligned}
        D_{\bm\eta}(X^{\otimes 8}(a)S^{\otimes 8}(b_0)\grp Z)\ket{\Phi} &= X^{\otimes 8m}(a)S^{\otimes 8m}(b_0)\ket{\Phi}.
    \end{aligned}
\end{equation}
This equation makes concrete what the algebra abstracts.
As we will see, beneath all of the representations and exact sequences, all of the measurement circuits are composed of Clifford gates, single qubit Pauli measurements, and classical feed-forward, at least in this case.
In keeping with this trend, we will make use of the following simple gadget multiple times throughout the remainder of the proof.
The gadget is substantially similar to a procedure in \cite{Arunachalam_TQC_2023_learning_phase_states} for learning phase states.

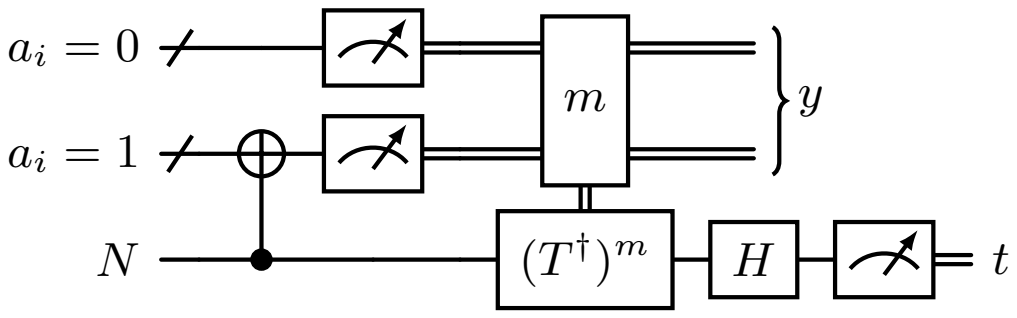
\begin{figure}[H]
    \centering
    \begin{quantikz}[row sep={0.7cm,between origins}, column sep=0.25cm]
    \lstick{$a_i = 0$}     & \qwbundle{} &           & \meter{} & \setwiretype{c} & \gate[2]{m} & \rstick[2]{$y$} \\
    \lstick{$a_i = 1$}     & \qwbundle{} & \targ{}   & \meter{} & \setwiretype{c} &             & \\
    \lstick{$N$}           &             & \ctrl{-1} &          &                 & \gate{(T^\dagger)^{m}}\wire[u][1]{c} & \gate{H} & \meter{} & \setwiretype{c} \rstick{$t$}
    \end{quantikz}
    \caption{The XS measurement gadget of \Cref{lem:xs-gadget}. The CNOT fans out from qubit $N$ to the other qubits $i < N$ with $a_i = 1$; the classical box computes $m$ from $y$ and $b$.}
    \label{fig:xs-gadget}
\end{figure}

\begin{ilem}[$\XS$ Gadget]\label{lem:xs-gadget}
    Let $X(a)S(b) \in \XS(N)$ with $a \neq 0$.
    For sake of exposition, assume that the first $N_0$ entries of $a$ are $0$ and the last $N_1 = N-N_0$ entries are $1$.
    Let $y \in \bb F_2^{N-1}$ and $t \in \bb F_2$ be the measurement outcomes of the circuit in \Cref{fig:xs-gadget} and define $m = \sum_{i = N_0 + 1}^{N - 1} b_i(2y_i - 1) - b_N$.
    Setting
    \begin{equation}
        \begin{aligned}
            \lambda = (-1)^t i^{\sum_{i = 1}^{N_0} b_i y_i}e^{i\pi \sum_{i = N_0 + 1}^N b_i / 4},
        \end{aligned}
    \end{equation}
    the following hold.
    \begin{enumerate}
        \item For every input state, $\lambda$ has the distribution of a projective measurement of $X(a)S(b)$.\label{item:xs-dist}
        \item \label{item:free-z-measurement} For every $c \in \bb F_2^N$ orthogonal to $a$ and every input state, the value $(-1)^{\sum_{i = 1}^{N - 1} c_i y_i}$ has the same distribution as a $Z(c)$ jointly with \Cref{item:xs-dist}.
        \item \label{item:no-free-xs-lunch} The circuit is Clifford with classical feed-forward if and only if $\sum_{i = N_0+1}^N b_i$ is even.
    \end{enumerate}
\end{ilem}
\begin{proof}
    This is a special case of \Cref{lem:xdiag-gadget} which we prove in full later.
\end{proof}

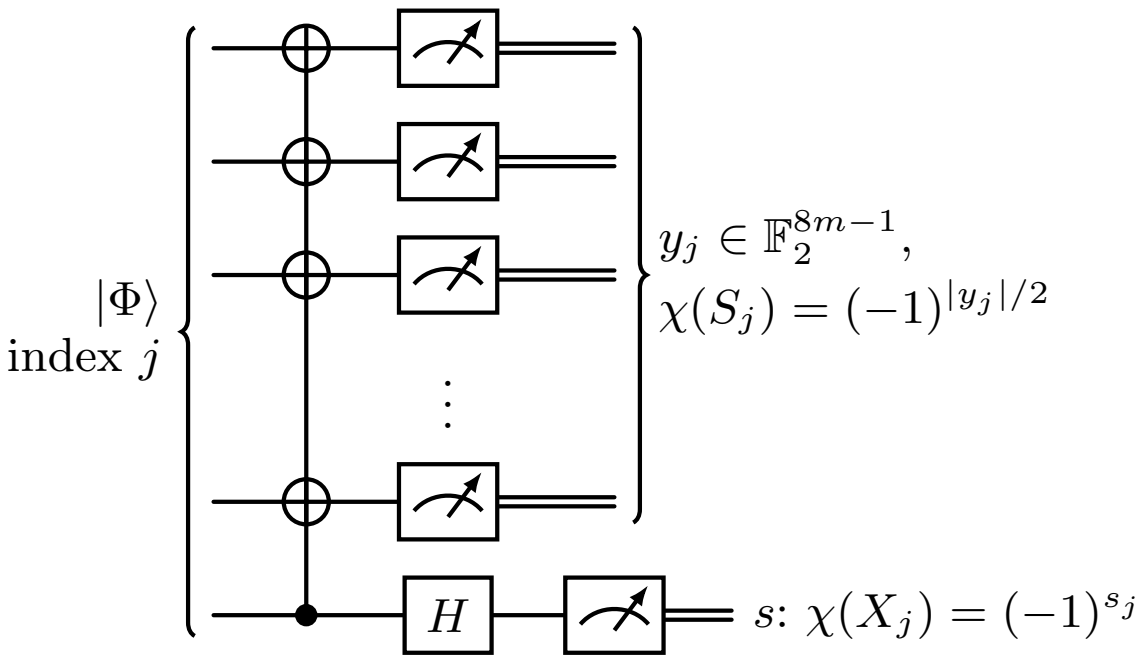
\begin{figure}[H]
    \centering
    \begin{quantikz}[row sep={0.75cm,between origins}, column sep=0.45cm]
    \lstick[6]{\begin{tabular}{@{}r@{}}$\ket{\Phi}$\\ \small index $j$\end{tabular}}
                      & \targ{}   & \meter{} & \setwiretype{c} \rstick[5]{\begin{tabular}{@{}l@{}}$y_j\in\bb F_2^{8m-1}$,\\[2pt] $\chi(S_j)=(-1)^{|y_j|/2}$\end{tabular}} \\
                      & \targ{}   & \meter{} & \setwiretype{c} \\
                      & \targ{}   & \meter{} & \setwiretype{c} \\
    \setwiretype{n}   &           & \vdots   & \\
                      & \targ{}   & \meter{} & \setwiretype{c} \\
                      & \ctrl{-5} & \gate{H} & \meter{} & \setwiretype{c} \rstick{$s$:\ $\chi(X_j)=(-1)^{s_j}$}
    \end{quantikz}
    \caption{Circuit for Fourier sampling $\grp A = \cal D_4^n / \grp Z$. $8nm$-qubit input state $\ket{\Phi_{\boldsymbol{\eta}}}$, with $8m$ qubits per index $j$, assembled from a neutral collection of $m$ states on $8n$ qubits. Post measurement state is discarded. Here we denote the cosets $X_j^{\otimes 8}\grp Z, S_j^{\otimes 8} \grp Z$ by $X_j,S_j$ for reasons of space.}
    \label{fig:fourier-sampling-D4}
\end{figure}

Fourier sampling $\grp L \subgroupeq \grp A$ can be implemented using the gadget of \Cref{lem:xs-gadget}.
The specific circuit is given \Cref{fig:fourier-sampling-D4}.
The critical point that makes everything work in this case is neutrality: $\ket{\Phi_{\bm \eta}}$ lies in the $+1$ eigenspace of $Z_j^{\otimes 8m}$ for every index $j$, and on that eigenspace $S_j^{\otimes 8m}$ acts on $\ket{x}$ by the sign $(-1)^{|x|/2}$ and commutes with $X_j^{\otimes 8m}$.
On the $-1$ eigenspace, which is also $2^{8m-1}$-dimensional, the two anticommute.
Thus, both the $X^{\otimes 8}$ and $S^{\otimes 8}$ measurement can be completed in a single, simplified circuit.
The measurement results $(y_j, s_j) \in \bb F_2^{8m}$ determine the values that the measured character $\chi$ takes by the formulas $\chi(X_j^{\otimes 8}\grp Z) = (-1)^{s_j}$ and $\chi(S_j^{\otimes 8}\grp Z) = (-1)^{|y_j| / 2}$.
These measurements could be implemented using a Hadamard test, but this would require the use of non-Clifford $C\!S$ gates.
The price of this is that we obtain no useful post-measurement state, though in this case we have no need for such a state anyway.

The circuits described above allow us to compute $\grp C$ and $\grp L$, but we have yet to discuss the circuits necessary to learn the lift $\tau_{\grp H} : \grp L \to \grp Z / \grp C$.
Learning the lift is a sequence of Abelian StateHSPs as described in \Cref{sssec:learning-lift} with groups $\grp B_x = \grp Z\langle s(x) \rangle$ for $x$ a generator of $\grp L$.
Here, $s: \grp A \to \cal D_4^n$ is a normalized section which we have already been tacitly using: namely
\begin{equation}
    \begin{aligned}
        s(X^{\otimes 8}(a)S^{\otimes 8}(b_0)\grp Z) = X^{\otimes 8}(a)S^{\otimes 8}(b_0).
    \end{aligned}
\end{equation}
Taking $x = X^{\otimes 8}(a)S^{\otimes 8}(b_0)\grp Z$, the group $\grp B_x$ is an abelian group generated by $X^{\otimes 8}(a)S^{\otimes 8}(b_0), Z_1^{\otimes 8},\dots,Z_n^{\otimes 8}$.
Fourier sampling can thus be performed by measuring the $n + 1$ generators on each state $\ket{\Psi}^{\otimes 8}$ to learn a character $\lambda$ of $\grp B_x$.
All of these measurements commute for the same reason that $\grp B_x$ is, itself, abelian.

\begin{figure}[H]
    \centering
    \begin{quantikz}[row sep={0.75cm,between origins}, column sep=0.45cm]
    \lstick[6]{\begin{tabular}{@{}r@{}}$\ket{\Psi}^{\otimes 8}$\\ \small index $j$\\ \small $a_j = 1$\end{tabular}}
                      & \targ{}   & \meter{} & \setwiretype{c} & \gate[5]{c_j} & & & \rstick[5]{$y_j$} \\
                      & \targ{}   & \meter{} & \setwiretype{c} & & & & \\
                      & \targ{}   & \meter{} & \setwiretype{c} & & & & \\
    \setwiretype{n}   &           & \vdots   & & & & & \\
                      & \targ{}   & \meter{} & \setwiretype{c} & & & & \\
                      & \ctrl{-5} &          & & \gate{S^\dagger}\wire[u][1]{c} & \gate{H} & \meter{} & \setwiretype{c} \rstick{$t_j$}
    \end{quantikz}
    \caption{Circuit for the $a_j = 1$ case of Fourier sampling $\grp B_x$, acting on the eight qubits of index $j$ of a copy of $\ket{\Psi}^{\otimes 8}$. The classical box computes the bit $c_j = b_{0,j}|y_j| \bmod 2$ from the measured $y_j$, and the $S^\dagger$ gate is controlled on $c_j$. Post measurement state is discarded.}
    \label{fig:lift-sampling-D4}
\end{figure}
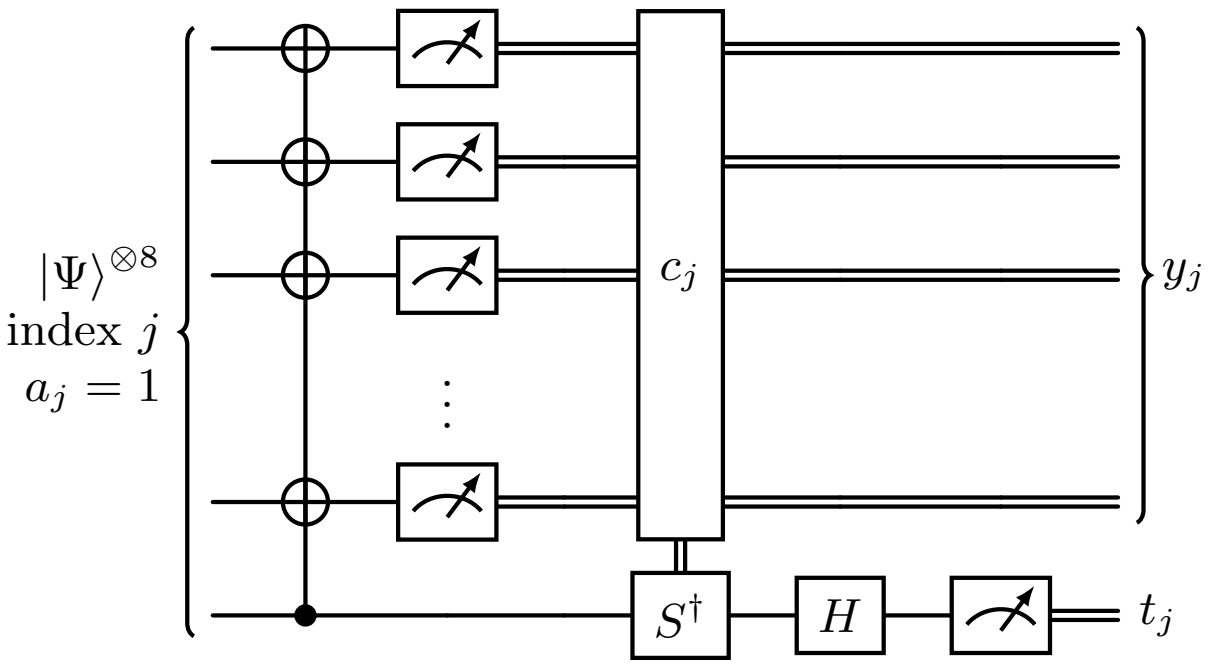

Once again, we invoke the gadget of \Cref{lem:xs-gadget}.
In this case, we want to measure $(X_j^{a_j}S_j^{b_{0,j}})^{\otimes 8}$ and $Z_j^{\otimes 8}$ on every $8$-qubit index $j$ of $\ket{\Psi}^{\otimes 8}$.
This only requires a single circuit, described in \Cref{fig:lift-sampling-D4}, to execute both measurements by \Cref{item:free-z-measurement} of the lemma.
For an index $j$ with $a_j = 1$, the measured values $y_j \in \bb F_2^7$ determine the value of the measured character $\lambda$ by the formula $\lambda(Z_j^{\otimes 8}) = (-1)^{|y_j|}$.
Together with $t_j$, they determine the eigenvalue $\nu_j = (-1)^{t_j + \lfloor b_{0,j}|y_j|/2\rfloor}$ of $(X_jS_j^{b_{0,j}})^{\otimes 8}$, where the floor accounts for the circuit applying only $(S^\dagger)^{c_j}$ in place of $(S^\dagger)^{b_{0,j}|y_j|}$.
For an index $j$ with $a_j = 0$, we instead measure all eight qubits in the $Z$-basis to obtain $x_j \in \bb F_2^8$, and set $\lambda(Z_j^{\otimes 8}) = (-1)^{|x_j|}$ and $\nu_j = i^{b_{0,j}|x_j|}$.
To obtain the value of the character on $X(a)S(b)$, we take the product $\lambda(X(a)S(b)) = \prod_{j = 1}^{n} \nu_j$.

Having now established that all of the sampling procedures described in \Cref{thm:efficient-nil-2-StateHSP} can be efficiently implemented in this case, we can conclude that solving the ``Projective-StateHSP'' described in \Cref{eq:statehsp-d4} is efficient.
In particular, we obtain the following result
\begin{ithm}\label{thm:d4n}
    Let $\grp H \subgroupeq \cal D_4^n$ and $\ket{\Psi}$ satisfy \Cref{eq:statehsp-d4} with gap $\varepsilon$.
    Then we can learn $\grp H$ with probability at least $1 - \delta$ using $O(n^3 \log(n/\delta)/\varepsilon)$ copies of $\ket{\Psi}$.
    Every circuit consists of $\rm{CNOT}$, $H$ and $S^\dagger$ gates, single-qubit measurements and classical feed-forward, with $O(n)$ gates per copy of $\ket{\Psi}$, and the classical computation takes time $O(n^4 \log(n/\delta)/\varepsilon)$.
\end{ithm}
\begin{proof}
    We apply \Cref{thm:efficient-nil-2-StateHSP} to the StateHSP instance $(R^{\otimes 8}, \ket{\Psi}^{\otimes 8}, \varepsilon')$, with modulus gap given by $\varepsilon'$ for $1 - \varepsilon' = (1-\varepsilon)^8$.
    The center $\grp Z$ is isomorphic to $\bb F_2^n$, so a neutral collection is formed from at most $n + 1$ blocks of length $b$ of labeled post-measurement states.
    By \Cref{cor:rbsa-constant-gap}, for a targeted constant gap of $3/4$ it suffices to take
    \begin{equation}
        \begin{aligned}
            b = \left\lceil \frac{2\ln(n + 1) + (n + 4)\ln 2}{-16\ln(1 - \varepsilon)} \right\rceil = O(n/\varepsilon),
        \end{aligned}
    \end{equation}
    so each neutral collection uses $8(n + 1)b = O(n^2/\varepsilon)$ copies of $\ket{\Psi}$.
    Since $\grp A \cong \bb F_2^{2n}$, learning $\grp L$ with failure probability $\delta/2$ requires $O(n\log(n/\delta))$ neutral collections by \Cref{lemma:learning-projection}, for a total of $O(n^3\log(n/\delta)/\varepsilon)$ copies.
    Learning $\grp C$ and each of the at most $2n$ lifts $\grp B_x$ requires $O(n\log(n/\delta)/\varepsilon)$ samples of $\ket{\Psi}^{\otimes 8}$ apiece by \Cref{thm:abelian-statehsp-alg}, since $\varepsilon' \geq \varepsilon$, which is $O(n^2\log(n/\delta)/\varepsilon)$ copies in total; the union bound is accounted for in the $\log$ factor.
    This is dominated by the previous count.

    The circuits of \Cref{fig:center-sampling-D4}, \Cref{fig:fourier-sampling-D4} and \Cref{fig:lift-sampling-D4} use at most one $\rm{CNOT}$ per qubit together with single-qubit $H$ and classically controlled $S^\dagger$ gates, so they use $O(n)$ gates per copy of $\ket{\Psi}$.
    Classically, forming a neutral collection requires computing the central labels of its $O(n^2/\varepsilon)$ samples in time $O(n)$ each and one Gaussian elimination over $\bb F_2^n$ in time $O(n^3)$, for $O(n^3/\varepsilon)$ per collection and $O(n^4\log(n/\delta)/\varepsilon)$ overall.
    The final linear algebra over $\bb F_2^{2n}$ and the $O(n)$ lifts, each a linear system of dimension $O(n)$ with $O(n\log(n/\delta)/\varepsilon)$ equations, take time $O(n^4\log(n/\delta)/\varepsilon)$.
\end{proof}

This properly generalizes the result of \cite{Lee_arXiv_2026_T_conjugated_stabilizers} to learning generic hidden subgroups of $\cal D_4^n$, with our representation only differing from theirs by a global phase.

\subsubsection{Learning XS stabilizer states~\cite{Ni_JMP_2015_noncommuting_stabilizers}}
\label{sssec:learning-xs-stabilizers}

With slight modification, the procedure in \Cref{sssec:d4n} can be applied to the group $\XS(n)$ itself, with the inclusion map into $\grp U(\cal H)$ serving as the representation.
For solving problems of interest, we will need to add a fourth phase-learning step to our algorithm which we will explain in this section.
There are two different problem that we consider in this case.
The first, which we will call $\XS$-stabilizer learning, is the problem of the same name from~\cite{Ni_JMP_2015_noncommuting_stabilizers}.
The problem of learning an $\XS$-stabilizer state $\ket{\Phi}$ given copies of $\ket{\Phi}$ is a Ray-StateHSP, with hidden subgroup $\grp H \subgroupeq \XS(n)$, of the form
\begin{equation}
    \begin{aligned}
        X(a)S(b) \ket{\Psi} = e^{ik_{a,b} \pi / 4}\ket{\Psi},& \; X(a)S(b) \in \grp H, \\
        |\bra{\Psi}X(a')S(b')\ket{\Psi}| \leq 1 - \varepsilon,& \; X(a')S(b') \notin \grp H,
    \end{aligned}
\end{equation}
under the assumption that such a group $\grp H$ exists and uniquely stabilizes $\ket{\Psi}$, up to phase.
For this reason, we can invoke \Cref{lem:xs-quantization-lemma} to obtain $\varepsilon = 1 - 2^{-1/2}$.
Here, the phases which are present in the $\cal P^S$ group of~\cite{Ni_JMP_2015_noncommuting_stabilizers} end up on the right hand side of the equation.
By raising everything in this problem to the eighth tensor power, we obtain a StateHSP
\begin{equation}
    \begin{aligned}
        g^{\otimes 8} \ket{\Psi}^{\otimes 8} &= \ket{\Psi}^{\otimes 8} && g^{\otimes 8} \in \grp H^{\otimes 8}, \\
        \bigl|\bra{\Psi}^{\otimes 8} g^{\otimes 8} \ket{\Psi}^{\otimes 8}\bigr| &\leq 2^{-4} && g^{\otimes 8} \notin \grp H^{\otimes 8},
    \end{aligned}
\end{equation}
which will learn $\grp H^{\otimes 8} \cong \grp H / \langle iI \rangle$, since $(iI)^{\otimes 8} = I$.
Because $iI$ stabilizes $\ket{\Psi}$ up to phase, $iI \in \grp H$, so $\grp H$ is the preimage of $\grp H^{\otimes 8}$ under $g \mapsto g^{\otimes 8}$.
Notably, the steps necessary for learning $\grp H^{\otimes 8}$ are identical to those described in \Cref{sssec:d4n}, so learning $\grp H$ is already efficient.

The problem as stated in~\cite{Ni_JMP_2015_noncommuting_stabilizers} requires recovering the phases.
While we could learn the phases by performing quantum phase estimation on each generator, the gadget of \Cref{lem:xs-gadget} provides a more efficient method.
Since $\ket{\Psi}$ is an eigenvector of every generator $X(a)S(b) \in \grp H$, the gadget will learn the phase exactly.
For the first time, depending on the particular values of $a$ and $b$, we will need to apply a classically controlled $T$-type operation, for reasons described in \Cref{item:no-free-xs-lunch} of the lemma.

The second problem, which we will call honest $\XS$-stabilizer learning, does not, yet, fall into the category of a StateHSP as defined in this paper.
This problem is to find a hidden subgroup $\grp H \subgroupeq \XS(n)$ given copies of a state $\ket{\Psi} \in \cal H$ that is uniquely stabilized by $\grp H$ such that 
\begin{equation}
    \begin{aligned}
        X(a)S(b) \ket{\Psi} = \ket{\Psi},& \; X(a)S(b) \in \grp H, \\
        |\bra{\Psi} X(a')S(b') \ket{\Psi}| \leq 1 - \varepsilon,& \; X(a')S(b') \notin \grp H\langle iI\rangle,
    \end{aligned}
\end{equation}
with $\varepsilon = 1 - 2^{-1/2}$ coming, again, from \Cref{lem:xs-quantization-lemma}.
Taking everything to the fourth tensor power yields a StateHSP of the form 
\begin{equation}
    \begin{aligned}
        g^{\otimes 4} \ket{\Psi}^{\otimes 4} &= \ket{\Psi}^{\otimes 4} && g^{\otimes 4} \in \grp H^{\otimes 4}, \\
        \bigl|\bra{\Psi}^{\otimes 4} g^{\otimes 4} \ket{\Psi}^{\otimes 4}\bigr| &\leq 2^{-2} && g^{\otimes 4} \notin \grp H^{\otimes 4},
    \end{aligned}
\end{equation}
with $g = X(a)S(b) \in \XS(n)$.
We can learn $\grp H^{\otimes 4}$ using circuits nearly identical to those in \Cref{sssec:d4n}, up to replacing every $8$ with a $4$.
In this case, $(iI)^{\otimes 4} = I$, so $\grp H^{\otimes 4} = (\grp H\langle iI\rangle)^{\otimes 4}$, and learning $\grp H^{\otimes 4}$ determines each generator of $\grp H$ only up to a power of $i$.
Thus, a final phase-learning step is necessary to recover $\grp H$.
This is handled by applying \Cref{lem:xs-gadget} to each generator of $\grp H \langle iI\rangle$ to learn the eigenvalue corresponding to $\ket{\Psi}$.
Unlike in the $\XS$-stabilizer case, we satisfy the conditions of \Cref{item:no-free-xs-lunch} and thus the circuit is only Clifford and classical feed-forward.
The following corollary describes the complexity of $\XS$ stabilizer learning.

\begin{icor}\label{cor:xs-learning}
    Given copies of an $\XS$-stabilizer state $\ket{\Psi}$ on $n$ qubits, we can learn its stabilizer group, including phases, and hence $\ket{\Psi}$ up to a global phase, with probability at least $1 - \delta$ using $O(n^3\log(n/\delta))$ copies of $\ket{\Psi}$ and classical computation in time $O(n^4\log(n/\delta))$.
    The circuits are as in \Cref{thm:d4n}, except that the final phase learning step uses $n$ further copies and at most $n$ classically controlled single-qubit $T$-type gates.
\end{icor}
\begin{proof}
    By \Cref{lem:xs-quantization-lemma}, $\varepsilon = 1 - 2^{-1/2}$, so $-16\ln(1 - \varepsilon) = 8\ln 2$ and $b = \lceil n/8 + 1/2 + \tfrac{1}{4}\log_2(n + 1)\rceil$ in \Cref{thm:d4n}.
    The phase of each of the $n$ learned generators is then obtained exactly from a single copy of $\ket{\Psi}$ by \Cref{lem:xs-gadget}, since $\ket{\Psi}$ is an eigenvector of each generator; by \Cref{item:no-free-xs-lunch}, this requires a classically controlled $T$-type gate only when $\sum_{i = N_0 + 1}^N b_i$ is odd.
\end{proof}

\subsection{Algorithmic primitives to learn hidden subgroup coordinates --- nil-$k$ groups}
\label{ssec:nil-k}

At this stage, we have detailed the process of solving StateHSP instances for nil-2 groups with central subgroups of constant exponent efficiently (\Cref{ssec:nil-2}). Further, we have discussed relevant examples in StateHSPs for $\cal D_4^n$ (\Cref{sssec:d4n}) as well as framing the task of learning $\XS$ stabilizer states as a nil-2 StateHSP (\Cref{sssec:learning-xs-stabilizers}). We now discuss the more general case of StateHSPs over nil-$k$ groups $\grp G$ for $k = O(1)$ where the $(k-1)$st center of $\grp G$ has constant exponent. In particular, in this section we show the following:

\begin{infthm}{thm:efficient-nil-k-StateHSP}{Efficient algorithm for StateHSPs over Nil-$k$ groups, informal}
    Let $\grp G$ have a central series of constant length $k$ whose penultimate term has constant exponent. Then StateHSPs over $\grp G$ with gap $\varepsilon$ can be solved with probability at least $1-\delta$ using $\rm{poly}(\log|\grp G|, 1/\varepsilon, \log(1/\delta))$ copies and classical time.
\end{infthm}

\begin{figure}[t]
\centering
\providecommand{\grp}[1]{#1}
\definecolor{kplgray}{HTML}{4D4D4D}
\definecolor{kplblue}{HTML}{0072B2}
\definecolor{kplorange}{HTML}{E69F00}
\definecolor{kplpurple}{HTML}{CC79A7}
\definecolor{kplgreen}{HTML}{009E73}
\begin{tikzpicture}[
  >=stealth,
  box/.style={draw=#1!85!black, fill=#1!12, line width=0.6pt, rounded corners=2pt,
              align=center, inner sep=2pt, minimum height=7.5mm, font=\footnotesize},
  box/.default=kplgray,
  arr/.style={->, line width=0.6pt, draw=#1!85!black},
  arr/.default=kplgray,
  lab/.style={font=\tiny, text=#1!85!black, inner sep=1pt},
  lab/.default=kplgray,
]
  \node[lab, anchor=south] at (0,0.55)    {descend: aggregate};
  \node[lab, anchor=south] at (2.95,0.55) {kernels};
  \node[lab, anchor=south] at (5.85,0.55) {ascend: lift, reconstruct};

  \node[box=kplgray,   text width=21mm] (L1) at (0,0)
       {copies of $\lvert\Psi\rangle$\\[-2pt]{\tiny $\mathcal S_0$ on $\grp G_0=\grp G$}};
  \node[box=kplblue,   text width=17mm] (M1) at (2.95,0)
       {learn $\grp C_0$\\[-2pt]{\tiny labels on $\grp A_0$}};
  \node[box=kplgreen,  text width=23mm] (R1) at (5.85,0)
       {$\grp H=\grp H_0$\\[-2pt]{\tiny $\langle \grp C_0,\,z_x s_0(x)\rangle$}};

  \node[box=kplorange, text width=21mm] (L2) at (0,-1.75)
       {$\mathcal S_1$ on $\grp G_1$\\[-2pt]{\tiny $\grp G_1=\grp G_0/\grp A_0$}};
  \node[box=kplblue,   text width=17mm] (M2) at (2.95,-1.75)
       {learn $\grp C_1$\\[-2pt]{\tiny labels on $\grp A_1$}};
  \node[box=kplgreen,  text width=23mm] (R2) at (5.85,-1.75)
       {$\grp H_1$\\[-2pt]{\tiny $\langle \grp C_1,\,z_x s_1(x)\rangle$}};

  \node (Ld) at (0,-2.85)    {$\vdots$};
  \node (Rd) at (5.85,-2.85) {$\vdots$};

  \node[box=kplorange, text width=21mm] (L3) at (0,-4.0)
       {$\mathcal S_{k-2}$ on $\grp G_{k-2}$};
  \node[box=kplblue,   text width=17mm] (M3) at (2.95,-4.0)
       {learn $\grp C_{k-2}$\\[-2pt]{\tiny labels on $\grp A_{k-2}$}};
  \node[box=kplgreen,  text width=23mm] (R3) at (5.85,-4.0)
       {$\grp H_{k-2}$\\[-2pt]{\tiny $\langle \grp C_{k-2},\,z_x s_{k-2}(x)\rangle$}};

  \node[box=kplorange, text width=21mm] (L4) at (0,-5.75)
       {$\mathcal S_{k-1}$ on $\grp G_{k-1}$\\[-2pt]{\tiny abelian}};
  \node[box=kplblue,   text width=17mm] (M4) at (2.95,-5.75)
       {Fourier\\[-2pt] sample $\grp G_{k-1}$};
  \node[box=kplgreen,  text width=23mm] (R4) at (5.85,-5.75)
       {$\grp H_{k-1}$};

  \foreach \i/\t in {1/0, 2/1, 3/k-2} {
    \draw[arr=kplblue] (L\i.east) -- node[lab=kplblue, above] {$\eta$} (M\i.west);
    \draw[arr=kplblue] (M\i.east) -- node[lab=kplblue, above] {$\grp C_{\t}$} (R\i.west);
  }
  \draw[arr=kplblue] (L4.east) -- (M4.west);
  \draw[arr=kplblue] (M4.east) -- (R4.west);

  \draw[arr=kplorange] (L1.south) -- node[lab=kplorange, right, align=left]
       {\textsf{RBSA}, $\pi=\frac{1}{2}$ (real-part), \\ $\pi=1$ (modulus)\\ $q_0b_0$ copies each} (L2.north);
  \draw[arr=kplorange] (L2.south) -- (Ld.north);
  \draw[arr=kplorange] (Ld.south) -- (L3.north);
  \draw[arr=kplorange] (L3.south) -- node[lab=kplorange, right, align=left]
       {\textsf{RBSA}, $\pi=1$\\ modulus $\le\tfrac14$} (L4.north);

  \draw[arr=kplgreen] (R2.north) -- node[lab=kplgreen, left, align=right]
       {lift $\tau_{\grp H_0}$ on\\ $\grp L_0=\grp H_1$} (R1.south);
  \draw[arr=kplgreen] (Rd.north) -- (R2.south);
  \draw[arr=kplgreen] (R3.north) -- (Rd.south);
  \draw[arr=kplgreen] (R4.north) -- node[lab=kplgreen, left, align=right]
       {lift $\tau_{\grp H_{k-2}}$ on\\ $\grp L_{k-2}=\grp H_{k-1}$} (R3.south);
\end{tikzpicture}
\caption{The KPL recursion along a central series $\grp G=\grp G_0\to\grp G_1\to\cdots\to\grp G_{k-1}$, with
$\grp G_{t+1}=\grp G_t/\grp A_t$ and $\grp G_{k-1}$ abelian. \emph{Descending} (orange): at layer $t$, center sampling
on $\grp A_t$ gives labels $\eta$, which learn the kernel $\grp C_t=\grp H_t\cap\grp A_t$ (blue); on fresh samples, \textsf{RBSA} turns the labeled post-measurement states into a labeled ensemble $\mathcal S_{t+1}$ for $\grp G_{t+1}$ with hidden subgroup $\grp L_t=\pi_t(\grp H_t)$. Layer 0 keeps random half-subsets (real-part gap only); later layers use whole blocks,
since every aggregated source has modulus $\le\frac14$. \emph{Base}: $\grp G_{k-1}$ is abelian, and Fourier sampling
returns $\grp H_{k-1}$. \emph{Ascending} (green): the lift $\tau_{\grp H_t}$, learned on the abelian subgroups
$\grp A_t\langle s_t(x)\rangle$, combines $\grp L_t=\grp H_{t+1}$ with $\grp C_t$ into
$\grp H_t=\langle\grp C_t,\,z_xs_t(x)\rangle$ (green), ending at $\grp H_0=\grp H$.}
\label{fig:kpl-recursion}
\end{figure}
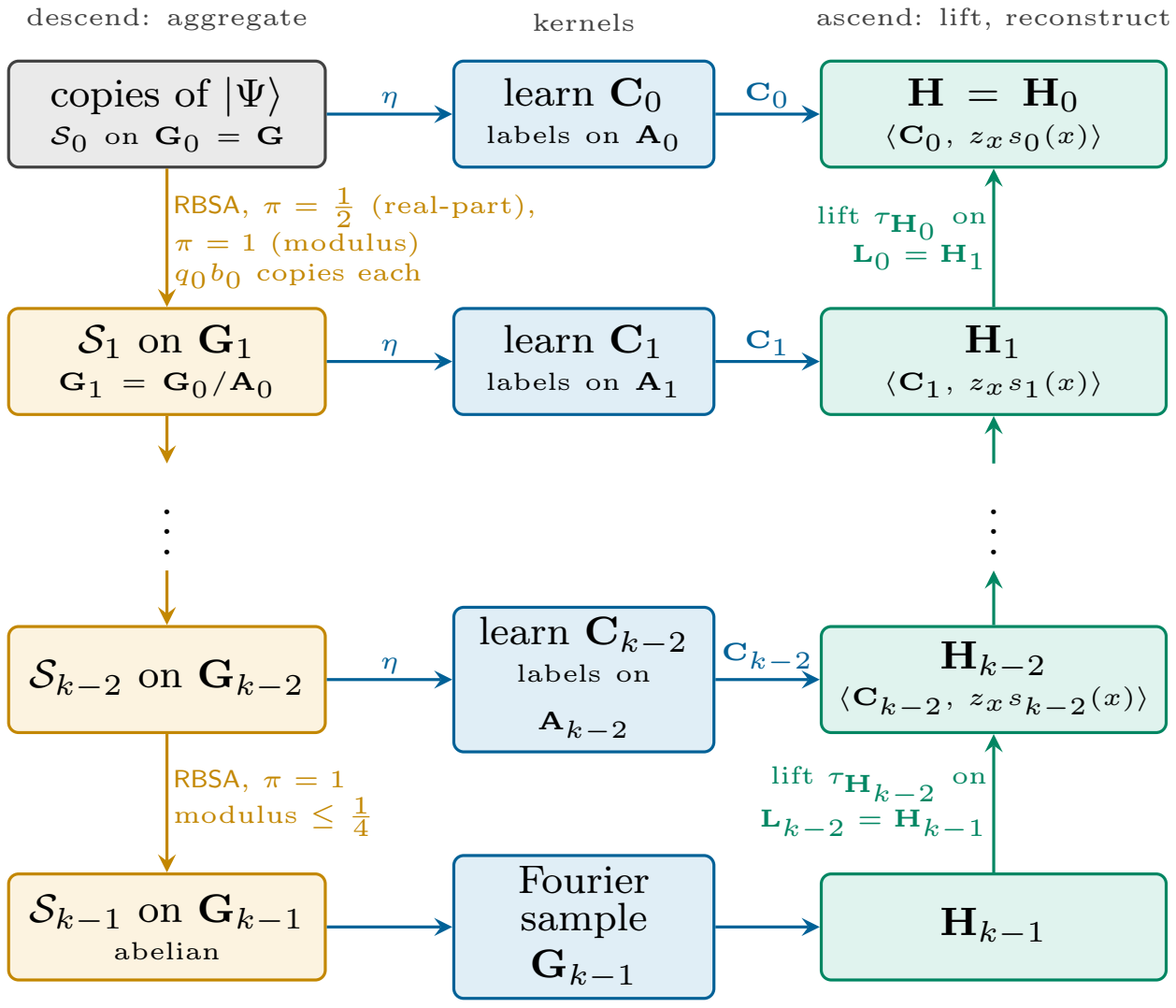

In essence, our algorithm utilizes the basic structure of the nil-2 StateHSP algorithm while recursing (\Cref{fig:kpl-recursion}) on a central series of $\grp G$ of constant length whose penultimate term has constant exponent (\Cref{ssec:nil-k-overview}).
\begin{equation}
    1 = \grp N_0 \triangleleft \grp N_1 \triangleleft \dots \triangleleft \grp N_k = \grp G.
\end{equation}
At layer-$t$ of our learning algorithm, for $0 \leq t \leq k-1$ we define 
\begin{gather}
    \grp G_t := \grp G/\grp N_t, \\ \grp A_t := \grp N_{t+1} / \grp N_t \leq \grpcent{\grp G_t} \\
    \pi_t : \grp G_t \to \grp G_{t+1}, \quad \grp G_{t+1} := \grp G_t / \grp A_t,
\end{gather}
and also define a section $s_t : \grp G_{t+1} \to \grp G_t$ of $\pi_t$.
Further,
\begin{equation}
    \begin{aligned}
        \grp H_0 &:= \grp H ,\\
        \grp H_t &:= \pi_{t-1}(\grp H_{t-1}),
    \end{aligned}
\end{equation}
or in other words, $\grp H_t$ is the projection of the original hidden subgroup $\grp H$ in $\grp G_t$.
At layer-$0$, we start with an EnsembleHSP instance $(\cal S_0, \kappa)$ where $\cal S_0$ is a source for identical copies $\ket{\Psi}$ and an ordinary representation $R$ for $\grp G_0 := \grp G/\grp Z_0 = \grp G$, and $\kappa$ is the real-part gap (Eq.~\eqref{eq:real-part-gap-promise}).
This is our initial StateHSP instance.
In general, at layer-$t$ for $0 < t \leq k-1$, we will have an EnsembleHSP instance $(\cal S_t, \varepsilon_t = 3/4)$ where $\cal S_t$ is a source for i.i.d. samples $(\lambda^{(t)}, \ket{\Phi_\lambda^{(t)}}, D_\lambda^{(t)})$ for $\lambda^{(t)}$ neutral collection labels and $\ket{\Phi_\lambda^{(t)}}$ and $D_\lambda^{(t)}$ states and ordinary representations of $\grp G_t$, respectively, obtained via \textsf{RBSA} (\Cref{alg:rbsa}).
Further, given $\textsf{RBSA}$ guarantees we have a constant, modulus gap promise for every $t > 0$, we set the gap $\varepsilon_t = 3/4$.
Much like the nil-2 setting, we can define the kernel $\grp C_t$, projection $\grp L_t$, and lift $\tau_{\grp H_t}$ as
\begin{gather}
    \grp C_t := \grp H_t \cap \grp A_t \\
    \grp L_t := \pi_t(\grp H_t) =: \grp H_{t+1}
\end{gather}
\begin{equation}
    \begin{aligned}
        \tau_{\grp H_t} : \grp L_t \to \grp A_t / \grp C_t, \\
    x \mapsto z_x\grp C_t, \quad z_x \in \grp A_t,\ z_xs_t(x) \in \grp H_t
    \end{aligned}
\end{equation}

and solve EnsembleHSPs to learn each component.
Finally, when $t = k-1$, by definition we know that the task of learning $\grp H_t \leq \grp G_t$ is an abelian EnsembleHSP, which can be solved efficiently by \Cref{thm:abelian-ensembleHSP}.
With this, we present our algorithm in full-generality.

\begin{boxedalgorithm}{$\textsf{KPL}(t,\ \mathcal S_t,\ \kappa_t,\ \varepsilon_t,\ \delta_t)$: StateHSP for nil-$k$ groups}
\label{alg:learn}
\begin{algorithmic}[1]
\Require  Fixed data: $\grp G$, a central series $1=\grp N_0\triangleleft \grp N_1\triangleleft\cdots\triangleleft \grp N_k=\grp G$ with $\grp N_{k-1}$ of constant exponent, and for each $0\le t\le k-1$: $\grp G_t:=\grp G/ \grp N_t$, $\grp A_t:=\grp N_{t+1}/\grp N_t \leq \grpcent{\grp G_t}$, the quotient map $\pi_t:\grp G_t\to \grp G_{t+1}=\grp G_t/\grp A_t$, and a section $s_t$ of $\pi_t$. \\
Inputs: a level $0\le t\le k-1$; a source $\cal S_t$ of i.i.d.\ samples $(\lambda^{(t)}, \ket{\Phi_\lambda^{(t)}}, D_\lambda^{(t)})$, each
fixed by $\grp H_t$ (the image of $\grp H$ in $\grp G_t$) under an ordinary representation $D_\lambda$ of $\grp G_t$, with real-part
gap $\kappa_t$ and modulus gap $\varepsilon_t \in [0,1)$, i.e.\ $|\bb E_\lambda \bra{\Phi_\lambda} D_\lambda(g) \ket{\Phi_\lambda}| \leq \mu_t := 1 - \varepsilon_t$ for all $g \notin \grp H_t$ ($\varepsilon_t = 0$: no modulus promise); a failure probability $\delta_t$.

\Ensure  Generators of $\grp H_t$.
\Statex \textit{Top-level call:} $\textsf{KPL}(0,\ \text{copies of }\ket\Psi,\ \varepsilon,\ \varepsilon,\ \delta)$, as a modulus gap $\varepsilon$ implies a real-part gap of at least $\varepsilon$.
\Statex
\Statex \textbf{BASE CASE}
\If{$t=k-1$}                                                          \Comment{base case: $\grp G_{k-1}$ is abelian}
  \State Learn $\grp H_{k-1}$ by abelian Fourier sampling on $\mathcal S_{k-1}$ (gap $\kappa_t$), failure probability $\delta_t$
  \State \Return its generators
\EndIf
\Statex
\Statex \textbf{KERNEL}
\State Center-sample $\grp A_t$ on samples from $\mathcal S_t$, keeping labels $\eta$ and
       post-measurement states
\State From the labels, learn $\grp C_t:=\grp H_t\cap \grp A_t$ as an abelian EnsembleHSP on $\mathcal S_t|_{\grp A_t}$ (gap $\kappa_t$),
       failure probability $\delta_t/3$
\Statex
\Statex \textbf{PROJECTION}
\Statex \textit{Here $q_t$ and $\cal A$ are the block count and \textsf{RecurseZeroSum} finder for $\grp C_t^\perp$.}
\If{$\varepsilon_t=0$}
  \State $(p,b)\gets\big(\tfrac12,\ \lceil4\ln(4q_t\sqrt{|\grp A_t|})/\kappa_t\rceil\big)$  \Comment{real-part gap only}
\Else
  \State $(p,b)\gets\big(1,\ \lceil\ln(4q_t\sqrt{|\grp A_t|})/\ln(1/\mu_t)\rceil\big)$      \Comment{modulus promise}
\EndIf

\State $\mathcal S_{t+1}\gets\textsf{RBSA}(q_t,b,p,\cal A)$ on fresh samples from $\mathcal S_t$
       \Comment{EnsembleHSP over $\grp G_{t+1}$ hiding $\grp L_t:=\pi_t(\grp H_t)=\grp H_{t+1}$, modulus gap $\frac{3}{4}$}

\State $\grp L_t\gets\textsf{KPL}\big(t+1,\ \mathcal S_{t+1},\ \frac{3}{4},\ \frac{3}{4},\ \delta_t/3\big)$  \Comment{generators $x_1,\dots,x_{r_t}$}
\Statex
\Statex \textbf{LIFT}
\For{$i=1,\dots,r_t$}
  \State $\grp B^{(t)}_{x_i} \gets \grp A_t\langle s_t(x_i)\rangle$                     \Comment{abelian}
  \State Learn $\grp H_t\cap \grp B^{(t)}_{x_i}$ as an abelian EnsembleHSP on $\mathcal S_t|_{\grp B^{(t)}_{x_i}}$ (gap $\kappa_t$),
         failure probability $\delta_t/(3r_t)$
  \State Extract $h_i=z_{x_i}s_t(x_i)\in \grp H_t\cap \pi_t^{-1}(x_i)$          \Comment{$z_{x_i}$ determined modulo $\grp C_t$}
\EndFor
\Statex
\State \Return generators of $\grp C_t$, together with $h_1,\dots,h_{r_t}$  \Comment{$\grp H_t=\langle \grp C_t,h_1,\dots,h_{r_t}\rangle$}
\end{algorithmic}
\end{boxedalgorithm}

What remains to be shown is that \Cref{alg:learn} solves a StateHSP defined over an ambient group $\grp G$ with a central series of constant length $k$ whose penultimate term $\grp N_{k-1}$ has constant exponent

\begin{thm}[Efficient algorithm for StateHSP over nil-$k$ groups]
    \label{thm:efficient-nil-k-StateHSP}
    Let $\grp G$ be a finite group with a central series $\{1\} = \grp N_0 \leq \grp N_1 \leq \dots \leq \grp N_k = \grp G$ of constant length $k \geq 2$ whose penultimate term $\grp N_{k-1}$ has constant exponent.
    Let $R: \grp G \to \grp U(\cal H)$ be a unitary representation of $\grp G$.
    Let $(R, \ket{\Psi}, \varepsilon)$ for $\varepsilon > 0$ be a StateHSP instance corresponding to a hidden subgroup $\grp H \leq \grp G$.
    Assume efficient implementations of the center-sampling and Fourier-sampling primitives used by \Cref{alg:learn}.
    Then, the generators of $\grp H$ can be learned with probability at least $1 - \delta$ with
    \begin{equation}
        O\left(\log|\grp G| \cdot \prod_{i=0}^{k-2} q_ib_i \cdot (\log |\grp G| + k + \log(1/\delta)) \right),
    \end{equation}
    copies of $\ket{\Psi}$ and
    \begin{equation}
        \rm{poly}(\log|\grp G| \cdot \prod_{i=0}^{k-2} q_ib_i \cdot (\log |\grp G| + k + \log(1/\delta))),
    \end{equation}
    classical time, where $q_i$ and $b_i$ are the \textsf{RBSA} block count and block length at layer $i$.
\end{thm}

\begin{proof}
    At layer $t$, $\textsf{RBSA}$ (\Cref{alg:rbsa}) consumes $q_tb_t$ layer-$t$ samples in order to produce a neutral collection.
    Recall that $q_t$ is determined by the zero-sum finders called in $\textsf{RecurseZeroSum}$ (\Cref{alg:recursive-finder}) and $b_t$ is a function of $q_t$ (\Cref{cor:rbsa-constant-gap}).
    We then define $N_t$ to be the number of copies of $\ket{\Psi}$ that are required to produce one layer-$t$ neutral collection.
    In particular,
    \begin{equation}
        N_0 = 1, \quad N_{t+1} = N_t q_tb_t = \prod_{i=0}^t q_ib_i.
    \end{equation}
    Further, define $AEHSP(\grp G, \varepsilon, \delta)$ to be the number of copies required to solve an abelian EnsembleHSP (\Cref{thm:abelian-ensembleHSP}) over $\grp G$ with gap $\varepsilon$ and failure probability $\delta$.
    We start by accounting for the copies required to learn kernels $\grp C_t \leq \grp A_t$:
    \begin{equation}
        c_{\grp C} := \sum_{t=0}^{k-2} N_t (AEHSP(\grp A_t, \varepsilon_t, \delta_t/3)).
    \end{equation}
    Then, we account for the copies required to learn lifts $\tau_{\grp H_t}$:
    \begin{equation}
        c_{\tau_{\grp H}} := \sum_{t=0}^{k-2} N_t \left(\sum_{j=1}^{r_t} AEHSP(\grp B_{x_j}^{(t)}, \varepsilon_t, \delta_t/(3r_t))\right),
    \end{equation}
    where $r_t$ is the number of generators of $\grp L_t$.
    Finally, we must account for the base case where $t = k-1$.
    Here, given $\grp G_t$ is an abelian group by definition, the task of learning $\grp H_t \leq \grp G_t$ is an abelian EnsembleHSP.
    \begin{equation}
        c_{\rm{base}} := N_{k-1} \cdot AEHSP(\grp G_{k-1},\varepsilon_{k-1},\delta_{k-1}).
    \end{equation}
    Further, we note that
    \begin{equation}
        \varepsilon_0 = \varepsilon, \quad \varepsilon_t = 3/4, t \geq 1, \quad \delta_0 := \delta, \quad \delta_{t+1} := \delta_{t}/3,
    \end{equation}
    to ensure that the failure probability of the entire algorithm is $\delta$.
    Since $N_t \leq N_{k-1}$, $r_t \leq \log_2|\grp G|$, $\log(1/\delta_t) = \log(1/\delta) + O(t)$ and $1/\varepsilon_0 \leq b_0$, each of the three terms is within the bound below.
    Therefore, the number of copies that suffices to solve the StateHSP is
    \begin{multline}
        c_{\grp C} + c_{\tau_{\grp H}} + c_{\rm{base}} = \\ O\left(\log|\grp G| \cdot \prod_{i=0}^{k-2} q_ib_i \cdot (\log |\grp G| + k + \log(1/\delta)) \right)
    \end{multline}
    Finally, from \Cref{thm:abelian-ensembleHSP} and \Cref{lemma:recursezerosum-efficient} we know that the classical time complexity is related by a polynomial-factor to the copy complexity.
    Hence, it follows that the total time is $\rm{poly}(c_{\grp C} + c_{\tau_{\grp H}} + c_{\rm{base}})$.
    By \Cref{lemma:recursezerosum-efficient} and the choice of $b$ in \Cref{alg:learn}, $q_i = \rm{polylog}|\grp G|$ (each $\grp A_t$ with $t \leq k-2$ is a subquotient of $\grp N_{k-1}$, so it has constant exponent), $b_0 = O(\log|\grp G|/\varepsilon_0)$ and $b_i = O(\log|\grp G|)$ for $i \geq 1$, so for $k = O(1)$ both bounds are $\rm{poly}(\log|\grp G|, 1/\varepsilon_0, \log(1/\delta))$.
\end{proof}

\Cref{fig:kpl-recursion} summarizes the recursion. At each layer, center-sampling labels determine the kernel $\grp C_t$, \textsf{RBSA} turns post-measurement states into an ensemble for the next quotient, and, once the next layer has returned $\grp H_{t+1}$, the lift and \Cref{lemma:hidden-subgroup-reconstruction} recover $\grp H_t$. The copy cost is dominated by the nested \textsf{RBSA} block counts and lengths $\prod_t q_tb_t$, which is polynomial when $k = O(1)$. We now turn to an application of this recursion: learning generalized phase states.

\subsubsection{Learning generalized phase states}
\label{sssec:generalized-phase-states}

In \Cref{sssec:learning-xs-stabilizers}, we established a procedure for efficiently learning $\XS$-stabilizer states~\cite{Ni_JMP_2015_noncommuting_stabilizers}.
Such states are, up to a permutation of the qubits and a circuit of $\rm{CNOT}$ and $X$ gates, of the form $\ket{\Psi_f}\otimes\ket{0}^{\otimes(n-n_0)}$~\cite[Theorem~6]{Ni_JMP_2015_noncommuting_stabilizers}, where $\ket{\Psi_f}$ is a generalized phase state~\cite{Arunachalam_TQC_2023_learning_phase_states} on $n_0$ qubits.
In this section, we demonstrate how to learn such states efficiently.
A generalized phase state $\ket{\Psi_f}$ on $n$ qubits is a state
\begin{equation}
    \begin{aligned}
        \ket{\Psi_f} = \frac{1}{2^{n/2}}\sum_{x \in \bb F_2^n} \omega_{q}^{f(x)} \ket{x}
    \end{aligned}
\end{equation}
with $\omega_{q} = e^{2\pi i /q}$ and $f : \bb F_2^n \to \bb Z_q$ a polynomial of degree $d$.
By this, we mean a sum
\begin{equation}
    \begin{aligned}
        f(x) = \sum_{\substack{S \subseteq [n]\\|S| \leq d}} \alpha_S x^{S} = \sum_{\substack{S\subseteq[n]\\|S|\leq d}} \alpha_S \prod_{i \in S} x_i
    \end{aligned}
\end{equation}
with $\alpha_S \in \bb Z_q$ and $x_i^2 = x_i$, for all $i \in [n]$.
We will restrict ourselves to the case of $q = 2^r$ and adopt the notation $\qpoly{q}{n,d}$ from~\cite{Arunachalam_TQC_2023_learning_phase_states} for the set of polynomials of this form.
Our task is, given copies of $\ket{\Psi_f}$, to learn the phase polynomial $f$.
We shall show that this can be reduced to solving a StateHSP over a nonabelian group, which we will define later.

The set $\qpoly{q}{n,d}$ forms a $\bb Z_q$-module with basis $x^S$ for $S \subseteq [n]$ of size at most $d$.
To disambiguate affine shifts in $\bb F_2^n$ from addition of polynomials, we use the notation $x \oplus a$ to refer to the former.
Note that under this convention, $x_i \oplus 1 = 1 - x_i$.
Given $g \in \qpoly{q}{n,d}$, we write $D[g]\ket{x} = \omega_{q}^{g(x)}\ket{x}$ for $g \in \qpoly{q}{n,d}$.
We now state the main theorem for this section.

\begin{ithm}\label{thm:xdiag}
    Given copies of a generalized phase state $\ket{\Psi_f}$ for $f \in \qpoly{2^r}{n,d}$, $r \geq 2$, we can learn the phase polynomial $f$, up to its constant term and with probability at least $1-\delta$, using $2^{O(r + d)}\, n^{e(r,d)} \log(1/\delta)$ copies.
    The circuits consist of Clifford gates, $O(r n^d)$ controlled diagonal gates per copy at level $k$ of the Clifford hierarchy for $2 \leq k \leq r + d - 2$, and one classically-controlled single-qubit phase gate per gadget at level at most $r+1$.
    The classical computation takes time $2^{O(r + d)}\, n^{e(r,d) + d} \log(1/\delta)$ when $d + 2r \geq 6$.
    Here
    \begin{equation}
        \begin{aligned}
            e(r,d) &= \sum_{t=1}^{r+d-3}\min(d,t) + \min(d,\, r+d-3) + d\\
            &= \begin{cases}
                \tfrac12(d^2 + 3d - 2), & r = 2,\\
                \tfrac12 d(d + 2r - 1), & r \geq 3.
            \end{cases}
        \end{aligned}
    \end{equation}
\end{ithm}

The proof of this theorem, which we provide in full at the end of this section, has two main parts.
In the first, we reduce the problem of learning $f$ to a StateHSP instance.
This requires a fair amount of knowledge about the Clifford hierarchy, which we cover.
Along the way, we show that we can choose an ambient group for the StateHSP with nilpotency class one lower than a na\"ive choice would suggest.
This significantly reduces the copy count and yields simpler quantum gates.
The second part is to give efficient, concrete descriptions of the circuits that we need to implement \Cref{alg:learn}.
As we will see, the circuits involved are substantially similar to those in \Cref{sssec:d4n} and \Cref{sssec:learning-xs-stabilizers}, which aligns with the preceding discussion.
\begin{definition}[Shift operator and discrete derivative] \label{def:xdiag-shift-and-derivative}
    Given $a \in \bb F_2^n$, we define the \df{shift operator} $C_a : \qpoly{q}{n,d} \to \qpoly{q}{n,d}$ by $C_a g(x) = g(x \oplus a)$, with $x_i \oplus 1 = (1 - x_i)$ as described above, and the \df{discrete derivative} $\Delta_ag(x) = C_a g(x) - g(x)$.
    The shift operator preserves degree and so the discrete derivative either decreases or preserves degree.
\end{definition}
\begin{remark}[Group Conventions]
    Throughout this section we reserve $f,g,h$ for polynomials and $\phi,\psi,\theta$ for other phase functions.
    As such, we adopt the notation $F,G,H$ for group elements.
    We also employ the group commutator convention
    \begin{equation}
        [G,H] = G^{-1}H^{-1}GH.
    \end{equation}
    This is advantageous as it yields the succinct equality $GH = HG[G,H]$ with the commutator on the right instead of the left.
\end{remark}
\begin{ilem}[Commutator to Derivative]\label{lem:xdiag-comm-to-derivative}
    Given $a \in \bb F_2^n$ and $g,g' \in \qpoly{q}{n,d}$, we have
    \begin{equation}
        \begin{aligned}
            [D[g], X(a)D[g']] = D[\Delta_a g]
        \end{aligned}
    \end{equation}
    where $[D[g], X(a)D[g']]$ is the group commutator.
\end{ilem}
\begin{proof}
    We first note the equality
    \begin{equation}
        \begin{aligned}
            X(a)D[g]X(a)\ket{x} = \omega_q^{g(x \oplus a)} \ket{x}
        \end{aligned}
    \end{equation}
    making $X(a)D[g]X(a) = D[C_a g]$.
    By the equality $C_a g = \Delta_a g + g$, the result follows from a straightforward calculation
    \begin{equation}
        \begin{aligned}
            [D[g], X(a)D[g']] &= D[-g]D[-g']X(a)D[g]X(a)D[g'] \\
            &= D[-g-g' + \Delta_a g + g + g'] \\
            &= D[\Delta_a g].
        \end{aligned}
    \end{equation}
\end{proof}
\begin{ilem}\label{lem:xdiag-x-phase-forms-group}
    The set 
    \begin{equation}
        \begin{aligned}
            \grp G_{q,d} = \set{X(a)D[g] \, : \, a \in \bb F_2^n,\; g \in \qpoly{q}{n,d}}
        \end{aligned}
    \end{equation}
    is a group under matrix multiplication.
    Moreover, it is a subgroup of the group $\xdiag{r + d - 1}$ generated by $X$-type Pauli operators and diagonal elements at the $(r + d - 1)$th level of the Clifford hierarchy.
\end{ilem}
\begin{proof}
    To show that $\grp G_{q,d}$ is a group, it suffices by finiteness to show that it is closed under products.
    Computing $X(a)D[g]X(a')D[g'] = X(a+a')D[g][D[g],X(a')]D[g']$, we observe that it suffices to show that a commutator of the form $[D[g],X(a)]$ for $g \in \qpoly{q}{n,d}$ lies in $\grp G_{q,d}$.
    By \Cref{lem:xdiag-comm-to-derivative}, the commutator satisfies $[D[g],X(a)] = D[\Delta_a g]$.
    Since the discrete derivative does not increase the degree, we are done.

    To show inclusion, it suffices to check the generators.
    The operators $X(a)$ are at level $1$ and the constant terms $g(0)$ contribute a phase in $\langle e^{2\pi i / q}\rangle$, which is contained in the phase group of $\xdiag{r + d - 1}$.
    Given a monomial $g = 2^j x^S$ for $S\subseteq [n]$ with $|S| \leq d$, observe that $D[g]\ket{x} = \ket{x}$ when any of the $x_i$ for $i \in S$ are $0$, and $D[g]\ket{x} = e^{2\pi i / 2^{r - j}}\ket{x}$ otherwise.
    So $D[g]$ is a $C^{|S|-1}P(2\pi / 2^{r - j})$ gate on the qubits in $S$, which is to say it is a phase gate $P(2 \pi / 2^{r - j})$ multiply-controlled by $|S| - 1$ qubits in $S$ with target in $S$.
    By~\cite[Theorem~3]{Cui_PRA_2017_diagonal_gates}, such gates lie in the $(r - j + |S| - 1) \leq (r + d - 1)$th level of the Clifford hierarchy.
\end{proof}
\begin{ilem}[{\cite[Corollary~A.9]{fechisin2026cliffordhierarchystabilizerformalismapplications}}]\label{lem:xdiag-derivative-decreases-level}
    Let $D$ be a diagonal unitary and $k \geq 2$.
    Then $D$ lies at the $k$th level of the Clifford hierarchy if and only if the diagonal unitary $[D, X(a)]$ lies at the $(k-1)$st level for every $a \in \bb F_2^n$.
    In particular, for $g \in \qpoly{q}{n,d}$, $D[g]$ lies at the $k$th level if and only if $D[\Delta_a g]$ lies at the $(k-1)$st level for every $a$.
\end{ilem}
\begin{proof}
    Write $D\ket{x} = e^{2\pi i \phi(x)}\ket{x}$ with $\phi : \bb F_2^n \to \bb R/\bb Z$.
    As in \Cref{lem:xdiag-comm-to-derivative}, $[D, X(a)]\ket{x} = e^{2\pi i \Delta_a\phi(x)}\ket{x}$, so the claim is \cite[Corollary~A.9]{fechisin2026cliffordhierarchystabilizerformalismapplications}, whose levels include all global phases.
\end{proof}

\begin{ilem}[Nilpotency Class of $\xdiag{k}$]\label{lem:xdiag-upper-central-series}
    The upper central series of $\xdiag{k}$ is 
    \begin{equation}
        \begin{aligned}
            \grp 1 = \grp Y_0 \normal \grp Y_1 \normal \dots \normal \grp Y_k \normal \grp Y_{k+1} = \xdiag{k}
        \end{aligned}
    \end{equation}
    for $\grp Y_{j}$, $j \leq k$, the group of diagonal elements at the $j-1$st level of the Clifford hierarchy times $\grp Y_1$.
    Here we interpret the $0$th level to be the group of global phases $\langle e^{i\pi / {2^k}} I\rangle$.
    In particular, $\xdiag{k}$ is a nil-$(k+1)$ group.
\end{ilem}

\begin{proof}
    The center of $\xdiag{k}$ certainly contains the scalars.
    Conjugation by the $X$-type elements of the group permutes the diagonal transitively, so only those matrices with constant diagonal can commute with every $X$-type operator.
    Moreover, any $X(a)D$ with $a \neq 0$ and $D$ diagonal does not commute with $Z_i$ for any $i$ with $a_i \neq 0$.
    Thus $\grp Y_1$ is the group of scalars.

    Now, assume for the sake of induction that $\grp Y_j$, for some $1 \leq j \leq k - 1$, is the group of diagonal elements at the $(j-1)$st level of the Clifford hierarchy times $\grp Y_1$.
    Fix an element $X(a)D \in \grp Y_{j+1}$ with $D$ diagonal, and assume, by way of contradiction, that $a \neq 0$.
    Choose $i$ with $a_i \neq 0$ and let $E = P(2\pi / 2^{j + 1})$ on the $i$th qubit, which lies at the $(j + 1)$th level of the Clifford hierarchy and hence in $\xdiag{k}$, since $j + 1 \leq k$.
    The group commutator $[E,X(a)D] = E^\dagger X(a) E X(a)$ is $P(-2\pi / 2^j)$ on the $i$th qubit up to a global phase, which lies at the $j$th level but not at the $(j-1)$st level~\cite[Corollary~1]{Cui_PRA_2017_diagonal_gates}, so it is not in $\grp Y_j$.
    So we must have $a = 0$, and $\grp Y_{j+1}$ contains only diagonal elements.

    Moreover, for $D$ and $E$ diagonal, $[D,X(a)E] = [D,X(a)]$, and $D$ commutes with every diagonal element.
    So a diagonal $D$ lies in $\grp Y_{j+1}$ if and only if $[D,X(a)] \in \grp Y_j$ for every $a \in \bb F_2^n$, that is, if and only if every $[D,X(a)]$ lies at the $(j-1)$st level up to global phase.
    By \Cref{lem:xdiag-derivative-decreases-level} when $j \geq 2$, and by \cite[Theorem~A.8]{fechisin2026cliffordhierarchystabilizerformalismapplications} when $j = 1$, this holds if and only if $D$ lies at the $j$th level.
    Thus, the elements of $\grp Y_{j + 1}$ are exactly the diagonal elements at the $j$th level of the hierarchy times $\grp Y_1$.

    Finally, $\xdiag{k}/\grp Y_k$ is generated by the images of the $X(a)$ and of the diagonal elements at the $k$th level.
    These commute pairwise up to $\grp Y_k$ by \Cref{lem:xdiag-derivative-decreases-level}, or by \cite[Theorem~A.8]{fechisin2026cliffordhierarchystabilizerformalismapplications} when $k = 1$, so the quotient is abelian and $\grp Y_{k+1} = \xdiag{k}$.
\end{proof}

\begin{ilem}[{\cite[Example~III.4, Theorem~IV.8]{fechisin2026cliffordhierarchystabilizerformalismapplications}}]\label{lem:xdiag-cutout-group}
    The generalized phase state $\ket{\Psi_f}$ is uniquely stabilized by the group 
    \begin{equation}
        \begin{aligned}
            \grp H_f = \set{X(a)D[\Delta_a f] : a \in \bb F_2^n}.
        \end{aligned}
    \end{equation}
    By \Cref{lem:xdiag-derivative-decreases-level}, this is a subgroup of $\grp G_{q,d}' = \grp G_{q,d} \cap \xdiag{r + d - 2}$.
\end{ilem}

\begin{ilem}[Explicit Generators for $\grp Y_{t+1}'/\grp Y_t'$]\label{lem:xdiag-explicit-generators}
    Let $\grp Y_t$ be as in the $k = r + d -2$ case of \Cref{lem:xdiag-upper-central-series} and define $\grp Y_t' = \grp G_{q,d}' \cap \grp Y_t$.
    Then for $1 \leq t \leq r + d - 3$, $\grp Y_{t+1}' / \grp Y_{t}' \cong \bb F_2^{N_t}$ with
    \begin{equation}
        \begin{aligned}
            N_t = \sum_{s = \max(1, t - r + 1)}^{\min(d,t)} \binom{n}{s}.
        \end{aligned}
    \end{equation}
    For $t = r + d - 2$, we instead have $\grp Y_{t+1}' / \grp Y_{t}' = \grp G_{q,d}' / \grp Y_{t}' \cong \bb F_2^{N_t + n}$ to account for the $X$-type Paulis.
\end{ilem}
\begin{proof}
    We can write out an explicit set of $\bb F_2$-generators of $\grp Y_{t + 1}'/\grp Y_t'$ when $1 \leq t \leq r + d - 3$.
    By \Cref{lem:xdiag-upper-central-series}, the elements of $\grp Y_{t+1}'$ are those diagonal elements $D[g]$ in the $t$th level of the Clifford hierarchy up to global phase.
    By \cite[Theorem~3]{Cui_PRA_2017_diagonal_gates}, the diagonal gates at the $t$th level of the Clifford hierarchy are, up to global phase, the products of powers of the gates $D[2^j x^S]$ with $r - j + |S| - 1 \leq t$.
    Since $g \in \qpoly{q}{n,d}$ has a unique expansion $g = \sum_S c_S x^S$, $D[g]$ lies at the $t$th level up to global phase if and only if each $c_S$ with $S \neq \emptyset$ is a multiple of $2^j$ for some $j$ with $r - j + |S| - 1 \leq t$, and the terms whose gates lie at level at most $t - 1$ lie in $\grp Y_t'$.
    Hence $\grp Y_{t+1}' / \grp Y_{t}'$ is generated by the monomials $D[2^j x^S] \grp Y_{t}'$ with $r - j + |S| - 1 = t$ as these are the monomials with level exactly $t$ in the Clifford hierarchy.
    These generators are $\bb F_2$-independent, since for fixed $t$ the exponent $j$ is determined by $S$, so a nontrivial product of distinct generators has a coefficient $c_S = 2^j$ with $r - j + |S| - 1 = t$ and hence is not in $\grp Y_t'$ by the same criterion.
    Multiplying any of them by an even constant would reduce them to the identity coset $\grp Y_t'$.
    The counting formula now amounts to counting the number of monomials $x^{S}$ with $|S| = t + j - r + 1$.
    The smallest this cardinality can be is $\max(1,t-r + 1)$, attained at $j = 0$, and the largest is $\min(d,t)$, attained when $j = r - 1$.
    The max and min account for the inequality $|S| \geq 1$ and maximum possible degree $d$.

    In the $t = r + d - 2$ case, the same argument above gives us all of the diagonal generators, but we must account for the $n$ generators of the Pauli-$X$ group.
\end{proof}

\begin{ilem}[Generalized Phase State Gap]\label{lem:xdiag-gap}
    Recall $q = 2^r$, $\omega_{q} = e^{2\pi i / q}$, and fix a degree $d \geq 1$.
    For a generalized phase state $\ket{\Psi_f} = 2^{-n/2} \sum_{x \in \bb F_2^n} \omega_{q}^{f(x)} \ket{x}$, define
    \begin{equation}
        \begin{aligned}
            \grp P_f = \set{G \in \grp G_{q,d} \, : \, G \ket{\Psi_f} \propto \ket{\Psi_f}},
        \end{aligned}
    \end{equation}
    the set of stabilizers up to phase of $\ket{\Psi_f}$.
    Then, for every $G \in \grp G_{q,d} \setminus \grp P_f$,
    \begin{equation}
        \begin{aligned}
            &|\bra{\Psi_f} G \ket{\Psi_f}|^2 \leq 1 - \gamma, \\
            &\gamma = 4  \cdot 2^{-d}(1 - 2^{-d})\sin^2(\pi / 2^r),
        \end{aligned}
    \end{equation}
    with equality for $G = D[x_1x_2\dots x_d]$.
\end{ilem}
\begin{proof}
    Write $G = X(a)D[h]$ with $h \in \qpoly{q}{n,d}$.
    Since $G\ket{\Psi_f} = 2^{-n/2}\sum_x \omega_{q}^{f(x) + h(x)}\ket{x \oplus a}$, we have
    \begin{equation}
        \begin{aligned}
            \bra{\Psi_f} G \ket{\Psi_f} = \bb E_x\, \omega_{q}^{g(x)}, \qquad g = h - \Delta_a f.
        \end{aligned}
    \end{equation}
    The shift operator preserves degree, so $g \in \qpoly{q}{n,d}$.
    Moreover, $G\ket{\Psi_f} = 2^{-n/2}\sum_y \omega_{q}^{f(y) + (C_ag)(y)}\ket{y}$, so $G\ket{\Psi_f} \propto \ket{\Psi_f}$ if and only if $g$ is constant.
    Hence $g$ is not constant for $G \in \grp G_{q,d} \setminus \grp P_f$.

    Let $p_v = \Pr_x[g(x) = v]$ for $v \in \bb Z_q$ and $\delta = 2^{-d}$.
    By~\cite[Lemma~6]{Arunachalam_TQC_2023_learning_phase_states}, a nonconstant polynomial of degree at most $d$ takes any fixed value with probability at most $1 - 2^{-d}$, so $p_v \leq 1 - \delta$ for every $v$.
    Since $1 - \cos(2\pi m/q) = 2\sin^2(\pi m/q) \geq 2\sin^2(\pi/q)$ for $m \not\equiv 0 \pmod q$,
    \begin{equation}
        \begin{aligned}
            \Big|\bb E_x\, \omega_{q}^{g(x)}\Big|^2 &= 1 - \sum_{v \neq w} p_v p_w \Big(1 - \cos\tfrac{2\pi (v - w)}{q}\Big) \\
            &\leq 1 - 2\sin^2\!\Big(\frac{\pi}{q}\Big)\Big(1 - \sum_{v} p_v^2\Big).
        \end{aligned}
    \end{equation}
    The function $\sum_v p_v^2$ is convex, so its maximum over the polytope $\set{p : \sum_v p_v = 1,\, 0 \leq p_v \leq 1 - \delta}$ is attained at a vertex.
    Since $\delta \leq 1/2$, the vertices are permutations of $(1 - \delta, \delta, 0, \dots, 0)$, so $1 - \sum_v p_v^2 \geq 2\delta(1 - \delta)$, and
    \begin{equation}
        \begin{aligned}
            |\bra{\Psi_f} G \ket{\Psi_f}|^2 \leq 1 - 4\delta(1 - \delta)\sin^2\!\Big(\frac{\pi}{q}\Big) = 1 - \gamma.
        \end{aligned}
    \end{equation}
    For $G = D[x_1 \cdots x_d]$, we have $a = 0$ and $g = x_1 \cdots x_d$, which takes the value $0$ with probability $1 - \delta$ and $1$ with probability $\delta$, so both inequalities are equalities.
\end{proof}
\begin{icor}[Quantization at Level Three]\label{cor:xdiag-quantization}
    Let $f \in \qpoly{q}{n,d}$ be such that $D[f]$ lies at the third level of the Clifford hierarchy, and let $G = X(a)D[h]$ with $D[h]$ at the second level.
    Then
    \begin{equation}
        \begin{aligned}
            |\bra{\Psi_f} G \ket{\Psi_f}|^2 \in \set{0} \cup \set{2^{-j} : j \geq 0},
        \end{aligned}
    \end{equation}
    and the value $1$ occurs exactly when $G\ket{\Psi_f} \propto \ket{\Psi_f}$.
\end{icor}
\begin{proof}
    As in the proof of \Cref{lem:xdiag-gap}, $\bra{\Psi_f} G \ket{\Psi_f} = \bb E_x\, \omega_{q}^{g(x)}$ with $g = h - \Delta_a f$.
    By \Cref{lem:xdiag-derivative-decreases-level}, $D[\Delta_a f]$ is Clifford, and so is $D[g]$.
    By \cite[Theorem~3]{Cui_PRA_2017_diagonal_gates}, $\omega_{q}^{g(x)} = \omega_q^{g(0)} i^{\ell(x)}(-1)^{c(x)}$, where $\ell \in \qpoly{4}{n,1}$ and $c \in \qpoly{2}{n,2}$ a Boolean quadratic form.
    Define $\phi(x) = i^{\ell(x)} (-1)^{c(x)}$ so that $\omega_q^{g(x)} = \omega_q^{g(0)} \phi(x)$.

    Any derivative of the linear polynomial $\ell$ is a constant plus twice a linear form, while any derivative of $c \in \qpoly{2}{n,2}$ has degree at most $1$.
    So, for $a \in \bb F_2^n$, the ratio
    \begin{equation}
        \begin{aligned}
            \overline{\phi(x)} \phi(x \oplus a) = i^{\Delta_a \ell(x)} (-1)^{\Delta_a c(x)} =: i^{\zeta_a}(-1)^{\chi_a(x)},
        \end{aligned}
    \end{equation}
    for $\zeta_a \in \bb Z_4$ a constant and $\chi_a \in \qpoly{2}{n,1}$ having zero constant term.
    Hence
    \begin{equation}
        \begin{aligned}
            &\Big|\bb E_x\, \phi(x)\Big|^2 = \bb E_a\, \bb E_x\, \overline{\phi(x)}\phi(x \oplus a) \\
            &= \bb E_a\, i^{\zeta_a}\, \bb E_x\, (-1)^{\chi_a(x)} = 2^{-n} \sum_{a \in \Gamma} i^{\zeta_a},
        \end{aligned}
    \end{equation}
    where $\Gamma = \set{a : \chi_a = 0}$.
    Notice the simple equality
    \begin{equation}
        \begin{aligned}
            \overline{\phi(x)}\,\phi(x \oplus a \oplus b)
            = \big[\overline{\phi(x)}\,\phi(x \oplus b)\big]\big[\overline{\phi(x \oplus b)}\,\phi(x \oplus b \oplus a)\big].
        \end{aligned}
    \end{equation}
    If $a, b \in \Gamma$, both factors on the right are constant, equal to $i^{\zeta_b}$ and $i^{\zeta_a}$, so $a \oplus b \in \Gamma$ and $i^{\zeta_{a \oplus b}} = i^{\zeta_a} i^{\zeta_b}$.
    It follows that the set $\Gamma$ is a subgroup of $\bb F_2^n$ and $a \mapsto i^{\zeta_a}$ is a character of $\Gamma$, so the sum is $|\Gamma|$ or $0$.
    The value $1$ occurs exactly when $\Gamma = \bb F_2^n$ with trivial character, that is, when $\omega_{q}^{g}$ is constant, which is when $G\ket{\Psi_f} \propto \ket{\Psi_f}$.
\end{proof}
We now have the language and tools to supply the proof of \Cref{lem:xs-quantization-lemma}.
\begin{proof}[Proof of \Cref{lem:xs-quantization-lemma}]
    Multiplying each element of $\grp H'$ by the inverse of its eigenvalue on $\ket{\Psi}$, we see that $\ket{\Psi}$ is an $\XS$-stabilizer state in the sense of~\cite{Ni_JMP_2015_noncommuting_stabilizers}.
    By \cite[Theorem~6]{Ni_JMP_2015_noncommuting_stabilizers}, $\ket{\Psi} = W(\ket{\Psi_f} \otimes \ket{0}^{\otimes(n - n_0)})$ for a circuit $W$ of qubit permutations, $\rm{CNOT}$ gates and $X$ gates, and a phase polynomial $f$ with $q = 8$ for which $D[f]$ lies at the third level of the Clifford hierarchy.
    Conjugation by $W$ maps $X$-type Paulis to $X$-type Paulis and diagonal Clifford gates to diagonal Clifford gates, so $W^\dagger X(a)S(b) W = X(a')D'$ with $D'$ diagonal at the second level.
    If $a'$ is nonzero on the last $n - n_0$ qubits, then $\bra{\Psi}X(a)S(b)\ket{\Psi} = 0$.
    Otherwise, restricting $D'$ to the last $n - n_0$ qubits being zero gives a diagonal $D[h]$ at the second level on $n_0$ qubits~\cite[Theorem~A.11]{fechisin2026cliffordhierarchystabilizerformalismapplications}, and $\bra{\Psi}X(a)S(b)\ket{\Psi} = \bra{\Psi_f}X(a'')D[h]\ket{\Psi_f}$, where $a''$ is the restriction of $a'$ to the first $n_0$ qubits.
    The result now follows from \Cref{cor:xdiag-quantization}.
\end{proof}

\begin{ilem}[Learning the Phase Polynomial]\label{lem:xdiag-recovery}
    Given the group $\grp H_f \subgroupeq \grp G_{q,d}$ of honest stabilizers of a generalized phase state $\ket{\Psi_f}$, we can efficiently learn the polynomial $f - f(0)$, which determines $\ket{\Psi_f}$ up to a global phase.
\end{ilem}
\begin{proof}
    The phase state $\ket{\Psi_f}$ is uniquely stabilized by the group $\grp H_f = \set{X(a)D[\Delta_a f] : a \in \bb F_2^n}$.
    Thus, learning the generators learns a collection of terms $\set{X(a_i)D[\Delta_{a_i}f] \, : \, i = 1,\dots, n}$ with the $a_i$ spanning $\bb F_2^n$.
    Running Gaussian elimination, we obtain the elements $\set{X(e_i)D[\Delta_{e_i}f]}$ and thus the discrete derivatives $\Delta_{e_i}f$ for all standard basis vectors $e_i \in \bb F_2^n$.
    From these, we can recover all of the coefficients of $f$ except for $f(0)$ via linear algebra over $\bb Z_q$.
    The $f(0)$ term only changes $\ket{\Psi_f}$ up to a global phase.
\end{proof}

With these lemmas in hand, we have a clear path to learning the phase polynomial of a generalized phase state given copies; learn the group $\grp H_f = \set{X(a)D[\Delta_a f] : a \in \bb F_2^n} \subgroupeq \grp G'_{q,d}$.
We obtain a gap
\begin{equation}
    \begin{aligned}
        |\bra{\Psi_f} G \ket{\Psi_f}| \leq 1 - \varepsilon
    \end{aligned}
\end{equation}
for $G \notin \grp P_f$, where 
\begin{equation}
    \begin{aligned}
        \varepsilon = 1 - \sqrt{1 - \gamma}
    \end{aligned}
\end{equation}
by \Cref{lem:xdiag-gap}. 
Much like the gap we studied in the honest stabilizer case of \Cref{sssec:learning-xs-stabilizers}, this gap is insufficient to specify a StateHSP on its own, since $\grp H_f$ is strictly contained in $\grp P_f$.
Raising everything to the $q = |\grpcent{\grp G'_{q,d}}|$th tensor power fixes this issue since $\grp H_f^{\otimes q} = \grp P_f^{\otimes q}$.
Thus, we have a StateHSP $(\iota, \ket{\Psi_f}^{\otimes q}, \varepsilon')$ for $\iota$ the inclusion map, with hidden subgroup $\grp H_f^{\otimes q} \subgroupeq (\grp G'_{q,d})^{\otimes q}$ and gap
\begin{equation}
    \begin{aligned}
        |\bra{\Psi_f}^{\otimes q} G^{\otimes q} \ket{\Psi_f}^{\otimes q}| \leq (1-\varepsilon') :=  (1 - \varepsilon)^{q}
    \end{aligned}
\end{equation}
when $G^{\otimes q} \in (\grp G'_{q,d})^{\otimes q} \setminus \grp H_f^{\otimes q}$.
To simplify notation, we take $\grp H = \grp H_f^{\otimes q}$ and $\grp G = (\grp G_{q,d}')^{\otimes q}$.

We now must supply the four primitives necessary for the KPL recursion.
All of the layers will only require operations at the $(r + d - 2)$th, or $(r+1)$th when $ d \leq 2$, level of the Clifford hierarchy or lower.
Due to the tensor powers removing phase information, we will need to do an extra phase learning step at the end which will require a classically controlled phase gate at the $(r + 1)$th level.
We will henceforth denote by $\grp Z_t$ the group $(\grp Y_t)^{\otimes q} \cap \grp G$ for $\grp Y_t$ the $t$th center of $\xdiag{r + d - 2}$.
Thus, by \Cref{lem:xdiag-upper-central-series}, $\grp Z_t$'s form a central series for $\grp G$
\begin{equation}
    \begin{aligned}
        \grp 1 = \grp Z_0 = \grp Z_1 \normal \grp Z_2 \normal \dots \normal \grp Z_{r + d - 2} \normal \grp Z_{r + d - 1} = \grp G
    \end{aligned}
\end{equation}
of length $r + d - 2$.
In particular, $\grp G$ is at most nil-$(r + d - 2)$.
We let $\grp G_t, \grp H_t, \grp A_t, \grp L_t, \grp C_t$ be as in \Cref{alg:learn} and we denote by $\cal H$ the $qn$-qubit space containing $\ket{\Psi_f}^{\otimes q}$.

\begin{ilem}[Character POVM for $\grp A_t$]\label{lem:xdiag-character-POVM}
    Fix a layer $1 \leq t \leq r + d - 3$.
    Consider a neutral collection $\bm \eta$ with $\ket{\Phi_{\bm \eta}} = \bigotimes_{j = 1}^{m} \ket{\Phi_{\eta_j}}$ and 
    \begin{equation}
        \begin{aligned}
            D_{\bm \eta} : \grp A_t \to \grp U(\cal H^{\otimes K}),
        \end{aligned}
    \end{equation}
    where $K$ is the total number of copies of $\ket{\Psi_f}^{\otimes q}$ from which $\ket{\Phi_{\bm \eta}}$ has been constructed.
    We can sample a character induced by the character POVM $\set{\Pi_{\chi}}_{\chi \in \widehat{\grp A}_t}$ by jointly performing Hadamard tests with all the unitaries $D[g_1]^{\otimes qK},\dots,D[g_{N_t}]^{\otimes qK}$, for $g_1,\dots,g_{N_t}$ as in \Cref{lem:xdiag-explicit-generators}.
\end{ilem}
\begin{proof}
    The group $\grp A_t$ is isomorphic with the group $\grp Y_{t+1}'/\grp Y_t'$ in \Cref{lem:xdiag-explicit-generators} under the map 
    \begin{equation}
        \begin{aligned}
            D[g]\grp Y_t'\mapsto D[g]^{\otimes q}\grp Z_t
        \end{aligned}
    \end{equation}
    and so it is generated by the cosets
    \begin{equation}
        \begin{aligned}
            D[g_1]^{\otimes q}\grp Z_t,\dots,D[g_{N_t}]^{\otimes q}\grp Z_t.
        \end{aligned}
    \end{equation}
    By \Cref{rmk:all-just-tensor-powers}, we note that $D_{\bm \eta}(g \grp Z_t)\ket{\Phi_{\bm \eta}} = g^{\otimes K} \ket{\Phi_{\bm \eta}}$.
    Write $U_j = D[g_j]^{\otimes qK}$.
    These commute, and since $D[2g_j] \in \grp Y_t'$, each $U_j^2$ is the image of an element of $\grp Z_t$, which acts trivially on $\ket{\Phi_{\bm \eta}}$ by neutrality.
    So each $U_j$ is an involution on the span of the states $U_1^{a_1}\cdots U_{N_t}^{a_{N_t}}\ket{\Phi_{\bm \eta}}$, and we can easily compute the product
    \begin{equation}
        \begin{aligned}
            \Pi_{\chi} \ket{\Phi_{\bm \eta}} &= \frac{1}{2^{N_t}} \sum_{a \in \bb F_2^{N_t}} \chi(D[a \cdot g]^{\otimes q}\grp Z_t) D[a \cdot g]^{\otimes qK} \ket{\Phi_{\bm \eta}} \\ 
            &= \left (\prod_{j = 1}^{N_t} \tfrac{1}{2}\big(I + \chi(D[g_j]^{\otimes q}\grp Z_t)\, U_j\big)\right )\ket{\Phi_{\bm\eta}},
        \end{aligned}
    \end{equation}
    where $a \cdot g = a_1g_1 + \dots + a_{N_t}g_{N_t}$ and the order of the product does not matter.
    Each factor $\frac{1}{2}(I + (-1)^{z_j} U_j)$ is the projector applied by the Hadamard test with $U_j$ on outcome $z_j \in \bb F_2$.
    So jointly performing Hadamard tests with all the unitaries $U_1,\dots,U_{N_t}$ yields measurement outcomes $z \in \bb F_2^{N_t}$ with probability $\bra{\Phi_{\bm \eta}}\Pi_\chi\ket{\Phi_{\bm \eta}}$ and post-measurement state proportional to $\Pi_\chi\ket{\Phi_{\bm \eta}}$, with learned character $\chi(D[a\cdot g]^{\otimes q} \grp Z_t) = (-1)^{a \cdot z}$.
\end{proof}

\begin{figure}[H]
    \centering
    \begin{quantikz}[row sep={0.7cm,between origins}, column sep=0.25cm]
    \lstick{$a_i = 0$}     & \qwbundle{} &           & \meter{} & \setwiretype{c} & \gate[2]{\theta} & \rstick[2]{$z$} \\
    \lstick{$a_i = 1$}     & \qwbundle{} & \targ{}   & \meter{} & \setwiretype{c} &             & \\
    \lstick{$M$}           &             & \ctrl{-1} &          &                 & \gate{P(-\theta)}\wire[u][1]{c} & \gate{H} & \meter{} & \setwiretype{c} \rstick{$u$}
    \end{quantikz}
    \caption{The measurement gadget of \Cref{lem:xdiag-gadget}, with $P(-\theta) = \mathrm{diag}(1, e^{-i\theta})$. The CNOT fans out from qubit $M$ to the other qubits $i < M$ with $a_i = 1$; the classical box computes $\theta$ from $z$ and $g$.}
    \label{fig:xdiag-gadget}
\end{figure}
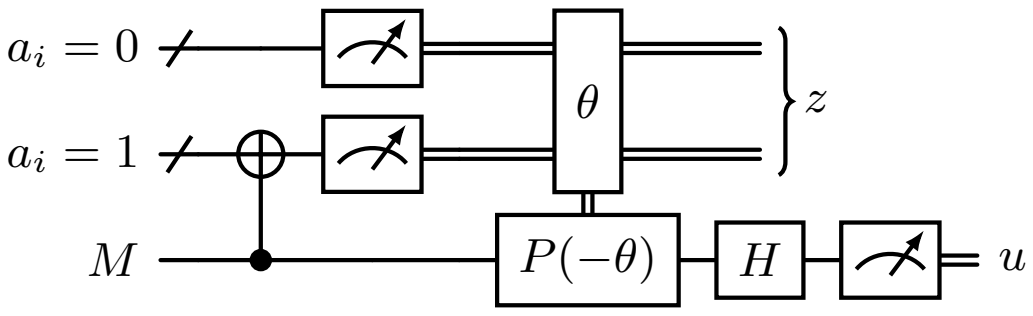

\begin{ilem}[Generalized Phase Gadget]\label{lem:xdiag-gadget}
    Recall $q = 2^r$, $\omega_{q} = e^{2\pi i/q}$, and let $U = X(a)D[g]$ with $0 \neq a \in \bb F_2^M$ and $g : \bb F_2^M \to \bb Z_q$, so that $D[g]\ket{x} = \omega_{q}^{g(x)}\ket{x}$.
    For the sake of exposition, assume that the first $M_0$ entries of $a$ are $0$ and the last $M_1 = M-M_0$ entries are $1$.
    For $z \in \bb F_2^{M-1}$ take $\theta(z) = -\pi \Delta_a g((z,0))/q$.
    Setting
    \begin{equation}
        \lambda = (-1)^u \omega_{q}^{g((z,0))} e^{-i\theta(z)}
    \end{equation}
    for $(z,u)$ the measurement outcomes of \Cref{fig:xdiag-gadget}, the following hold.
    \begin{enumerate}
        \item For every input state, $\lambda$ has the distribution of a projective measurement of $U$.\label{item:xdiag-dist}
        \item Let $h : \bb F_2^M \to \bb Z_q$ and $V \subseteq \bb F_2^M$ satisfy $V + a = V$ and $h(x + a) = h(x)$ for all $x \in V$.
        Then, $D[h]$ commutes with $U$ on $\operatorname{span}\set{\ket{x} : x \in V}$ and for every input state supported on $\operatorname{span}\set{\ket{x} : x \in V}$, the value $\omega_{q}^{h((z,0))}$ has the distribution of a measurement of $D[h]$, jointly with \Cref{item:xdiag-dist} and with any other $h'$ satisfying the same hypothesis.
        In particular, for $c \in \bb F_2^M$ orthogonal to $a$, taking $h(x) = \frac{q}{2}\, c \cdot x$ and $V = \bb F_2^M$ shows that $(-1)^{\sum_{i=1}^{M-1} c_i z_i}$ has the distribution of a $Z(c)$ measurement for every input state.\label{item:xdiag-diag}
        \item If $\theta(z) \in \frac{\pi}{2^k}\bb Z$ for all possible $z$, then this circuit only requires a classically controlled phase gate in the $(k+1)$st level of the Clifford hierarchy.\label{item:xdiag-clifford-level}
        \item If instead $a = 0$, so that $U = D[g]$, measure all $M$ qubits in the computational basis with outcome $x \in \bb F_2^M$.
        Then $\lambda = \omega_{q}^{g(x)}$ has the distribution of a projective measurement of $U$, jointly with the measurement of $D[h]$ given by $\omega_{q}^{h(x)}$ for every $h : \bb F_2^M \to \bb Z_q$.
        This requires no gates.\label{item:xdiag-zero}
    \end{enumerate}
\end{ilem}
\begin{proof}
    Let $C$ be the layer of $\rm{CNOT}$ gates in \Cref{fig:xdiag-gadget}, so that $C\ket{x} = \ket{x_{<M} \oplus x_M a_{<M}, x_M}$, where $x_{<M}$ denotes the first $M - 1$ entries of $x$.
    For $z \in \bb F_2^{M-1}$, write $x^0 = (z,0)$ and $x^1 = x^0 + a$.
    Then $C\ket{x^0} = \ket{z,0}$ and $C\ket{x^1} = \ket{z,1}$, so measuring the first $M - 1$ qubits with outcome $z$ is the projective measurement onto the blocks $B_z = \operatorname{span}\set{\ket{x^0}, \ket{x^1}}$, and it leaves the qubit $M$ in the state $\alpha\ket{0} + \beta\ket{1}$ when the input projected to $B_z$ is $\alpha\ket{x^0} + \beta\ket{x^1}$.
    Since $U$ maps $\ket{x^0} \mapsto \omega_{q}^{g_0}\ket{x^1}$ and $\ket{x^1} \mapsto \omega_{q}^{g_1}\ket{x^0}$, where $g_0 = g(x^0)$ and $g_1 = g(x^1)$, each block is invariant under $U$, on which $U$ acts by the matrix $\begin{psmallmatrix} 0 & \omega_{q}^{g_1} \\ \omega_{q}^{g_0} & 0 \end{psmallmatrix}$.
    Its eigenvectors are $\frac{1}{\sqrt 2}(\ket{0} \pm e^{i\theta}\ket{1})$ with eigenvalues $\pm e^{i\pi(g_0 + g_1)/q} = \pm\omega_{q}^{g_0}e^{-i\theta}$, where $\theta = \pi(g_0 - g_1)/q = -\pi\Delta_a g((z,0))/q$.
    The gate $P(-\theta)$ maps these to $\frac{1}{\sqrt 2}(\ket{0} \pm \ket{1})$, and $H$ followed by measurement returns $u = 0$ or $u = 1$ respectively, so the outcome $(z, u)$ applies the projector onto the eigenvector of $U|_{B_z}$ with eigenvalue $\lambda = (-1)^u\omega_{q}^{g_0}e^{-i\theta}$.
    Since $U = \bigoplus_z U|_{B_z}$, summing these projectors over all $(z,u)$ with $\lambda = \mu$ gives the eigenprojector of $U$ for $\mu$, which proves \Cref{item:xdiag-dist}.

    For \Cref{item:xdiag-diag}, the computation $D[h]U\ket{x} = \omega_{q}^{g(x) + h(x + a)}\ket{x + a}$ and $UD[h]\ket{x} = \omega_{q}^{g(x) + h(x)}\ket{x + a}$ shows that $D[h]$ and $U$ commute on $\operatorname{span}\set{\ket{x} : x \in V}$.
    Since $V + a = V$, each block $B_z$ either lies in this span or is orthogonal to it, and in the latter case an input supported on the span gives the outcome $z$ with probability zero.
    On a block in the span, $h(x^0) = h(x^1)$, so $D[h]$ acts on $B_z$ as the scalar $\omega_{q}^{h((z,0))}$.
    The projectors applied for the outcomes $(z,u)$ are mutually orthogonal and refine both the eigenprojectors of $U$ and, on the span, those of $D[h]$ and of any other $D[h']$ satisfying the same hypothesis, which gives the joint distribution.
    For $c \cdot a = 0$, the function $h(x) = \frac{q}{2}\, c \cdot x$ satisfies $h(x + a) - h(x) = \frac{q}{2}\, c \cdot a = 0$ on all of $\bb F_2^M$, and $\omega_{q}^{h((z,0))} = (-1)^{\sum_{i=1}^{M-1} c_i z_i}$.

    For \cref{item:xdiag-clifford-level}, if $\theta(z) \in \frac{\pi}{2^k}\bb Z$ for every $z$, then each gate $P(-\theta(z))$ is a power of $P(2\pi/2^{k+1})$, which lies in the $(k+1)$st level of the Clifford hierarchy~\cite[Corollary~1]{Cui_PRA_2017_diagonal_gates}, and the remaining gates are $\rm{CNOT}$ and $H$.
    Finally, for \Cref{item:xdiag-zero}, the computational basis projectors refine the eigenprojectors of every diagonal operator, so a single computational basis measurement jointly measures $D[g]$ and every $D[h]$.
\end{proof}

\begin{icor}[Fourier Sampling in $\grp A_t$, $t \leq r + d - 3$]\label{cor:xdiag-generic-fourier-sampling}
    Fix $1\leq t \leq r + d - 3$ and let $g_1,\dots,g_{N_t} \in \qpoly{q}{n,d}$ be the $N_t$ monomials of \Cref{lem:xdiag-explicit-generators}.
    Let $\ket{\Phi_{\bm \eta}}$ be the state formed from a neutral collection, built from a total of $qK$ $n$-qubit states, so that the image of $\grp Z_t$ acts trivially on $\ket{\Phi_{\bm \eta}}$.
    Measure each of the $qKn$ qubits of $\ket{\Phi_{\bm \eta}}$ in the $Z$-basis to obtain $x_1,\dots,x_{qK} \in \bb F_2^n$, and let $\chi$ be the character of $\grp A_t$ with $\chi(D[g_i]^{\otimes q}\grp Z_t) = \omega_{q}^{\sum_{j = 1}^{qK} g_i(x_j)}$ for $i = 1, \dots, N_t$.
    Then $\chi$ is distributed according to the Fourier sampling distribution $\chi \mapsto \bra{\Phi_{\bm \eta}}\Pi_\chi\ket{\Phi_{\bm \eta}}$.
\end{icor}
\begin{proof}
    This follows from the $a = 0$ case of \Cref{lem:xdiag-gadget}.
\end{proof}

\begin{icor}[Fourier Sampling in $\grp A_t$, $t = r + d - 2$]\label{cor:xdiag-base-case}
    Consider the group $\grp A_t$ for $t = r + d -2$, which is $\grp G / \grp Z_t$.
    Let $g_1,\dots,g_{N_t} \in \qpoly{q}{n,d}$ be the $N_t$ monomials of \Cref{lem:xdiag-explicit-generators}.
    Let $\ket{\Phi_{\bm \eta}}$ be the state formed from a neutral collection, built from a total of $qK$ $n$-qubit states, so that the image of $\grp Z_t$ acts trivially on $\ket{\Phi_{\bm \eta}}$.
    We can sample a character $\chi$ of $\grp A_t$ with distribution $\bra{\Phi_{\bm \eta}}\Pi_\chi \ket{\Phi_{\bm \eta}}$, the Fourier sampling distribution, in the following way.
    First, we apply the gadget of \Cref{lem:xdiag-gadget} with $a = \bf 1_{qK}$ and $g = 0$ to each of the $n$ $qK$-qubit indices of $\ket{\Phi_{\bm \eta}}$.
    From this, we obtain measurements $z_1,\dots,z_n \in \bb F_2^{qK-1}$ and $u_1, \dots, u_n \in \bb F_2$.
    Taking $\chi(D[g_i]^{\otimes q}\grp Z_t) = \omega_{q}^{\sum_{j = 1}^{qK} g_i(x_j)}$, where $(x_j)_s = (z_s)_j$ for $j < qK$ and $x_{qK} = 0$, and $\chi(X(a)^{\otimes q}\grp Z_t) = (-1)^{\sum_{s = 1}^{n} a_s u_s}$ yields the result.
\end{icor}
\begin{proof}
    This follows from \Cref{item:xdiag-dist} and \Cref{item:xdiag-diag} of \Cref{lem:xdiag-gadget}, since each commutator $[D[g_i], X(e_s)]^{\otimes qK}$ lies in $\grp Z_t$ and so acts trivially on $\ket{\Phi_{\bm \eta}}$.
\end{proof}

\begin{icor}[Fourier Sampling in $\grp B_x^{(t)}$]\label{cor:xdiag-lift}
    Fix $1 \leq t \leq r + d - 3$ and let $g_1,\dots,g_{N_t} \in \qpoly{q}{n,d}$ be the $N_t$ monomials of \Cref{lem:xdiag-explicit-generators}.
    For $x \in \grp L_{t}$, write $s_t(x) = X(b)^{\otimes q}D[h]^{\otimes q}\grp Z_t$ with $b \in \bb F_2^n$ and $h \in \qpoly{q}{n,d}$, and let $\grp B_x^{(t)} = \grp A_t\langle s_t(x)\rangle$.
    Let $\ket{\Phi_{\bm \eta}}$ be the state formed from a neutral collection, built from a total of $qK$ $n$-qubit states, so that the image of $\grp Z_t$ acts trivially on $\ket{\Phi_{\bm \eta}}$.
    We can sample a character $\chi$ of $\grp B_x^{(t)}$ with distribution $\bra{\Phi_{\bm \eta}}\Pi_\chi \ket{\Phi_{\bm \eta}}$, the Fourier sampling distribution, by applying the gadget of \Cref{lem:xdiag-gadget} to $\ket{\Phi_{\bm \eta}}$ with $a = (b, \dots, b) \in \bb F_2^{nqK}$ and $g(x_1, \dots, x_{qK}) = \sum_{j=1}^{qK} h(x_j)$, or the $a = 0$ case of \Cref{lem:xdiag-gadget} if $b = 0$.
    From this, we obtain measurements $z \in \bb F_2^{nqK-1}$ and $u \in \bb F_2$, and we set $(x_1, \dots, x_{qK}) = (z, 0)$.
    Taking $\chi(D[g_i]^{\otimes q}\grp Z_t) = \omega_{q}^{\sum_{j = 1}^{qK} g_i(x_j)}$ and $\chi(s_t(x)) = \lambda$, the value of \Cref{item:xdiag-dist}, yields the result.
\end{icor}
\begin{proof}
    This follows from \Cref{item:xdiag-dist} and \Cref{item:xdiag-diag} of \Cref{lem:xdiag-gadget}, since each commutator $[D[g_i]^{\otimes q}, X(b)^{\otimes q}D[h]^{\otimes q}]$ lies in $\grp Z_t$ and so acts trivially on $\ket{\Phi_{\bm \eta}}$.
\end{proof}

\begin{icor}[Phase Learning]\label{cor:xdiag-phase-learning}
    Suppose we have learned $\grp H = \grp H_f^{\otimes q}$, and for each $i \in [n]$ let $X(e_i)D[g_i] \in \grp G'_{q,d}$ satisfy $(X(e_i)D[g_i])^{\otimes q} \in \grp H$.
    Then $g_i = \Delta_{e_i} f + c_i$ for some $c_i \in \bb Z_q$, and we can learn $c_i$ by applying the gadget of \Cref{lem:xdiag-gadget} with $a = e_i$ and $g = g_i$ to a single copy of $\ket{\Psi_f}$.
    From this, we obtain measurements $z \in \bb F_2^{n-1}$ and $u \in \bb F_2$, and the value $\lambda$ of \Cref{item:xdiag-dist} equals $\omega_{q}^{c_i}$ with probability $1$.
    Taking $X(e_i)D[g_i - c_i]$ for $i = 1, \dots, n$ yields generators of $\grp H_f$, and hence $f - f(0)$ by \Cref{lem:xdiag-recovery}.
\end{icor}
\begin{proof}
    Since $(X(e_i)D[g_i])^{\otimes q} = (X(e_i)D[\Delta_{e_i}f])^{\otimes q}$, the two operators differ by a scalar in $\langle \omega_{q} \rangle$, so $X(e_i)D[g_i]\ket{\Psi_f} = \omega_{q}^{c_i}\ket{\Psi_f}$ and the result follows from \Cref{item:xdiag-dist} of \Cref{lem:xdiag-gadget}.
\end{proof}

We now complete the proof of the main theorem \Cref{thm:xdiag}.

\begin{proof}[Proof of \Cref{thm:xdiag}]
    We have already seen that the problem of learning the phase polynomial $f$ of a generalized phase state $\ket{\Psi_f}$ can be reduced to solving a StateHSP, plus an additional phase learning step.
    Recall that by \Cref{lem:xdiag-cutout-group}, $\ket{\Psi_f}$ is uniquely stabilized by operators living in ambient group $\grp G_{q,d}'$. 
    Further, by \Cref{lem:xdiag-gap}, all non-stabilizers have a modulus gap, after we tensor up by a factor of $2^r$.
    With this, we can form the StateHSP instance
    \begin{equation}
        \begin{aligned}
            (\iota, \ket{\Psi_f}^{\otimes 2^r}, 1 - (1 - \gamma)^{q/2}),
        \end{aligned}
    \end{equation}
    where $\iota : \grp G \to \grp U(\cal H)$ denotes the inclusion map and $\cal H$ is the $qn$-qubit space containing $\ket{\Psi_f}^{\otimes q}$.

    To solve this StateHSP efficiently in copies and classical time, we appeal to \Cref{thm:efficient-nil-k-StateHSP}.
    The theorem requires quantum circuits to implement four primitives: the base case, Fourier sampling to learn the kernels $\grp C_t$, center sampling for the projection, and Fourier sampling to learn the lift.
    In the case of phase states, we know \textit{a priori} that the kernels $\grp C_t$ for $0 \leq t \leq r + d - 3$ are all trivial; the group $\grp H_f$ contains no diagonal elements except for the identity.
    So while we include an algorithm for Fourier sampling $\grp A_t$ in \Cref{cor:xdiag-generic-fourier-sampling} for completeness, we do not need it in this case.
    Implementations of the three remaining primitives required for \Cref{thm:efficient-nil-k-StateHSP} are contained in the following results: \Cref{cor:xdiag-base-case} for the base case, \Cref{lem:xdiag-character-POVM} for the projection step, and \Cref{cor:xdiag-lift} for the lift.

    To compute the copy cost, we first consider how many copies it takes to construct a single neutral collection at layer $t$.
    We must be careful since layer $t$ in the notation of this section would be layer $t - 1$ in the language of \Cref{thm:efficient-nil-k-StateHSP}.
    Thus, constructing a neutral collection at layer $t = 1$ takes a single copy $\ket{\Psi_f}^{\otimes q}$; the only character of $\grp Z_1 = \grp 1$ is the trivial character.
    By \Cref{lem:xdiag-explicit-generators}, the group $\grp A_t$ is isomorphic to $\bb F_2^{N_t}$.
    Forming a neutral collection at level $t + 1$, for $1 \leq t \leq r + d - 3$, requires at most $N_t + 1$ blocks of length $b_t$ consisting of labeled post-measurement states produced by applying \Cref{lem:xdiag-character-POVM} to neutral collections at layer $t$.
    This requires classical computation $O(N_t^3)$ for Gaussian elimination.
    By \Cref{thm:RBSA-preserves-gap} and \Cref{lem:xdiag-gap}, the bounds $\mu_t$ on the moduli of the overlaps at layer $t$, so that layer $t$ has gap $1 - \mu_t$, satisfy $\mu_1 = (1 - \gamma)^{q/2}$ and $\mu_{t+1} = (N_t + 1)\, 2^{N_t/2}\, \mu_t^{b_t}$.
    We take
    \begin{equation}
        \begin{aligned}
            b_1 &= \left\lceil \frac{\sum_{t = 1}^{r + d - 3}\big(2\ln(N_t + 1) + N_t\ln 2\big) + 4\ln 2}{-2^r \ln(1 - \gamma)} \right\rceil, \\
            b_t &= 1,
                 \quad (2 \leq t \leq r + d - 3), \\
            \gamma &= 4 \cdot 2^{-d}\left(1 - 2^{-d}\right)\sin^2\!\left(\frac{\pi}{2^r}\right)
        \end{aligned}
    \end{equation}
    using $N_1 = n$.
    With $b_t = 1$ for $t \geq 2$, each layer multiplies the overlap bound by $(N_t + 1)2^{N_t/2} \geq 1$, so the $\mu_t$ increase with $t$ and it suffices to bound the last one.
    Unrolling the recursion gives
    \begin{equation}
        \begin{aligned}
            \mu_{r + d - 2} = (1 - \gamma)^{q b_1/2} \prod_{t = 1}^{r + d - 3} (N_t + 1)\, 2^{N_t/2} \leq \frac{1}{4}
        \end{aligned}
    \end{equation}
    by the choice of $b_1$, so every layer has gap $1 - \mu_t \geq 3/4$.
    Thus $b_1 = 2^{O(r + d)}n^{\min(d,\, r + d - 3)}$ and $b_t = 1$ for $t \geq 2$.
    We can bound $N_t$ by
    \begin{equation}
        \begin{aligned}
            N_t \leq \sum_{s = 1}^{\min(d,t)} \binom{n}{s} \leq (en/\min(d,t))^{\min(d,t)}
        \end{aligned}
    \end{equation}
    by~\cite[Proposition~1.4]{Jukna_2011_extremal_combinatorics}.
    Putting this all together, forming a single neutral collection at level $r + d - 2$ takes
    \begin{equation}
        \begin{aligned}
            b_1 \prod_{t = 1}^{r + d - 3} (N_t + 1) = 2^{O(r + d)}n^{e(r,d) - d}
        \end{aligned}
    \end{equation}
    many copies of $\ket{\Psi_f}^{\otimes q}$.
    The same copy cost holds for $\ket{\Psi_f}$ with the $2^r$ being absorbed into the $2^{O(r+d)}$.
    
    Each copy will have necessitated the application of $N_t = O(n^{\min(d,t)})$ diagonal unitaries at the $(t+1)$th level of the Clifford hierarchy at each step for the Hadamard tests by \Cref{lem:xdiag-character-POVM} for a total cost per copy of $O(rn^d)$ gates per copy.
    The classical computation cost of forming a neutral collection is $O(N_t^3)$ for Gaussian elimination.
    This computation is run every time we form a neutral collection at layer $t$ for a total classical compute cost of 
    \begin{equation}
        \begin{aligned}
            \sum_{t = 1}^{r + d - 3} O(N_t^3) \prod_{s = t+1}^{r + d - 3} (N_s+1)b_s.
        \end{aligned}
    \end{equation}
    By the same bounds as above, the total classical computational cost of forming a single neutral collection at level $t = r + d - 2$ is $2^{O(r+d)}n^{e(r,d)}$, since each term is at most $N_t^2 \prod_{s = 1}^{r + d - 3}(N_s + 1)$ and $2\min(d,t) \leq d + \min(d,\, r + d - 3)$.
    By \Cref{lemma:learning-projection}, learning $\grp L_t$ with probability at least $1 - \delta_t$ for $t = r + d - 3$ requires $O(n^d\log (1/\delta_t))$ many neutral collections at level $r + d - 2$ (recall that $\grp L_t := \grp H_{t + 1}$ lies at level $t + 1$).
    Evaluating the $O(n^d)$ labels of \Cref{cor:xdiag-base-case}, each a sum over the $qK = 2^{O(r+d)}n^{e(r,d) - d}$ copies in a collection, takes time $2^{O(r+d)}n^{e(r,d)}$ per collection, which dominates the classical cost of forming it.
    The final Gaussian elimination over the $O(n^d)$ generators of the top layer takes time $O(n^{3d})$, which is within the bound below when $d + 2r \geq 6$.
    
    This brings the total copy cost of learning $\grp L_t$ with probability at least $1 - \delta_t$ for $t = r +d -3$ to $2^{O(r+d)}n^{e(r,d)}\log(1/\delta_t)$ copies and classical compute in time $2^{O(r+d)}n^{e(r,d) + d}\log(1/\delta_t)$.
    If we want the total failure probability of learning $\grp H_f$ to be $\delta$, then from the union bound we would have $\delta_t = O(\delta/(r+d))$.
    However, this dependency on $r+d$ can be absorbed into the $2^{O(r+d)}$ term to obtain the desired result.
    
    The cost, both in copies and in compute, is dominated by the base case (learning $\grp L_{r + d - 3}$) due to the exponential dependence on the layer $t$; the lift and phase learning steps all work at lower layers and are thus no more expensive, up to a constant.
    Worth noting is that the gadget of \Cref{cor:xdiag-lift} used to learn the lift and the gadget of \Cref{cor:xdiag-phase-learning} used to learn the phase require a classically controlled phase gate of level at most $r + 1$ of the Clifford hierarchy.
    For $d < 3$, this would constitute the gate at the highest level of the Clifford hierarchy.
\end{proof}

\begin{icor}\label{cor:xdiag-general}
    Consider a group $\grp G \subgroupeq \xdiag{k}$ and a state $\ket{\Psi}$ that is uniquely stabilized, up to phase, by some subgroup of $\grp G$.
    Let $\grp H \subgroupeq \grp G$ be the group of all elements of $\grp G$ that stabilize $\ket{\Psi}$ up to phase.
    Then every $G \in \grp G \setminus \grp H$ satisfies
    \begin{equation}
        \begin{aligned}
            &|\bra{\Psi} G \ket{\Psi}|^2 \leq 1 - \gamma_k, \\
            &\gamma_k = 4 \cdot 2^{-(k+1)}\left(1 - 2^{-(k+1)}\right)\sin^2\!\left(\frac{\pi}{2^{k+1}}\right),
        \end{aligned}
    \end{equation}
    and we can identify $\grp H$, and hence $\ket{\Psi}$ up to a global phase, with probability at least $1 - \delta$ using $C_k^{(1)}n^{\rm{poly}(k)}\log(1/\delta)$ copies, $C_k^{(2)}n^{\rm{poly}(k)}\log(1/\delta)$ non-Clifford gates, and $C_k^{(3)}n^{\rm{poly}(k)}\log(1/\delta)$ classical computation for $C_k^{(1)},C_k^{(2)},C_k^{(3)}$ absolute constants depending only on $k$.
    In particular, this applies to the Clifford-hierarchy stabilizer states of~\cite{fechisin2026cliffordhierarchystabilizerformalismapplications}.
\end{icor}

\begin{proof}
    The gap follows as in the proof of \Cref{lem:xs-quantization-lemma}, with \cite[Theorem~IV.8]{fechisin2026cliffordhierarchystabilizerformalismapplications} in place of \cite[Theorem~6]{Ni_JMP_2015_noncommuting_stabilizers} and \Cref{lem:xdiag-gap} with $r = d = k + 1$ in place of \Cref{cor:xdiag-quantization}.
    In practice, one should take $r,d$ smallest so that $\grp G \subgroupeq \grp G_{2^r,d}$ up to phase, but $r = d = k+1$ suffices.
    For learning, the machinery of \Cref{thm:xdiag} assumes that $\grp G$ is contained, up to global phase, in some $\grp G_{2^r, d}$, and by \cite[Theorem~3]{Cui_PRA_2017_diagonal_gates}, $r = d = k$ always suffices.
    The proof then proceeds almost identically to that of \Cref{thm:xdiag}, using the $2^{k+2}$th tensor power to remove the phases, since every element of $\xdiag{k}$ has order dividing $2^{k+2}$, and recovering them at the end as in \Cref{cor:xdiag-phase-learning}.
    The only other major difference is that the kernels $\grp C_t$ will, in general, be nontrivial.
\end{proof}

\subsubsection{Learning Stabilizers of a Subspace}
\label{sssec:learning-subspace-stabilizers}

The StateHSP framework is surprisingly applicable to problems that do not appear to be StateHSPs.
The high level picture is to take an object and encode it into a quantum state in such a way that the object's symmetries become unitary.
Provided that we can manifest some kind of gap condition, the resulting problem will be a StateHSP.
We will describe a rich class of physically motivated StateHSPs in \Cref{sec:dynamical-symmetry-learning}, but first we can study a simpler model problem.

In algebra, perhaps the two most famous maps that fit the description arise from Cayley's theorem, which is at the heart of the reduction between HSP and StateHSP, and the Pl\"ucker embedding which we explore now.
Fix a finite dimensional Hilbert space $\cal H$. 
The Pl\"ucker embedding is the map taking a $K$-dimensional vector space $\cal U \subseteq \cal H$ with basis $\ket{u_1},\dots,\ket{u_K}$ to the ray $\set{\alpha \ket{u_1} \wedge \ket{u_2} \wedge \dots \wedge \ket{u_K} \, : \, \alpha \in \bb C}$.
This $K$-fold wedge product has many names in different fields but it is most common in quantum computing to refer to it as a \df{Slater determinant}.
We will use the term \df{Slater state} to refer to any Slater determinant with norm $1$.
Regardless, we denote it by $\ket{\det(u_1,\dots,u_K)} \in \cal H^{\otimes K}$.
While the embedding appears to be basis dependent, the following standard lemma shows that it is not.
\begin{ilem}
    Let $A \in \grp{GL}(\cal H)$ be an invertible matrix such that $A \cal U \subseteq \cal U$.
    Then 
    \begin{equation}
        \begin{aligned}
            A^{\otimes K} \ket{\det(u_1,\dots,u_K)} = \det(A|_{\cal U}) \ket{\det(u_1,\dots,u_K)}.
        \end{aligned}
    \end{equation}
    In particular, if $\ket{v_1},\dots,\ket{v_K}$ is another basis of $\cal U$ and $A\ket{v_i} = \ket{u_i}$ for each $i$, then 
    \begin{equation}
        \begin{aligned}
            \ket{\det(u_1,\dots,u_K)} = \det(A|_{\cal U}) \ket{\det(v_1,\dots,v_K)}.
        \end{aligned}
    \end{equation}
    If $A$ is unitary, then $\det(A|_{\cal U})$ will just be a phase.
    So, if $\ket{u_1},\dots,\ket{u_K}$ and $\ket{v_1},\dots,\ket{v_K}$ are two orthonormal bases for $\cal U$, their Slater states are the same up to a global phase.
    Thus, it makes sense to say that every subspace has a unique Slater state $\ket{\det \cal U}$ (up to global phase).
\end{ilem}

\begin{icor}
    Let $\grp H \subgroupeq \grp U(\cal H)$ be such that $\cal U$ is an invariant subspace of all $h \in \grp H$, that is, $\grp H \cal U \subseteq \cal U$.
    Then the Slater state $\ket{\det \cal U}$ of $\cal U$ is jointly stabilized, up to global phase, by $\grp H^{\otimes K}$.
\end{icor}

\begin{icor}\label{cor:slater-gap}
    Let $\grp H \subgroupeq \grp G \subgroupeq \grp U(\cal H)$ with $\grp G$ finite, with $\grp H$ satisfying $\grp H \cal U \subseteq \cal U$ and $\varepsilon > 0$ such that
    \begin{equation}
        \begin{aligned}
            \min_{\ket{\Psi}\in\cal U}\max_{\ket{\Phi}\in \cal U} |\bra{\Phi} g \ket{\Psi}| \leq 1 - \varepsilon, \; \forall g \in \grp G\setminus \grp H,
        \end{aligned}
    \end{equation}
    where $\ket{\Psi}$ and $\ket{\Phi}$ range over unit vectors.
    Then, we obtain a gap 
    \begin{equation}
        \begin{aligned}
            |\bra{\det \cal U}g^{\otimes K}\ket{\det \cal U}| \leq 1 - \varepsilon, \; \forall g \in \grp G \setminus \grp H.
        \end{aligned}
    \end{equation}
\end{icor}
\begin{proof}
    The overlap $\bra{\det \cal U} g^{\otimes K} \ket{\det \cal U}$ is the determinant of the $K \times K$ matrix
    \begin{equation}
        \begin{aligned}
            M_{ij} = \bra{u_i} g \ket{u_j}
        \end{aligned}
    \end{equation}
    for $\ket{u_1},\dots, \ket{u_K}$ any orthonormal basis of $\cal U$.
    The singular values $c_1,\dots,c_K$ of $M$ are the cosines of the canonical angles between $\cal U$ and $g\cal U$, and thus the determinant of $M$ is, up to phase, the product $c_1\cdots c_K$.
    The smallest singular value is $\min_{\ket{\Psi}} \max_{\ket{\Phi}} |\bra{\Phi} g \ket{\Psi}|$, so the gap guarantees that at least one $c_j$ is at most $1 - \varepsilon$ when $g \in \grp G \setminus \grp H$, and we conclude
    \begin{equation}
        \begin{aligned}
            |\bra{\det \cal U}g^{\otimes K}\ket{\det \cal U}| = c_1\cdots c_K \leq 1-\varepsilon,
            \; \forall g \in \grp G \setminus \grp H.
        \end{aligned}
    \end{equation}
\end{proof}

For the more general case, consider a group $\grp H \subgroupeq \grp G$ for $\grp G$ finite, a representation $R : \grp G \to \grp U(\cal H)$, a subspace $\cal U \subseteq \cal H$, and $\varepsilon > 0$ such that 
\begin{equation}
    \begin{aligned}
        R(\grp H) \cal U \subseteq \cal U, \\
        \min_{\ket{\Psi}\in\cal U} \max_{\ket{\Phi} \in\cal U} |\bra{\Phi} R(g) \ket{\Psi}| \leq 1 - \varepsilon, \;\forall g \in \grp G \setminus \grp H.
    \end{aligned}
\end{equation}
Each $h \in \grp H$ only stabilizes $\ket{\det \cal U}$ up to the phase $\det(R(h)|_{\cal U})$.
Letting $N$ be the exponent of $\grp G$, we have $\det(R(h)|_{\cal U})^N = \det(R(h^N)|_{\cal U}) = 1$, so we can learn $\grp H$ by solving the StateHSP $(R^{\otimes KN}, \ket{\det\cal U}^{\otimes N}, 1 - (1 - \varepsilon)^N)$.
The tensor power only loses the scalars of $\grp G$, and these lie in $\grp H$ since they preserve $\cal U$, so no additional phase learning step is needed.

For this procedure to work, we must assume access to the Slater state $\ket{\det\cal U}$, which is our most non-trivial assumption.
The gap, for instance, is a comparatively lax assumption, only requiring a single vector in $\cal U$ to be rotated out of the subspace.
Depending on the access model and the size of the dimension $K$, there are different methods of computing the Slater states.

\begin{figure}[H]
    \centering
    \begin{quantikz}[row sep={0.6cm,between origins}, column sep=0.3cm]
    \lstick{$\sigma$} & \qwbundle{}  & \ctrl{1}           & \\
    \lstick{$1$}      & \qwbundle{n} & \gate[3]{P_\sigma} & \\
    \lstick{$\vdots$} &              &                    & \\
    \lstick{$K$}      & \qwbundle{n} &                    &
    \end{quantikz}
    \caption{The controlled permutation $\sum_{\sigma \in S_K} \ket{\sigma}\bra{\sigma} \otimes P_\sigma$, where $P_\sigma$ permutes the $K$ registers of $n$ qubits each according to $\sigma$. The controlled permutation can be implemented with $O(K^2 n)$ controlled swaps by building up $\sigma$ one transposition at a time~\cite[Section~4]{Barenco_SIAMJComput_1997_symmetrization}, or with sorting networks~\cite{Abrams_PRL_1997_fermi_simulation,Berry_npjQI_2018_fermionic_eigenstates}.}
    \label{fig:ctrl-perm}
\end{figure}
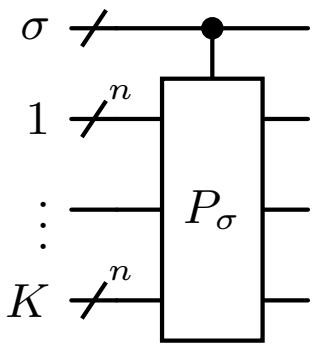

\begin{ilem}[Slater States Given Copies]\label{lem:slater-states-from-copies}
    Suppose we have access to copies $\ket{u_i}$ for $i\in [K]$ of an orthonormal basis for the space $\cal U$.
    Then, we can prepare the Slater state $\ket{\det \cal U}$ with probability $1/K!$ using $K$ total copies.
\end{ilem}
\begin{proof}
    We begin by preparing the ancilla state
    \begin{equation}
        \begin{aligned}
            \frac{1}{\sqrt{K!}} \sum_{\sigma \in S_K} \ket{\sigma}
        \end{aligned}
    \end{equation}
    and then apply the circuit of \Cref{fig:ctrl-perm} to the state $\ket{u_1}\otimes \cdots \otimes \ket{u_K}$ to prepare the state
    \begin{equation}
        \begin{aligned}
            \frac{1}{\sqrt{K!}} \sum_{\sigma \in S_K} \ket{u_{\sigma(1)}u_{\sigma(2)}\dots u_{\sigma(K)} , \sigma}.
        \end{aligned}
    \end{equation}
    Finally we measure to see if the ancilla is $\frac{1}{\sqrt{K!}}\sum_{\sigma \in S_K} \operatorname{sgn}(\sigma) \ket{\sigma}$ which is true with probability $1/K!$.
    On success, we have the state
    \begin{equation}
        \begin{aligned}
            \frac{1}{\sqrt{K!}} \sum_{\sigma \in S_K} \operatorname{sgn}(\sigma) \ket{u_\sigma} = \ket{\det \cal U}, \; \ket{u_\sigma} = \bigotimes_{i = 1}^K \ket{u_{\sigma(i)}}.
        \end{aligned}
    \end{equation}
    This is the symmetric-subspace projection of~\cite[Section~3]{Barenco_SIAMJComput_1997_symmetrization}, with the sign character of $S_K$ in place of the trivial character.
\end{proof}

\begin{icor}\label{cor:slater-copies}
    Suppose we have access to copies $\ket{u_i}$ for $i\in [K]$ of an orthonormal basis for the space $\cal U$.
    We can prepare a Slater state with probability at least $1 - \delta$ using $K\,\lceil K!\, \ln(1/\delta) \rceil$ many copies.
\end{icor}
\begin{proof}
    Repeat \Cref{lem:slater-states-from-copies} $T = \lceil K!\,\ln(1/\delta)\rceil$ times.
    All attempts fail with probability $(1 - 1/K!)^T \leq e^{-T/K!} \leq \delta$.
\end{proof}

\begin{icor}
    Suppose we have access to copies $\ket{u_i}$ for $i\in [K]$ of an orthonormal basis for the space $\cal U$.
    Then, we can prepare a Slater state with probability at least $1 - \delta$ using at most $e\,T + K\sqrt{T\ln(2/\delta)/2}$ many copies, where $T = \lceil K!\,\ln(2/\delta)\rceil$.
\end{icor}
\begin{proof}
    We build $\ket{\det(u_1,\dots,u_j)}$ one particle at a time, starting from $\ket{u_1}$ and restarting on failure.
    Given $\ket{\det(u_1,\dots,u_j)}\otimes \ket{u_{j+1}}$, we first prepare the ancilla state
    \begin{equation}
        \begin{aligned}
            \frac{1}{\sqrt{j+1}}(\ket{0} + \sum_{i=1}^{j}\ket{i}).
        \end{aligned}
    \end{equation}
    We then swap registers $i$ and $j + 1$ controlled on $\ket{i}$, yielding the state
    \begin{equation}
        \begin{aligned}
            \frac{1}{\sqrt{j+1}} \Big(&\ket{\det(u_1,\dots,u_j),u_{j+1}}\ket{0} \\
            + \sum_{i = 1}^{j} &\mathrm{SWAP}_{i,j+1}\ket{\det(u_1,\dots,u_j),u_{j+1}}\ket{i}\Big).
        \end{aligned}
    \end{equation}
    Finally, we measure whether the ancilla is $\frac{1}{\sqrt{j+1}}(\ket{0} - \sum_{i=1}^{j}\ket{i})$.
    This is one stage of the network of~\cite[Section~4]{Barenco_SIAMJComput_1997_symmetrization}, again with the sign character in place of the trivial character.
    
    This projects onto the antisymmetric subspace of the first $j+1$ registers, and since $\ket{u_{j+1}}$ is orthogonal to $\ket{u_1},\dots,\ket{u_j}$, it succeeds with probability $1/(j+1)$, yielding $\ket{\det(u_1,\dots,u_{j+1})}$.
    An attempt therefore reaches stage $j$ with probability $1/(j-1)!$, so it uses at most $K$ and in expectation $\sum_{j=1}^K 1/(j-1)! < e$ copies, and it succeeds with probability $1/K!$.
    With probability at least $1 - \delta/2$ one of the first $T$ attempts succeeds, and by Hoeffding's inequality the first $T$ attempts use at most $e\,T + K\sqrt{T\ln(2/\delta)/2}$ copies with probability at least $1 - \delta/2$.
\end{proof}

Alternatively, if we assume access to a black-box unitary $V$ mapping the first $K$ standard basis vectors to $\ket{u_1},\dots,\ket{u_K}$, then we can produce copies of the Slater state deterministically using $K$ applications of $V$ and a single copy of $\ket{e_1}\wedge\dots \wedge\ket{e_K}$ which can be prepared deterministically with the antisymmetrization algorithms of~\cite{Abrams_PRL_1997_fermi_simulation,Berry_npjQI_2018_fermionic_eigenstates}.
This is an access assumption far beyond what we have assumed previously in this work, so we mostly mention it for completeness.

Similarly, if we assume access to copies of the state $\frac{1}{\sqrt{K}}\sum_{i = 1}^K \ket{u_i,\overline{u}_i}$, which is the purification of the maximally mixed state of $\cal U$, then the overlap with $g \otimes \overline{g}$ is $\sum_{i = 1}^K c_i^2 / K$, for $c_1,\dots,c_K$ the cosines of the canonical angles as in \Cref{cor:slater-gap}, which gives a weaker gap than the Slater state.
Thus, unlike in the Slater case, to bound the overlap by $1 - \varepsilon$ we would need the canonical angles to be large on average, $\frac{1}{K}\sum_{i=1}^K c_i^2 \leq 1 - \varepsilon$, rather than just one of them.
A method similar to this is fleshed out in detail in \cite{Holt_arXiv_2026_learning_quantum_symmetries}, so we will not explore it further here.
 
Even with the $O(K!)$ dependency from post-selection, there are some genuine applications of this approach.
The gap theorems \Cref{lem:xs-quantization-lemma} and \Cref{lem:xdiag-gap} assume that there is a unique state stabilized, up to phase, by the groups involved.
This assumption cannot be easily removed.
However, if we know \textit{a priori} that $\grp H$ stabilizes orthonormal states $\ket{u_1},\dots,\ket{u_K}$, each up to an individual phase, then we can instead search for the group $\grp H' \subgroupeq \grp G$ of all elements $h \in \grp G$ satisfying $R(h)\cal U \subseteq \cal U$, where $\cal U$ is the space spanned by the states $\ket{u_1},\dots,\ket{u_K}$.
This group always contains $\grp H$, and so long as every element $g \in \grp G$ with $R(g)\cal U \subseteq \cal U$ acts diagonally on the basis $\ket{u_1},\dots,\ket{u_K}$, we have $\grp H' = \grp H$.

Another application that arises when the condition above does not hold is learning the logical operators of a code with a small number $k$ of logical qubits.
Here $\cal U$ is the code space, of dimension $K = 2^k$, and $\ket{u_1},\dots,\ket{u_K}$ are logical basis states.
The group $\grp H'$ then consists of every element of $\grp G$ that preserves the code space.
It contains the elements acting on $\cal U$ as scalars, such as the stabilizers of the code that lie in $\grp G$, together with every element of $\grp G$ that implements a logical operator.
Learning $\grp H'$ therefore learns, all at once, the group of logical operators of the code that can be implemented within $\grp G$, modulo those acting on $\cal U$ as scalars.
For instance, taking $\grp G$ to be one of the groups $\xdiag{\ell}$ of \Cref{lem:xdiag-upper-central-series} learns every logical gate of the code that is a product of $X$-type Paulis and diagonal gates at level at most $\ell$.
Moreover, the gap of \Cref{cor:slater-gap} only requires each element of $\grp G$ that fails to preserve the code space to move a single codeword far from $\cal U$, rather than every codeword.

\subsection{Resource comparison to indirect algorithms}
\label{ssec:indirect_algorithms}

As mentioned previously, there exists a reduction from StateHSP to HSP via orthogonality amplification \cite{Bouland_STOC_2025_state_hidden_subgroup}.
The StateHSP promises allow us to create states that are exponentially close to the usual coset states needed for a HSP algorithm. 
Thus, creating a state arbitrarily close to a coset state requires only $\rm{polylog} |\grp G|$ many copies.
This follows from the discussion following \cite[Fact~3.3]{Bouland_arXiv_2024_state_hidden_subgroup}, which is the public access version of \cite{Bouland_STOC_2025_state_hidden_subgroup}.

In this section, we analyze the copy and gate cost of this reduction. 
We assume access to an efficient HSP solver that accepts coset states instead of a hiding function.
Specifically, we will consider the HSP solvers presented in \cite{Imran_QuantumInfProcess_2024_zero_sum, Friedl_SIAMJComput_2014_hidden_translation} as these solvers work in many of the same regimes that we study and accept coset states as inputs.
We make no attempt at improving the HSP solvers themselves, treating them as black-box algorithms.
What we will see is that, in all but a few edge cases, our direct algorithm outperforms \textit{indirectly} solving the StateHSP through the reduction. 
We will also briefly discuss a hybrid strategy using both methods and conclude with some numerics demonstrating the performance of all the algorithms.

\Cref{alg:learn} assumes access to primitives which then determine the gate and copy cost, so we must consider some example problems.
The problems we will choose are those detailed in \Cref{sssec:d4n} and \Cref{sssec:generalized-phase-states}.
\Cref{tab:hsp-algorithms} contains our computations of the copy and gate costs of each of the three methods.
Each of these computations amounts to an argument roughly on par with the proof of \Cref{thm:xdiag} and in fact much of the machinery is similar.
However, a full explanation of these results is out of the scope of this paper.
We also note that we were unable to obtain an exact gate count in the generalized phase state, hence the $O(d)$ term in each of the exponents there.
Comparing exponents in \Cref{tab:hsp-algorithms}, the gate count of \Cref{alg:learn} exceeds the explicit part $n^{d(2r+d-3)/2}$ of the HSP gate counts by a factor of $n^{2d-1}$ for $r = 2$ and $n^{2d}$ for $r \geq 3$.
So, our algorithm only outperforms on gate count if the coefficient in the $O(d)$ term is at least $2$.

\begin{table*}[t]
\centering
\footnotesize
\renewcommand{\arraystretch}{1.25}
\setlength{\tabcolsep}{3pt}
\begin{tabular}{@{}p{0.12\textwidth}p{0.10\textwidth}p{0.34\textwidth}p{0.17\textwidth}p{0.21\textwidth}@{}}
\hline
\raggedright Result & \raggedright Case & \raggedright Access & \raggedright Copies & \raggedright Gates \tabularnewline
\hline
\multicolumn{5}{@{}l@{}}{\emph{This work} (no group register, no reduction)} \tabularnewline
\raggedright \Cref{alg:learn} & \raggedright $D_4^n$
  & \raggedright Copies of the state; Hadamard tests with one ancilla; mid-circuit measurement with classical feed-forward
  & \raggedright $O(n^3\log n)$
  & \raggedright $O(n^4\log n)$; Clifford \tabularnewline
\raggedright \Cref{cor:xs-learning} & \raggedright $\XS$ stabilizer states
  & \raggedright Copies of the state; Hadamard tests with one ancilla; mid-circuit measurement with classical feed-forward
  & \raggedright $O(n^3\log n)$
  & \raggedright $O(n^4\log n)$; Clifford, plus at most $n$ classically controlled $T$-type gates \tabularnewline
\raggedright \Cref{alg:learn} & \raggedright Phase states
  & \raggedright Copies of the state; Hadamard tests with one ancilla; mid-circuit measurement with classical feed-forward
  & \raggedright $r=2$: $2^{O(d)}n^{(d^2+3d-2)/2}$;\newline $r\geq 3$: $2^{O(r+d)}n^{d(d+2r-1)/2}$
  & \raggedright $r=2$: $2^{O(d)}n^{(d^2+5d-2)/2}$;\newline $r\geq 3$: $2^{O(r+d)}n^{d(d+2r+1)/2}$;\newline uses gates at level $\le\max(r+d-2,r+1)$ \tabularnewline
\hline
\multicolumn{5}{@{}p{0.96\textwidth}@{}}{\raggedright\emph{Reduction to HSP}~\cite{Bouland_arXiv_2024_state_hidden_subgroup} (cost per coset state; included in the rows below)} \tabularnewline
\raggedright Orthogonality amplification & \raggedright $D_4^n/\XS$
  & \raggedright Copies of the state; group register of $3n$ qubits; controlled action $|g\rangle|\psi\rangle\mapsto|g\rangle g|\psi\rangle$
  & \raggedright $O(n)$
  & \raggedright $O(n^2)$; Clifford+$\rm{CS}$ gates (for $\XS$, plus at most $n$ classically controlled $T$-type gates) \tabularnewline
\raggedright Orthogonality amplification & \raggedright Phase states
  & \raggedright Copies of the state; group register of $O(n^d)$ qubits; controlled action $|g\rangle|\psi\rangle\mapsto|g\rangle g|\psi\rangle$
  & \raggedright $O(n^d)$
  & \raggedright $O(n^{2d})$; uses gates at level $\le r+d-1$ \tabularnewline
\hline
\multicolumn{5}{@{}l@{}}{\emph{Friedl--Ivanyos--Magniez--Santha--Sen~\cite{Friedl_SIAMJComput_2014_hidden_translation}} (bounded error)} \tabularnewline
\raggedright Thm.~4.16 & \raggedright $D_4^n/\XS$
  & \raggedright QFTs over $\mathbb Z_2$; coherent operations on blocks of coset states
  & \raggedright $O(n^3\log^2 n)$
  & \raggedright $O(n^5\log^2 n)$; Clifford+$\rm{CS}$+Toffoli gates (for $\XS$, plus at most $n$ classically controlled $T$-type gates) \tabularnewline
\raggedright Thm.~4.13 & \raggedright Phase states
  & \raggedright QFTs over $\mathbb Z_2$; coherent operations on blocks of coset states
  & \raggedright $\tilde O(n^{d(2r+d-1)/2})$
  & \raggedright $n^{d(2r+d-3)/2+O(d)}$; uses Toffoli gates and gates at level $\le r+d-1$ \tabularnewline
\hline
\multicolumn{5}{@{}l@{}}{\emph{Imran--Ivanyos~\cite{Imran_QuantumInfProcess_2024_zero_sum}} (bounded error)} \tabularnewline
\raggedright Prop.~3 & \raggedright $D_4^n/\XS$
  & \raggedright QFTs over $\mathbb Z_2$; coherent operations on $\le\log_2|\mathbf G|+1$ coset states at a time
  & \raggedright $O(n^5)$
  & \raggedright $O(n^6)$; Clifford+$\rm{CS}$+Toffoli gates (for $\XS$, plus at most $n$ classically controlled $T$-type gates) \tabularnewline
\raggedright Prop.~3 & \raggedright Phase states
  & \raggedright QFTs over $\mathbb Z_2$; coherent operations on $\le\log_2|\mathbf G|+1$ coset states at a time
  & \raggedright $O(n^{d(2r+d+3)/2})$
  & \raggedright $n^{d(2r+d-3)/2+O(d)}$; uses Toffoli gates and gates at level $\le r+d-1$ \tabularnewline
\hline
\end{tabular}
\caption{Algorithms for learning $D_4^n$-stabilized states, $\XS$ stabilizer states and phase states with $q=2^r$ and degree $d$ ($r$, $d$ constant), with constant success probability. The $\tilde O$ hides factors polylogarithmic in $n$, and the $O(d)$ in the HSP gate counts hides an absolute constant. The HSP rows include the reduction and require its access; their non-Clifford gates are the controlled action and the reversible group arithmetic.}
\label{tab:hsp-algorithms}
\end{table*}

To compare these three approaches in practice, we ran numerics estimating the copy and non-Clifford gate counts of each method, all with failure probability $\delta = 0.1$.
For $n \leq 8$ qubits, we simulated \Cref{alg:learn}, with five runs per instance.
We used weak simulation in the sense of~\cite{VanDenNest_QuantumInfComput_2010_classical_simulation}: rather than storing the state of the algorithm, we sampled each measurement outcome from its exact distribution, which we computed from the expectation values $\bra\Psi g\ket\Psi$.
Copies are counted as copies of $\ket\Psi$, including those used to recover phases.
This was mainly a sanity check, as the numbers of copies and non-Clifford gates are determined by $n$, $\dim\grp C$ and $\dim\grp L$, and agreed with every simulated run.
For $n > 8$, we instead plot these numbers directly for $\dim\grp C = 0$ and $\dim\grp C = n/2$, both with $\dim\grp L = n$.
The only non-Clifford gates in \Cref{alg:learn} are the classically controlled $T$-type gates used to recover phases, at most one for each generator of $\grp H$ with nonzero $X$-part.
For the HSP routes, we did no quantum simulation, instead using our knowledge of the hidden subgroup to sample from the required probability distributions directly.
We ran both routes on exact coset states, with three runs per instance up to $n = 128$, and charged each coset state the number of copies noted in the table.
Both methods would be exact if supplied exact coset states, so the failure probability only enters in the reduction.
Preparing the coset states uses $\rm{CS}$ gates, and both routes require group arithmetic, which uses Toffoli and $\rm{CNOT}$ gates.
We leave Toffoli gates uncompiled so that a single Toffoli gate counts as a single non-Clifford gate.

\begin{figure}
    \centering
    \includegraphics[width=\columnwidth]{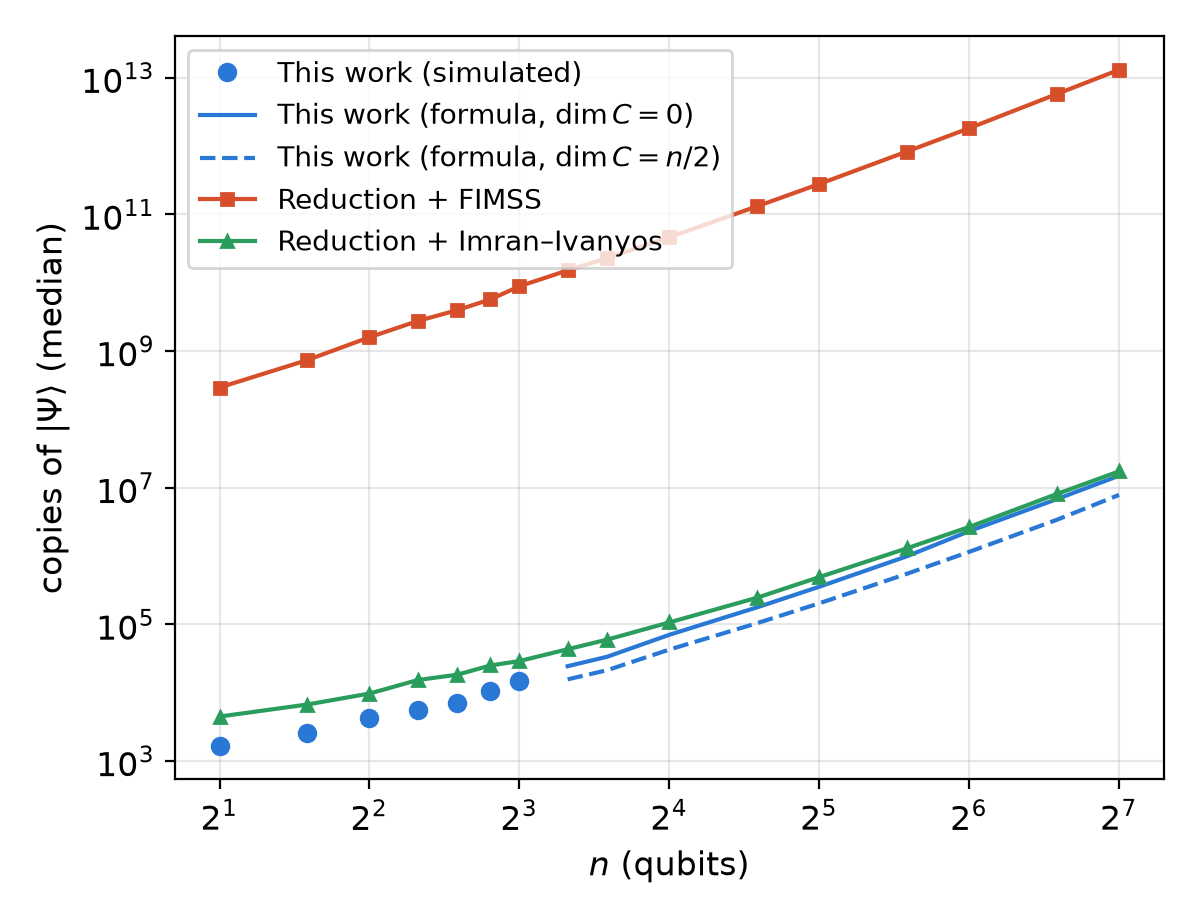}
    \caption{Total cost of copies for all three routes to learn random planted subgroup of $\XS(n)$. Exact circuit simulation is used for our algorithm for $n \leq 8$ qubits.}
    \label{fig:route_compare_copies}
\end{figure}

\begin{figure}
    \centering
    \includegraphics[width=\columnwidth]{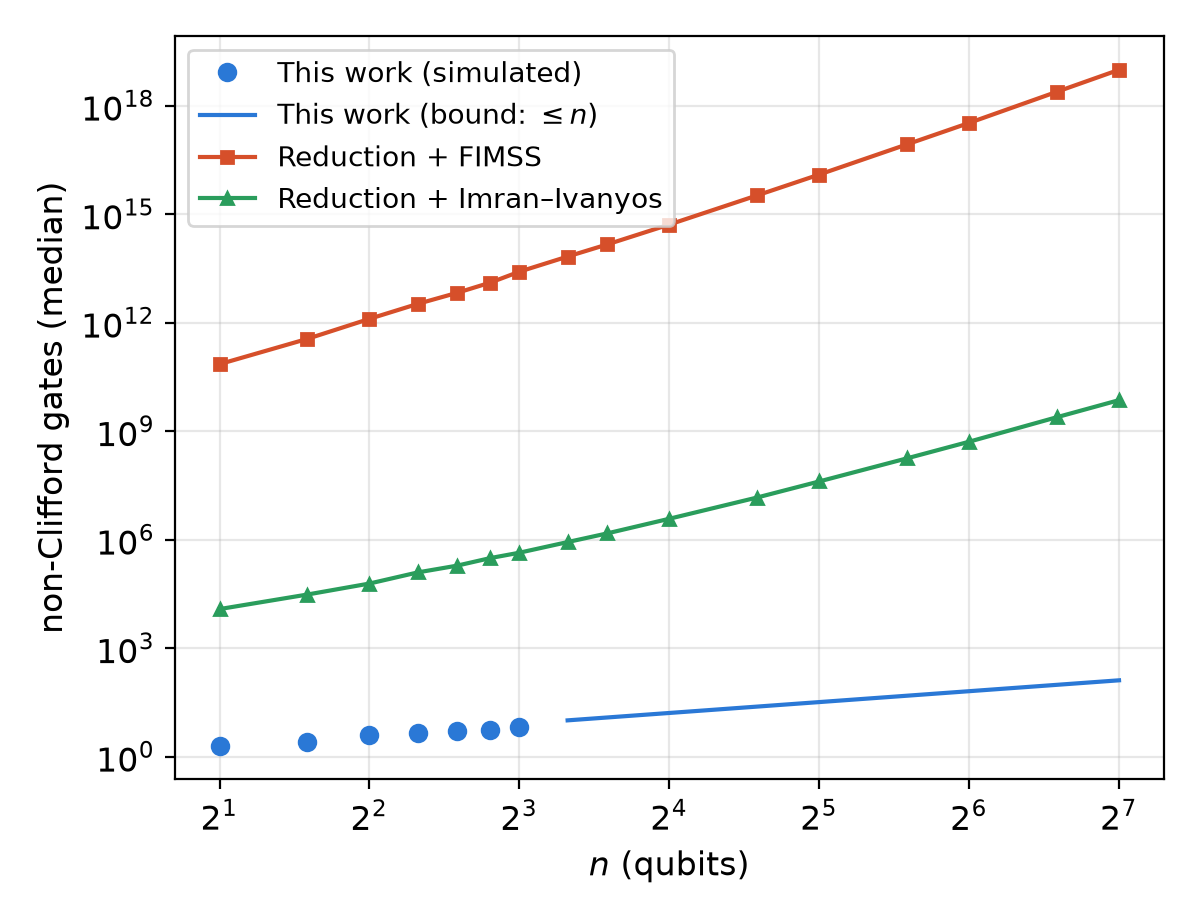}
    \caption{Total non-Clifford gates for all three routes to learn random planted subgroup of $\XS(n)$. Exact circuit simulation is used for our algorithm for $n \leq 8$ qubits.}
    \label{fig:route_compare_gates}
\end{figure}

In \Cref{fig:route_compare_copies,fig:route_compare_gates}, we compare the copy and non-Clifford gate costs of solving the StateHSP for planted hidden subgroups of $\XS(n)$.
Each point is the median over all runs on eight problem instances.
The first four problems are random phase states, prepared from $\ket{+}^{\otimes n}$ by applying $\rm{CZ}$ to each pair of qubits with probability $1/2$ and then random powers of $S$ and $X$ to every qubit.
The resulting states are generalized phase states.
As discussed in \Cref{sssec:generalized-phase-states}, the stabilizer groups of these states have a trivial kernel $\grp C$.
The solid blue line in \Cref{fig:route_compare_copies} shows the number of copies that would be needed under this assumption.
We remind the reader that this is actually the worst-case scenario in terms of copies, as it maximizes the index $[\grp Z : \grp C]$.
The second four problems are tensor products of random Pauli stabilizer states on blocks of one to three qubits, followed by $\rm{CZ}$ on each pair of qubits with probability $1/2$, random powers of $S$ and $X$ on every qubit, and a random permutation of the qubits.
For these instances, $\dim\grp C$ ranged from $2$ to $5$ at $n = 6$ to $8$. 
Since this number is roughly $n / 2$, the dashed blue line in \Cref{fig:route_compare_copies} shows the number of copies for $\dim\grp C = n/2$.
All runs of \Cref{alg:learn} and of the route through~\cite{Imran_QuantumInfProcess_2024_zero_sum} succeeded, while $6$ of the $384$ runs of the route through~\cite{Friedl_SIAMJComput_2014_hidden_translation} failed, within the allowed failure probability.

While designing \Cref{alg:learn}, we ran thousands of numerical examples and empirically noticed that the algorithm never failed in practice, despite having a nominal failure probability of $\delta = 0.1$.
This can be explained through a lack of tightness in various bounds throughout the procedure, such as the union bound, the choice of $b_t$ in \Cref{alg:rbsa}, and the number of characters that we chose to sample when solving an abelian StateHSP.
Such laxity can also be observed in \Cref{fig:route_compare_copies} when comparing the performance of the route of \cite{Imran_QuantumInfProcess_2024_zero_sum} to our own.
While \Cref{tab:hsp-algorithms} suggests that this route should perform the worst of all the routes with an $O(n^5)$ copy complexity, empirically, this worst case bound is far from saturated.

\begin{figure}
    \centering
    \includegraphics[width=\columnwidth]{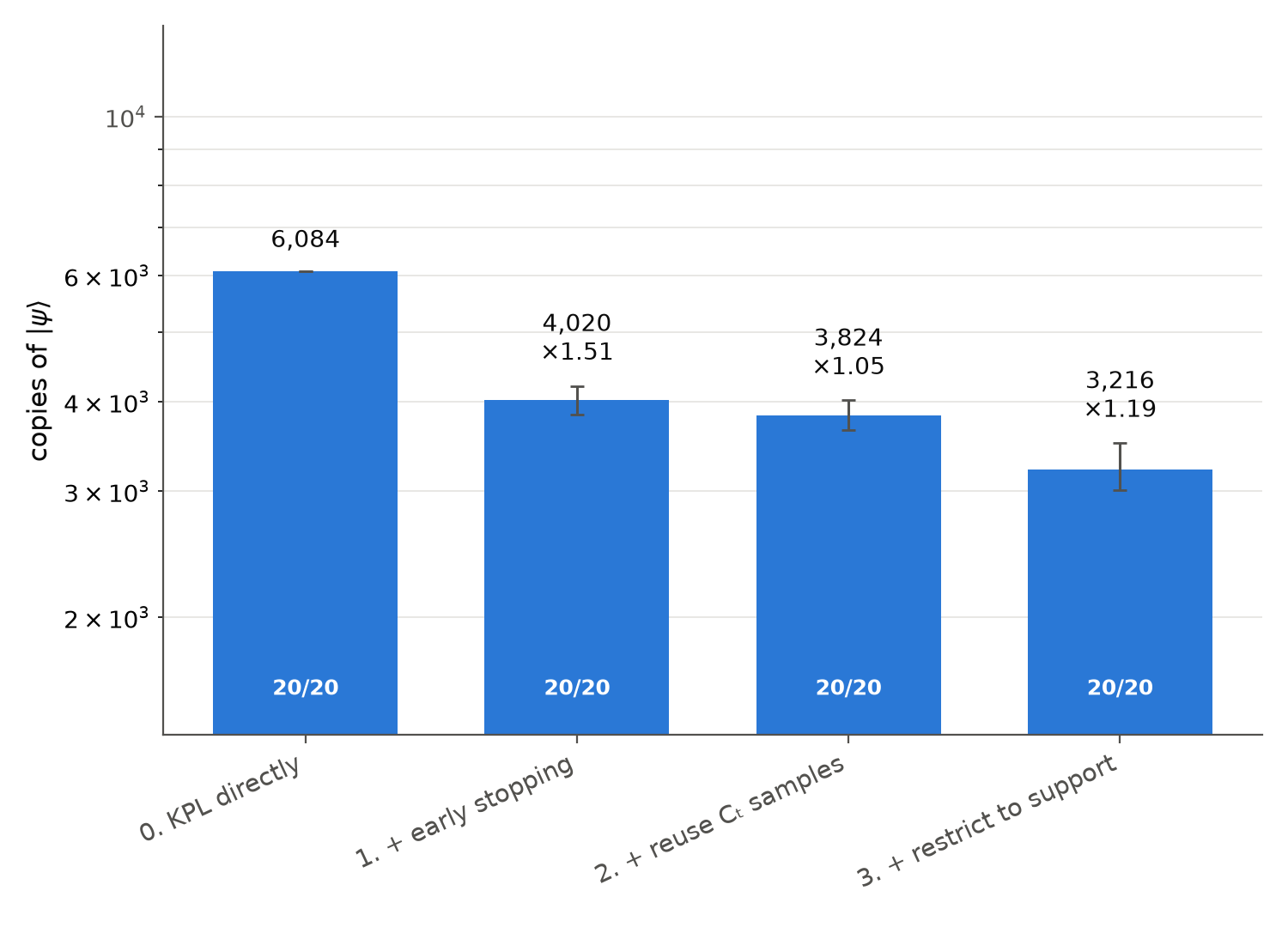}
    \caption{Total number of copies needed to learn a single planted subgroup of $\XS(6)$. The first column is from \Cref{thm:d4n}, each later column adds an additional optimization.}
    \label{fig:staircase5}
\end{figure}

In \Cref{fig:staircase5}, we show how some small improvements to the algorithm reduce the copy cost of \Cref{alg:learn} by nearly a factor of two.
We stress that this is numerical evidence.
While we will provide justifications for each of the improvements, we will not prove any rigorous decrease in the constant.
For this experiment, the hidden subgroup $\grp H \subgroupeq \XS(6)$ is generated by two randomly chosen elements, and $\ket\Psi$ is a state fixed by $\grp H$, chosen numerically to maximize the gap.
Bar~$0$ runs \Cref{alg:learn} with the parameters of \Cref{thm:d4n}, and each subsequent bar adds one improvement to the bar before it.
Each bar is the median over $20$ independent runs on this single instance, with whiskers giving the range.
Copies are counted as copies of $\ket\Psi$, including those used to recover phases and to learn the support, and a run succeeds if it outputs generators of $\grp H$.
Every run succeeded, and the median copy count falls from $6084$ in bar~$0$ to $3216$ in bar~$3$.
We now discuss the improvements in order.

Our first improvement adds an early stopping criterion to the abelian StateHSP portions of \Cref{alg:learn}.
The number of characters that we sample when solving an abelian StateHSP is dictated by \Cref{lemma:probability-mass-generated-subgroup}.
However, only samples that shrink the set of candidate subgroups actually contribute to the final learned subgroup.
Thus, instead of sampling a fixed number of characters, we stop once $T = \lceil (2/\kappa)\ln((D+1)/\delta')\rceil$ consecutive samples have failed to shrink this set, where $D$ is the dimension of the group being sampled.
While the candidate set is wrong, each fresh sample shrinks it with probability at least $\kappa/2$, so this rule fails with probability at most $(D+1)(1-\kappa/2)^T \le \delta'$, matching the failure probability of the fixed sample count.
The copy cost of this modification is shown in bar~$1$.

Our second improvement is much more straightforward.
We have, thus far, treated learning $\grp C$ and $\grp L$ as separate tasks with separate pools of copies for each.
However, the character information needed to form neutral collections is the same information that we use to learn $\grp C$.
By measuring these characters nondestructively and reusing the measured copies to form neutral collections, we save the copies that would otherwise be spent learning $\grp C$.
The copy cost of this modification is shown in bar~$2$.

Our third and final improvement restricts the problem to the support of $\ket\Psi$.
The support of $\ket\Psi$ spans an affine subspace $x_0 + V \subseteq \bb F_2^n$, which every element of $\grp H$ preserves.
Before running \Cref{alg:learn}, we learn $x_0 + V$ by measuring single copies of $\ket\Psi$ in the computational basis, stopping once $T_s$ consecutive outcomes have failed to enlarge $V$.
The diagonal elements of $\grp H$ are then determined by $x_0 + V$, so we quotient them out and run \Cref{alg:learn} on the reduced problem.
The gap promise of \Cref{thm:d4n} controls when this stopping rule is safe.
If the outcomes so far lie in a hyperplane $W = \{x : c\cdot(x + x_0) = 0\}$ of $x_0 + V$ and $p$ is the probability mass of $\ket\Psi$ off $W$, then $|\bra\Psi Z(c)\ket\Psi| = |1 - 2p|$ with $0 < p < 1$, so $Z(c) \notin \grp H$ and the gap promise gives $|1 - 2p| \le 1 - \varepsilon$, that is, $p \ge \varepsilon/2$.
Each outcome therefore enlarges $V$ with probability at least $\varepsilon/2$ while $V$ is incomplete, and stopping after $T_s = \lceil \ln((n+1)/\delta_s) / {-\ln(1-\varepsilon/2)} \rceil$ such outcomes fails with probability at most $\delta_s$.
For the instance in \Cref{fig:staircase5}, with $\varepsilon = 1 - 2^{-1/2}$ and $\delta_s = 0.05$, this gives $T_s = 32$.
The copy cost of this modification is shown in bar~$3$.

\section{Dynamical symmetry learning}
\label{sec:dynamical-symmetry-learning}
One problem that motivated this line of work in Ref.~\cite{Lee_arXiv_2026_T_conjugated_stabilizers} is that of Hamiltonian spectroscopy. In this case, we imagine we are given some many-body Hamiltonian $K$ ($\grp H$ is reserved for hidden subgroups) and asked to obtain the full spectrum of this Hamiltonian. In practice, this is a demanding task, and a standard first step is to find symmetries of this Hamiltonian, which can simplify the problem. We take these symmetries to be a subgroup $\grp H$ of some ambient group $\grp G$, acting through a representation $R$, such that all elements of this subgroup commute with the Hamiltonian. When the representation theory of this group is well-understood, one can then block-diagonalize the Hamiltonian into symmetry sectors and treat each sector separately, reducing the spectroscopic problem to smaller blocks, severely reducing the size of the spectroscopic problem.

One way to do so is to imprint this symmetry onto a state. A standard strategy \cite{LaBorde_PRL_2022_testing_Hamiltonian_symmetry,LaBorde_Quantum_2023_testing_symmetry} is to prepare a maximally entangled pair $| \Phi \rangle \propto \sum_i|i\rangle|i\rangle$ on $\cH\otimes\cH$, with $d=\dim\cH$, and evolve one half
under the generated dynamics $U=e^{-itK}$. The result is the Choi state \cite{Jamiolkowski_RepMathPhys_1972_linear_transformations,Choi_LinearAlgebraAppl_1975_completely_positive},
\begin{equation}\label{eq:choi_state}
  |U\rangle\!\rangle\propto(I\otimes U)|\Phi\rangle.
\end{equation}
The doubled representation $\widetilde R(g):=\overline{R(g)}\otimes R(g)$ acts on the Choi state by conjugating the dynamics, $\widetilde R(g)|U\rangle\!\rangle=|R(g)UR(g)^\dagger\rangle\!\rangle$ and is an ordinary representation in this space, with every symmetry of $U$ fixing $|U \rangle\!\rangle$ up to a phase.%

For the Choi state the relevant overlap is
\begin{equation}
    F_g(U):=\langle\!\langle U|\widetilde R(g)|U\rangle\!\rangle
    =\frac1d\Tr\!\bigl(U^\dagger R(g)\,U R(g)^\dagger\bigr),
    \label{eq:choi-overlap}
\end{equation}
the normalized return amplitude of the candidate operator after one
step of Heisenberg evolution.  Then, $|F_g(U)|=1$ exactly when $g$ is a
symmetry (\Cref{def:dynamical-symmetry}) of $U$. 
In \Cref{sec:autocorrelator}, we characterize this quantity as an infinite-temperature autocorrelator and as a Loschmidt echo.

If a StateHSP could be systematically obtained, then an algorithm for the StateHSP would yield the symmetry-finding reduction for spectroscopy. This is one of our key goals --- the reduction of this learning task to an algorithmic task, similar to what has been done for stabilizer learning \cite{Bouland_arXiv_2024_state_hidden_subgroup,Hinsche_PRXQuantum_2026_abelian_StateHSP,Chen_STOC_2025_stabilizer_bootstrapping}. However, \Cref{eq:choi-overlap} only gives us the positive statement that every hidden/true symmetry attains $|F_g(U)| = 1$. The difficulty is the negative statement that every false candidate is separated by a non-vanishing (at least inverse-polynomial) gap, which is a necessary condition for admitting a polynomial-sample algorithm. 

We colloquially refer to a statement that every false candidate has a gap $\varepsilon\geq1/\poly(n)$ as a \emph{converse theorem}. This section will prove several versions of such a theorem, see \Cref{ilem:short-time,ithm:long-times,ithm:kicked-diagonal,ithm:fresh-window,ithm:fresh-gaussian}. There are several key difficulties in proving such theorems, outlined in \Cref{sec:ergodicity-spoilers}. Theorems aside, why should a gap be expected at all? In algorithms, problems arrive with promises. In cryptographic and other computer science problems these promises sometimes arise by construction. Here, we instead ask how natural sources in physics fulfill these promises on their own. The StateHSP has claimed a close connection to physical problems~\cite{Bouland_STOC_2025_state_hidden_subgroup,Hinsche_PRXQuantum_2026_abelian_StateHSP}; our contribution here is to promote this to the dynamical setting and make explicit the connection to ideas of genericity (see \cref{sec:ergodicity-rigorous}). The minimal ingredients seem to be symmetry together with some notion of thermalization, in a sense that we will make precise through this section.  Here thermalization broadly refers to how a system converges to its constraints, symmetry being such a constraint. Note this is the usual maximum-entropy reading of thermalization~\cite{Mark_PRX_2024_maximum_entropy_temporal_ensembles,Mark_arXiv_2026_deep_thermalization_review}, in which a system, or ensemble, relaxes to the state, or ensemble of states, fixed by its conserved quantities~\cite{Vidmar_JSTAT_2016_generalized_Gibbs_ensemble,Majidy_NatRevPhys_2023_noncommuting_conserved_charges}.  This points to a rather compelling, if surprising, connection: \emph{symmetry, together with thermalization, often produces a hidden subgroup problem.} This section will make this notion precise in several representative examples. Throughout this section, we will derive rigorous bounds, but these often overstate the problem: in numerics we find that gaps are much larger than our bounds would suggest.  However, we have not seriously attempted to tighten them, as the polynomial gap suffices.

The rest of this section is organized as follows. In \Cref{sec:dsl} we define dynamical symmetries and their characters. In \Cref{sec:reduction} we reduce dynamical symmetry learning to a StateHSP (\Cref{lem:choi-statehsp-correspondence}), or, with a fresh draw per shot, to an EnsembleHSP (\Cref{def:ensembleHSP}; throughout this section we use only its conditions (1)--(2)), and interpret the relevant overlap as an infinite-temperature autocorrelator (\Cref{sec:autocorrelator}). In \Cref{sec:ergodicity-expectation} we explain why genericity leads one to expect a gap, what can spoil it, and what the algorithm needs from the dynamics (\Cref{sec:ergodicity-rigorous}). Finally, in \Cref{sec:routes} we give three representative examples: generic Hamiltonian evolution (\Cref{sec:route1}), disordered Floquet evolution (\Cref{sec:route2}), and a random-time ensemble (\Cref{sec:route3}).

Almost all statements in this section remain informal, as formality is secondary to the point we wish to make. All formal statements and proofs can be found in \Cref{app:formal-statements}.

\subsection{Dynamical symmetries and characters}
\label{sec:dsl}
\label{ssec:dynamical-symmetries}
Fix a finite group $\grp G$, Hilbert space $\mathcal{H}$, and a known projective representation of $\grp G$ on $\mathcal H$, given by a lift $R:\grp G\to\grp U(\mathcal H)$ (\Cref{def:dynamical-symmetry}). We assume that we are supplied with efficient circuits for controlled $R(g), \overline{R(g)}$ (conjugated in some basis fixed by the Choi state). Note that we do not assume access to the conjugated version of the dynamics. A dynamical symmetry is defined as follows:

\begin{definition}[Dynamical symmetry
(after~\cite{Engelhardt_PRL_2021_dynamical_symmetries,
Chinzei_PRL_2020_time_crystals,Yates_PRB_2021_strong_modes})]
\label{def:dynamical-symmetry}
    Let $U\in\grp U(\cH)$ be a unitary, and let
    $R:\grp G\to\grp U(\cH)$ be a lift of a projective representation (in the sense of \Cref{rmk:proj-reps}), so that $R(g)R(h)=\omega(g,h)R(gh)$
    with $|\omega(g,h)|=1$.  The dynamical-symmetry group of $U$
    relative to $R$ is
    \begin{equation}
    \label{eq:dynamical-symmetry}
        \grp H_U:=\bigl\{g\in\grp G:\;U^\dagger R(g)\,U = \chi_U(g) R(g) \bigr\},
    \end{equation}
    where $\chi_U(g)$ is a phase. We refer to $\chi_U(g)$ as the dynamical character.
\end{definition}

Following \Cref{rmk:proj-reps}, we refer to $R$ itself as a projective representation. It is quick to check that $\grp H_U$ is a subgroup and $\chi_U$ a one-dimensional character of it (justifying the name), and that neither depends on the choice of lift. The projective nature of a dynamical-symmetry group speaks to the fact that global phases are unobservable. In terms of Hamiltonian symmetry, this comes from the fact that if an operator commutes with $K$, then so does every scalar multiple of that operator.

Why allow for an additional phase (on top of $R$) in \Cref{eq:dynamical-symmetry}? For Hamiltonian-generated dynamics, the symmetries of the generator $K$ are always in $\ker \chi_U$, which we think about as conserved quantities; at a fixed time, aliased symmetries of $e^{-itK}$ need not be. However our more general interest is in dynamical symmetries, which do not have to be conserved quantities, and hence may contain a phase, as is common in Floquet driving. This is an expression of the fact that Hamiltonian symmetry lifts to dynamical symmetry but not conversely. Note also that all conserved quantities lead to symmetries with trivial phase, so a non-trivial phase implies a symmetry that is intrinsically dynamical. The dynamical symmetry learning problem is then as follows.

\begin{definition}[Dynamical symmetry learning]
\label{def:dsl-task}
    Given a representation $R$ and access to unknown dynamics $U$,
    the \emph{dynamical symmetry learning} task asks for generators
    of $\grp H_U$ together with the values of $\chi_U$ on those
    generators.
\end{definition}

We specify the access model for this work: we assume we can prepare any probe state of interest (in practice, this will always be some kind of Bell or entangled state, see \Cref{sec:reduction-statehsp}), and that we have relatively unrestricted access to the representation $R$ as mentioned. However, where we will be careful is how we allow the application of the unknown dynamics. We will try to mirror how these dynamics might be accessed in experiments: a Floquet drive is applied period by period, or a quench might be randomized by jitter. Accordingly, we may only allow the application of $U$ either once or an integer number of times per prepared copy. In some cases, when $U$ is generated by some $K$, we may assume access to $e^{-i t K}$ for arbitrary $t$ (see \Cref{sec:route1}). Finally, we may also consider access where $t$ itself is a random variable (see \Cref{sec:route3}).

How is efficiency quantified for this problem? The natural metrics are the number of applications of $U$ in addition to the failure probability $\delta$. The latter will typically contribute a $\log(1/\delta)$ term and therefore does not pose a serious obstacle for any of the cases we consider. Further, when reducing dynamical symmetry learning to a StateHSP, a gap parameter $\varepsilon$ must emerge and also contributes to the efficiency. Finally, a system size parameter $n$ also contributes, which in most problems is the number of qubits. We say a solution is efficient when it is polynomial in $n$, $\log (1/\delta)$, and $1/\varepsilon$.

We emphasize that dynamical symmetries are well studied as a physical phenomenon. One canonical example turns up in periodically driven systems, where a symmetry acting with character $-1$ makes the response oscillate at twice the drive period. This is the phenomenon of period doubling~\cite{Chinzei_PRL_2020_time_crystals,Else_PRL_2016_floquet_time_crystals,Khemani_PRL_2016_phase_structure_driven,Zaletel_RMP_2023_discrete_time_crystals}, and we study an analogous problem in \Cref{sec:route2}. In the physics context, these symmetry operators are postulated, and the goal is to establish their consequences. Our task is to learn these unknown symmetry operators in some given system.

\subsection{Reduction and the gap problem}
\label{sec:reduction}
\label{ssec:reduction}

\subsubsection{Identical copies: reduction to StateHSP}
\label{sec:reduction-statehsp}

Recall that $\widetilde{R} = \overline{R} \otimes R$. The following lemma identifies the exact objects in the dynamical symmetry problem that we will want to identify with the StateHSP. 

\begin{lem}[Choi--StateHSP correspondence objects]
    \label{lem:choi-statehsp-correspondence}
    For every $g \in \grp G$, 
    \begin{equation}
    \label{eq:choi-statehsp-correspondence-1}
        \begin{aligned}
            \widetilde R(g)|U\rangle\!\rangle
        &=
        |R(g)UR(g)^\dagger\rangle\!\rangle,
\\
        \langle\!\langle U|\widetilde R(g)|U\rangle\!\rangle
        &=
        \frac{1}{d}{\rm Tr}\!\left(
          U^\dagger R(g)U R(g)^\dagger
        \right)
        =:F_g(U).
        \end{aligned}
    \end{equation}
    Moreover,
    \begin{equation}
\label{eq:choi-statehsp-correspondence-2}
    \grp H_U
    =
    \bigl\{
      g\in\grp G:\;
      \widetilde R(g)|U\rangle\!\rangle
      = \chi_U(g)\,|U\rangle\!\rangle
    \bigr\},
\end{equation}
    and, for $h\in \grp H_U$,
    \begin{equation}
    \label{eq:choi-statehsp-correspondence-3}
        \widetilde R(h)|U\rangle\!\rangle
        =\chi_U(h)|U\rangle\!\rangle,
        \qquad
        F_h(U)=\chi_U(h).
    \end{equation}
\end{lem}

The proof is in \Cref{app:common-tools} (\Cref{lem:choi-statehsp-correspondence-app}).

Due to the confounding phase, the StateHSP gap of a
candidate has a direct reading in terms of the dynamics: it is the distance from $R(g)$ to its evolved image, up to phase optimization.

\begin{prop}[Gap identity]
    \label{prop:dynamical-gap-identity}
    For every $g\in\grp G$,
    \begin{equation}
    \label{eq:dynamical-gap-identity-1}
    \begin{aligned}
        1-|F_g(U)|
        &=\min_{\theta\in\mathbb R}
        \frac{1}{2d}
        \norm{
          U^\dagger R(g)U-e^{i\theta}R(g)
        }_2^2\\
        &=
        \min_{\theta\in\mathbb R}
        \frac{1}{2d}
        \norm{R(g)UR(g)^\dagger-e^{i\theta}U}_2^2.
    \end{aligned}
    \end{equation}
\end{prop}

\begin{proof}
    Put $A=U^\dagger R(g)U$ and $B=R(g)$.  Both are unitary, so
    \begin{equation}
        \norm{A-e^{i\theta}B}_2^2
        =
        2d-2\operatorname{Re}\!\left(
          e^{i\theta}{\rm Tr}(A^\dagger B)
        \right).
        \label{eq:phase-optimized-distance-proof}
    \end{equation}
    Optimizing the phase replaces the final real part by
    $|{\rm Tr}(A^\dagger B)|$.  By complex conjugation and cyclicity of
    the trace, this absolute value is $d|F_g(U)|$. The result follows.
\end{proof}

From \Cref{lem:choi-statehsp-correspondence}, the presence of hidden subgroups in dynamical symmetry learning is immediate. What remains and is non-trivial is bounding the gap $\varepsilon$ away from zero. The upshot of \Cref{prop:dynamical-gap-identity} is that we can now focus our energies on calculating $F_g(U)$, and bounding it over false candidates $g \notin \grp H_U$.

Note that for $U(t)=e^{-itK}$, we always have $\grp H_K\subseteq \grp H_{U(t)}$. However, distinct energies coinciding modulo $2 \pi/t$ can create dynamical symmetries with no Hamiltonian counterpart, which is the phenomenon of \textit{aliasing}. In the case where the group of interest is $\grp H_K$, we have to be careful about finding ways to avoid aliasing, see \Cref{sec:route1}, or for random times, see \Cref{sec:route3}.

Finally, we have assumed throughout access to the Choi state as a probe of the dynamics. Working with the Choi state requires access to $\overline{R(g)}$, which is standard and mild\footnote{For an explicitly described representation, conjugation is achieved by simply conjugating the gate list element-wise, so conjugate access follows from circuit access, and is only an issue when the representation is given as a black box.}, but something to keep in mind nevertheless. On the other hand, we will not allow a similar operation to be applied to the unknown dynamics: the access model of \Cref{def:dsl-task}
invokes the unknown dynamics only \emph{forward} and only \emph{plainly}, i.e. we do not assume any access to the controlled, conjugated, or inverted versions of the dynamics. This is a natural restriction in light of the fact that even implementing the conjugate of an unknown unitary requires a number of parallel calls growing linearly in the Hilbert-space dimension~\cite{Miyazaki_PRResearch_2019_conjugation_supermap}, and thus exponentially many in the number of qubits.
\subsubsection{Fresh samples: reduction to EnsembleHSP}
\label{sec:reduction-ensemble}

Fresh sources supply the gap associated instead with the EnsembleHSP
(\Cref{def:ensembleHSP}). In this case, individual realizations may have
larger stabilizer groups, but only the subgroup common to all of them is promised, so the gap is a statement about the mean dynamics. The same Choi probe gives the following.

\begin{prop}[Choi ensemble]
    \label{prop:fresh-choi-ensemble}
    Let $R:\grp G\to\grp U(\cH)$ be the known projective representation, and let each shot supply
    $|V\rangle\!\rangle=(I\otimes V)|\Phi\rangle$, with
    $|\Phi\rangle=d^{-1/2}\sum_j|j,j\rangle$, for a random unitary $V$ given by some distribution. Then:
    \begin{enumerate}[label=\textup{(\roman*)}]
        \item $\widetilde R=\overline R\otimes R$ is an ordinary
              representation, with
              $\widetilde R(g)|V\rangle\!\rangle=|R(g)VR(g)^\dagger\rangle\!\rangle$
              and
              $\langle\!\langle V|\widetilde R(g)|V\rangle\!\rangle=F_g(V)$;
        \item $\widetilde R(g)$ stabilizes $|V\rangle\!\rangle$ if and only if $[R(g),V]=0$,
              so the relevant hidden subgroup of the EnsembleHSP is
              $\grp H_{\mathcal E}:=\{g\in\grp G:[R(g),V]=0\ \text{for every $V$ the source can produce}\}$;
        \item the real-part gap of \Cref{def:ensembleHSP} equals
              $\kappa_g=\mathbb{E}_V\norm{[R(g),V]}_2^2/(2d)$.
    \end{enumerate}
\end{prop}

The proof is in \Cref{app:route3} (\Cref{prop:fresh-choi-ensemble-app}).

\subsubsection{The overlap as an autocorrelator}
\label{sec:autocorrelator}
Rather serendipitously, the object of study that determines the gap is actually already extremely familiar to statistical physics. Physically speaking, the overlap $F_g$ (cf. \Cref{lem:choi-statehsp-correspondence}) is nothing more than an observable, and more specifically an autocorrelation function at infinite temperature --- for each candidate symmetry operator, we have 
\begin{equation*}
    F_g(U) = \frac{1}{d} {\rm Tr} \left( U^{\dag} R(g) U R(g)^{\dag} \right) = \langle R(g)(t)\, R(g)^{\dag}(0) \rangle_{\beta = 0},
\end{equation*}
where $O(t) := U^{\dag} O U$ is Heisenberg operator $O$, and 
$\langle A^\dagger B\rangle_{\beta=0} = \frac{1}{d} {\rm Tr}(A^\dagger B)$. This reframing is appealing from the point of view of statistical physics, as infinite-temperature is the regime in which the thermalization literature has already made many rigorous statements --- this is where we will look to justify our claims of `genericity'. $F_g(U)$ is also called a Loschmidt echo~\cite{Gorin_PhysRep_2006_Loschmidt_echo}, in so far as it compares the response of the infinite-temperature state under $U$ and its conjugation $R(g) U R(g)^{\dag}$ by a candidate; for $U = e^{-itK}$, this is the echo between $K$ and $R(g) K R(g)^{\dag}$.

\subsection{Genericity and Hidden Subgroups}
\label{sec:ergodicity-expectation}
As mentioned, we may regard the overlap $F_g(U)$ as an infinite-temperature autocorrelator (\Cref{sec:autocorrelator}). We give a short preview of how the generic properties of this object are studied. The literature gives a standard picture of what happens to this object. At short times, this lives in the so-called Zeno regime~\cite{Gorin_PhysRep_2006_Loschmidt_echo,Parker_PRX_2019_operator_growth_hypothesis}, with the echo decaying quadratically at a rate governed by a commutator norm. At long times, it relaxes to its time average, or a plateau, which is fixed by conserved quantities~\cite{Mazur_Physica_1969_nonergodicity,Suzuki_Physica_1971_ergodicity}. About the plateau the fluctuations are expected to be small at typical times when the spectrum has no resonances~\cite{Short_NJP_2012_finite_time_equilibration,Mark_PRX_2024_maximum_entropy_temporal_ensembles}; however, calculating the speed at which the plateau is reached (an equilibration time) often requires further smoothness assumptions~\cite{GarciaPintos_PRX_2017_equilibration_time_scales,Alhambra_PRL_2020_correlation_function_time_evolution}. The above discussion describes time averages, but averages over disorder or various model ensembles give similar kinds of statements by replacing time
averages with ensemble averages.

One way to be precise about ``genericity'' is by appealing to the idea that many physical processes converge to universal ensembles. This discussion of genericity follows the spirit of Ref.~\cite{Bauer_PRE_2020_universal_fluctuations_typicality}. For some function $f$ of some given dynamics, the long-time average approaches an average over an ensemble $\mathcal E$ of unitaries,
\begin{equation}
    \underbrace{\lim_{T\to\infty}\frac1T\int_0^T dt\, f\bigl(U(t)\bigr)}_{\text{natural average}}\;\approx\;\underbrace{\mathbb E_{V\sim\mathcal E}\, f(V)}_{\text{universal ensemble}}.
    \label{eq:ergodic-equality}
\end{equation}
A property is called generic, or universal, when the statistics of $\mathcal E$ (e.g. the Haar ensemble) that it depends on do not depend on microscopic details. While the above is phrased over time, the left-hand side can equally be an average over disorder realizations, or over a fresh draw per shot (see \Cref{sec:route3}). In our context, the left-hand side defines the natural ensembles a learner samples from, and the approximate equality can be justified by weak hypotheses expected to hold in nature, such as the absence of resonances. 

This picture is shared in the deep thermalization and Hilbert-space ergodicity literature~\cite{Mark_arXiv_2026_deep_thermalization_review,Mark_PRX_2024_maximum_entropy_temporal_ensembles}, where the ensembles are either universal, maximal-entropy ensembles (Haar, random-matrix, Scrooge) or derived from the dynamics (the random phase ensemble). There, the no-resonance condition leading to random phase ensembles is sometimes used to \textit{define} genericity~\cite{Riddell_SciPost_2023_concentration_quantum_equilibration}.

We do not write \Cref{eq:ergodic-equality} as a rigorous statement, but to convey a flavor of genericity or universality; as we argue below, this notion of genericity is closely related to StateHSPs --- many of the structures that we will use to show the emergence of a StateHSP are similarly the structures that yield the approximate equality. In the examples that follow, we deal with natural ways to take averages, i.e. the left-hand side of \Cref{eq:ergodic-equality}, with the relevant function being $f=F_g$.

\subsubsection{Why this looks like a hidden subgroup problem}
\label{sec:ergodicity-hsp}

A true symmetry of the dynamics is never decays: $|F_g(e^{-it K})|=1$ at every time (\Cref{lem:choi-statehsp-correspondence}). Conversely, a false candidate generically relaxes towards a plateau, with the height of that plateau determining whether there is a gap. To make this precise we will consider some spectral data. Here, let $U = e^{-i t K}$ be generated by a Hamiltonian $K$, and set
$ K=\sum_a E_a \Pi_a$ as the spectral decomposition of $K$, with $E_a$ eigenvalues and $\Pi_a$ projectors onto their eigenspaces, with dimension $d_a$. Define also $d_{\rm max} := \max_a d_a$. For a candidate element $g \in \grp G$, the
\emph{transition weights} are
\begin{equation*}
    p_g(a,b):=\frac1d\| \Pi_aR(g)\Pi_b \|_2^2 ,
\end{equation*}
which collect the squared matrix elements of $R(g)$ between the
eigenspaces $a$ and $b$.
The overlap may be expanded in terms of its transition weights and eigenvalues, as, 
\begin{equation}
    F_g(e^{-itK}) = \sum_{a, b} p_g(a,b)\, e^{i (E_a - E_b) t}.
    \label{eq:overlap-expansion}
\end{equation}

The frequencies $G_{ab}:=E_a-E_b$ are the \emph{Bohr
frequencies} of $K$, and $p_g$ is a probability distribution on them:
$p_g\geq0$, with row and column sums $d_a/d$ and $d_b/d$, so
\Cref{eq:overlap-expansion} is its characteristic function.  Three numbers
recur.  The \emph{pinched weight} 
\begin{equation}
 D_0(g):=\sum_ap_g(a,a)   
\end{equation}
is the weight at
zero frequency, whose meaning is explored in \Cref{lem:separation}. It is also the average of $F_g$: averaging \Cref{eq:overlap-expansion} over a long time window removes every non-zero frequency, so $D_0(g)$ is exactly the natural average of \Cref{eq:ergodic-equality} with $f=F_g$. The
\emph{commutator norm},
\begin{equation}
    \Lambda_g:=\frac1d\norm{[K,R(g)]}_2^2
=\sum_{a,b}p_g(a,b)\,G_{ab}^2
\end{equation}
is its second moment (the first vanishes).
Finally, the \emph{spectral width} is 
\begin{equation}
    G_{\max}:=\max_{a,b}|G_{ab}|\leq2\norm K_\infty,
\end{equation}
which bounds every frequency.  These and their properties are collected, with
proofs, in \Cref{lem:frequency-picture}.

$1-D_0(g)$ is roughly speaking the dynamical analogue of the gap, with the caveat that it is not the optimized quantity, but rather the expected quantity. Note however that it is exactly the real-part gap at infinite window (\Cref{eq:fresh-kappa}). We now establish some simple properties of this quantity.
\begin{lem}[The separation]
    \label{lem:separation}
    Let \begin{equation}
        \mathcal E_K(X):=\sum_a\Pi_aX\Pi_a,
        \label{eq:separation}
    \end{equation} 
    which is the 
    projection onto the operators commuting with $K$.
    For every candidate $g$:
    \begin{enumerate}[label=\textup{(\roman*)}]
        \item \textup{(Distance)}
              $1-D_0(g)=\frac1d\norm{R(g)-\mathcal E_K(R(g))}_2^2$;
              in particular $D_0(g)=1$ if and only if
              $[R(g),K]=0$.
        \item \textup{(Scale-free)} $D_0(g)$ depends on $K$ only
              through its eigenprojectors, so it is unchanged under
              $K\mapsto\lambda K+\mu I$ with $\lambda\neq0$.
        \item \textup{(Necessary at every time)}
              $|F_g(e^{-itK})|\geq2D_0(g)-1$ for every $t$.
              Hence a gap $1-|F_g(e^{-itK})|\geq\varepsilon$ at any
              single time forces $1-D_0(g)\geq\varepsilon/2$.
    \end{enumerate}
\end{lem}
The proof is in \Cref{app:common-tools} (\Cref{lem:frequency-picture}(iii), (vii)); part (ii) is immediate from the definition. For time averages part~(i) is due to Mazur and Suzuki \cite{Mazur_Physica_1969_nonergodicity,Suzuki_Physica_1971_ergodicity}. Note that (i) also tells us that $D_0(g)$ exactly diagnoses symmetries. Part~(ii) says the separation is not a norm statement, as $D_0$ sees only the eigenbasis but not the eigenvalues of $K$; the size of $K$ only enters through time scales. Part~(iii) says no Hamiltonian setting can escape requiring some kind of separation assumption. However, the examples later differ in how they supply it: in one case, for long and intermediate times we assume $1-D_0(g)\geq\Delta$ outright, whereas the short-time lemma and the fresh draws instead assume a floor $\Lambda_g\geq\Lambda$ on the commutator norm, which itself implies $1-D_0(g)\geq\Lambda/G_{\max}^2$ (\Cref{lem:frequency-picture}(iv)). Drawing $K$ from the Gaussian model obtains a separation by simply assuming some kind of disorder.

In all cases, we might say that the symmetry is what protects the hidden subgroup, but it is notions of genericity that protect the StateHSP gap.

\subsubsection{Apparent obstructions}
\label{sec:ergodicity-spoilers}

This clean picture of equilibration can be broken by further structure. Conservation laws are an obvious one, and are often accounted for at the level of further constraints on the model ensembles, but approximate structures such as integrable spectra can bring $|F_g|$ close to $1$. Even if it never actually reaches it, a closing gap can still ruin the efficiency of our algorithms. 

Finally, the examples also have to contend with the structure imposed by the problem's hidden symmetries. Symmetry is of course central to the thermalization literature, see e.g. generalized Gibbs ensembles~\cite{Vidmar_JSTAT_2016_generalized_Gibbs_ensemble} and conservation and thermalization of commuting and noncommuting charges~\cite{Majidy_NatRevPhys_2023_noncommuting_conserved_charges,Kranzl_PRXQuantum_2023_thermalization_noncommuting_charges}. The usual move is to resolve the dynamics into symmetry sectors and apply the generic statements within each. We note that here the symmetry is not given but learnt; as such the degeneracies can enter the problem at the scale $d_{\max}/d$, the largest eigenspace of $K$ as a fraction of the whole space. Handling this is mostly adapting statements from the literature to the structured case.

Two further effects are specific to dynamics. Aliasing (\Cref{sec:reduction-statehsp}) creates spurious symmetries at special times, where distinct energies coincide modulo $2\pi/t$, and resonances in the spectrum can enlarge the fluctuations about the plateau. These largely present as proof issues rather than fundamental obstructions, and are handled in the examples.

\subsubsection{Guaranteeing a gap}
\label{sec:ergodicity-rigorous}

In our dynamical symmetry learning examples, the learner receives either the same dynamics in every shot, which gives a StateHSP, or a fresh draw in each shot, which gives an EnsembleHSP (\Cref{sec:reduction}).
Both cases are concerned with the same quantity. This is the \textit{average} of $F_g(U)$ over whatever the source of randomness, which, as above, we call the plateau; it is the value to which the overlap equilibrates~\cite{Reimann_PRL_2008_equilibration,
Linden_PRE_2009_thermal_equilibrium,
Short_NJP_2012_finite_time_equilibration}. In order for dynamical symmetry learning to work, we will require (whether by proof or assumption) that
\begin{equation}\label{eq:avg_obligation}
    1 - \operatorname{Re}\mathbb{E}\, F_g(U) \geq \Omega\left( \frac{1}{{\rm poly}(n)} \right),
\end{equation}
where $n$ is some system size entering the problem, and  $\mathbb{E} $ denotes the relevant notion of averaging. Indeed, with fresh access in each shot, this is the whole obligation, since the EnsembleHSP gap is the real-part gap. Otherwise, this is necessary but not sufficient. As discussed, we require inverse polynomial gaps in order to make sure that efficient solutions to the StateHSP remain efficient. 
For systems with large fluctuations, an average can be a terrible characterization of a sample, so we will have to show that the realization of the dynamics in hand is not exceptional. This requires that uniformly over the false candidates, $|F_g(U)|\leq1-\varepsilon$ for all but a
small fraction of realizations, schematically
\begin{equation}
    \Pr_U\Bigl[\,\max_{g\notin\grp H}|F_g(U)|>1-\varepsilon\,\Bigr]\leq\delta ,
\end{equation}
where the probability is over the source of randomness (the time, or
the draw).  The examples employ several strategies to meet this constraint. These give well-posed versions of the statement that, in each case, dynamical symmetry learning generically becomes a StateHSP.

What makes a realization typical here mirrors how genericity is understood in many-body and statistical physics. We now turn to this perspective, which will also inform how we approach the problem in our actual examples. In general, we will consider the following possible sources of genericity. The first are \emph{natural hypotheses}: weak, structural assumptions that we take to be true, and expect to hold for many systems in nature, such as the eigenstate thermalization hypothesis~\cite{DAlessio_AdvPhys_2016_quantum_chaos_ETH}. The second is \emph{disorder}; we think of a phenomenon as generic because it covers some sizeable portion of parameter space (as opposed to measure zero points, which are said to be fine-tuned). A slightly stronger notion of this shows up in the study of phases of matter, which are required to be robust against perturbation in some ball of parameter space. We will only consider the former notion --- a property holding with high probability over some disordered set of couplings. The third is \emph{typicality}; a property is often said to be generic if it is a typical property of some model ensemble. This is a sense closely related to the first point in that these model ensembles tend to be built from some natural hypothesis, but typicality itself is a statement about distributions over such ensembles.

We have now established what the dynamics must supply and discussed the difficulties. While there may not be one monolithic way by which nature hands us gaps, we may still identify broad categories of methods by which gaps arise, which organize the examples of the next section. The examples below take on various senses of genericity; for given fixed dynamics, we might use typicality
over time resting on natural hypotheses, for drawn systems we might use genericity from
disorder. We will try to make the gap both concrete and physical; beyond solving HSPs, we try to elucidate how HSPs can arise in natural settings.

\subsection{Some representative examples}
\label{sec:routes}
\label{ssec:routes}
There are, of course, many notions of what is generic or universal, but they have certain broad (but non-exhaustive) flavors (\Cref{sec:ergodicity-rigorous}). Our choice of examples is meant to express representative examples of these: some generic Hamiltonian evolving in time (\Cref{sec:route1}), some kind of disorder (\Cref{sec:route2}), and random sampling to create an ensemble (\Cref{sec:route3}). The last example demonstrates that the EnsembleHSP we define in \Cref{def:ensembleHSP} is not merely an artifact of an algorithmic strategy but in close correspondence to the way one might observe symmetry in an experimental setting. In the main text we focus on natural ways of obtaining these states. In principle, we may also sample directly from a model or universal ensemble, such as random circuits built over the commutant of the hidden symmetries. For these cases, the gap falls out much more easily. We collect some of these other cases in \Cref{app:further-examples} and return to them in the discussion.

\subsubsection{Generic Hamiltonian evolution}
\label{sec:route1}

Our first example deals with generic Hamiltonian evolution at some fixed time, which is probably the single most natural source of dynamics. Here we are given a fixed $K$ and one fixed evolution time $t$. We can imagine these things to be drawn from some source of randomness, but the learning problem asks us to draw once and reuse the dynamics. Such sources arise naturally in quench experiments~\cite{Polkovnikov_RMP_2011_nonequilibrium_closed_systems}. 

\begin{definition}[Fixed-time source]
    \label{def:fixed-time-source}
    Fix a group $\grp G$ with a known (possibly projective)
    representation $R$, and an unknown Hamiltonian $K$.  The source
    supplies copies of the Choi state of $e^{-itK}$ at one time $t$, the
    same for every copy.  The task is dynamical symmetry learning
    (\Cref{def:dsl-task}) for $e^{-itK}$.
\end{definition}

We note that how $t$ is chosen is not part of the problem. Nevertheless, for concreteness, one could imagine a uniform draw from some time window $[0, T]$, in which case the statements below can be read as probabilities. 

By \Cref{lem:choi-statehsp-correspondence}, the copies form a ray-StateHSP with hidden subgroup $\grp H_{e^{-itK}}$. This always contains the symmetry group $\grp H_K$ of $K$, but can be larger (aliasing, \Cref{sec:reduction}). Often, as in the case of Hamiltonian spectroscopy, our interest is not in the symmetries of $e^{-itK}$ but $K$ itself, for which we would like the two groups to coincide.  Either way the gap matters, and a candidate with $|F_g|$ close to $1$ makes it small. We say $t$ is  \emph{good with gap $\varepsilon$} if
\begin{equation}
    \bigl|F_g(e^{-itK})\bigr|\leq1-\varepsilon
    \qquad\text{for every }g\in\grp G\setminus\grp H_K.
    \label{eq:good-time}
\end{equation}
At a good time, the StateHSP gap is at least
$\varepsilon$, and the hidden subgroup is exactly $\grp H_K$ with trivial character, so the answer is also the symmetry group of the Hamiltonian. 

As stated, \Cref{def:fixed-time-source} does not tell us anything about good $t$, as one can construct arbitrarily pathological $K$. Furthermore, there is no completely generic hypothesis that makes every $t$ good --- by \Cref{eq:overlap-expansion} $F_g$ is quasiperiodic, so it returns arbitrarily close to $1$ infinitely often, by the quantum recurrence theorem~\cite{Bocchieri_PR_1957_quantum_recurrence_theorem}. 
 The task is instead to identify appropriate and natural constraints that give a handle on the problem. 

One way to break this down is by regimes in the size of $t$. At short times (relative to the spectral width) the answer is every $t$; at long times it is all but a vanishing fraction of times.  This is the sense in which the example makes a statement about typical fixed-time dynamics. These statements make heavy use of machinery developed in the equilibration and deep thermalization literature~\cite{Short_NJP_2012_finite_time_equilibration,Mark_PRX_2024_maximum_entropy_temporal_ensembles}. What changes with $t$ is which physics controls the overlaps --- at short times, false candidates are perturbed away, whereas at long times, the mechanism is closer to dephasing. At short times the gap requires a promise about the false candidates; at long times it rests on a natural hypothesis about the spectrum.

One is tempted to interpolate between long and short times and claim intermediate times should mostly give good $t$ as well, but it is hard to make this statement rigorous, running into the same obstructions as the thermalization literature (\Cref{sec:ergodicity-spoilers}). Instead, to treat intermediate times, we will lean on numerical probes. 

\paragraph{Short times.} For short times, one may easily write down a short-time bound for the gap, as has been done in other works studying Hamiltonian symmetries~\cite[Eq.~(13)]{LaBorde_PRL_2022_testing_Hamiltonian_symmetry}. A straightforward calculation yields the following result:

\begin{ilem}[Every short time is good (informal; formal:
\Cref{prop:short-window})]
    \label{ilem:short-time}
    Suppose every false candidate has commutator norm
    $\Lambda_g=\sum_{a,b}p_g(a,b)\,G_{ab}^2\geq\Lambda$.  Every $t$ with
    $0<|t|\,G_{\max}\leq\frac12$ is good (\Cref{eq:good-time}) with gap
    \begin{equation}
        \varepsilon\;\geq\;\frac{t^2}{4}\,\Lambda .
        \label{eq:short-time}
    \end{equation}
    Suppose further that $G_{\max}=\poly(n)$ and $\Lambda=1/\poly(n)$.  Then at
    $t=1/(2G_{\max})$,
    \begin{equation}
        \varepsilon\;\geq\;\frac{\Lambda}{16\,G_{\max}^2}=1/\poly(n).
        \label{eq:short-time-2}
    \end{equation}
\end{ilem}

In other words, at short times a false candidate is visible to the extent that its eigenvalues are separated, weighted by the off-diagonal terms $p_g(a,b)$. Up to the small quantity $t^2$, a constant or inverse-polynomial commutator norm suffices. We note that the short time window shrinks with $G_{\rm max}$ which, being a spectral width, tends to be extensive in system size. In the language of the dynamics literature, this is the Zeno regime of a Loschmidt echo, see e.g. Ref.~\cite{Gorin_PhysRep_2006_Loschmidt_echo}. Furthermore, this also depends on the commutator norm of false candidates, which quantifies how far they are from being symmetries of $K$ and must be at least $\Lambda = 1/\poly(n)$. As such, the short-time gap is contingent on these quantities being promised in the problem.

\paragraph{Long times.}
Once every frequency has dephased, $F_g$ fluctuates about its
zero-frequency part $D_0(g)$, the plateau, and the question is how often
the fluctuations grow to the size of the separation.  The answer comes from the
no-resonance conditions of the thermalization and deep-thermalization
literature~\cite{Short_NJP_2012_finite_time_equilibration,Mark_PRX_2024_maximum_entropy_temporal_ensembles}.
$K$ satisfies $\mathrm{NRC}_m$ modulo degeneracies if two sums of $m$ of
its distinct eigenvalues agree only when they are sums of the same multiset
(\Cref{def:nrc-m}); $\mathrm{NRC}_2$ says that nonzero gaps $E_a-E_b$ do
not repeat.

\begin{ithm}[Typical long times (informal; formal:
\Cref{cor:uniform-drawn-time})]
    \label{ithm:long-times}
    Suppose every false candidate has separation
    $1-D_0(g)\geq\Delta$, and $K$ satisfies $\mathrm{NRC}_{2k}$ modulo
    degeneracies.  For $t$ drawn uniformly from $[0,T]$, the probability that
    $t$ is not good with gap $\Delta/2$ (\Cref{eq:good-time}) satisfies
    \begin{equation}
        \limsup_{T\to\infty}\Pr_t\bigl[t\text{ not good}\bigr]
        \;\leq\;
        |\grp G|\,(2k)!\,\Bigl(\frac{4d_{\max}}{\Delta^2d}\Bigr)^{k}.
        \label{eq:long-times}
    \end{equation}
    Suppose further that the system has $n$ sites, each of dimension at
    least $2$, so that $d\geq2^n$; that $|\grp G|\leq d^{\alpha}$ with $k>\alpha$ and
    $k,\alpha=O(1)$ (e.g. with an on-site qudit representation); and that $\Delta\geq1/\poly(n)$ and
    $d_{\max}\leq\poly(n)$.  Then this is
    \begin{equation}
        \poly(n)\,d^{-(k-\alpha)}\;\leq\;\poly(n)\,2^{-(k-\alpha)n}
        \;\xrightarrow{n\to\infty}\;0 .
        \label{eq:long-times-2}
    \end{equation}
\end{ithm}

Concretely, for an on-site group on sites of dimension $q$ with $|\grp G_i|\leq c$, $\alpha=\log_qc$, so for the $XS$ representation of $\cal D_4^n$, $\alpha=3$ and $k=4$ suffices.

At long times, the dynamical quantity $F_g$ effectively gets replaced (modulo the NRC assumption) by the separation $1-D_0(g)$, a static, time-independent quantity. The main cost is $|\grp G|$, which sets requirements on the order of no-resonance.  The proof (\Cref{cor:uniform-drawn-time}, via the moment bound of \Cref{lem:centered-moments}) uses pairing between phases --- over long times only products of phases whose frequencies cancel survive, under $\mathrm{NRC}_{2k}$ they cancel only in pairs, and each pairing only costs the fluctuation scale $d_{\max}/d$.

How strong is the NRC assumption? In fact, it is well-established that no-resonance is typical without symmetry. Local Hamiltonians whose Pauli coefficients are drawn independently from a continuous distribution satisfy $\mathrm{NRC}_m$ almost surely \cite{Huang_arXiv_2021_extensive_entropy, Lee_arXiv_2026_sustained_circuit_complexity}.  With a symmetry, we are not aware of rigorous statements for orders $m\geq2$, but no-resonance modulo degeneracies remains a conventional assumption of the temporal-ensemble literature~\cite{Mark_PRL_2023_benchmarking_ergodic_dynamics,Mark_PRX_2024_maximum_entropy_temporal_ensembles}. NRC is therefore a natural hypothesis in the sense of \Cref{sec:ergodicity-rigorous}. We discuss the case of forced resonances in \Cref{app:route1}.

\paragraph{Intermediate times.} We remark that it is difficult to make exact statements about intermediate times. We will investigate this numerically with an example; for now we comment on what it might take to ensure a gap. For intermediate times, this amounts to ensuring some kind of uniform relaxation bounds, e.g. we might want to say that every false candidate has $D_0(g)\leq1-\Delta$ and relaxes without revival: there are $t_{\mathrm{relax}}<T_{\max}$ and $\eta<\Delta/2$ such that, for every false $g$ and every $t\in[t_{\mathrm{relax}},T_{\max}]$,
\begin{equation}
    \bigl|F_g(e^{-itK})-D_0(g)\bigr|\leq\eta .
    \label{eq:relaxation-window}
\end{equation}
In such a situation, every $t\in[t_{\mathrm{relax}},T_{\max}]$ will be good (\Cref{eq:good-time}) with gap $\Delta-\eta>\Delta/2$. However, such statements can seldom be justified at this level of generality, and intermediate-time results are mostly only proven in special settings~\cite{GarciaPintos_PRX_2017_equilibration_time_scales,Alhambra_PRL_2020_correlation_function_time_evolution,Ho_PRL_2022_exact_emergent_designs,CedilloVaysondePradenne_arXiv_2026_learning_Hamiltonians_long_times}. One natural obstruction comes from slow hydrodynamics of conserved charges (see e.g.~\cite{DeNardis_PRL_2020_spin_transport_isotropic_magnets}). ETH predicts relaxation at almost all later times for few-body operators~\cite{DAlessio_AdvPhys_2016_quantum_chaos_ETH}, and relaxation throughout a window is proved for local observables of translation-invariant free-fermion chains, from initial states with finite correlation length~\cite[Thm.~1]{Gluza_SciPost_2019_equilibration_GGE_noninteracting}. Our candidates are global on-site products, which neither covers. For variants of the HSP with a locality promise on the hidden subgroup, such as Simon's problem with a Hamming-weight cutoff on the hidden string~\cite{Singkanipa_arXiv_2026_Simon_constant_depth}, the false candidates that matter are few-body, and the local formulation may apply.

\paragraph{Example: trapped-ion Heisenberg chain.} As an example, we consider the Hamiltonian of the trapped-ion observation of
thermalization with noncommuting $\mathrm{SU}(2)$ charges, studied experimentally in Ref.~\cite{Kranzl_PRXQuantum_2023_thermalization_noncommuting_charges}. The model is a chain of spins with open boundary conditions and power-law coupling, 
\begin{equation*}
    K=\sum_{j<k}\frac{J_0}{3|j-k|^{\alpha}}\,\vec\sigma_j\cdot\vec\sigma_k,
    \qquad\alpha=0.70.
\end{equation*}
Here, $G_{\max}=\poly(n)$. We take the ambient group to be $\cal D_4^n$ in its $XS$ representation, in which case $\grp H_K$ is the global $\cal D_4$ generated by $X^{\otimes n}$ and $S^{\otimes n}$. We will study this model numerically.

We check the three regimes by exact diagonalization ($J_0=1$, up to $n=12$), where here the hidden subgroup is the global $\cal D_4$.

\begin{figure}[t]
    \centering
    \includegraphics[width=\columnwidth]{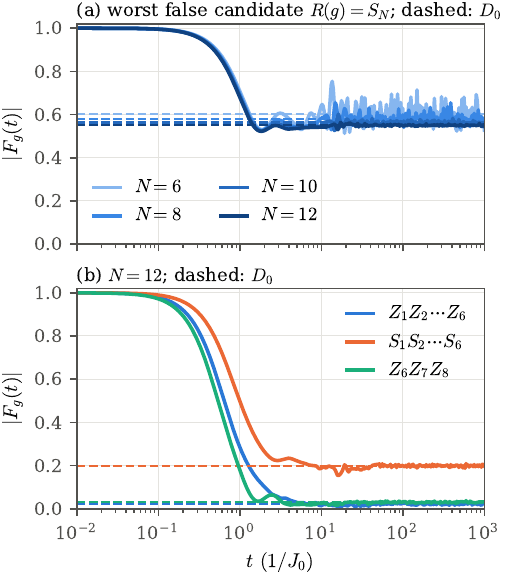}
    \caption{The trapped-ion chain of \Cref{sec:route1} ($\alpha=0.70$, $J_0=1$, exact diagonalization). (a)~$|F_g(t)|$ for the single-site candidate $R(g)=S_n$ at $n=6$--$12$ (this happens to be the worst candidate for $n=8,10,12$); dashed: the plateau $D_0(g)$. (b)~$R(g)=Z_1Z_2\cdots Z_6$, $S_1S_2\cdots S_6$ and $Z_6Z_7Z_8$ at $n=12$. Every false candidate relaxes within $t\approx1/J_0$ and stays near its plateau.}
    \label{fig:route1-relaxation}
\end{figure}

In \Cref{fig:route1-relaxation} we plot the exactly computed overlaps $|F_g(t)|$ for the worst false candidate and for a few strings on blocks of the chain, and see the gap borne out. First, the time scale is gentle: every false candidate relaxes to its plateau within $t\approx1/J_0$, independently of $n$, and stays there. This is as expected for a chaotic chain. Second, the gap is large. The worst candidate at $n=8,10,12$, a single $S$ on the last site ($R(g)=S_n$), has plateau $D_0\approx0.55$, so every time after relaxation is good with gap about $0.3$ or more, and the separation does not shrink with $n$. This is far more than the analytical bounds guarantee; with the computed commutator norms, explicitly computing \Cref{ilem:short-time} gives a gap of only $10^{-4}$--$10^{-3}$ at $t=1/(2G_{\max})$ for $n=6$--$10$, and \Cref{eq:long-times} becomes nontrivial only for $n\geq57$.

Finally, \Cref{app:further-examples} contains a further variant for generic Hamiltonian evolution, the case of assumptions on spectral spread (a weak hypothesis in the spirit of NRC).
\subsubsection{Disordered Floquet evolution}
\label{sec:route2}

In this example we consider the case where a drive is drawn once from some ensemble of dynamics, e.g.\ some disordered configuration. As an illustrative and practically relevant example, we consider disordered spin chains under a periodic spin-flip kick. This is the class of dynamics associated with discrete time-crystal experiments \cite{Mi_Nature_2022_time_crystal_processor, Khemani_PRL_2016_phase_structure_driven,Else_PRL_2016_floquet_time_crystals,Zaletel_RMP_2023_discrete_time_crystals}. In Ref.~\cite{Mi_Nature_2022_time_crystal_processor} for example, they consider evolution for some time $\tau$ under a disordered Ising Hamiltonian, followed by a flip of every spin. The genericity of this model arises from disorder, which we take to be independent Gaussian couplings. Inspired by this set of Floquet dynamics, we define the following problem.
\begin{definition}[Kicked disordered diagonal drift]
    \label{def:kicked-diagonal-source}
    Fix $n$ qubits along with:
    \begin{enumerate}
        \item \emph{candidates}: an on-site group $\grp G=\prod_i \grp G_i$, where $|\grp G_i|\leq c$, with
              representation $R=\bigotimes_iR_i$ in which every
              $R_i(g_i)$ is a
              permutation matrix times a diagonal unitary (monomial);
        \item \emph{a drift family}: $Z$-strings
              $Z^{S_a}=\prod_{i\in S_a}Z_i$, $a\in I$, where $I$ is some finite index
              set labelling distinct nonempty supports $S_a$ of size at most $k$,
              each site in at most $D$ supports;
        \item \emph{a kick}: an on-site unitary $W=\bigotimes_iW_i$ that normalizes the candidates,
              for every $g_i\in\grp G_i$, $W_i^\dagger R_i(g_i)W_i=e^{i\theta}R_i(g_i')$ for some $g_i'\in\grp G_i$ and phase $e^{i\theta}$;
        \item \emph{a period} $\tau>0$.
    \end{enumerate}
    The source draws $K=\sum_a\xi_aZ^{S_a}$ once, with independent
    couplings $\xi_a\sim\mathcal N(0,v_a)$, $v_a\geq v>0$, and supplies
    copies of the Choi state of the one-period map
    $U_F=W\,e^{-i\tau K}$.  The task is dynamical symmetry learning
    (\Cref{def:dsl-task}) for $U_F$ relative to $R$.
\end{definition}

In the language of the definition, the experiment of Ref.~\cite{Mi_Nature_2022_time_crystal_processor} has Ising terms ($S_a = \{i, i + 1\}$) and fields ($S_a=\{i\}$) with disorder, and a kick that looks like a product of $X_i$ terms. 

Let us give some physical interpretation of the symmetries present in \Cref{def:kicked-diagonal-source}. From the previous section, we are already familiar with symmetries of Hamiltonians and how they turn up in dynamical symmetry learning. The symmetries $\overline{\grp H}$ of the drift (the candidates commuting with every drift term, defined formally below) play that role here; they are fixed by the drift terms and hold for every draw. What distinguishes this problem, and time-crystal phenomena more generally, is the kick. It acts on these symmetries in two ways. It may scramble some set of symmetries, which are then lost. Those it fixes survive, but may come back with a phase. This is a character, which a symmetry of a Hamiltonian never carries.

Disorder is an important part of such problems, and provides some element of genericity. The fact that the drift comes from a draw of independent Gaussian couplings means that the problem is not specially tuned. Importantly, disorder in driving sidesteps the question of spectral genericity that we had to deal with in the previous section. A commuting drift structurally violates no-resonance conditions, and commuting local Hamiltonians are exactly the non-generic class of~\cite{Lee_arXiv_2026_sustained_circuit_complexity}. This example thus shows that disorder can also supply a gap.

We now restate the problem in terms of its hidden subgroup. The candidate symmetries commuting with every drift term form $\overline{\grp H}$. The relevant hidden subgroup itself is the set of elements among them which the kick leaves invariant up to a phase,
\begin{equation}
    \overline{\grp H}^W:=\{g\in\overline{\grp H}:\ W^\dagger R(g)W=\chi(g)\,R(g)\},
\end{equation} 
where $\chi(g)$ is a phase.

Finally, this allows us to state the gap theorem for this section, where the gap is bounded below by an inverse polynomial in system size, with the exponent given by a coordination number, which quantifies the sparsity of the drift.

\begin{ithm}[Kicked disordered diagonal drifts are StateHSPs at any period
(informal; formal: \Cref{thm:kicked-diagonal-normalizing})]
    \label{ithm:kicked-diagonal}
    In the setting of \Cref{def:kicked-diagonal-source}, almost surely
    over the draw, the given state is a
    ray-StateHSP whose hidden subgroup is $\overline{\grp H}^W$, with dynamical character given by $W^\dagger R(g)W=\chi(g)R(g)$. With high probability over the draw, the associated gap is inverse-polynomial in $n$, of degree $2r$, where $r:=1+D(k-1)$ is the coordination of
    the drift ($k$, $D$ as in \Cref{def:kicked-diagonal-source}(ii);
    see the discussion before \Cref{thm:kicked-diagonal-normalizing}).
    Suppose further that $k,D, c=O(1)$.  Then for every $g\notin\overline{\grp H}^W$,
    \begin{equation}
        1-|F_g(U_F)|=1/\mathrm{poly}(n).
        \label{eq:kicked-diagonal}
    \end{equation}
    This holds for any period with $\tau\sqrt v\geq1/\mathrm{poly}(n)$.
\end{ithm}

The full proof is in \Cref{thm:kicked-diagonal-normalizing}, and uses 
anti-concentration over the draw. In particular, the $F_g$ of a false candidate is an average of phases set by sign-weighted sums of the Gaussian couplings, whose modulus is unlikely to come close to one.

We can instantiate this with an example.

\begin{figure}[t]
    \centering
    \includegraphics[width=\columnwidth]{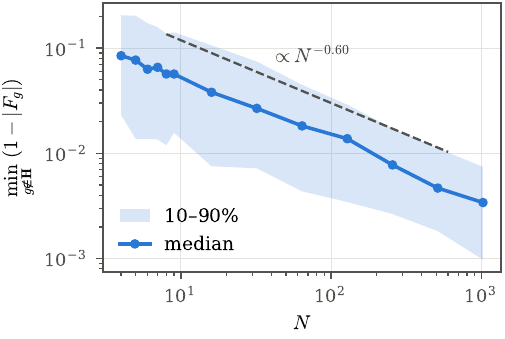}
    \caption{The kicked Ising chain of \Cref{ex:kicked-ising-d4} with $v=1$ at $\tau=1$. We compute the minimum $1-|F_g|$ over all candidates outside the hidden subgroup, for each instance. We draw $200$ instances per point $n$, and plot the median and 10--90\% band. The median falls as about $n^{-0.6}$.}
    \label{fig:route2-tightness}
\end{figure}

\begin{example}[The kicked Ising chain with $XS$ candidates (formal:
\Cref{cor:kicked-diagonal-d4})]
    \label{ex:kicked-ising-d4}
    Take the $XS$ representation of $\cal D_4^n$, the drift
    $K=\sum_iJ_iZ_iZ_{i+1}+\sum_ih_iZ_i$ ($k=2$, $D=3$), with disordered fields as in Ref.~\cite{Mi_Nature_2022_time_crystal_processor}, and the global
    spin flip $W=\prod_iX_i$, which makes $U_F$ one period of a
    discrete-time-crystal drive.
    For the drift alone, we can regard this as an instance of the
    Hamiltonian problem over $XS$ stabilizers: $K$ is
    diagonal, so any product of powers of $S$ is a symmetry, and these generate
    $\overline{\grp H}$.  However, the effect of the kick is to scramble the
    odd powers. The spin flip normalizes the
    candidates without phase-normalizing them, $XSX=iS^\dagger$, built only from powers of $S$, with an odd power on some site, is mapped off itself and is broken exactly, with $F_g(U_F)=0$.  The even powers survive, so
    $\overline{\grp H}^W$ is the group of $Z$-strings, and $XZX=-Z$ gives the
    character $\chi(Z_i)=-1$, which is period doubling.
    \Cref{ithm:kicked-diagonal} gives a gap of degree $8$ at every
    period. Numerically (\Cref{fig:route2-tightness}), the gap decays only as about $n^{-0.6}$, far slower than the degree-$8$ bound, which is below $10^{-30}$ already at $n=10$.
\end{example}

We note that the time crystal forms a phase, in the sense that it is robust against perturbations~\cite{vonKeyserlingk_PRB_2016_absolute_stability,Yao_PRL_2017_dtc_rigidity}. The symmetries may then be dressed versions of the $Z$ strings. However, a StateHSP solver cannot find these dressed symmetries unless it is given the deformed representation, which we do not address in this work.

Finally, we note that the dynamics of the above example reduced a StateHSP on a nonabelian group to an abelian one. As before, in \Cref{app:further-examples} we study further examples of disordered Floquet evolution. Some of these give rise to genuine nonabelian  StateHSPs. They include the case where the drifts are non-commuting, as well as an example using random Haar dynamics over the commutant of some hidden symmetries. One interesting feature of random-circuit examples is that gaps are much easier to guarantee there, compared to the more natural sources of Hamiltonian and Floquet dynamics.
\subsubsection{Random-time ensemble}
\label{sec:route3}

This example deals with fresh draws per shot. By this, we mean that every time the dynamical symmetry learning task gives us a state, we can regard it as being freshly and independently drawn from the Choi states of some ensemble of dynamics. In contrast to the last two examples, this invokes the idea of an EnsembleHSP; the target here is to learn the common commuting subgroup of the ensemble. Note that in these cases, we generally can no longer learn the character. For Hamiltonian drives the lost character costs nothing, since it is always trivial anyway.

Such a source of dynamics arises in experiments when one has randomized evolution times, e.g. from jitter, or sometimes on purpose. For instance, the experiment in Ref.~\cite{Shaw_PRX_2025_universal_bitstring_distributions} sampled many evolution times in order to learn some noise channel. This can also arise from randomized compiling~\cite{Wallman_PRA_2016_noise_tailoring}, or other protocols that give fresh circuits per shot. The source is described as follows.

\begin{definition}[Fresh random-time source]
    \label{def:fresh-random-time-source}
    Fix a group $\grp G$ with a known (possibly projective) representation $R$, an unknown Hamiltonian $K$, and a
    time window $[0, T]$.  On every shot the source draws a fresh time $t$
    uniformly and independently from $[0,T]$, and
    supplies one copy of the Choi state of $e^{-itK}$.  The task is to learn the hidden subgroup
    $\grp H_K=\{g:[R(g),K]=0\}$.
\end{definition}

This is an EnsembleHSP in the sense of \Cref{def:ensembleHSP}. Recall the relevant gap is now the real-part gap $\kappa_g$, a mean over realizations. For uniform times on some window $[0,T]$, averaging
\Cref{eq:overlap-expansion} over $t$ gives
\begin{equation}
    \kappa_g(T)=\sum_{a\neq b}p_g(a,b)\bigl(1-\operatorname{sinc}(G_{ab}T)\bigr)
    \;\xrightarrow{\;T\to\infty\;}\;1-D_0(g),
    \label{eq:fresh-kappa}
\end{equation}
and the hidden subgroup is exactly $\grp H_K$
(\Cref{prop:fresh-random-time}). This holds for any $K$, and does not require any spectral hypothesis. The idea is that to present a HSP, overlaps associated with false candidates must somehow dephase. For generic Hamiltonian evolution (\Cref{sec:route1}) this dephasing is given by the NRC, which ensures that coherences between different energies go away. Here, the dephasing comes from randomness in the time --- random phases do not add coherently.

We note that random times with fresh inputs are even
stronger randomizers, giving state designs of every order for random-matrix Hamiltonians \cite{Hou_arXiv_2026_state_designs_Hamiltonian_evolution}. However, design properties are not needed here as the EnsembleHSP only needs the first moment. Note that in contrast the fixed-time formulation of the long-time problem (\Cref{sec:route1}) required higher moments. 

With respect to the ensemble, most distributions (over time) will work. The hidden subgroup is exactly $\grp H_K$ as long as the support contains some time interval. To ensure a gap, the interval needs some length of order $1/\sqrt{\Lambda}$, where $\Lambda$ is a lower bound on the commutator norm $\Lambda_g=\sum_{a,b}p_g(a,b)\,G_{ab}^2$ of every false candidate. This is the content of the following statement. 

\begin{ithm}[Commutator norm gives an EnsembleHSP (informal; formal:
\Cref{prop:fresh-commutator-window})]
    \label{ithm:fresh-window}
    Suppose every false candidate has $\Lambda_g\geq\Lambda$.  For fresh
    uniform times on $[0,T]$ with $T\geq2\sqrt{2/\Lambda}$, the samples
    form an EnsembleHSP (\Cref{def:ensembleHSP}) with
    hidden subgroup $\grp H_K$ and real-part gap
    \begin{equation}
        \kappa_g(T)\;\geq\;\frac{\Lambda}{4G_{\max}^2}
        \qquad\text{for every }g\notin\grp H_K .
        \label{eq:fresh-window}
    \end{equation}
    Conversely, for every $T$ and every $g$,
    \begin{equation}
        \kappa_g(T)\;\leq\;\frac{T^2}{6}\,\Lambda_g .
        \label{eq:fresh-window-converse}
    \end{equation}
    Suppose further that $\Lambda=1/\poly(n)$ and $G_{\max}=\poly(n)$.  Then
    \begin{equation}
        \begin{aligned}
        \kappa_g(T)\;\geq\;\frac{\Lambda}{4G_{\max}^2}=1/\poly(n) \\
        \quad\text{at}\quad T=2\sqrt{2/\Lambda}=\poly(n).
        \label{eq:fresh-window-2}
        \end{aligned}
    \end{equation}
\end{ithm}

Note that $\Lambda/(4G_{\max}^2) \leq 1/4$ from \Cref{lem:frequency-picture}(iv). The lower bound of \cref{eq:fresh-window} is all we need to guarantee that a gap exists. \Cref{eq:fresh-window-converse} strengthens the statement by telling us that in fact we require that the window is at least of order $1/\sqrt{\Lambda}$ in size, so this window size is both necessary and sufficient for ensuring a gap. This fact tells us that there is no getting around some kind of promise on $\Lambda$. Heuristically, $\Lambda$ specifies the time at which non-commutation of the false candidates becomes visible. For a given Hamiltonian, $\Lambda=1/\poly(n)$ therefore enters as a promise on the problem. Fortunately it is a weak one: it rules out only near-symmetries broken at exponentially small strength but does not place any requirements on the spectrum. From \Cref{eq:fresh-window-converse} no weaker promise can work (for some given time window). Drawing $K$ from disorder removes it altogether, as we now show.

To anchor this section and instantiate the problem, we define a simple, natural way to draw Hamiltonians with Gaussian-distributed couplings. For instance, one might imagine a random Hamiltonian constructed by drawing Pauli strings with independent Gaussian coefficients. The following definition captures such an act.

\begin{definition}[Gaussian interaction model]
    \label{def:gaussian-interaction-model}
    Fix $n$ qubits, an on-site candidate group
    $\grp G=\prod_{i=1}^n\grp G_i$ with $|\grp G_i|\leq c$ and
    representation $R=\bigotimes_iR_i$, and a family
    $\{B_a\}_{a\in I}$ of Hermitian operators, each commuting with the
    planted symmetry, traceless, with $\norm{B_a}_2^2=d$ and
    $\norm{B_a}_\infty\leq b$, each supported on at most $k$ sites, and
    each site in at most $D$ supports (so $|I|\leq Dn$).  Draw $K=\sum_a\xi_aB_a$ with independent couplings
    $\xi_a\sim\mathcal N(0,\sigma^2)$.  Call a term
    \emph{displaced} by $g$ if $R(g)$ does not fix it, and assume a
    \emph{displacement floor} $c_0$:
    $\frac1d\norm{B_a-R(g)B_aR(g)^\dagger}_2^2\geq c_0>0$ for every
    displaced term. The candidates fixing every
    term form the group $\overline{\grp H}$ of
    symmetries common to every draw.
\end{definition}

We remark that the stabilizer group here is pointwise, in that each $B_a$ is stabilized by every element of $\overline{\grp H}$. It is not yet $\grp H_K$, whose elements, as symmetries of $K$, may also permute the terms of $K$. This is dealt with in the next statement. Also note that the displacement floor is a condition on the on-site representation, e.g. $c_0\geq2$ when the candidates permute pairwise orthogonal terms up to signs. The drift of the disordered Floquet example (\Cref{sec:route2}) fits this model in the sense that the kicked diagonal
drift of \Cref{def:kicked-diagonal-source} draws its couplings on the
diagonal family $\{Z^{S_a}\}$, whose terms are traceless with $\norm{Z^{S_a}}_\infty=1$.  Its candidates are monomial, so they map each
$Z$-string to $\pm$ itself, and a displaced term flips sign, a displacement floor $c_0=4$. 

\begin{ithm}[Polynomial window from one Gaussian draw (informal; formal:
\Cref{cor:fresh-gaussian-window})]
    \label{ithm:fresh-gaussian}
    Draw $K$ once from a Gaussian interaction model of
    \Cref{def:gaussian-interaction-model} and fix $0<\delta\leq1$.  With
    probability at least $1-\delta-\frac{1}{3Dn}$, every false candidate has $\Lambda_g\geq\gamma$, with $\gamma$ inverse-polynomial of
    degree $2kD$ (\Cref{thm:gaussian-uniform-gap-general}), and the hidden
    subgroup is $\grp H_K=\overline{\grp H}$.  Suppose further that
    $k,D,c,b,c_0,\delta$ are constants.  Then for fresh times uniform on $[0,T]$ with
    $T\geq2\sqrt{2/\gamma}$,
    \begin{equation}
    \begin{aligned}
        \kappa_g(T)=1/\poly(n)\ &\text{of degree }2+2kD, \\
        \quad\text{at}\quad T=\poly(n)\ &\text{of degree }kD .
        \label{eq:fresh-gaussian}
    \end{aligned}
    \end{equation}
    The promise on $\Lambda$ is replaced by structural conditions on the
    interaction family (bounded supports and the displacement floor $c_0$),
    which can be read off its description, and the disorder supplies the
    rest.  Nothing is assumed about the separation or the spectrum.
\end{ithm}

As in \Cref{ithm:kicked-diagonal}, the degree is set by the locality structure of the interaction family. There it was the number of sites a single site interacts with; here it is $kD$, which can also be thought of as a coordination number.

\begin{example}[Random-coupling Heisenberg chain, planted global $\cal D_4$]
    \label{ex:fresh-heisenberg}
    Take the $XS$ representation of $\cal D_4^n$ and the open boundary chain with terms
    \begin{equation}
        \begin{aligned}
            B_i&=\tfrac1{\sqrt3}\bigl(X_iX_{i+1}+Y_iY_{i+1}+Z_iZ_{i+1}\bigr),\\
            i&=1,\dots,n-1,
        \label{eq:fresh-heisenberg-bond}
        \end{aligned}
    \end{equation}
    with independent couplings $\xi_i\sim\mathcal N(0,\sigma^2)$ ($k=2$, $D=2$,
    $b=\sqrt3$).  Each bond commutes with every global rotation, and a
    candidate fixes the bond on sites $i,i+1$ exactly when it acts on both
    sites by the same element.  So $\overline{\grp H}$ is the global
    $\cal D_4$, generated by $\prod_iX_i$ and $\prod_iS_i$.  A false candidate is one with
    a domain wall, i.e. a bond across which it changes element of $\cal D_4$, and the displacement floor is $c_0=4/3$.  Fix
    $0<\delta\leq1$.  With probability at least $1-\delta-\frac1{6n}$ over the couplings, the hidden
    subgroup is $\overline{\grp H}$ and every false candidate has
    \begin{equation}
    \begin{aligned}
        \kappa_g(T)\;&\geq\;\frac{\pi}{1152\,n^2}
        \Bigl(\frac{\delta}{256n}\Bigr)^{8} \\
        &=1/\poly(n)\ \text{of degree }10,
        \label{eq:fresh-heisenberg}
    \end{aligned}
    \end{equation}
    at a window of degree $4$ (\Cref{ex:fresh-heisenberg-app}). 
\end{example}

Numerically, for $n=4$--$8$ with $20$ draws each, the hidden subgroup is exactly the global $\cal D_4$ in every draw, and at the window $T=2\sqrt{2/\Lambda}$ the smallest gap we find over false candidates is at least $0.13$, two to three orders of magnitude above the bound of \Cref{ithm:fresh-window}. The numerics also confirm that a shorter window does not suffice. With regards to ensemble-type problems, in \Cref{app:further-examples}, we sketch further examples, including dynamics drawn from model Haar dynamics.

\section{Discussion}
\label{sec:discussion}

In this work, we introduce an efficient, direct algorithm for StateHSPs over nil-$k$ groups for $k = O(1)$ and $(k-1)$-st center of bounded exponent. The key insight is that, similar to algorithms for the HSP, a manifestly nonabelian StateHSP instance can be decomposed into abelian sub-problems of the closely-related EnsembleHSP problem with corresponding unitary representations that can be efficiently constructed; crucially, \textit{unlike} these HSP algorithms where all coset states are orthogonal by definition, we show that the more stringent gap promise required by each of these abelian sub-problems can be fulfilled efficiently.  

Besides being a sub-problem, the EnsembleHSP serves as an interesting structure in its own right --- for instance, in dynamical symmetry learning, the EnsembleHSP setting allows for the weakest assumptions, and furthermore, the nature of obtaining coset states for an indirect HSP algorithm looks quite different for the StateHSP and EnsembleHSP -- the actual boundaries between the two remains an interesting question for future work. Aside from questions of complexity, we also showed that in practical and finite settings, the circuits for direct algorithms yield many simplifications that are not immediately apparent in the indirect route.

Interestingly, our algorithm shares high-level similarities with sieving algorithms for nonabelian HSPs~\cite{Regev_arXiv_2004_polynomial_space_dihedral_HSP,Kuperberg_SIAMJComput_2005_dihedral_HSP,Kuperberg_TQC_2013_collimation_sieve} in that we combine randomly-sampled projective representations of generically nonabelian groups to form useful ordinary representations of these same groups. Additionally, in line with the observations of Ref.~\cite{Kuperberg_TQC_2013_collimation_sieve}, we notice that our algorithm does not really make use of the representation theory of the nonabelian groups the StateHSPs we consider are defined over.

As an application, we give algorithms for learning large classes of states, including the $XS$ extension of stabilizer states, and generalized phase states. These are all states of great interest in physics and quantum computing. Combined with our finding that generic dynamics yields StateHSPs in dynamical settings, what our work seems to reveal is that we are only just beginning to grasp the deep connections between HSPs and physics. Many states of interest indeed have group structure --- in fact much of quantum physics is organized by group structure. Exploiting this led us to new algorithms, and we expect many, many more applications of the StateHSP to be found.

We may push the idea of applications a little further. The reader may note that there is an obvious similarity between quantum-enhanced sensing and dynamical symmetry learning: both treat dynamics as an oracle and process the states it produces. The two are nevertheless distinct. Learning symmetries and sensing a parameter are qualitatively different tasks, and the advantage in quantum-enhanced sensing comes from carefully engineering how a parameter enters the dynamics of interest~\cite{Allen_arXiv_2025_quantum_computing_enhanced_sensing}, whereas in this work, we focus on symmetries that are handed to us through some natural dynamics. Still, the central idea behind quantum-enhanced sensing suggests turning our question around: can dynamics serve as an engineered way to encode information that we can then learn efficiently through a StateHSP? This could provide sone concrete answer to the open question of when dynamical symmetry learning is useful (\Cref{ssec:open-questions}). We leave this question for future work.

\section{AI disclosure and Acknowledgements}

\textit{AI disclosure --- } The main ideas behind this work were conceived by the authors without AI assistance. Subsequently, an LLM was used to work out the technical details; throughout the writing of this paper, the authors have tried to emphasize digestion and interpretability for the reader. Numerics were performed with LLM assistance; the code is available upon reasonable request, but was not created for re-use. The LLM was also used in copy-editing.

\textit{Acknowledgements --- } A. E and S. S acknowledge support from the Advanced Scientific Computing Research program in the Office of Science of the Department of Energy (DE-SC0026109). A. E and S. S also thank Isaac Kim for pointing out the applicability of StateHSPs to learning generalized phase states. G. L thanks Tony Jin for many extended discussions of universality in statistical physics, which heavily informed the exposition in this work, as well as Jonathan Gross, Masaya Fukami, Zhang Jiang, and Aashish A Clerk for useful discussions.

\bibliography{references}

\widetext
\appendix

\section{Inefficient method to obtain gapped neutral collections}
\label{app:inefficient-gapped-neutral-collection}
Suppose we try to obtain a gapped neutral collection in the most naive way possible: repeatedly sample a fixed number of central characters and post-measurement states until neutrality is achieved. We prove a bound on the number of copies of $\ket{\Psi}$ necessary for this method to succeed. 

For each attempt, consider sampling $m$ copies of $\ket{\Psi}$ and perform center sampling to obtain labels $\eta_1, \dots, \eta_m \in \mathbf C^\perp$. We keep the collection, consisting of character labels and post-measurement states, if and only if $\sigma = \sum_{j = 1}^m \eta_j = 0$. Else we discard it and repeat the process. We encode this selection criteria in the function $\Gamma$ whereby $\Gamma(\sigma) = \bf{1}[\sigma = 0]$. We highlight a few quantities of interest:

\begin{gather}
    G_m(y) := \underset{\{\eta_j\}_{j \in S}}{\mathbb E} \left[\prod_{j \in S} f_{\eta_j}(y) \Gamma(\sigma)\right], \\ D_m := \mathrm{Pr}[\sigma = 0].
\end{gather}

We note that 
\begin{gather}
    \widehat{\Gamma}(w) = \frac{1}{[\grp Z : \grp C]} \sum_{\eta \in \grp C^\perp} \overline{\eta(w)}\bf{1}[\eta = 0] \\
    = \frac{1}{[\grp Z : \grp C]} \overline{\eta_0(w)} = \frac{1}{[\grp Z : \grp C]},
\end{gather}
where the first equality is obtained via the Fourier coefficient formula, the second equality is obtained by defining $\eta_0$ to be the zero-character and using the fact that the indicator function is only 1 for that particular character, and the third equality follows from the fact that the zero-character is trivial. Hence, by \Cref{lemma:multi-copy-gap-bridging-identity}, we get 
\begin{equation}
    G_m(y) = \frac{1}{[\grp Z : \grp C]} \sum_{w \in \grp Z / \grp C} (F_y(w))^m.
\end{equation}
For $y \not \in \grp L$, by \Cref{cor:multi-copy-gap-bridging-identity-ub} we can conclude that 
\begin{equation}
    \label{eq:modulus-gap-inefficient-method}
    |G_m(y)| \leq (1 - \varepsilon)^m.
\end{equation}
Importantly, since success is conditioned on $\sigma = 0$, we compute the probability of this event. In particular, 
\begin{gather}
    D_m = \underset{\sigma}{\bb E}[\bf{1}[\sigma = 0]] \\ = \frac{1}{[\grp Z : \grp C]} \sum_{w \in \grp Z / \grp C} \underset{\sigma}{\bb E}[\sigma(w)] = \frac{1}{[\grp Z : \grp C]} \sum_{w \in \grp Z / \grp C} (F_1(w))^m.
\end{gather}
Using the fact that for $w = eC$, $F_1(w) = 1$, we can split the above sum as
\begin{equation}
    \frac{1}{[\grp Z : \grp C]} + \underbrace{\sum_{\substack{w \in \grp Z / \grp C \\ w \ne eC}} (F_1(w))^m}_{:= E_m}.
\end{equation}
Givne $w \ne eC$ implies that no element in the coset $w$ is in $\grp H$, we can apply the modulus gap promise to $F_1(w)$: $|F_1(w)| \leq 1 - \varepsilon$. Hence, by the triangle inequality, we have 
\begin{equation}
    |E_m| \leq \frac{[\grp Z : \grp C] - 1}{[\grp Z : \grp C]} (1 - \varepsilon)^m \leq (1 - \varepsilon)^m.
\end{equation}
Therefore, we can bound the probability $D_m$ in the following way:
\begin{equation}
    \frac{1}{[\grp Z : \grp C]} - (1 - \varepsilon)^m \leq D_m \leq \frac{1}{[\grp Z : \grp C]} + (1 - \varepsilon)^m.
\end{equation}
Suppose we want the gap of our neutral collection to be $1/4$. Then, it suffices to let $m \geq \varepsilon^{-1} \ln(5[\grp Z : \grp C])$. However, in order to succeed, on average we must take at least $1/D_m$ many attempts of the above naive procedure. For the above choice of $m$, given 
\begin{equation}
    D_m \leq \frac{5}{4[\grp Z : \grp C]},
\end{equation}
it follows that we will require, on average
$$\geq \frac{4m[\grp Z : \grp C]}{5}$$
copies of $\ket{\Psi}$ per neutral collection. In the worst-case, this copy complexity becomes exponential in $\log |\grp G|$.

\section{Deferred proofs from Sec. IV}
\label{app:formal-statements}

\subsection{Setup and common tools}
\label{app:common-tools}

This subsection fixes the language shared by all three examples (candidates, hidden subgroups, etc.).  Each example then describes its source and hypotheses in its own subsection.

\emph{Candidates.}  Throughout, $\grp G$ is a finite group of candidate symmetries acting on a Hilbert space $\cH$ of dimension $d$ through a projective representation fixed by some lift $R:\grp G\to\grp U(\cH)$ satisfying,
\begin{equation}
    R(g)R(h)=\omega(g,h)\,R(gh),\qquad|\omega(g,h)|=1
    \label{eq:app-lift}
\end{equation}
(see \Cref{def:dynamical-symmetry}). Note that nothing will depend on the choice of the lift --- in physics, $R$ itself is usually referred to as the projective representation. On $n$ qubits, $d=2^n$, and we take $n$ as our scaling parameter.

\emph{Choi states and the overlap.}  For an operator $X$ we write
$|X\rangle\!\rangle:=(I\otimes X)|\Phi\rangle$ with
$|\Phi\rangle:=d^{-1/2}\sum_j|j,j\rangle$, so that
$\langle\!\langle X|Y\rangle\!\rangle=\frac1d\Tr(X^\dagger Y)$. Let
$\widetilde R:=\overline R\otimes R$, which will be an ordinary representation of
$\grp G$ since the phases of $\overline R$ and $R$ cancel. The basic
quantity of every route is the overlap of a unitary $U$ with a candidate,
\begin{equation}
    F_g(U):=\langle\!\langle U|\widetilde R(g)|U\rangle\!\rangle
    =\frac1d\Tr\bigl(U^\dagger R(g)UR(g)^\dagger\bigr),
    \label{eq:app-overlap}
\end{equation}
(see \Cref{lem:choi-statehsp-correspondence-app}), which may also be interpreted as an infinite-temperature autocorrelation function of $R(g)$ over one
application of $U$. It satisfies $|F_g(U)|\leq1$, with equality exactly
on the dynamical-symmetry group: taking $c=F_g(U)/|F_g(U)|$ in
\Cref{eq:app-choi-distance} gives $\frac1d\|R(g)UR(g)^\dagger-cU\|_2^2
=2(1-|F_g(U)|)$, so $|F_g(U)|=1$ exactly when $R(g)UR(g)^\dagger\in\grp U(1)U$,
that is, when $g\in\grp H_U$.

\emph{Symmetry groups.}  There are three notions of a symmetry group that recur in this section. These are:
\begin{itemize}[leftmargin=1.2em,itemsep=1pt]
    \item $\grp H_U$, the dynamical-symmetry group of a fixed unitary $U$,
    with its character $\chi_U$ (\Cref{def:dynamical-symmetry}). This is the group we want to learn when every copy comes from the same $U$ (\Cref{sec:route1,sec:route2}).
    \item $\grp H_K:=\{g\in\grp G:[R(g),K]=0\}$ for a Hamiltonian $K$. For Hamiltonian evolution, these are symmetries of the generator but not necessarily the motion;  $\grp H_K\leq\grp H_{e^{-itK}}$ for every
    $t$, where the inclusion can be strict at a fixed time (aliasing, \Cref{sec:reduction}).  It is the target when the time itself is drawn afresh from some distribution (\Cref{sec:route3}).
    \item $\overline{\grp H}:=\{g:R(g)B_aR(g)^\dagger=B_a\ \text{for all}\
    a\}$ for a family of terms $\{B_a\}$. These are the candidates fixing every
    term, hence contained in $\grp H_K$ for every $K$ in the span of the
    family.  These are the symmetries common to every draw of the
    couplings, which is relevant to the disordered case.
\end{itemize}

For identical copies of one Choi state, a false candidate
is separated by the \emph{StateHSP gap} $\varepsilon_g = 1-|F_g(U)|$ of the ray-StateHSP (written
$\varepsilon$ when uniform over false candidates).  For fresh samples, each a random draw $V$,
the EnsembleHSP (\Cref{def:ensembleHSP}) uses the
\emph{real-part gap}
\begin{equation}
    \kappa_g:=1-\operatorname{Re}\,\E_V F_g(V)
    \label{eq:app-kappa}
\end{equation}
(written $\kappa$ when uniform). Note a StateHSP gap on every sample gives a real-part gap, but the converse does not hold. 

The next two statements establish some basic properties of these objects. 

\begin{lem}[Choi--StateHSP correspondence objects; restated from
\Cref{lem:choi-statehsp-correspondence}]
    \label{lem:choi-statehsp-correspondence-app}
    For every $g \in \grp G$, 
    \begin{equation}
    \label{eq:app-choi-statehsp-correspondence-1}
        \begin{aligned}
            \widetilde R(g)|U\rangle\!\rangle
        &=
        |R(g)UR(g)^\dagger\rangle\!\rangle,
\\
        \langle\!\langle U|\widetilde R(g)|U\rangle\!\rangle
        &=
        \frac{1}{d}\Tr\!\left(
          U^\dagger R(g)U R(g)^\dagger
        \right)
        =F_g(U).
        \end{aligned}
    \end{equation}
    Moreover,
    \begin{equation}
    \label{eq:app-choi-statehsp-correspondence-2}
        \grp H_U
        =
        \left\{
          g\in\grp G:
          \widetilde R(g)|U\rangle\!\rangle
          \in\grp U(1)|U\rangle\!\rangle
        \right\},
    \end{equation}
    and, for $h\in \grp H_U$,
    \begin{equation}
    \label{eq:app-choi-statehsp-correspondence-3}
        \widetilde R(h)|U\rangle\!\rangle
        =\chi_U(h)|U\rangle\!\rangle,
        \qquad
        F_h(U)=\chi_U(h).
    \end{equation}
\end{lem}

\begin{proof}
    From the transpose rule, we have
    $(A\otimes B)|\Phi\rangle=(I\otimes BA^{T})|\Phi\rangle$. Setting
    $A=\overline{R(g)}$ and $B = R(g)U$, we get
    $\widetilde R(g)|U\rangle\!\rangle=|R(g)UR(g)^\dagger\rangle\!\rangle$,
    and hence
    $\langle\!\langle U|\widetilde R(g)|U\rangle\!\rangle
    =\frac1d\Tr(U^\dagger R(g)UR(g)^\dagger)=F_g(U)$.

    Next, for every $c\in\C$ with $|c|=1$, since $\norm{R(g)UR(g)^\dagger}_2^2
    =\norm U_2^2=d$ and $\Tr\bigl(U^\dagger R(g)UR(g)^\dagger\bigr)=dF_g(U)$, we have
    \begin{equation}
        \frac1d\bigl\|R(g)UR(g)^\dagger-cU\bigr\|_2^2
        =2-2\operatorname{Re}\bigl(\bar c\,F_g(U)\bigr)
        \label{eq:app-choi-distance}
    \end{equation}
    (this is the dynamical gap identity, \Cref{prop:dynamical-gap-identity}).

    If $g\in\grp H_U$, then $U^\dagger R(g)U=\chi_U(g)R(g)$, or equivalently, 
    $R(g)UR(g)^\dagger=\chi_U(g)U$. Applying the first line of
    \Cref{eq:app-choi-statehsp-correspondence-1} gives
    $\widetilde R(g)|U\rangle\!\rangle=\chi_U(g)|U\rangle\!\rangle$, and the second line gives
    $F_g(U)=\chi_U(g)$.  Conversely, if
    $\widetilde R(g)|U\rangle\!\rangle=c\,|U\rangle\!\rangle$ for some
    $c\in\grp U(1)$ (no other $c$ can occur, since $\widetilde R(g)$ is
    unitary), then $F_g(U)=c$, so the right-hand side of \Cref{eq:app-choi-distance}
    vanishes.  Hence $R(g)UR(g)^\dagger=cU$, that is,
    $U^\dagger R(g)U=cR(g)$, so $g\in\grp H_U$ with $\chi_U(g)=c$.  This
    proves \Cref{eq:app-choi-statehsp-correspondence-2,eq:app-choi-statehsp-correspondence-3}.
\end{proof}

\emph{The frequency distribution of a candidate.} We often work with Hamiltonian generators, for which it will be convenient to develop some language and properties of their frequencies. When $U=e^{-itK}$ for a
Hamiltonian $K=\sum_aE_a\Pi_a$, with $E_a$ distinct eigenvalues and $\Pi_a$ projectors onto each eigenspace of rank $d_a$ (set $d_{\max} := \max_a d_a$), every quantity
above is controlled by how $R(g)$ spreads over the \textit{Bohr frequencies}
$G_{ab}:=E_a-E_b$.  Define
\begin{equation}
    p_g(a,b):=\frac1d\norm{\Pi_aR(g)\Pi_b}_2^2,
    \label{eq:app-pg}
\end{equation}
together with the spectral width $G_{\max}:=\max_{a,b}|G_{ab}|=\max_aE_a-\min_aE_a$
(the largest Bohr frequency, so $|G_{ab}|\leq G_{\max}\leq2\norm K_\infty$). We define the \textit{pinched weight} $D_0(g)$, the \textit{commutator
norm} $\Lambda_g$, and the \textit{tail weight} $\alpha_g(\omega_0)$ via
\begin{equation}
    D_0(g):=\sum_ap_g(a,a),\qquad
    \Lambda_g:=\frac1d\norm{[K,R(g)]}_2^2,\qquad
    \alpha_g(\omega_0):=\sum_{|G_{ab}|\geq\omega_0}p_g(a,b).
    \label{eq:app-moments}
\end{equation}
One may think of $D_0(g)$ as the zero frequency part of $p_g$. We gather some useful properties in the following statement.

\begin{lem}[Frequency picture]
    \label{lem:frequency-picture}
    For every candidate $g$:
    \begin{enumerate}[label=\textup{(\roman*)}]
        \item \textup{(Distribution)} $p_g\geq0$, with
        $\sum_bp_g(a,b)=d_a/d$ and $\sum_ap_g(a,b)=d_b/d$; in particular
        $p_g$ is a probability distribution on pairs $(a,b)$.
        \item \textup{(Characteristic function)}
        \begin{equation}
            F_g(e^{-itK})=\sum_{a,b}p_g(a,b)\,e^{iG_{ab}t}.
            \label{eq:app-charfn}
        \end{equation}
        \item \textup{(Distance to the commutant)}
        $1-D_0(g)=\frac1d\norm{R(g)-\mathcal E_K(R(g))}_2^2$ with
        $\mathcal E_K(X):=\sum_a\Pi_aX\Pi_a$ (\Cref{lem:separation}).
        \item \textup{(Moments)} $\sum_{a,b}p_g(a,b)\,G_{ab}=0$, and
        $\Lambda_g=\sum_{a,b}p_g(a,b)\,G_{ab}^2\leq G_{\max}^2\bigl(1-D_0(g)\bigr)$.
        If $g\notin\grp H_K$, also
        \begin{equation}
            \Lambda_g\geq\delta_{\min}(g)^2\bigl(1-D_0(g)\bigr),
            \qquad
            \delta_{\min}(g):=\min\{|G_{ab}|:a\neq b,\ p_g(a,b)>0\},
            \label{eq:app-frequency-picture-lower}
        \end{equation}
        so the commutator norm is the separation $1-D_0(g)$ times a squared
        frequency scale between $\delta_{\min}(g)^2$ and $G_{\max}^2$.
        \item \textup{(Random times)} If $t\sim\nu$, with
        $\widehat\nu(x):=\E_{t\sim\nu}e^{ixt}$, then
        \begin{equation}
            \E_{t\sim\nu}F_g(e^{-itK})=\sum_{a,b}p_g(a,b)\,\widehat\nu(G_{ab}),
            \qquad
            \kappa_g(\nu)=\sum_{a,b}p_g(a,b)\bigl(1-\operatorname{Re}\widehat\nu(G_{ab})\bigr).
            \label{eq:app-random-times}
        \end{equation}
        \item \textup{(Membership)} $g\in\grp H_K$ if and only if
        $D_0(g)=1$, if and only if $\Lambda_g=0$.
        \item \textup{(Separation is necessary)} For every $t$,
        \begin{equation}
            1-\bigl|F_g(e^{-itK})\bigr|\leq2\bigl(1-D_0(g)\bigr).
            \label{eq:app-frequency-picture-floor}
        \end{equation}
        So a gap $1-|F_g(e^{-itK})|\geq\varepsilon$ at any single time
        forces $1-D_0(g)\geq\varepsilon/2$. Note this bounds the gap from
        above only.
    \end{enumerate}
\end{lem}

\begin{proof}
    \begin{enumerate}[label=\textup{(\roman*)},leftmargin=*]
        \item $\sum_b\norm{\Pi_aR\Pi_b}_2^2=\norm{\Pi_aR}_2^2
        =\Tr(\Pi_aRR^\dagger\Pi_a)=d_a$, and similarly for the sum over $a$.
        \item $F_g(e^{-itK})=\frac1d\Tr(e^{itK}Re^{-itK}R^\dagger)
        =\frac1d\sum_{a,b}e^{i(E_a-E_b)t}\Tr(\Pi_aR\Pi_bR^\dagger)$, and
        $\Tr(\Pi_aR\Pi_bR^\dagger)=\norm{\Pi_aR\Pi_b}_2^2$.
        \item $\mathcal E_K$ projects onto operators commuting with $K$, hence the terms in $\norm{R-\mathcal E_K(R)}_2^2$ sum orthogonally, and yield
        $\norm{R-\mathcal E_K(R)}_2^2=d-\sum_a\norm{\Pi_aR\Pi_a}_2^2$. The identity follows.
        \item By (i), $\sum_{a,b}p_g(a,b)E_a=\sum_aE_ad_a/d
        =\sum_{a,b}p_g(a,b)E_b$, so the first identity follows.  Next,
        $[K,R]=\sum_{a,b}G_{ab}\Pi_aR\Pi_b$, a sum of mutually
        Hilbert--Schmidt-orthogonal blocks, so
        $\norm{[K,R]}_2^2=\sum_{a,b}G_{ab}^2\norm{\Pi_aR\Pi_b}_2^2$, so the
        second identity follows; the bound
        uses $|G_{ab}|\leq G_{\max}$ and $G_{aa}=0$.
        For the lower bound, only off-diagonal pairs contribute,
        those with $p_g(a,b)>0$ have $G_{ab}^2\geq\delta_{\min}(g)^2$, and
        their total mass is $1-D_0(g)$.
        \item Average (ii) over $t$ and use $\sum_{a,b}p_g(a,b)=1$.
        \item $[R(g),K]=0$ if and only if $R(g)$ commutes with every $\Pi_a$,
        if and only if $p_g$ vanishes off the diagonal.  Finally, in
        $\Lambda_g=\sum_{a,b}p_g(a,b)\,G_{ab}^2$ from (iv), every term is
        non-negative, the diagonal terms vanish, and off the diagonal
        $G_{ab}^2>0$, since the eigenvalues are distinct.  So
        $\Lambda_g=0$ exactly when $p_g$ vanishes off the diagonal.
        \item In (ii) the diagonal terms sum to $D_0(g)$ at every
        $t$, and the off-diagonal terms have moduli summing to $1-D_0(g)$ by
        (i); the triangle inequality gives
        $|F_g|\geq D_0(g)-(1-D_0(g))=2D_0(g)-1$, which is
        \Cref{eq:app-frequency-picture-floor}.
    \end{enumerate}
\end{proof}

\begin{remark}[Locality of the commutator norm]
    \label{rem:commutator-locality}
    Group the Pauli strings of $K$ by exact support, $K=\sum_SK_S$.  For an
    on-site candidate $R(g)=\bigotimes_iR_i(g_i)$,
    \begin{equation}
        \Lambda_g=\sum_S\frac1d\bigl\|[K_S,R(g)]\bigr\|_2^2 ,
        \label{eq:app-commutator-locality}
    \end{equation}
    with no cross terms: on-site conjugation keeps each single-site factor
    traceless, so $K_S-R(g)K_SR(g)^\dagger$ stays in the span of strings
    with support exactly $S$, and different supports are
    Hilbert--Schmidt orthogonal.  A candidate that moves a single support
    block of order-one weight therefore has $\Lambda_g=\Omega(1)$ at every
    system size.  (Grouping by exact support matters: terms sharing a
    support can cancel in $[K,R(g)]$.)
\end{remark}

\emph{Uniform windows.}  When the time is uniform on a window $[0,T]$,
write $\langle f\rangle_T:=\frac1T\int_0^Tf(t)\,dt$ for the average and
$\widehat\nu_T$ for the characteristic function of the uniform
distribution.  Its infinite-window limit
$\langle f\rangle_\infty:=\lim_{T\to\infty}\langle f\rangle_T$ is the Ces\`aro average
of the thermalization literature. The following is a straightforward calculation of some useful identities in such a setup.

\begin{lem}[Uniform windows]
    \label{lem:uniform-window}
    For $T>0$ and real $x$,
    \begin{equation}
        \widehat\nu_T(x)=\langle e^{ixt}\rangle_T
        =\begin{cases}
            \dfrac{e^{ixT}-1}{ixT}, & x\neq0,\\[4pt]
            1, & x=0,
        \end{cases}
        \qquad
        \operatorname{Re}\widehat\nu_T(x)=\operatorname{sinc}(xT),
        \label{eq:app-uniform-window}
    \end{equation}
    with $\operatorname{sinc}y:=\sin y/y$, and
    \begin{enumerate}[label=\textup{(\roman*)}]
        \item \textup{(Decay)}
        \begin{equation}
            |\widehat\nu_T(x)|\leq\min\Bigl\{1,\frac{2}{|x|T}\Bigr\};
            \label{eq:app-uniform-window-decay}
        \end{equation}
        \item \textup{(Infinite window)} $\widehat\nu_T(x)\to\mathbf 1[x=0]$
        as $T\to\infty$.  Hence for any finite sum
        $f(t)=\sum_jc_je^{ix_jt}$ with distinct $x_j$, the limit $\langle f\rangle_\infty$
        exists and equals the coefficient of $x_j=0$ (zero if there is none).
    \end{enumerate}
\end{lem}

\begin{proof}
    Integrate: $\frac1T\int_0^Te^{ixt}\,dt=(e^{ixT}-1)/(ixT)$, whose real
    part is $\sin(xT)/(xT)$.
    \begin{enumerate}[label=\textup{(\roman*)},leftmargin=*]
        \item $|e^{ixT}-1|\leq\min\{|x|T,2\}$.
        \item Follows from (i), and linearity gives the statement about $f$.
    \end{enumerate}
\end{proof}

In this language each route can be thought of as a statement about $p_g$. For a Floquet
unitary $U_F=e^{-iK_F}$ the same picture holds with quasienergies in place
of eigenvalues and $t$ restricted to integers; this will be described as it comes up.

\emph{Short times.}  The frequency picture says what the overlap does over
a whole time window; the next lemma says what it does at one short time.
Taylor expanding each phase in \Cref{eq:app-charfn} to second order in
$t$, the coefficients are the moments of $p_g$: the first vanishes
(\Cref{lem:frequency-picture}(iv)) and the second is the commutator norm,
so $F_g(e^{-itK})=1-\frac{t^2}{2}\Lambda_g+O(t^3)$, and at short times every
false candidate is visible in proportion to $t^2\Lambda_g$.
Versions of this statement appear in
Refs.~\cite{LaBorde_PRL_2022_testing_Hamiltonian_symmetry,Holt_arXiv_2026_learning_quantum_symmetries};
we state it with explicit constants because \Cref{sec:route1} uses it in its
short-time regime (\Cref{app:route1-short-times}) and the same expansion gives the necessary
window of \Cref{sec:route3}.

\begin{lem}[Controlled short-time gap]
    \label{lem:controlled-short-time-gap}
    For every candidate $g$ and every $t$,
    \begin{equation}
        F_g(e^{-itK})=1-\frac{t^2}{2}\Lambda_g+r_g(t),
        \qquad
        |r_g(t)|\leq\frac{|t|^3G_{\max}}{6}\Bigl(1+\frac{|t|G_{\max}}{4}\Bigr)\Lambda_g .
        \label{eq:app-short-time}
    \end{equation}
    In particular, if $|t|G_{\max}\leq1/2$, then
    \begin{equation}
        1-|F_g(e^{-itK})|\geq\frac{t^2}{4}\Lambda_g
        =\Omega\bigl(t^2\Lambda_g\bigr).
        \label{eq:app-short-time-gap}
    \end{equation}
\end{lem}

\begin{proof}
    By \Cref{lem:frequency-picture}(ii) and (iv),
    \begin{equation*}
        1-F_g(e^{-itK})=\sum_{a,b}p_g(a,b)\bigl(1-e^{iG_{ab}t}\bigr),
        \qquad
        \sum_{a,b}p_g(a,b)\,G_{ab}=0 .
    \end{equation*}
    For real $x$ write $1-e^{ix}=\frac{x^2}{2}-ix+\rho(x)$, where
    \begin{equation*}
        \operatorname{Re}\rho(x)=1-\cos x-\frac{x^2}{2}
        \in\Bigl[-\frac{x^4}{24},\,0\Bigr],
        \qquad
        |\operatorname{Im}\rho(x)|=|x-\sin x|\leq\frac{|x|^3}{6}.
    \end{equation*}
    Put $x=G_{ab}t$ and sum against $p_g$.  The linear term vanishes by the
    first moment and the quadratic term is $\frac{t^2}{2}\Lambda_g$, so
    \begin{equation*}
        F_g(e^{-itK})=1-\frac{t^2}{2}\Lambda_g+r_g(t),
        \qquad
        r_g(t):=-\sum_{a,b}p_g(a,b)\,\rho(G_{ab}t).
    \end{equation*}
    Since $|G_{ab}|\leq G_{\max}$,
    \begin{equation*}
        |\rho(G_{ab}t)|
        \leq\frac{|G_{ab}t|^3}{6}+\frac{(G_{ab}t)^4}{24}
        \leq(G_{ab}t)^2\Bigl(\frac{|t|G_{\max}}{6}+\frac{(tG_{\max})^2}{24}\Bigr),
    \end{equation*}
    and summing against $p_g$ gives the remainder bound in
    \Cref{eq:app-short-time}.

    For the gap, take real and imaginary parts separately.  Using the sign
    of $\operatorname{Re}\rho$ and the zero first moment,
    \begin{equation*}
        1-\frac{t^2}{2}\Lambda_g
        \leq\operatorname{Re}F_g
        \leq1-\frac{t^2}{2}\Lambda_g+\frac{t^4G_{\max}^2}{24}\Lambda_g,
        \qquad
        |\operatorname{Im}F_g|\leq\frac{|t|^3G_{\max}}{6}\Lambda_g .
    \end{equation*}
    If $|t|G_{\max}\leq\frac12$, then $\operatorname{Re}F_g\geq
    1-\frac{t^2}{2}G_{\max}^2\geq\frac78>0$, using
    $\Lambda_g\leq G_{\max}^2$ (\Cref{lem:frequency-picture}(iv)), so
    \begin{equation*}
        |F_g|\leq\operatorname{Re}F_g+|\operatorname{Im}F_g|
        \leq1-t^2\Lambda_g\Bigl(\frac12-\frac{(tG_{\max})^2}{24}
        -\frac{|t|G_{\max}}{6}\Bigr)
        \leq1-\frac{t^2}{4}\Lambda_g ,
    \end{equation*}
    since the bracket is at least $\frac12-\frac1{96}-\frac1{12}>\frac14$.
\end{proof}

\subsection{Generic Hamiltonian evolution}
\label{app:route1}

Having established some common notation and tools (which will be followed throughout the rest of this section), we now discuss generic Hamiltonian evolution, which in the main text considered Hamiltonian dynamics drawn at some fixed time $t$.

\subsubsection{Setup and notation}
\label{app:route1-setup}

Let us recall the setting specified in the main text
(\Cref{def:fixed-time-source}).  Fix a group $\grp G$ with a known
(possibly projective) representation $R$, and an unknown Hamiltonian $K$.
The source supplies copies of the Choi state of $e^{-itK}$ at one time
$t$, the same for every copy, and the task is dynamical symmetry learning
for $e^{-itK}$; how $t$ is chosen is not part of the problem.  A time $t$
is \emph{good with gap $\varepsilon$} if
\begin{equation}
    \bigl|F_g(e^{-itK})\bigr|\leq1-\varepsilon
    \qquad\text{for every }g\in\grp G\setminus\grp H_K .
    \tag{\ref*{eq:good-time}}
\end{equation}
At a good time with $\varepsilon>0$, the hidden subgroup of the
ray-StateHSP is exactly $\grp H_K$ with trivial character, and its gap is
at least $\varepsilon$: false candidates have $|F_g|<1$, so they lie outside
$\grp H_{e^{-itK}}$ (\Cref{lem:choi-statehsp-correspondence-app}), while
for $g\in\grp H_K$, $R(g)$ commutes with $e^{-itK}$ and $F_g=1$.

\emph{Frozen and oscillating parts.}  By \Cref{lem:frequency-picture}(ii) (\Cref{eq:app-charfn}), we can split $F_g$ into,
\begin{equation}
    F_g(e^{-itK})=D_0(g)+X_g(t),
    \qquad
    X_g(t):=\sum_{a\neq b}p_g(a,b)\,e^{iG_{ab}t},
    \qquad
    \sum_{a\neq b}p_g(a,b)=1-D_0(g),
    \label{eq:app1-split}
\end{equation}
where the first part, $D_0(g)$ does not depend on $t$, and is hence frozen. The separation $1-D_0(g)$ quantifies how far
$R(g)$ is from commuting with $K$ (\Cref{lem:frequency-picture}(iii)).

These terms let us identify two conditions for goodness. By \Cref{eq:app1-split}, a time is good with gap
$\varepsilon$ as soon as two conditions hold for every
$g\in\grp G\setminus\grp H_K$:
\begin{enumerate}[label=\textup{(\roman*)}]
    \item \emph{the plateau:} $D_0(g)\leq1-\Delta$;
    \item \emph{the fluctuation at the given time:} $|X_g(t)|\leq\Delta-\varepsilon$.
\end{enumerate}
Then $|F_g|\leq D_0(g)+|X_g(t)|\leq1-\varepsilon$.  The plateau
condition (i) is necessary: a gap $\varepsilon$ at any single time forces
$1-D_0(g)\geq\varepsilon/2$ (\Cref{lem:frequency-picture}(vii)).  The fluctuation condition (ii) fails exactly
at a revival, when the phases of $X_g$ realign.

\subsubsection{Short times}
\label{app:route1-short-times}

At short times the overlap is controlled by its second moment.  Taylor
expanding each phase in \Cref{eq:app-charfn} of \Cref{lem:frequency-picture}(ii) to second order in $t$, the
coefficients are the moments of $p_g$: the first vanishes
(\Cref{lem:frequency-picture}(iv)) and the second is the commutator norm,
so $F_g(e^{-itK})=1-\frac{t^2}{2}\Lambda_g+O(t^3)$ and every false candidate
leaves $F_g=1$ quadratically, at rate $\Lambda_g$
(\Cref{lem:controlled-short-time-gap}).  Every short time is therefore
good, for the whole group at once. In fact, this follows immediately from \Cref{lem:controlled-short-time-gap} (\Cref{eq:app-short-time-gap}).

\begin{prop}[Every short time is good]
    \label{prop:short-window}
    Suppose $\Lambda_g\geq\Lambda>0$ for every $g\in\grp G\setminus\grp H_K$.
    Every $t$ with $0<|t|G_{\max}\leq\frac12$ is good
    (\Cref{eq:good-time}) with gap
    \begin{equation}
        \varepsilon\;\geq\;\frac{t^2\Lambda}{4}.
        \label{eq:app-short-window}
    \end{equation}
    Suppose further that $G_{\max}=\poly(n)$ and $\Lambda=1/\poly(n)$.  Then at
    $t=1/(2G_{\max})$,
    \begin{equation}
        \varepsilon\;\geq\;\frac{\Lambda}{16G_{\max}^2}=1/\poly(n).
        \label{eq:app-short-window-2}
    \end{equation}
\end{prop}

\begin{proof}
    \Cref{lem:controlled-short-time-gap} (\Cref{eq:app-short-time-gap}) gives
    $1-|F_g(e^{-itK})|\geq t^2\Lambda_g/4\geq t^2\Lambda/4$ for every false
    $g$.
\end{proof}

\subsubsection{The no-resonance plateau}

We now look at long times. The weak structural constraint here turns out to be the no-resonance conditions.

\begin{definition}[{kth no-resonance conditions
(after~\cite[Def.~3]{Mark_PRX_2024_maximum_entropy_temporal_ensembles})}]
    \label{def:nrc-m}
    Let $K=\sum_aE_a\Pi_a$ with distinct eigenvalues $E_a$, as in
    \Cref{app:common-tools}.  Say
    that $K$ satisfies $\mathrm{NRC}_m$ modulo degeneracies if for
    all index tuples $(u_1,\dots,u_m)$ and $(v_1,\dots,v_m)$,
    \begin{equation}
    \label{eq:app-nrc-m}
        \sum_{i=1}^mE_{u_i}=\sum_{i=1}^mE_{v_i}
        \quad\Longrightarrow\quad
        \{u_1,\dots,u_m\}=\{v_1,\dots,v_m\}
        \text{ as multisets.}
    \end{equation}
    Padding both sides with a common tuple shows that
    $\mathrm{NRC}_m$ implies $\mathrm{NRC}_j$ for all $j\leq m$;
    in particular $\mathrm{NRC}_2$ is the non-degenerate-gaps
    hypothesis of \Cref{lem:nrc2-pinched-weight}.
\end{definition}

As mentioned in the main text, the no-resonance conditions is in many ways generic in nature. The above conditions are stated modulo degeneracies because degeneracies are forced by the symmetries assumed in the problem. 
Here degeneracy enters only through the \emph{fluctuation scale} $d_{\max}/d$, which bounds how far the overlap keeps fluctuating about its plateau at long times (see \Cref{lem:nrc2-pinched-weight,lem:centered-moments}); it is negligible unless one level is macroscopically degenerate.
Time-averaging $|F_g|^2$ keeps exactly the pairs of terms with equal Bohr
frequencies, $G_{ab}=G_{ce}$.  Two kinds always occur: both diagonal
($a=b$, $c=e$), which gives the plateau $D_0(g)^2$, and a term paired with
itself ($(c,e)=(a,b)$).  $\mathrm{NRC}_2$ says there are no others.

\begin{lem}[Moments of the overlap and the pinched weight]
    \label{lem:nrc2-pinched-weight}
    Let $K$ and $g$ be as in \Cref{app:common-tools}, with frequency
    distribution $p_g$, pinched weight $D_0(g)$ and largest eigenspace
    rank $d_{\max}$.
    If $K$ satisfies
    $\mathrm{NRC}_2$ modulo degeneracies,
    then
    \begin{equation}
    \label{eq:app-nrc2-pinched-weight}
        D_0(g)^2
        \;\leq\;
        \bigl\langle |F_g|^2\bigr\rangle_\infty
        \;\leq\;
        D_0(g)^2+\frac{d_{\max}}{d}.
    \end{equation}
\end{lem}
\begin{proof}
    By \Cref{lem:frequency-picture}(ii) (\Cref{eq:app-charfn}), $|F_g|^2$ is a finite sum
    of terms $p_g(a,b)\,p_g(c,e)\,e^{i(G_{ab}-G_{ce})t}$, so by
    \Cref{lem:uniform-window}(ii) its infinite-window average exists and
    keeps exactly the terms with $G_{ab}=G_{ce}$.  Grouping by the common frequency $x$,
    \begin{equation*}
        \bigl\langle |F_g|^2\bigr\rangle_\infty
        =\sum_{x}
        \Bigl(\sum_{(a,b):\,G_{ab}=x}p_g(a,b)\Bigr)^{2}.
    \end{equation*}
    Each summand contributes nonnegatively, and the $x=0$ term is $D_0(g)^2$, which gives the lower bound.  

    Now, under $\mathrm{NRC}_2$
    modulo degeneracies, we must have $\{a, e\} = \{b, c\}$. For $x \neq 0$, this forces $a = c, e = b$. Consider, 
    \begin{equation*}
        \langle| F_g - D_0 | ^2 \rangle_{\infty} = \langle |F_g|^2\rangle_{\infty} - 2 D_0 {\rm Re} \langle F_g \rangle_{\infty} + D_0^2.
    \end{equation*}
    By \Cref{lem:uniform-window}(ii), $\langle F_g\rangle_\infty$ is the
    zero-frequency coefficient of \Cref{eq:app-charfn} in
    \Cref{lem:frequency-picture}(ii), namely $D_0(g)$, so the last two terms
    combine to $-D_0(g)^2$.  Every class with $x\neq0$ is a single pair
    $(a,b)$ with $a\neq b$, contributing $p_g(a,b)^2$ to the sum over $x$
    above, so
    \begin{equation*}
        \bigl\langle|F_g-D_0(g)|^2\bigr\rangle_\infty
        =\bigl\langle|F_g|^2\bigr\rangle_\infty-D_0(g)^2
        =\sum_{a\neq b}p_g(a,b)^2 .
    \end{equation*}
    Each $p_g(a,b)\geq0$ is at most its row sum $d_a/d$ and its column sum
    $d_b/d$ (\Cref{lem:frequency-picture}(i)), so
    $p_g(a,b)\leq\min(d_a,d_b)/d\leq d_{\max}/d$.  Bounding each square by
    the largest entry times the entry itself, and using that the
    off-diagonal entries sum to $1-D_0(g)$,
    \begin{equation*}
        \sum_{a\neq b}p_g(a,b)^2
        \;\leq\;\Bigl(\max_{a\neq b}p_g(a,b)\Bigr)\sum_{a\neq b}p_g(a,b)
        \;=\;\Bigl(\max_{a\neq b}p_g(a,b)\Bigr)\bigl(1-D_0(g)\bigr)
        \;\leq\;\frac{d_{\max}}{d},
    \end{equation*}
    which is the upper bound.
\end{proof}

Note that \Cref{lem:nrc2-pinched-weight} is also, up to a constant factor, an instance of the degeneracy-tolerant equilibration Theorem~1 of~\cite{Short_NJP_2012_finite_time_equilibration}, specialized here to our purposes. We also comment that the mechanism underlying the bounds above is similar to the ones described in Ref.~\cite{Mark_PRX_2024_maximum_entropy_temporal_ensembles}, and our moments are simply linear functionals of their ensemble averages. The above makes several modifications to their statements to account for the Choi state spanning all symmetry sectors, the specifics of our identification with the StateHSP structure, as well as explicit-constant bounds required for our gap.

\subsubsection{Typical long times}
The previous statement showed that any given candidate $g$ is well-gapped at long-times. However, what we need is for every candidate to be simultaneously gapped. We now show $\mathrm{NRC}_{2k}$ suffices to provide this. We do so by bounding the fluctuating part. The next proof follows the techniques of~\cite[Thm.~1]{Riddell_SciPost_2023_concentration_quantum_equilibration}.
\begin{lem}[Centered moments under no-resonance]
    \label{lem:centered-moments}
    Let $K$ and $g$ be as in \Cref{app:common-tools}, with frequency
    distribution $p_g$, pinched weight $D_0(g)$ and largest eigenspace
    rank $d_{\max}$ (\Cref{eq:app-pg,eq:app-moments}).  Let
    $X_g(t)=F_g(e^{-itK})-D_0(g)$ be the oscillating part of
    \Cref{eq:app1-split} and fix $k\geq1$.  If $K$ satisfies
    $\mathrm{NRC}_{2k}$ modulo degeneracies, then
    \begin{equation}
    \label{eq:app-centered-moments}
        \bigl\langle|X_g|^{2k}\bigr\rangle_\infty
        \;\leq\;
        (2k)!\,\Bigl(\frac{d_{\max}}{d}\Bigr)^{k}.
    \end{equation}
\end{lem}
\begin{proof}
    For notational convenience, denote by $P$ the matrix with entries
    $P_{ab}:=p_g(a,b)$ for $a\neq b$ and $P_{aa}:=0$, so that
    $X_g(t)=\sum_{a,b}P_{ab}e^{iG_{ab}t}$ by \Cref{eq:app1-split}.  Expanding
    $|X_g|^{2k}=X_g^k\,\overline{X_g}^{\,k}$,
    \begin{equation*}
        |X_g(t)|^{2k}
        =\sum_{\substack{a_1,b_1,\dots,a_k,b_k\\c_1,d_1,\dots,c_k,d_k}}
        \Bigl(\prod_{i=1}^kP_{a_ib_i}\Bigr)\Bigl(\prod_{j=1}^kP_{c_jd_j}\Bigr)
        \exp\Bigl[it\Bigl(\sum_{i}(E_{a_i}-E_{b_i})-\sum_{j}(E_{c_j}-E_{d_j})\Bigr)\Bigr].
    \end{equation*}
    This is a finite sum of phases, so by \Cref{lem:uniform-window}(ii) its
    infinite-window average exists and keeps exactly the tuples whose
    frequency vanishes,
    \begin{equation*}
        \sum_{i=1}^kE_{a_i}+\sum_{j=1}^kE_{d_j}
        =\sum_{i=1}^kE_{b_i}+\sum_{j=1}^kE_{c_j}.
    \end{equation*}
    Each side is a sum of $2k$ eigenvalues, so $\mathrm{NRC}_{2k}$ turns this
    condition into an equality of multisets,
    \begin{equation*}
        \{a_1,\dots,a_k,d_1,\dots,d_k\}=\{b_1,\dots,b_k,c_1,\dots,c_k\}.
    \end{equation*}

    \emph{Pairings.}  Call $a_1,\dots,a_k,d_1,\dots,d_k$ the \emph{top} slots
    and $b_1,\dots,b_k,c_1,\dots,c_k$ the \emph{bottom} slots.  A
    \emph{labeling} $\lambda$ is a choice of eigenvalue index for each of the
    $4k$ slots; write
    $w(\lambda):=\prod_{i=1}^kP_{a_ib_i}\prod_{j=1}^kP_{c_jd_j}\geq0$ for its
    weight, and $\mathcal L$ for the set of labelings that survive the average,
    so that $\bigl\langle|X_g|^{2k}\bigr\rangle_\infty=\sum_{\lambda\in\mathcal L}w(\lambda)$.
    For a bijection $\sigma$ from top slots to bottom slots, call $\lambda$
    \emph{compatible with $\sigma$} if every top slot carries the same label
    as its image under $\sigma$, and write $\mathcal C_\sigma$ for the set of
    such labelings.  The multiset equality says exactly that $\lambda$
    survives if and only if it is compatible with at least one $\sigma$, so
    \begin{equation*}
        \mathcal L=\bigcup_\sigma\mathcal C_\sigma .
    \end{equation*}
    The sets $\mathcal C_\sigma$ may overlap: a labeling with repeated labels
    can be compatible with several $\sigma$.  Since every weight is
    nonnegative, the sum over a union is at most the sum of the sums,
    \begin{equation*}
        \bigl\langle|X_g|^{2k}\bigr\rangle_\infty
        =\sum_{\lambda\in\bigcup_\sigma\mathcal C_\sigma}w(\lambda)
        \;\leq\;\sum_\sigma\sum_{\lambda\in\mathcal C_\sigma}w(\lambda).
    \end{equation*}
    Here a labeling compatible with $m$ bijections is over-counted $m\geq1$ times on the right.  There are $(2k)!$ bijections $\sigma$, so this overcounting can be large, but it suffices for our purposes.

    \emph{Each pairing is a product of traces.}  Fix $\sigma$.  Number the
    $2k$ factors of $w(\lambda)$ by $r=1,\dots,2k$, and give factor $r$ a top
    slot $\tau_r$, a bottom slot $\beta_r$ and a matrix $M_r$.  Here a slot is
    a position in the tuple, and $\lambda(\cdot)$ is the index the labeling
    puts there.  Factor $r=i$ is $P_{a_ib_i}$: $\tau_r$ is the slot of $a_i$,
    $\beta_r$ the slot of $b_i$, and $M_r:=P$, so the factor is
    $(M_r)_{\lambda(\tau_r)\lambda(\beta_r)}$ with $\lambda(\tau_r)=a_i$ and
    $\lambda(\beta_r)=b_i$.  Factor $r=k+j$ is
    $P_{c_jd_j}=(P^{\mathsf T})_{d_jc_j}$: $\tau_r$ is the slot of $d_j$,
    $\beta_r$ the slot of $c_j$, and $M_r:=P^{\mathsf T}$.  Hence
    \begin{equation*}
        w(\lambda)=\prod_{r=1}^{2k}\bigl(M_r\bigr)_{\lambda(\tau_r)\,\lambda(\beta_r)} .
    \end{equation*}
    Each bottom slot $\beta_r$ is the image under $\sigma$ of exactly one top
    slot, which belongs to a factor we call $\pi(r)$; since $\sigma$ is a
    bijection and each factor has one slot of each kind, $\pi$ is a
    permutation of $\{1,\dots,2k\}$.  Compatibility with $\sigma$ says
    $\lambda(\beta_r)=\lambda(\tau_{\pi(r)})$, so a labeling in
    $\mathcal C_\sigma$ is the same as a free choice of the top labels
    $x_r:=\lambda(\tau_r)$, and
    \begin{equation*}
        \sum_{\lambda\in\mathcal C_\sigma}w(\lambda)
        =\sum_{x_1,\dots,x_{2k}}\ \prod_{r=1}^{2k}\bigl(M_r\bigr)_{x_r\,x_{\pi(r)}} .
    \end{equation*}
    The permutation $\pi$ splits into disjoint cycles.  The index $x_r$
    appears only in the factors of the cycle containing $r$, so the sum over
    all indices factorizes into one sum per cycle.  For a cycle
    $r_1\to r_2\to\cdots\to r_L\to r_1$ of $\pi$, that sum is a trace:
    \begin{equation*}
        \sum_{x_{r_1},\dots,x_{r_L}}
        \bigl(M_{r_1}\bigr)_{x_{r_1}x_{r_2}}\bigl(M_{r_2}\bigr)_{x_{r_2}x_{r_3}}
        \cdots\bigl(M_{r_L}\bigr)_{x_{r_L}x_{r_1}}
        =\Tr\bigl(M_{r_1}M_{r_2}\cdots M_{r_L}\bigr).
    \end{equation*}
    Hence
    \begin{equation*}
        \sum_{\lambda\in\mathcal C_\sigma}w(\lambda)=\prod_{\text{cycles of }\pi}\Tr(A_1A_2\cdots A_L),
        \qquad A_\ell:=M_{r_\ell}\in\{P,P^{\mathsf T}\}.
    \end{equation*}

    \emph{Bounding each cycle.}  A cycle of length one contributes
    $\Tr P=\Tr P^{\mathsf T}=0$, since $P$ has zero diagonal, so only those
    $\sigma$ whose $\pi$ has all cycles of length $L\geq2$ contribute.  Write
    $\norm\cdot_2$ for the Hilbert--Schmidt norm and $\norm\cdot_\infty$ for
    the operator norm, so that $\norm Z_\infty\leq\norm Z_2$ and
    $\norm{YZ}_2\leq\norm Y_2\norm Z_\infty$; both norms are unchanged by
    transposition.  For $L\geq2$, Cauchy--Schwarz for the Hilbert--Schmidt
    inner product and then these two facts, applied once per remaining
    factor, give
    \begin{equation*}
        |\Tr(A_1A_2\cdots A_L)|
        \;\leq\;\norm{A_1}_2\,\norm{A_2A_3\cdots A_L}_2
        \;\leq\;\prod_{\ell=1}^L\norm{A_\ell}_2
        \;=\;\norm P_2^{L}.
    \end{equation*}
    As in the proof of \Cref{lem:nrc2-pinched-weight},
    $\norm P_2^2=\sum_{a\neq b}p_g(a,b)^2\leq d_{\max}/d$, so a cycle of
    length $L$ contributes at most $(d_{\max}/d)^{L/2}$.

    \emph{Collecting.}  The cycle lengths of $\pi$ sum to $2k$, so
    \begin{equation*}
        \sum_{\lambda\in\mathcal C_\sigma}w(\lambda)
        \;\leq\;\prod_{\text{cycles}}\Bigl(\frac{d_{\max}}{d}\Bigr)^{L/2}
        =\Bigl(\frac{d_{\max}}{d}\Bigr)^{k}.
    \end{equation*}
    Summing over the $(2k)!$ bijections gives \Cref{eq:app-centered-moments}.
\end{proof}

Note that by Stirling's formula the RHS of
\Cref{eq:app-centered-moments} in \Cref{lem:centered-moments} behaves as
$\sqrt{4\pi k}\,\bigl(4k^2d_{\max}/(e^2d)\bigr)^k$.  Since $|X_g|\leq1$, the
bound is informative only while $k\lesssim\frac e2\sqrt{d/d_{\max}}$, which is
exponentially large in $n$, so this is quite safe. The next statement only uses $k=O(1)$.
\begin{cor}[Typical long times, uniformly over the whole group]
    \label{cor:uniform-drawn-time}
    Let $K$ satisfy $\mathrm{NRC}_{2k}$ modulo degeneracies, and suppose
    $D_0(g)\leq1-\Delta$ for every $g\in\grp G\setminus\grp H_K$.  Let
    \begin{equation*}
        B_T:=\Bigl\{t\in[0,T]:\ |F_g(e^{-itK})|\geq1-\tfrac\Delta2
        \ \text{for some}\ g\in\grp G\setminus\grp H_K\Bigr\}
    \end{equation*}
    be the \emph{bad times} up to $T$.  Every $t\notin B_T$ is good with gap
    $\Delta/2$ (\Cref{eq:good-time}), and for $t$ drawn uniformly from $[0,T]$,
    \begin{equation}
    \label{eq:app-uniform-drawn-time}
        \limsup_{T\to\infty}\Pr_{t\sim[0,T]}\bigl[t\in B_T\bigr]
        \;\leq\;
        |\grp G|\,(2k)!\,\Bigl(\frac{4d_{\max}}{\Delta^2d}\Bigr)^{k}.
    \end{equation}
\end{cor}
\begin{proof}
    Since $D_0\leq1-\Delta$, a candidate with $|F_g|\geq1-\Delta/2$ has
    $|X_g|\geq\Delta/2$, with $X_g=F_g-D_0$ as in \Cref{eq:app1-split}.  A
    union bound over the false candidates and Markov's inequality, pointwise in
    $t$, give
    \begin{equation*}
        \Pr_{t\sim[0,T]}\bigl[t\in B_T\bigr]
        =\bigl\langle\mathbf 1_{B_T}\bigr\rangle_T
        \;\leq\;\sum_{g\in\grp G\setminus\grp H_K}
        \bigl\langle\mathbf 1\bigl[|X_g|\geq\tfrac\Delta2\bigr]\bigr\rangle_T
        \;\leq\;\sum_{g\in\grp G\setminus\grp H_K}
        \Bigl(\frac2\Delta\Bigr)^{2k}\bigl\langle|X_g|^{2k}\bigr\rangle_T .
    \end{equation*}
    By \Cref{lem:centered-moments}, as $T\to\infty$, we have $\langle|X_g|^{2k}\rangle_\infty\leq(2k)!(d_{\max}/d)^k$
    (\Cref{lem:centered-moments}). There are fewer than $|\grp G|$ terms,
    which gives \Cref{eq:app-uniform-drawn-time}. 
\end{proof}

We note that while NRC is largely generic absent symmetry, similar strong statements have not been proved in the literature for the case of NRC modulo degeneracies. In some cases, forced resonances have been identified, see eg. Ref.~\cite[SM~F.1--F.2]{Mark_PRL_2023_benchmarking_ergodic_dynamics}. Nevertheless, no-resonance modulo degeneracies is often assumed for many systems~\cite{Mark_PRX_2024_maximum_entropy_temporal_ensembles}, and for our numerical examples we check it directly, by testing whether each near-coincidence among sums of $m$ eigenvalues persists as a coupling is varied.  In the trapped-ion chain of \Cref{sec:route1}, persistent (forced) resonances occur only at $n=4$ and $n=6$, from small-size relations between $\mathrm{SU}(2)$ multiplets, and none occur at $n=5$ or $n\geq7$ for $m=2$ ($n\leq12$), $m=3$ ($n\leq11$) and $m=4$ ($n\leq9$).  The order $2k=8$ that \Cref{cor:uniform-drawn-time} needs for $\cal D_4^n$ is beyond these sizes, and remains an assumption.

\subsection{Disordered Floquet evolution}
\label{app:route2}

\emph{Setting.} As in \Cref{def:kicked-diagonal-source}, take $n$ qubits and a family of $Z$-strings
$Z^{S_a}=\prod_{i\in S_a}Z_i$, $a\in I$, where $I$ is some finite index set that serves to label the $S_a$, with distinct nonempty
supports $|S_a|\leq k$, each site in at most $D$ supports, and draw
$K=\sum_a\xi_aZ^{S_a}$ with independent centered Gaussian couplings of
variance at least $v>0$.  Candidates act on-site, $R=\bigotimes_iR_i$
on $\grp G=\prod_i\grp G_i$ with $|\grp G_i|\leq c$, so that $c$ bounds the order of every site group. Every candidate has the form,
$R_i(g_i)\propto X^{f_i}e^{-i\theta_iZ/2}$; we write $f_g\in\mathbb F_2^n$ for its flip pattern.

We start by examining how the symmetries show up in the problem. 

\emph{The drift.}  A candidate acts on a $Z$-string by a sign, fixed by
the overlap of its flip pattern with the string's support:
\begin{equation}
    R(g)Z^SR(g)^\dagger=\sigma_g(S)Z^S,
    \qquad
    \sigma_g(S)=(-1)^{|f_g\cap S|},
\end{equation}
since diagonal factors commute with $Z$, $XZX=-Z$, and the action is
on-site.  Conjugating the drift therefore reverses the displaced terms
$A_g:=\{a:\sigma_g(S_a)=-1\}$,
\begin{equation}
    R(g)^\dagger KR(g)=K-2\sum_{a\in A_g}\xi_aZ^{S_a},
\end{equation}
and we write the \emph{effective support} $E_g:=\bigcup_{a\in A_g}S_a$.  A
candidate displacing no term commutes with $K$ for every draw.  These
form the symmetry group of the drift,
$\overline{\grp H}:=\{g:A_g=\varnothing\}$, which is fixed by the
supports $S_a$ alone and not by the couplings.

\emph{The kick.}  The second part of the motion is the kick, $W=\bigotimes_iW_i$. As stated, these normalize the candidates,
$W_i^\dagger R_i(\grp G_i)W_i\subseteq\grp U(1)\cdot R_i(\grp G_i)$.
Analogously to $\sigma_g$, its failure to commute with a candidate is
recorded by the commutator
\begin{equation}
    m_i(g_i):=R_i(g_i)^\dagger W_i^\dagger R_i(g_i)W_i,
    \qquad
    M_g:=\bigotimes_im_i(g_i)=R(g)^\dagger W^\dagger R(g)W,
\end{equation}
so that $W^\dagger R(g)W=R(g)M_g$.  By normalization $m_i(g_i)$ is a phase
times a candidate, hence monomial (one nonzero entry in each row and column), and so has the same form as the
candidates,
\begin{equation}
    \label{eq:app-kick-commutator-form}
    m_i(g_i)=e^{i\alpha_i}X^{b_i}e^{i\beta_iZ},
    \qquad
    \alpha_i\in[0,2\pi),\quad b_i\in\{0,1\},\quad
    \beta_i\in(-\tfrac\pi2,\tfrac\pi2],
\end{equation}
with all three angles depending on $g_i$.  At each site exactly one of
the following holds.
\begin{enumerate}
    \item \emph{Scalar} ($b_i=0$, $\beta_i=0$).  The kick commutes with
    the candidate up to the phase $e^{i\alpha_i}$.
    \item \emph{Diagonal} ($b_i=0$, $\beta_i\neq0$).  Here
    $m_i=\operatorname{diag}(e^{i\mu^+},e^{i\mu^-})$ with
    $\mu^\pm=\alpha_i\pm\beta_i$, so $\beta_i=(\mu^+-\mu^-)/2$ and
    $e^{i\beta_iZ}$ is a residual $Z$-rotation.  It commutes with the
    drift, so it enters $F_g$ as a fixed shift $\beta_i$ of the cosine at
    site $i$ (\Cref{lem:witness-bound}), rather than killing the trace
    as an off-diagonal factor would.
    \item \emph{Off-diagonal} ($b_i=1$).  The kick changes the candidate's flip
    pattern; against a diagonal drift this gives $F_g=0$
    (\Cref{lem:offdiagonal-echo}).
\end{enumerate}

The group of interest is the set of drift symmetries on which the kick
is scalar at every site,
\begin{equation}
    \overline{\grp H}^W:=\{g\in\overline{\grp H}:M_g\in\C I\}.
\end{equation}
These are dynamical symmetries of the full period: for
$g\in\overline{\grp H}^W$, $R(g)$ commutes with $K$ and $M_g$ is a
scalar, so $U_F^\dagger R(g)U_F=M_gR(g)$ for $U_F=We^{-i\tau K}$, and
hence $\chi_{U_F}(g)=e^{i\sum_i\alpha_i(g_i)}$.\footnote{The phases are not
free: as for any unitary (\Cref{def:dynamical-symmetry}), the phase
in $U^\dagger R(g)U\propto R(g)$ is multiplicative on the group of $g$
satisfying it, since the projective factor relating $R(g)R(h)$ to
$R(gh)$ appears on both sides and cancels, so $\chi_{U_F}$ is a
character of $\overline{\grp H}^W$.} The drift group
$\overline{\grp H}$ is in general larger than $\overline{\grp H}^W$; the kick removes drift
symmetries that it moves to other candidates.  As usual, the converse statement, that nothing outside $\overline{\grp H}^W$ is a symmetry, together with a gap, is the harder part: this is the content of \Cref{thm:kicked-diagonal-normalizing}, which  establishes that  $\grp H_{U_F}=\overline{\grp H}^W$ almost surely (with probability one over the draw), with an inverse-polynomial gap with high probability.

One piece of book-keeping: the scalar and off-diagonal cases have no size (a scalar site contributes a factor $1$ to $|F_g|$, an off-diagonal one forces $F_g=0$). Only the diagonal case has an associated angle-dependent size.  For a drift symmetry with
every $m_i$ diagonal, the diagonal echo (\Cref{lem:diagonal-echo}) factorizes over sites, $|F_g|=\prod_i|\cos\beta_i|$: each scalar site contributes $1$, and each residual rotation lowers the overlap by a
factor $|\cos\beta_i|<1$.  A single such site already gives
$1-|F_g|\geq1-|\cos\beta_i|$, so the gap these candidates can have is
controlled by the smallest residual rotation.  Within the normalizing hypothesis
this is not an extra parameter: the residual rotations are quantized by
the group. We first show that this size is bounded below.

\begin{lem}[Quantized residual rotations]
    \label{lem:quantized-residual-rotation}
    If $m_i(g_i)$ is diagonal and not scalar, then
    \begin{equation}
    \label{eq:app-quantized-residual-rotation}
        1-|\cos\beta_i(g_i)|\geq1-\cos\frac\pi c\geq\frac2{c^2}.
    \end{equation}
    Suppose further that $c=O(1)$.  Then $1-|\cos\beta_i(g_i)|=\Omega(1)$.
\end{lem}

\begin{proof}
    By normalization $W_i^\dagger R_i(g_i)W_i=\lambda R_i(g_i')$ for some
    $g_i'\in\grp G_i$ and phase $\lambda$, and since $R_i$ is a
    projective representation, $m_i(g_i)\propto R_i(h)$ with
    $h=g_i^{-1}g_i'$.  Let $\ell\leq|\grp G_i|\leq c$ be the order of $h$;
    then $m_i(g_i)^\ell\propto I$, so the eigenvalue ratio $e^{2i\beta_i}$ is
    an $\ell$-th root of unity and $\beta_i\in\frac\pi \ell\mathbb Z$.  Not
    scalar means $\beta_i\notin\pi\mathbb Z$, so $\beta_i$ lies at
    distance at least $\pi/\ell$ from $\pi\mathbb Z$ and
    $|\cos\beta_i|\leq\cos(\pi/\ell)\leq\cos(\pi/c)$.  Finally
    $1-\cos x=2\sin^2(x/2)\geq2x^2/\pi^2$ on $[0,\pi]$, by concavity of
    the sine on $[0,\pi/2]$.
\end{proof}

The next few statements prove some helpful properties of each class of candidates. 

\begin{lem}[Off-diagonal kick commutator]
    \label{lem:offdiagonal-echo}
    If some $m_i(g_i)$ is off-diagonal, then $F_g(We^{-i\tau K})=0$.
\end{lem}

\begin{proof}
    Label the computational basis by $Z$-eigenvalues,
    $x\in\{\pm1\}^n$ with $Z_i|x\rangle=x_i|x\rangle$, and write
    $x^S:=\prod_{i\in S}x_i$, so that $Z^S|x\rangle=x^S|x\rangle$.
    Write $U_F=We^{-i\tau K}$ and $K':=R(g)^\dagger KR(g)$.  Since
    $W^\dagger R(g)W=R(g)M_g$ and $e^{i\tau K}R(g)=R(g)e^{i\tau K'}$,
    \begin{equation}
        U_F^\dagger R(g)\,U_F
        =e^{i\tau K}R(g)M_ge^{-i\tau K}
        =R(g)\,e^{i\tau K'}M_ge^{-i\tau K},
    \end{equation}
    so by cyclicity
    \begin{equation}
        \label{eq:app-echo-trace}
        F_g(U_F)= \frac{1}{d} \Tr(U^{\dag}_F R(g) U_F R(g)^{\dag}) = \frac1d\Tr\bigl(e^{i\tau K'}M_ge^{-i\tau K}\bigr).
    \end{equation}
    Both $K$ and $K'=K-2\sum_{a\in A_g}\xi_aZ^{S_a}$ are diagonal. Note that the monomial form of $m_i(g_i)$ (\Cref{eq:app-kick-commutator-form}) implies that if $m_i(g_i)$ is off-diagonal, its diagonal entries vanish. In the computational basis
    $(M_g)_{xx}=\prod_i(m_i)_{x_ix_i}$, so every diagonal entry of $M_g$
    vanishes.  Since $e^{i\tau K'}$ and $e^{-i\tau K}$ are diagonal,
    \begin{equation}
        \Tr\bigl(e^{i\tau K'}M_ge^{-i\tau K}\bigr)
        =\sum_x\bigl(e^{i\tau K'}\bigr)_{xx}(M_g)_{xx}\bigl(e^{-i\tau K}\bigr)_{xx}=0.
    \end{equation}
\end{proof}

\begin{lem}[Diagonal echo]
    \label{lem:diagonal-echo}
    If every $m_i(g_i)$ is diagonal, then
    \begin{equation}
        \label{eq:app-diagonal-echo}
        F_g\bigl(We^{-i\tau K}\bigr)
        =\E_x\Bigl[m_g(x)\exp\Bigl(-2i\tau\sum_{a\in A_g}\xi_ax^{S_a}\Bigr)\Bigr],
        \qquad m_g(x):=\prod_im_i(g_i)_{x_ix_i},
    \end{equation}
    with $x$ uniform on $\{\pm1\}^n$, labelling the computational basis
    as in the proof of \Cref{lem:offdiagonal-echo}.
\end{lem}

\begin{proof}
    Start from \Cref{eq:app-echo-trace}.  All three factors are now
    diagonal, so they commute, and
    \begin{equation}
        F_g=\frac1d\Tr\Bigl(M_g\,e^{i\tau(K'-K)}\Bigr),
        \qquad
        K'-K=-2\sum_{a\in A_g}\xi_aZ^{S_a}.
    \end{equation}
    In this labelling $Z^S|x\rangle=x^S|x\rangle$ and
    $\langle x|M_g|x\rangle=m_g(x)$; dividing the trace by $d=2^n$ gives
    the average over $x$ in \Cref{eq:app-diagonal-echo}.
\end{proof}

In the following lemma we choose a set $P\subseteq E_g$ of
\emph{witness sites}, such that no displaced term $Z^{S_a}$,
$a\in A_g$, has more than one witness in its support.  Note that this is always possible --- any single site of $E_g$
qualifies.  Its role is to decouple --- intuitively, bounding the gap is easy to derive when the dynamics comprises of disjoint terms; the witness sites play the role of such a (softer) partitioning. Fixing the spins off
$P$, each witness spin enters the phase in
\Cref{eq:app-diagonal-echo} only linearly, through its own displaced
terms, so the average over the witnesses splits into one shifted
cosine per witness.  The rest of the sites are given up, each bounded
by $1$.

A single witness already bounds one candidate.  The reason to take $P$ large is the theorem that follows, which needs every candidate at once: the number of candidates with effective support of size $|E_g|$ grows exponentially in $|E_g|$, and each witness contributes an independent anti-concentration factor, so a witness set of size proportional to $|E_g|$ makes the failure probability decay fast enough to survive the union bound (\Cref{thm:kicked-diagonal-normalizing}, where $|P|\geq|E_g|/r$).  Such a set can be taken large because the drift is
sparse: a site shares a term with at most $D(k-1)$ others, so a greedy
choice keeps at least a $1/r$ fraction of $E_g$ (for a nearest-neighbour
chain, every other site).  For dense drifts, where every pair of sites
shares a term, $P$ may be a single site and the bound degrades
accordingly; we do not consider this case (i.e. we will fix $D, k = O(1)$).

\begin{lem}[Witness bound]
    \label{lem:witness-bound}
    Suppose every $m_i(g_i)$ is diagonal, and let $P\subseteq E_g$
    satisfy $|S_a\cap P|\leq1$ for every $a\in A_g$.  Then, with
    $A_{g,p}:=\{a\in A_g:p\in S_a\}$,
    \begin{equation}
        \label{eq:app-diagonal-echo-bound}
        \bigl|F_g\bigl(We^{-i\tau K}\bigr)\bigr|
        \leq\prod_{p\in P}\max_{\epsilon\in\{\pm1\}^{A_{g,p}}}
        \Bigl|\cos\Bigl(2\tau\sum_{a\in A_{g,p}}\epsilon_a\xi_a-\beta_p\Bigr)\Bigr| .
    \end{equation}
\end{lem}

\begin{proof}
    Start from \Cref{eq:app-diagonal-echo} and split $x$ into $x=(x_P,y)$, with $x_P$ the spins in the support of $P$ and $y$ the complement. Each displaced term meets $P$ in at most one
    site, so
    \begin{equation}
        2\tau\sum_{a\in A_g}\xi_ax^{S_a}
        =\sum_{p\in P}x_pL_p(y)+L_0(y),
        \qquad
        L_p(y):=2\tau\sum_{a\in A_{g,p}}\xi_a\,y^{S_a\setminus\{p\}},
    \end{equation}
    where $L_0(y)$ collects the displaced terms missing $P$.
    Likewise $m_g(x)=\prod_{p\in P}m_p(x_p)\cdot m'(y)$ with $|m'(y)|=1$.
    Hence
    \begin{equation}
        F_g=\E_y\Bigl[m'(y)\,e^{-iL_0(y)}\prod_{p\in P}
        \E_{x_p}\bigl[m_p(x_p)\,e^{-ix_pL_p(y)}\bigr]\Bigr].
    \end{equation}
    With $m_p=e^{i\alpha_p}e^{i\beta_pZ}$, i.e.\
    $m_p(\pm)=e^{i(\alpha_p\pm\beta_p)}$, each inner average is
    \begin{equation}
        \tfrac12\Bigl(e^{i(\alpha_p+\beta_p-L_p)}
        +e^{i(\alpha_p-\beta_p+L_p)}\Bigr)
        =e^{i\alpha_p}\cos\bigl(L_p(y)-\beta_p\bigr).
    \end{equation}
    Taking moduli,
    \begin{equation}
        |F_g|\leq\E_y\prod_{p\in P}\bigl|\cos\bigl(L_p(y)-\beta_p\bigr)\bigr|
        \leq\prod_{p\in P}\max_y\bigl|\cos\bigl(L_p(y)-\beta_p\bigr)\bigr|,
    \end{equation}
    and $L_p(y)$ depends on $y$ only through the signs
    $\epsilon_a=y^{S_a\setminus\{p\}}\in\{\pm1\}$, which gives
    \Cref{eq:app-diagonal-echo-bound}.
\end{proof}

Each witness factor is controlled by a standard anti-concentration
estimate for a wrapped Gaussian. The following is a standard calculation, and we wrap it in a lemma for easy reference.
\begin{lem}[Anti-concentration of a wrapped Gaussian]
    \label{lem:shifted-cos-small-ball}
    If $Y\sim\mathcal N(0,\sigma^2)$, $\beta\in\mathbb R$, and
    $0<\eta\leq1$, then
    $\Pr[|\cos(Y-\beta)|\geq1-\eta]\leq(1+\sqrt{2\pi}/\sigma)\sqrt\eta$.
\end{lem}

\begin{proof}
    First, $\arccos(1-\eta)\leq w:=\frac\pi2\sqrt\eta\leq\frac\pi2$:
    with $u=\arccos(1-\eta)$, $\eta=2\sin^2(u/2)$, and concavity of
    the sine on $[0,\pi/4]$ gives $\sin(u/2)\geq\sqrt2u/\pi$.  So the
    event lies in the disjoint intervals $|Y-\beta-j\pi|\leq w$,
    $j\in\mathbb Z$, of total probability at most
    $2w\sup_\zeta\sum_j\phi(\zeta+j\pi)$, with $\phi$ the density of $Y$.  For
    a density symmetric about a single peak at $0$, as $\phi$ is, this sum over the points $\zeta+j\pi$ is at most
    $2\phi(0)+\frac1\pi$: the nearest such point on each side of the
    peak contributes at most $\phi(0)$, and each further point at most
    $\frac1\pi$ times the integral of $\phi$ over the preceding interval of length $\pi$.
    Hence the probability is at most
    $\pi\sqrt\eta\bigl(\frac2{\sigma\sqrt{2\pi}}+\frac1\pi\bigr)$.
\end{proof}

The bound for the gap derived in \Cref{eq:app-kicked-diagonal-normalizing} contains a foreboding number of terms. Before we introduce it, we informally discuss its components and what turns up.

The theorem below does two things. First it identifies the hidden subgroup as $\overline{\grp H}^W$ (almost surely). Second, it shows that the gap is robust with high probability over the disorder. Some work goes into working out the size of the gap. It is controlled by three 
three features: the coordination of the drift, the
angular spread of the disorder, and the number of candidates that must be controlled at once. We discuss these three features in order.

\emph{Coordination.} By coordination, we refer to the connectivity and support of each site, with respect to the generators of the dynamics. A site lies in at most $D$ terms, each touching at most $k-1$ other sites, so a spin is coupled directly to at most
$D(k-1)$ others, and
\begin{equation}
    r:=1+D(k-1)
\end{equation}
bounds the size of a spin's neighbourhood (including the spin itself).  One interpretation is that it quantifies how far the drift is from disjoint single-site terms ($r=1$). We will find that $1/r$ bounds from below the fraction of the effective support of each site that dephases independently; these can be regarded as the witnesses of \Cref{lem:witness-bound}.  For LDPC-like drifts with bounded $k$ and $D$, we have $r=O(1)$.

\emph{Angular spread.}  We will refer to the arguments $2\tau\sum_{a\in A_{g,p}}\epsilon_a\xi_a$ of the cosines in \Cref{eq:app-diagonal-echo-bound} as witness angles.
Fix a witness $p$ and a sign pattern $\epsilon$. Recall that a sum of independent Gaussians with variance $v_a$ is a Gaussian with variance $\sum_av_a$. A fixed sign $\epsilon_a$ leaves the distribution of $\xi_a$ unchanged, and the prefactor $2\tau$ multiplies the variance by $4\tau^2$. As such, each witness angle is a centred Gaussian with variance $4\tau^2\sum_{a\in A_{g,p}}v_a$. However, at this point we do not necessarily know the size of $A_{g,p}$, so we need to satisfy ourselves with bounding it. In particular, $A_{g,p}$ is nonempty and every $v_a\geq v$, so the variance $\sigma_\angle^2$ and (one plus) inverse spread $C_{\tau}$ is at least,
\begin{equation}
    \sigma_\angle^2:=4\tau^2 v,
    \qquad
    C_\tau:=1+\frac{\sqrt{2\pi}}{\sigma_\angle}.
\end{equation}
Similarly, while the angle for a fixed $\epsilon$ is Gaussian, the maximum over $\epsilon$ in \Cref{eq:app-diagonal-echo-bound} is not. To get around this, the proof therefore applies \Cref{lem:shifted-cos-small-ball} to each of the at most $2^D$ fixed patterns separately and takes a union bound.

\emph{Counting candidates.}  A failure (to obtain a good gap) is a draw of the couplings for
which some false candidate $g$ comes close to being a symmetry. This occurs when $|F_g|\geq1-\eta$ for some $\eta$, which requires that for every witness of $g$ the witness angle lands near $\beta_p$ modulo $\pi$. By
\Cref{lem:witness-bound}, whether this happens depends on $g$ only
through three pieces of data: the effective support $E_g$, the
displaced terms $A_g$, and the shifts $\beta_p$ at the witnesses (the
residual rotations of the kick, which shift the cosines in
\Cref{eq:app-diagonal-echo-bound}).  (The
witness set $P$ is chosen by a fixed rule from $E_g$ and $A_g$, and the
phases $\alpha_i$ drop out of $|F_g|$.)  Many candidates share the same
data, so the union bound runs over these failure events rather than
over candidates.  For $|E_g|=j$ there are at most $\binom nj\leq n^j$ choices of
$E_g$, an unordered set of $j$ sites.  Given $E_g$, the displaced terms are fixed by the flip pattern
on $E_g$, since a term inside $E_g$ is displaced exactly when it has odd
overlap with it: at most $2^j$ choices.  Each shift takes at most $c$
values: at most $c^j$ choices (only the $|P|\leq j$ witnesses need one,
so this overcounts).  

\begin{thm}[Kicked diagonal family under a normalizing kick, at any period;
formal version of \Cref{ithm:kicked-diagonal}]
    \label{thm:kicked-diagonal-normalizing}
    In the setting above (\Cref{def:kicked-diagonal-source}), fix any $\tau>0$ and set
    $U_F:=We^{-i\tau K}$, $r:=1+D(k-1)$,
    $C_\tau:=1+\sqrt{2\pi}/\sigma_\angle$ with $\sigma_\angle:=2\tau\sqrt v$.
    Almost surely over $K$,
    $\grp H_{U_F}=\overline{\grp H}^W$, and the character on $\overline{\grp H}^W$ is the
    phase by which $M_g$ acts, $M_g=\chi_{U_F}(g)\,I$, i.e.\ $\chi_{U_F}(g)=e^{i\sum_i\alpha_i(g_i)}$.  For every $0<\delta\leq1$,
    with probability at least $1-\delta$ over $K$, every $g\notin\overline{\grp H}^W$ satisfies
    \begin{equation}
    \label{eq:app-kicked-diagonal-normalizing}
        1-|F_g(U_F)|
        \geq\frac{1}{4^DC_\tau^2}
        \Bigl(\frac{\delta}{4cn}\Bigr)^{2r}.
    \end{equation}
    Suppose further that $k,D,c,\delta=O(1)$ and $\tau\sqrt v\geq1/\mathrm{poly}(n)$.  Then
    \begin{equation}
    \label{eq:app-kicked-diagonal-normalizing-2}
        1-|F_g(U_F)|=\Omega\bigl(\min\{1,\tau^2v\}\,n^{-2r}\bigr)=1/\mathrm{poly}(n).
    \end{equation}
    (\Cref{eq:app-kicked-diagonal-normalizing-2} uses $C_\tau\leq2\max\{1,\sqrt{2\pi}/\sigma_\angle\}$.)
\end{thm}

\begin{proof}

    We proceed by considering different cases for $g$. 

    First suppose $g$ does not displace any drift term. In that case, we have $A_g=\varnothing$. If $M_g$ is off-diagonal we have $F_g=0$ (\Cref{lem:offdiagonal-echo}), so the identity holds. Suppose instead that $M_g$ is diagonal. Then the average in \Cref{lem:diagonal-echo} factorizes over sites as
    \begin{equation}
    \label{eq:app-kicked-diagonal-no-displaced}
        \begin{aligned}
        |F_g|&=\prod_i\bigl|\mathbb E_{x_i}\bigl[m_i(x_i)\bigr]\bigr|=\prod_i\bigl|\tfrac12\bigl(e^{i(\alpha_i+\beta_i)}+e^{i(\alpha_i-\beta_i)}\bigr)\bigr|\\
        &=\prod_i|\cos\beta_i|
        \begin{cases}
            =1, & g\in\overline{\grp H}^W,\\
            \leq1-2/c^2, & \text{otherwise},
        \end{cases}
        \end{aligned}
    \end{equation}
    with inequality from \Cref{lem:quantized-residual-rotation}.  This exceeds the stated
    bound, since $C_\tau\geq1$, $r\geq1$ and $\delta\leq1$ give
    $(4^DC_\tau^2)^{-1}(\delta/4cn)^{2r}\leq1/(16c^2)$.
    For $g\in\overline{\grp H}^W$ the character $\chi_{U_F}(g)=e^{i\sum_i\alpha_i(g_i)}$ can be computed by keeping the phases $e^{i\alpha_i}$ in the above computation.

    Next, suppose $g$ does displace at least some drift term, so that $A_g\neq\varnothing$. Then fixing any given 
    $p\in E_g$ in \Cref{lem:witness-bound} gives
    $|F_g|\leq\max_\epsilon|\cos(2\tau\sum_{a\in A_{g,p}}\epsilon_a\xi_a-\beta_p)|$. Since this is a maximum of finitely many cosines of Gaussians with nonzero variance, this must be less than $1$ almost surely. Since there are only finitely many candidates, almost surely no $g\notin\overline{\grp H}^W$ has $|F_g|=1$.  Together
    with the cases above, $\grp H_{U_F}=\overline{\grp H}^W$ almost surely.

    We now consider the size of these $F_g$ (that do displace at least some drift term). Let us call two sites of $E_g$ adjacent when a displaced term contains both, i.e.\ they both lie in the support $S_a$ of a single displaced term $a\in A_g$. \Cref{lem:witness-bound} allows us to choose witness sets $P$ as long as they satisfy
    $P\subseteq E_g$ and $|S_a\cap P|\leq1$ for every $a\in A_g$, i.e.\ no two witnesses are adjacent.
    We now proceed to make a greedy choice of such sets in order to
    obtain $|P|\geq|E_g|/r$. Note here $P$ depends on $g$ through $E_g$ and $A_g$.

    The procedure is as follows: repeatedly add to $P$ the remaining site of $E_g$ with the smallest site number $i$
    (any fixed ordering of the sites would do), then remove it together with its adjacent sites.  A site lies in at most $D$ supports,
    each with at most $k-1$ other sites, so each step removes at most $1+D(k-1)=r$ sites.  The procedure stops only
    once every site of $E_g$ has been removed, so it runs for at least $|E_g|/r$ steps, and each step
    adds one witness: $|P|\geq|E_g|/r$.  The resulting sets $A_{g,p}$ are nonempty since $p\in E_g$. They are also disjoint, since a displaced term
    through two witnesses would have $|S_a\cap P|\geq2$. Hence, the maxima in \Cref{lem:witness-bound} factorize into 
    disjoint sets of independent couplings.  

    Now fix $0<\delta\leq1$, as in the theorem.  We will show that, with probability at least
    $1-\delta$, every $g$ with $A_g\neq\varnothing$ has $|F_g|<1-\eta$, where $\eta$ is the right-hand side of
    \Cref{eq:app-kicked-diagonal-normalizing}.  Until the last step we keep $\eta\in(0,1]$ as a free
    quantity. We will first bound the probability that a single candidate fails, $|F_g|\geq1-\eta$, and then sum
    over candidates, before finally choosing the value of $\eta$ at the end as the largest one that keeps this
    sum below $\delta$.
    We now bound the probability that $g$ fails, $|F_g|\geq1-\eta$.  For a witness $p\in P$ and a
    sign pattern $\epsilon\in\{\pm1\}^{A_{g,p}}$, write
    $\phi_{p,\epsilon}:=2\tau\sum_{a\in A_{g,p}}\epsilon_a\xi_a$ for the witness angle, and let
    \begin{equation}
    \label{eq:app-kicked-diagonal-bad-witness}
        B_p:=\Bigl\{\max_{\epsilon}\bigl|\cos(\phi_{p,\epsilon}-\beta_p)\bigr|\geq1-\eta\Bigr\}
    \end{equation}
    be the event of failure due to $p$. We proceed in three steps. First, with $\epsilon$ fixed, $\phi_{p,\epsilon}$ is a
        centred Gaussian with standard deviation $\sigma_p\geq\sigma_\angle$ (Angular spread).  By
        \Cref{lem:shifted-cos-small-ball} with $Y=\phi_{p,\epsilon}$ and $\beta=\beta_p$, and since
        $1+\sqrt{2\pi}/\sigma$ decreases in $\sigma$,
        \begin{equation}
            \Pr\bigl[|\cos(\phi_{p,\epsilon}-\beta_p)|\geq1-\eta\bigr]
            \leq\Bigl(1+\frac{\sqrt{2\pi}}{\sigma_p}\Bigr)\sqrt\eta
            \leq C_\tau\sqrt\eta .
        \end{equation}
    Next, with since $B_p$ is the union of these events over the
        at most $2^{|A_{g,p}|}\leq2^D$ sign patterns, the union bound gives
        \begin{equation}
            \Pr[B_p]\leq2^DC_\tau\sqrt\eta .
        \end{equation}

    Finally, by \Cref{lem:witness-bound}, $|F_g|$ is at most the product
    over $p\in P$ of the maxima in \Cref{eq:app-kicked-diagonal-bad-witness}, each of which lies
    in $[0,1]$.  A product of numbers in $[0,1]$ that is at least $1-\eta$ has every factor at
    least $1-\eta$, so $\{|F_g|\geq1-\eta\}\subseteq\bigcap_{p\in P}B_p$.  These events are independent due to the disjointness of $A_{g, p}$, so:
    \begin{equation}
    \label{eq:app-kicked-diagonal-one-candidate}
        \Pr\bigl[|F_g|\geq1-\eta\bigr]
        \leq\prod_{p\in P}\Pr[B_p]
        \leq\bigl(2^DC_\tau\sqrt\eta\bigr)^{|P|}
        \leq\bigl(2^DC_\tau\sqrt\eta\bigr)^{|E_g|/r}.
    \end{equation}
    The last step uses $|P|\geq|E_g|/r$ and $2^DC_\tau\sqrt\eta\leq1$, which holds for the
    value of $\eta$ fixed below.

    Having established the statement for a single $g$, we can now lift this to all candidates. Here, the event is determined by $A_g$ and the
    diagonal factors $m_p(g_p)$, $p\in P$.  Every displaced term lies
    in $E_g$, and a term inside $E_g$ is displaced exactly when its
    sign product is $-1$, so at most $\binom nj2^jc^j\leq(2cn)^j$ distinct events have
    $|E_g|=j$.
    The bound \Cref{eq:app-kicked-diagonal-one-candidate} depends on the event only through
    $|E_g|$, so the union bound over the distinct failure events, grouped by their size $j=|E_g|$, gives
    \begin{equation}
    \label{eq:app-kicked-diagonal-union}
        \Pr\bigl[\exists\,g\text{ with }A_g\neq\varnothing:\ |F_g|\geq1-\eta\bigr]
        \leq\sum_{j=1}^{N}\#\{\text{events with }|E_g|=j\}\,\bigl(2^DC_\tau\sqrt\eta\bigr)^{j/r}
        \leq\sum_{j=1}^{N}(2cn)^j\bigl(2^DC_\tau\sqrt\eta\bigr)^{j/r}.
    \end{equation}
    We now choose $\eta$.  Taking $2^DC_\tau\sqrt\eta=(\delta/4cn)^r$, i.e.
    $\eta=\frac{1}{4^DC_\tau^2}(\frac{\delta}{4cn})^{2r}$, the right-hand side of
    \Cref{eq:app-kicked-diagonal-normalizing}, makes the $j$-th term of \Cref{eq:app-kicked-diagonal-union}
    $(2cn)^j(\delta/4cn)^j=(\delta/2)^j$, so the total failure probability is at most
    $\sum_{j\geq1}(\delta/2)^j\leq\delta$.
\end{proof}

Note that in the above problem setup, the hidden subgroup $\overline{\grp H}^W$ is fixed by the supports of the
drift and by the kick, and so varies depending on what they are. We now specialize to the example described in the main text.

\begin{cor}[$XS$ candidates under a spin-flip kick; formal version of
\Cref{ex:kicked-ising-d4}]
    \label{cor:kicked-diagonal-d4}
    Let $K=\sum_iJ_iZ_iZ_{i+1}+\sum_ih_iZ_i$ ($k=2$, $D=3$), with couplings as in \Cref{def:kicked-diagonal-source}, with
    candidates from the $XS$ representation of $\cal D_4^n$ ($c=8$) and $W=\prod_iX_i$.  Almost surely,
    $\grp H_{U_F}$ is the group of $Z$-strings and $\chi_{U_F}(Z_i)=-1$.  For every $0<\delta\leq1$,
    with probability at least $1-\delta$ over $K$, every other candidate has
    \begin{equation}
    \label{eq:app-kicked-diagonal-d4}
        1-|F_g(U_F)|\geq\frac{1}{4^3C_\tau^2}\Bigl(\frac{\delta}{32n}\Bigr)^8.
    \end{equation}
    Candidates with an
    odd power of $S$ on some site and no displaced term have
    $F_g(U_F)=0$.
\end{cor}

\begin{proof}
    For $g_i=s^tr^j$, $m_i(g_i)\propto S^{-j}XS^jX\propto S^{-2j}\propto
    Z^j$, which is diagonal, and non-scalar exactly for odd $j$, where
    $|\cos\beta_i|=0$.  The field terms make it so that every
    candidate with a reflection on some site displaces that site's $Z_i$,
    so $\overline{\grp H}$ consists only of the reflection-free candidates $\prod_iS^{j_i}$,
    and $\overline{\grp H}^W$ consists of the $Z$-strings, with $XZX=-Z$ giving the
    character.  We apply \Cref{thm:kicked-diagonal-normalizing} with
    $r=4$.
\end{proof}

\subsection{Random-time ensemble}
\label{app:route3}

\subsubsection{Setup and notation}
\label{app:route3-setup}
We use the setup and notation of \Cref{app:common-tools}: in particular,  the
candidates $\grp G$ with their projective representation $R$, the Choi
states and the overlap $F_g$ (\Cref{eq:app-overlap}), the groups $\grp H_K$
and $\overline{\grp H}$, the real-part gap $\kappa_g$
(\Cref{eq:app-kappa}), and the spectral data $p_g$, $D_0$, $\Lambda_g$,
$\alpha_g$, $G_{ab}$ and $G_{\max}$ of $K$
(\Cref{eq:app-pg,eq:app-moments}).

On every shot the source draws a unitary $V$
independently from a fixed distribution and supplies one copy of its
Choi state $|V\rangle\!\rangle$.  For \emph{random times},
$V=e^{-itK}$ for a fixed, unknown Hamiltonian $K$ and a time $t$ drawn
from a probability distribution $\nu$ on $[0,\infty)$; \emph{uniform
times on the window $[0,T]$} means that $\nu$ is uniform on $[0,T]$.
The statements below take uniform times, for which the hidden subgroup is exactly
$\grp H_K$ (\Cref{prop:fresh-random-time}).  We comment on discrete time
distributions below \Cref{prop:fresh-random-time}.

By \Cref{prop:fresh-choi-ensemble-app} below, the
samples form an EnsembleHSP (\Cref{def:ensembleHSP}) over $\grp G$ with the
$\lambda$-independent (recall $\lambda$ labels states drawn from $\nu$) representation $\widetilde R$.  Its hidden
subgroup is the set of $g$ with $[R(g),V]=0$ for every $V$ the source can produce, and the quantity to bound is the real-part gap
$\kappa_g$ of \Cref{eq:app-kappa}.
The goal is to obtain some $\kappa$ such that $\kappa_g\geq\kappa$ for every $g\notin\grp H_K$, with $1/\kappa$ polynomial in system size. Note that in contrast to the StateHSP gap, the gap here is a real part gap. 

A candidate lies in $\grp H_K$ exactly when
$\Lambda_g=0$ (\Cref{lem:frequency-picture}(vi)).  We write
\begin{equation}
    \Lambda:=\min_{g\notin\grp H_K}\Lambda_g
    \label{eq:app3-Delta}
\end{equation}
for the uniform commutator norm.  It is always positive, but we will also have to promise some size on $\Lambda=1/\poly(n)$; the main text (\Cref{sec:route3}) discusses how
strong a promise this is.

\subsubsection{Statements}

In full generality, \Cref{def:ensembleHSP} supposes a new labelled representation $D_{\lambda}$ for each draw. In this section, we will assume a common representation across all draws, reflecting the physics of the situation we are aiming for --- random time draws from a single Hamiltonian.

\begin{prop}[Choi ensemble; restated from \Cref{prop:fresh-choi-ensemble}]
    \label{prop:fresh-choi-ensemble-app}
    Let $R:\grp G\to\grp U(\cH)$ be the known projective representation, and let each shot supply
    $|V\rangle\!\rangle=(I\otimes V)|\Phi\rangle$, with
    $|\Phi\rangle=d^{-1/2}\sum_j|j,j\rangle$, for a random unitary $V$ given by some distribution. Then:
    \begin{enumerate}[label=\textup{(\roman*)}]
        \item $\widetilde R=\overline R\otimes R$ is an ordinary
              representation, with
              $\widetilde R(g)|V\rangle\!\rangle=|R(g)VR(g)^\dagger\rangle\!\rangle$
              and
              $\langle\!\langle V|\widetilde R(g)|V\rangle\!\rangle=F_g(V)$;
        \item $\widetilde R(g)$ stabilizes $|V\rangle\!\rangle$ if and only if $[R(g),V]=0$,
              so the relevant hidden subgroup of the EnsembleHSP is
              $\grp H_{\mathcal E}:=$$\{g\in\grp G:[R(g),V]=0\ \text{for every $V$ the source can produce}\}$;
        \item the real-part gap of \Cref{def:ensembleHSP} equals
              $\kappa_g=\mathbb{E}_V\norm{[R(g),V]}_2^2/(2d)$.
    \end{enumerate}
\end{prop}

\begin{proof}[Proof of \Cref{prop:fresh-choi-ensemble-app}]
    (i) This is \Cref{lem:choi-statehsp-correspondence-app},
    applied to each realization $V$.

    (ii) The if direction is obvious. For the other direction, note that by (i),
    $\widetilde R(g)|V\rangle\!\rangle=|R(g)VR(g)^\dagger\rangle\!\rangle$,
    and the map $X\mapsto|X\rangle\!\rangle$ is injective. Hence, this equals
    $|V\rangle\!\rangle$ exactly when $R(g)VR(g)^\dagger=V$, i.e.\
    $[R(g),V]=0$, giving the only if direction.
    
    The set $\grp H_{\mathcal E}$ of $g$ with
    $[R(g),V]=0$ for every $V$ the source can produce is an intersection of
    stabilizers, hence a subgroup, and it is
    condition~(1) of \Cref{def:ensembleHSP} with $\lambda$
    labelling the samples.

    (iii) By unitary invariance of the Hilbert--Schmidt norm,
    \begin{equation*}
        \norm{[R(g),V]}_2^2
        =\norm{R(g)VR(g)^\dagger-V}_2^2
        =2d-2\operatorname{Re}\Tr\bigl(V^\dagger R(g)VR(g)^\dagger\bigr)
        =2d\,\bigl(1-\operatorname{Re}F_g(V)\bigr).
    \end{equation*}
    Taking expectations, and recalling that the real-part gap of
    \Cref{def:ensembleHSP} is
    $\kappa_g=1-\operatorname{Re}\E_V\langle\!\langle V|\widetilde R(g)
    |V\rangle\!\rangle$, which is $1-\operatorname{Re}\E_VF_g(V)$ by (i),
    \begin{equation*}
        \kappa_g=1-\operatorname{Re}\E_VF_g(V)
        =\frac{1}{2d}\,\E_V\norm{[R(g),V]}_2^2 .
    \end{equation*}
\end{proof}

Consequently the fresh Choi source is an instance of \Cref{def:ensembleHSP}, with ambient group $\grp G$, $D_\lambda=\widetilde R$ for every $\lambda$ (so no label need be supplied), and hidden subgroup $\grp H_{\mathcal E}$.  

\begin{prop}[Random-time real-part gap]
    \label{prop:fresh-random-time}
    Let $V=e^{-itK}$ with $t\sim\nu$.  For uniform times on the window
    $[0,T]$, every candidate $g$ has real-part gap
    \begin{equation}
        \kappa_g(T)
        =\sum_{a\neq b}p_g(a,b)
        \bigl(1-\operatorname{sinc}(G_{ab}T)\bigr),
        \label{eq:app3-kappa-uniform}
    \end{equation}
    and
    \begin{equation}
        \lim_{T\to\infty}\kappa_g(T)=1-D_0(g).
        \label{eq:app3-kappa-limit}
    \end{equation}
    The hidden subgroup $\grp H_{\mathcal E}$ of
    \Cref{prop:fresh-choi-ensemble-app} is $\grp H_K$.
\end{prop}

\begin{proof}
    For $t$ uniform on $[0,T]$, write $\langle\cdot\rangle_T$ for the
    average over $t$.  Then
    \begin{align*}
        \kappa_g(T)
        &=1-\operatorname{Re}\bigl\langle F_g(e^{-itK})\bigr\rangle_T
        \tag*{(\Cref{eq:app-kappa})}\\
        &=1-\operatorname{Re}\sum_{a,b}p_g(a,b)\,\bigl\langle e^{iG_{ab}t}\bigr\rangle_T
        \tag*{(\Cref{lem:frequency-picture}(ii))}\\
        &=\sum_{a,b}p_g(a,b)\bigl(1-\operatorname{Re}\widehat\nu_T(G_{ab})\bigr)
        \tag*{($\textstyle\sum_{a,b}p_g(a,b)=1$, \Cref{lem:frequency-picture}(i))}\\
        &=\sum_{a\neq b}p_g(a,b)\bigl(1-\operatorname{sinc}(G_{ab}T)\bigr)
        \tag*{(\Cref{lem:uniform-window}; $G_{ab}=0$ iff $a=b$)}\\
        &\xrightarrow{\;T\to\infty\;}\sum_{a\neq b}p_g(a,b)=1-D_0(g)
        \tag*{(\Cref{lem:uniform-window}(ii), \Cref{eq:app-moments})}
    \end{align*}
    which are \Cref{eq:app3-kappa-uniform,eq:app3-kappa-limit}.

    Finally, by
    \Cref{prop:fresh-choi-ensemble-app}(ii), $g$ lies in the hidden
    subgroup exactly when $[R(g),e^{-itK}]=0$ for every $t$ the
    source can produce.  By the expansion $e^{itK}R(g)e^{-itK}=\sum_{a,b}e^{iG_{ab}t}\,\Pi_aR(g)\Pi_b$, and $R(g)=\sum_{a,b}\Pi_aR(g)\Pi_b$,
    this commutator vanishes if and only if
    $\sum_{a,b}(e^{iG_{ab}t}-1)\,\Pi_aR(g)\Pi_b=0$.  The blocks
    $\Pi_aR(g)\Pi_b$ are mutually orthogonal, so this holds exactly when
    $e^{iG_{ab}t}=1$ for every pair with $p_g(a,b)>0$.  If
    $g\in\grp H_K$, then $p_g$ is supported on the diagonal and the
    condition holds.  Conversely, let $g$ lie in the hidden subgroup and
    take a pair with $p_g(a,b)>0$.  For uniform times this means
    every $t\in[0,T]$, and $e^{iG_{ab}t}=1$ on an interval forces
    $G_{ab}=0$, so $a=b$ since the eigenvalues are distinct.  Hence
    $p_g$ is supported on the diagonal and $g\in\grp H_K$.
\end{proof}

Note that in contrast to the fixed-time setting of \Cref{sec:route1}, the above formulas do not use any nondegeneracy of energy differences or nonresonance conditions. In this sense the random-time ensemble provides somewhat more robust statements. It still remains to argue the size, which is the content of
\Cref{prop:fresh-commutator-window}. Note that if $\nu$ is discrete, for which we have to be a little more careful about aliasing. Nevertheless, as long as we can produce one time with no accidental resonances ($G_{ab}t\notin2\pi\mathbb Z\setminus\{0\}$ for every pair with $p_g(a,b)>0$), for instance a short one, or two times with irrational ratio, which works for every spectrum, we are good, similar to the situation in \Cref{prop:short-window}.

\phantomsection\label{rem:fresh-discrete-times}
\emph{Discrete times.}  Note that if $\nu$ is discrete, we have to be a little more careful about aliasing. Nevertheless, as long as we can produce at least two discrete times that have no accidental resonances, we are good.
More precisely, for a discrete $\nu$ (a grid of times, or a single fixed time),
    the same argument shows that the hidden subgroup consists of the $g$
    with $e^{iG_{ab}t}=1$ for every $t$ the source can produce and
    every pair with $p_g(a,b)>0$.  It contains $\grp H_K$, and equals it
    as soon as the source can produce one $t$ with $0<tG_{\max}<2\pi$, since then
    $G_{ab}t\in2\pi\mathbb Z$ and $|G_{ab}t|\leq tG_{\max}<2\pi$ force
    $E_a=E_b$.  Otherwise it may be larger, by aliasing.

Having established basic formulas for the gap, we can now establish explicit bounds for the gap. Random times act on the Choi state by averaging
coherences between energy levels. Analgous to the usual rotating wave approximation,  a coherence at Bohr
frequency $\omega$ survives the average only when $\omega T$ is small,
so whatever weight a candidate places on frequencies faster than $1/T$
appears in the real-part gap. We now make this intuition quantitative. The first lemma bounds the large frequency side tail.
\begin{lem}[Weight at large frequency]
    \label{lem:fresh-weight-gap}\label{cor:fresh-finite-time}
    Take uniform times on the window $[0,T]$, and let $g$ be a
    candidate and $\omega_0>0$, with $\alpha_g(\omega_0)$ as in
    \Cref{eq:app-moments}.  If $T\omega_0\geq2$, then
    \begin{equation}
        \kappa_g(T)\geq\tfrac12\,\alpha_g(\omega_0).
        \label{eq:app3-weight-gap}
    \end{equation}
\end{lem}
\begin{proof}
    The summands of \Cref{eq:app3-kappa-uniform} are nonnegative,
    since $\operatorname{sinc}x\leq1$.  For $|x|\geq2$,
    $\operatorname{sinc}x\leq1/|x|\leq1/2$.  Keep only the pairs with
    $|G_{ab}|\geq\omega_0$, for which $|G_{ab}T|\geq2$.
\end{proof}
Note the prefactor $1/2$ is a pretty arbitrary choice chosen for convenience, and only affects constants in the final answer. Permissible values can be obtained by straightforward inspection of the sinc function.

The weight at large frequency is a spectral quantity, and hard to control directly. Fortunately, disorder allows us to make stronger statements (\Cref{app:route2-gaussian-separation}), in particular it gives us a lower bound on the commutator norm $\Lambda_g$, which can be converted into a lower bound for the spectral quantity of the previous statement. 
\begin{lem}[Splitting]
    \label{lem:fresh-splitting}
    For every candidate $g$ and every $\omega_0>0$,
    \begin{equation}
        \alpha_g(\omega_0)\geq\frac{\Lambda_g-\omega_0^2}{G_{\max}^2}.
        \label{eq:app3-splitting}
    \end{equation}
\end{lem}
\begin{proof}
    Split the sum defining $\Lambda_g$ in \Cref{eq:app-moments} at
    $|G_{ab}|=\omega_0$: the small frequencies contribute at most
    $\omega_0^2$, and the rest at most $G_{\max}^2\alpha_g(\omega_0)$.
\end{proof}

Since $\Lambda_g$ is the second
moment of the Bohr frequency under $p_g$, and no frequency exceeds $G_{\max}$,
a large second moment forces weight at large frequency. We will now have to invoke the promise $\Lambda=1/\poly(n)$ on the uniform commutator norm of \Cref{eq:app3-Delta}, whose strength is discussed in the main text (\Cref{sec:route3}). Composing the two lemmas gives the required lower bound on $\kappa$ for some explicit window. As window size goes to zero, we approach the fixed-time setting of \Cref{sec:route1}, which requires an NRC, which is not used in this route. To get some idea of the minimum required size of the window then, we also obtain a converse bound showing that the window cannot be
shortened below order $1/\sqrt{\Lambda_g}$.  

\begin{prop}[The commutator norm sets the window]
    \label{prop:fresh-commutator-window}
    Recall that $\Lambda_g\geq\Lambda=1/\poly(n)$ for every
    $g\notin\grp H_K$, as in the setup.
    Take uniform times on the window $[0,T]$, so that the hidden
    subgroup is $\grp H_K$ (\Cref{prop:fresh-random-time}).
    \begin{enumerate}[label=\textup{(\roman*)}]
        \item \textup{(Sufficient window)} With $\Lambda$ as
              in \Cref{eq:app3-Delta}, for every
              $T\geq2\sqrt{2/\Lambda}$ and every $g\notin\grp H_K$,
              \begin{equation}
                  \kappa_g(T)\geq\frac{\Lambda}{4G_{\max}^2}.
                  \label{eq:app3-sufficient}
              \end{equation}
              Note that the same holds with $\Lambda$ replaced by any
              lower bound $\Lambda'\leq\Lambda$, since a longer window is
              harmless.
        \item \textup{(Necessary window)} For every $T$ and every $g$,
              \begin{equation}
                  \kappa_g(T)\leq\frac{T^2}{6}\,\Lambda_g .
                  \label{eq:app3-necessary}
              \end{equation}
    \end{enumerate}
    With $\Lambda=1/\poly(n)$ and $G_{\max}=\poly(n)$,
    \begin{equation}
    \label{eq:app-fresh-commutator-window}
        \kappa_g(T)\geq\frac{\Lambda}{4G_{\max}^2}=1/\poly(n)
        \quad\text{at}\quad T=2\sqrt{2/\Lambda}=\poly(n).
    \end{equation}
\end{prop}

\begin{proof}
    (i) Put $\omega_0:=\sqrt{\Lambda/2}$, so that $T\omega_0\geq2$.  By
    \Cref{lem:fresh-splitting},
    $\alpha_g(\omega_0)\geq(\Lambda_g-\Lambda/2)/G_{\max}^2\geq\Lambda/(2G_{\max}^2)$, which can then be fed into \Cref{lem:fresh-weight-gap} to give the bound.  (ii) $1-\operatorname{sinc}x
    \leq x^2/6$ for all real $x$; sum \Cref{eq:app3-kappa-uniform}
    against $p_g$ and compare with \Cref{eq:app-moments}.
\end{proof}

Part~(ii) is the converse of part~(i)m and tells us that a gap
$\kappa$ at a candidate $g$ needs a window
$T\geq\sqrt{6\kappa/\Lambda_g}$: the window must be at least of order
$1/\sqrt{\Lambda_g}$, the time on which $R(g)$ and $e^{-itK}$ visibly fail
to commute.  Part~(i) shows that a window of the same order in $\Lambda$,
namely $2\sqrt{2/\Lambda}$. The bounds are not tight, but both windows are polynomial whenever $\Lambda$ and $G_{\max}$ are.

At a finite window it is
the commutator norm that matters, not the infinite-window weight
$1-D_0(g)$ alone. As mentioned in the main text, instead of promising a uniform bound on the commutator, we can work with a disordered ensemble, providing another form of genericity. This is the content of the next part.

\subsubsection{Disorder: the Gaussian interaction model}
\label{app:gaussian-model}\label{app:route2-gaussian-separation}

\begin{definition}[Gaussian interaction model; restated from \Cref{def:gaussian-interaction-model}]
    Fix $n$ qubits, an on-site candidate group
    $\grp G=\prod_{i=1}^n\grp G_i$ with $|\grp G_i|\leq c$ and
    representation $R=\bigotimes_iR_i$, and a family
    $\{B_a\}_{a\in I}$ of Hermitian operators, each commuting with the
    planted symmetry, traceless, with $\norm{B_a}_2^2=d$ and
    $\norm{B_a}_\infty\leq b$, each supported on at most $k$ sites, and
    each site in at most $D$ supports (so $|I|\leq Dn$).  Draw $K=\sum_a\xi_aB_a$ with independent couplings
    $\xi_a\sim\mathcal N(0,\sigma^2)$.  Call a term
    \emph{displaced} by $g$ if $R(g)$ does not fix it, and assume a
    \emph{displacement floor} $c_0$:
    $\frac1d\norm{B_a-R(g)B_aR(g)^\dagger}_2^2\geq c_0>0$ for every
    displaced term. The candidates fixing every
    term form the group $\overline{\grp H}$ of
    symmetries common to every draw.
\end{definition}

This subsection discusses the consequences of disorder. Here, we will find that with high probability, every candidate outside $\overline{\grp H}$
will have a commutator norm bounded below, uniformly over the candidates. The random-time ensemble
uses it in \Cref{cor:fresh-gaussian-window}, and disordered Floquet evolution uses it in \Cref{app:further-route2-noncommuting}. While the following statement assumes uniform disorder for simplicity, we note that it easily extends to the inhomogeneous case (varying variances) as well.

\begin{thm}[Uniform commutator norm for one Gaussian draw, with a displacement floor]
    \label{thm:gaussian-uniform-gap-general}
    Assume the Gaussian interaction model of
    \Cref{def:gaussian-interaction-model}, and let $0<\delta\leq1$.  With
    probability at least $1-\delta$ over $K$, every candidate
    $g\notin\overline{\grp H}$ has
    \begin{equation}
    \label{eq:app-gaussian-uniform-gap-general}
        \Lambda_g=\frac1d\norm{K-R(g)KR(g)^\dagger}_2^2\;\geq\;\gamma
        :=\frac{\pi\sigma^2c_0}{2}\Bigl(\frac{\delta}{2D Nc^k}\Bigr)^{2kD},
    \end{equation}
    which is inverse-polynomial in $n$ of degree $2kD$.
\end{thm}
\begin{proof}
    Fix a candidate $g\notin\overline{\grp H}$, and
    let $A_g\neq\varnothing$ be the set of displaced terms.  For
    $a\in A_g$ set $C_a:=B_a-R(g)B_aR(g)^\dagger$.  Each $C_a$ is
    traceless, has support contained in the support of $B_a$, and has
    $\norm{C_a}_2^2\geq c_0d$ by the displacement floor. Note that the analogous term for $a \notin A_g$ is zero, so
    \begin{equation}
        K-R(g)KR(g)^\dagger=\sum_{a\in A_g}\xi_aC_a .
        \label{eq:app-gaussian-displacements}
    \end{equation}

    This is the operator whose norm defines $\Lambda_g$. We now select a subset of these terms in a sensible way so that we can bound the norm. Our strategy now is exactly analogous to the choice of witnesses in the proof of \Cref{thm:kicked-diagonal-normalizing} (see also \Cref{lem:witness-bound}).  First, we pick witnesses, which here are displaced terms with pairwise disjoint supports (there, sites), each carrying a component of the commutator that no other witness sees.  Second, we use anti-concentration. A single candidate fails only if every witness's component is small, which has probability exponentially small in the number of witnesses.  Third, we count candidates, and use a union bound.
    
    First we pick witnesses. By construction, the support of each term has at most $k$ sites, each in at most $D$ supports, so it meets at most $kD$ supports.    Let us choose terms of $A_g$ one at a time by a fixed rule (say, the smallest index
    not yet excluded; the first choice is arbitrary), and excluding the terms whose supports overlap with the support of the chosen term. This gives a set $P\subseteq A_g$ of terms with pairwise disjoint
    supports and $|P|\geq|A_g|/(kD)$ (since each step excludes at most $kD$ terms). Traceless operators on disjoint supports are Hilbert--Schmidt
    orthogonal, so the $u_p:=C_p/\norm{C_p}_2$, $p\in P$, are orthonormal,
    and $\langle u_p,C_{p'}\rangle=\norm{C_p}_2\,\delta_{pp'}$ for
    $p,p'\in P$.  Write $X:=K-R(g)KR(g)^\dagger$, so that
    $\Lambda_g=\frac1d\norm X_2^2$.  By Bessel's inequality for the
    orthonormal $u_p$,
    \begin{equation}
        \Lambda_g\;\geq\;\frac1d\sum_{p\in P}y_p^2,
        \qquad
        y_p:=\langle u_p,X\rangle ,
        \label{eq:app-gaussian-witnesses}
    \end{equation}
    and the $y_p$ are real since the $C_a$ are Hermitian.  Expanding $X=K-R(g)KR(g)^\dagger$ by
    \Cref{eq:app-gaussian-displacements},
    \begin{equation}
        y_p=\sum_{a\in A_g}\xi_a\langle u_p,C_a\rangle
        =\xi_p\norm{C_p}_2+\sum_{a\in A_g\setminus P}\xi_a\langle u_p,C_a\rangle .
        \label{eq:app-gaussian-yp}
    \end{equation}
    Each witness's own coupling $\xi_p$ enters only $y_p$, with coefficient
    $\norm{C_p}_2\geq\sqrt{c_0d}$; every other term involves only couplings
    outside $P$.

    Next, we compute anti-concentration bounds. Fix the couplings $(\xi_a)_{a\notin P}$.  Then the
    $y_p$ are independent Gaussians, each with standard deviation
    $\sigma\norm{C_p}_2\geq\sigma\sqrt{c_0d}$.  A Gaussian of standard
    deviation $s$ has density at most $1/(s\sqrt{2\pi})$, so it lies in an
    interval of half-width $r$ with probability at most $r\sqrt{2/\pi}/s$.
    The event $\Lambda_g<\eta$ forces $|y_p|<\sqrt{\eta d}$ for every
    $p\in P$, so, averaging over the fixed couplings,
    \begin{equation}
        \Pr\bigl[\Lambda_g<\eta\bigr]
        \;\leq\;\Bigl(\frac{2\eta}{\pi\sigma^2c_0}\Bigr)^{|P|/2}
        \;\leq\;\Bigl(\frac{2\eta}{\pi\sigma^2c_0}\Bigr)^{|A_g|/(2kD)}
        \qquad\text{for }\eta\leq\frac{\pi\sigma^2c_0}{2}.
        \label{eq:app-gaussian-small-ball}
    \end{equation}

    Finally, we count candidates and use a union bound. Note that by \Cref{eq:app-gaussian-displacements} the event
    $\Lambda_g<\eta$ depends on $g$ only through $A_g$ and the
    restriction of $g$ to the supports of the terms in $A_g$.  With
    $|A_g|=W$ there are at most $(Dn)^W$ choices of $A_g$ and at most
    $c^{kW}$ restrictions, hence at most $(DNc^k)^W$ distinct events.
    A union bound over these events, grouped by $W$, gives, with
    $x:=DNc^k(2\eta/(\pi\sigma^2c_0))^{1/(2kD)}$,
    \begin{equation}
        \Pr\bigl[\exists\,g\notin\overline{\grp H}:\ \Lambda_g<\eta\bigr]
        \;\leq\;\sum_{W\geq1}x^W\;\leq\;2x
        \qquad\text{for }x\leq\tfrac12 .
        \label{eq:app-gaussian-union}
    \end{equation}
    At $\eta=\gamma$ we have $x=\delta/2$, so the right-hand side is at
    most $\delta$; this $\eta$ also satisfies the condition of
    \Cref{eq:app-gaussian-small-ball}.
\end{proof}

The commutator bound that
\Cref{prop:fresh-commutator-window} assumes is what one draw of
disorder supplies.  For the Gaussian interaction model,
\Cref{thm:gaussian-uniform-gap-general} gives it uniformly over the false
candidates, and Chebyshev's inequality bounds the norm of the drawn
Hamiltonian.  Together they make the random-time statement a theorem about a
typical draw: the promise on $\Lambda$ is replaced by structural conditions
on the interaction family, and the disorder supplies the rest.
\begin{cor}[Polynomial window from one Gaussian draw]
    \label{cor:fresh-gaussian-window}
    Assume the Gaussian interaction model of
    \Cref{def:gaussian-interaction-model}, let $\gamma$ be the
    lower bound on $\Lambda_g$ of \Cref{thm:gaussian-uniform-gap-general},
    and let $0<\delta\leq1$.  Draw $K$ once, and take uniform times on a
    window $[0,T]$ with $T\geq2\sqrt{2/\gamma}$.  With probability at
    least $1-\delta-\frac{1}{3Dn}$ over $K$, the hidden subgroup is
    $\grp H_K=\overline{\grp H}$, and every
    $g\notin\overline{\grp H}$ has
    \begin{equation}
        \kappa_g(T)\geq\frac{\gamma}{64\,b^2\sigma^2D^2n^2}
        =\frac{\pi c_0}{128\,b^2D^2n^2}
        \Bigl(\frac{\delta}{2DNc^k}\Bigr)^{2kD}.
        \label{eq:app3-gaussian-gap}
    \end{equation}
    With $k,D,c,b,c_0,\delta$ fixed, $\gamma$ is inverse-polynomial
    of degree $2kD$, so
    \begin{equation}
    \label{eq:app-fresh-gaussian-window}
        \kappa_g(T)=1/\poly(n)\ \text{of degree }2+2kD,
        \quad\text{at}\quad T=2\sqrt{2/\gamma}=\poly(n)\ \text{of degree }kD.
    \end{equation}
\end{cor}
\begin{proof}
    We use two events.  First, by \Cref{thm:gaussian-uniform-gap-general},
    with probability at least $1-\delta$,
    \begin{equation}
        \Lambda_g=\frac1d\norm{K-R(g)KR(g)^\dagger}_2^2\;\geq\;\gamma
        \qquad\text{for every }g\notin\overline{\grp H}.
        \label{eq:app-fresh-gaussian-separation}
    \end{equation}
    Second, the norm of $K$ is controlled by the sum of the $|I|\leq Dn$
    couplings, $\norm K_\infty\leq b\sum_a|\xi_a|$, whose mean and variance
    are
    \begin{equation}
        \E\sum_a|\xi_a|=\sqrt{2/\pi}\,\sigma|I|\leq\sqrt{2/\pi}\,\sigma Dn,
        \qquad
        \operatorname{Var}\sum_a|\xi_a|=\Bigl(1-\frac2\pi\Bigr)\sigma^2|I|
        \leq\Bigl(1-\frac2\pi\Bigr)\sigma^2Dn ,
        \label{eq:app-fresh-gaussian-moments}
    \end{equation}
    using $\E|\xi_a|=\sqrt{2/\pi}\,\sigma$ and $\E\xi_a^2=\sigma^2$ for each
    coupling, and independence for the variance.  Exceeding $2\sigma Dn$
    requires a deviation of at least $(2-\sqrt{2/\pi})\,\sigma Dn$ above the
    mean, so by Chebyshev's inequality
    \begin{equation}
        \Pr\Bigl[\sum_a|\xi_a|>2\sigma Dn\Bigr]
        \;\leq\;\frac{1-2/\pi}{\bigl(2-\sqrt{2/\pi}\bigr)^2}\,\frac{1}{Dn}
        \;\leq\;\frac{1}{3Dn},
        \qquad\text{hence}\qquad
        \norm K_\infty\leq2b\sigma Dn
        \label{eq:app-fresh-gaussian-norm}
    \end{equation}
    with probability at least $1-\frac{1}{3Dn}$.

    By a union bound over the two failure events, both hold with
    probability at least $1-\delta-\frac{1}{3Dn}$.  On both events, every
    term of the family commutes with $R(h)$ for
    $h\in\overline{\grp H}$, so $\overline{\grp H}\leq\grp H_K$, and
    $\Lambda_g>0$ off $\overline{\grp H}$ by
    \Cref{eq:app-fresh-gaussian-separation}, so $\grp H_K=\overline{\grp H}$.
    Uniform times make $\grp H_K$ the hidden subgroup
    (\Cref{prop:fresh-random-time}).

    Finally, apply \Cref{prop:fresh-commutator-window}(i) with the lower
    bound $\Lambda':=\gamma\leq\Lambda$, and bound the spectral width by the
    norm, $G_{\max}\leq2\norm K_\infty\leq4b\sigma Dn$ (so $G_{\max}=O(n)$
    for the local model):
    \begin{equation*}
        \kappa_g(T)\;\geq\;\frac{\gamma}{4G_{\max}^2}
        \;\geq\;\frac{\gamma}{64\,b^2\sigma^2D^2n^2}.
    \end{equation*}
\end{proof}

In the main text, we provided the example of the Heisenberg chain. With random couplings it is an instance of a disordered spin chain.  The
symmetry is planted and nonabelian: the candidates act site by site, and
the learner must find the global $\cal D_4$ from
fresh-time data.
\begin{example}[Random-coupling Heisenberg chain, planted global $\cal D_4$]
    \label{ex:fresh-heisenberg-app}
    On each of $n$ qubits take the $XS$ representation of $\cal D_4$,
    $R_i(s^tr^k)=X^tS^k$ ($c=8$), and take the open chain with bonds
    \begin{equation}
        B_i=\tfrac1{\sqrt3}\bigl(X_iX_{i+1}+Y_iY_{i+1}+Z_iZ_{i+1}\bigr),
        \qquad i=1,\dots,n-1,
        \label{eq:app3-heisenberg-bond}
    \end{equation}
    with independent centered Gaussian couplings of variance $\sigma^2$.
    This is an instance of \Cref{def:gaussian-interaction-model}
    with $k=2$, $D=2$, $b=\sqrt3$.
    \begin{enumerate}[label=\textup{(\roman*)}]
        \item $\overline{\grp H}$ is the global copy of $\cal D_4$, the
              candidates $(h,\dots,h)$: nonabelian, containing the global
              $Z$-string $\prod_iZ_i$ and no single $Z_i$.  A false candidate
              is one with a domain wall, $h_i\neq h_{i+1}$ for some bond.
        \item The displacement floor is $c_0=4/3$.
        \item With probability at least $1-\delta-\frac{1}{6n}$ over the
              couplings, the hidden subgroup is $\grp H_K=\overline{\grp H}$, and for every
              $T\geq2\sqrt{2/\gamma}$ every false candidate has
              \begin{equation}
                  \kappa_g(T)\geq\frac{\pi}{1152\,n^2}
                  \Bigl(\frac{\delta}{256n}\Bigr)^{8},
                  \qquad
                  \gamma=\frac{2\pi\sigma^2}{3}\Bigl(\frac{\delta}{256n}\Bigr)^{8}.
                  \label{eq:app3-heisenberg-gap}
              \end{equation}
              With $\delta$ fixed, $\kappa_g(T)=1/\poly(n)$ of degree
              $10$, at a window $T=\poly(n)$ of degree $4$.
    \end{enumerate}
    The $SU(2)$ degeneracies of the spectrum are irrelevant, since no
    no-resonance condition is used.
\end{example}
These claims follow from the identity $XX+YY+ZZ=2\,\mathrm{SWAP}-I$,
so $B_i=(2\,\mathrm{SWAP}_{i,i+1}-I)/\sqrt3$, and for the candidate's
actions $U=R_i(h_i)$ and $V=R_{i+1}(h_{i+1})$ on sites $i,i+1$, $(U\otimes V)\,\mathrm{SWAP}\,(U\otimes V)^\dagger
=\mathrm{SWAP}\,(W\otimes W^\dagger)$ with $W:=VU^\dagger$.  Hence the
displacement of a bond is
$\frac1d\norm{B_i-R(g)B_iR(g)^\dagger}_2^2=\frac43\bigl(2-\tfrac12|\Tr W|^2\bigr)$,
which vanishes exactly when $W$ is scalar.  The eight matrices $X^tS^k$
are pairwise non-proportional, so a bond is fixed exactly when the
candidate acts by the same element on both of its sites.  The chain is
connected, so $\overline{\grp H}$ consists of the constant candidates
$(h,\dots,h)$; it is nonabelian since $XSX\propto S^\dagger$, contains
$\prod_iZ_i$ since $Z=S^2$, and a single $Z_i$ has a domain wall.  This
gives (i).
Among the non-scalar $X^tS^k$, $|\Tr|^2$ is $2$ for $S^{\pm1}$ and $0$ otherwise,
so every displacement is $4/3$ or $8/3$, which gives (ii).  Item (iii) is
\Cref{cor:fresh-gaussian-window} with $k=D=2$, $c=8$, $b=\sqrt3$, $c_0=4/3$.

\section{Further dynamical symmetry learning examples}

\label{app:further-examples}
\label{app:routes-tiers}
In this appendix we present further examples of gaps arising in dynamical symmetry learning. The examples are meant to impress the general fact that hidden subgroup problems arise in many instances of dynamical symmetry learning, across different sources of dynamics and access models. The examples in the main text were chosen for correspondence to physically natural situations -- some of the examples also demonstrate what happens with more engineered ensembles, complementing the perspective in the main text. Here, our main interest is not in the particulars of each proof, but rather in how frequently the phenomenon occurs. As such (and also in order to keep the length manageable), we will only give the physical shape of each instance and its gap, with the finer details of any argument left out.

\begin{example}[Commutant-Haar dynamics]
 \label{app:further-route2-commutant-haar}
 The simplest example of a HSP appearing comes from Haar dynamics over some commutant. Of course, this is a model ensemble (in the sense of the right-hand side of \Cref{eq:ergodic-equality}) rather than a physical example. Plant a subgroup $\grp H\leq\grp G$ that is closed, in the sense that no candidate outside $\grp H$ has $R(g)$ in the linear span of $R(\grp H)$. Note this is without loss of generality, since any unitary commuting with $R(\grp H)$ commutes with that whole span, so planting $\grp H$ plants its closure anyway, e.g. in the $XS$ case we know $Z$ eigenstates are automatically $S$ eigenstates. We can draw the dynamics once as a unitary $C$, which is
 Haar-random among unitaries commuting with $R(\grp H)$. Then, the hidden subgroup is almost surely $\grp H$, with
 trivial character. For every other candidate the overlap has mean
 $\E_C F_g(C)=\norm{P(R(g))}_2^2/d$, where $P$ is the projection onto the span of $R(\grp H)$, and the gap
 concentrates about the separation $\Delta_{\grp H}=1-\max_g\norm{P(R(g))}_2^2/d$ such that for false
 candidates $\Pr_C[|\varepsilon(C)-\Delta_{\grp H}|>t]\leq4Me^{-A t^2}$ where $M$ counts false candidates and $A$ grows with the dimension of the commutant (exponentially in $n$ for small $\grp H$). These quantities can all be calculated using standard Haar measure techniques. Hence, the gap concentrates despite $M$ being large. We have treated Haar dynamics over the commutant as a model ensemble, but such ensembles are well known to be approximated by random circuits built from symmetric gates~\cite{Hearth_PRX_2025_number_conserving_designs,Mitsuhashi_PRL_2025_symmetric_local_designs,Li_PRXQuantum_2024_SUd_designs}, which are then perhaps one step closer to being a physical source.
\end{example}
\begin{example}[Fresh draws from the commutant]
 \label{app:further-route3-engineered}
 This case easily extends to the EnsembleHSP case, where we are given fresh draws every time: if a fresh $C$ is drawn on every shot, as in randomized compiling within a symmetry~\cite{Wallman_PRA_2016_noise_tailoring}, the real-part gap is exactly $\Delta_{\grp H}$, with no concentration step, and it suffices that the circuit ensemble be a unitary 1-design for the commutant (jointly across symmetry sectors).
\end{example}

\begin{example}[Generic Hamiltonian evolution via spreading of spectral weight]
 \label{app:further-weighted-window}
 As in \Cref{sec:route1}, take a given Hamiltonian $K$ at one evolution time. In this setting, we point out that no-resonance conditions are not the only weak hypothesis which yields a gap. Recall from \Cref{eq:app-charfn} that $F_g(e^{-itK})$ has a diagonal component which fixes the size of the mean, and an off-diagonal component, which fixes the size of the gap as well as the fluctuations. In order for typical time to realize the gap, the off-diagonal weight must not concentrate at a few frequencies, so that its terms dephase. One can quantify this through two assumptions of the kind the eigenstate thermalization hypothesis predicts for chaotic systems~\cite{DAlessio_AdvPhys_2016_quantum_chaos_ETH}. First, the Bohr frequencies $G_{ab}$ do not cluster: for every window $I$ of width $\varepsilon\ll B$, the fraction $\mu(I)=\sum_{a\neq b,\,G_{ab}\in I}d_ad_b/d^2$ of pairs of energies with frequency in $I$ is $O(\varepsilon/B)$ (this is the distribution of energy gaps that controls equilibration times~\cite{GarciaPintos_PRX_2017_equilibration_time_scales}). Second, candidates are not special: no candidate weights a pair much more than average, $p_g(a,b)\leq C\,d_ad_b/d^2$ for $a\neq b$, with $C=\poly(n)$. Given these, if $D_0(g)\leq1-\Delta$, a time drawn uniformly from $[0,T]$ has $|F_g|<1-\Delta/2$ with probability at least $1-\delta$ once $T=O\bigl(C/(\delta^2\Delta^4B)\bigr)$. This is essentially the same situation as the main text, but using a different natural hypothesis in place of no-resonance.
\end{example}

\begin{example}[Non-commuting disordered drifts]
 \label{app:further-route2-noncommuting}
 In the main text we considered a commuting (diagonal) drift; the same picture extends to non-commuting drifts, such as a transverse-field Ising chain with Gaussian couplings followed by a phase-normalizing kick: at short period the Gaussian model of \Cref{thm:gaussian-uniform-gap-general} again gives an inverse-polynomial gap, and numerically the gap stays polynomial at a fixed period.
\end{example}

\end{document}